\documentclass[a4paper,oneside,12pt,openany]{book}

\usepackage{thesis}
\usepackage{macros}

\title{Wielding Quantum Circuits}
\author{Noé Delorme}
\subject{PhD thesis}
\degree{Doctor of Philosophy}
\institution{University of Lorraine}
\place{Nancy, France}
\date{December 2026}

\begin{document}

\thispagestyle{empty}

\begin{center}

    \includegraphics[height=1cm]{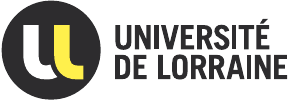}
    \hfill\small \textbf{École doctorale IAEM Lorraine}

    \vspace{-0.5cm}
    \noindent\rule{\textwidth}{0.5pt}

    \vspace{2.5cm}

    \Huge \textbf{Manier les circuits quantiques}

    \vspace{2.5cm}

    \Large \textbf{THÈSE} \\[0.5cm]
    \small présentée et soutenue publiquement le 11 décembre 2026 \\ pour l'obtention du \\
    \textbf{Doctorat de l'Université de Lorraine} \\
    (mention informatique) \\[0.5cm]
    par \\[0.5cm]
    \Large \textbf{Noé Delorme}

    \vspace{2.5cm}

    \small \textbf{Composition du jury}

    Véronique Cortier (présidente) -- Université de Lorraine, CNRS, LORIA\\[0.3em]
    Chris Heunen (rapporteur) -- University of Edinburgh\\[0.3em]
    Peter Selinger (rapporteur) -- Dalhousie University\\[0.3em]
    Mnacho Echenim (examinateur) -- Université Grenoble Alpes, CNRS, LIG \\[0.3em]
    Claudia Faggian (examinatrice) -- Université Paris Cité, CNRS, IRIF \\[0.3em]
    Simon Perdrix (directeur) -- Université de Lorraine, INRIA, LORIA 

    \vfill \noindent\rule{\textwidth}{0.5pt}

    \small \textbf{Laboratoire Lorrain de Recherche en Informatique et ses Applications — UMR 7503}
\end{center}

\chapter*{Remerciements}
\markboth{Remerciements}{Remerciements}

Je suis chanceux d'avoir croisé le chemin de Simon Perdrix, mon directeur, avec qui il a été si agréable de travailler ces quatre dernières années. Merci à lui pour les opportunités qu'il m'a données, la liberté qu'il m'a accordée, pour sa capacité à se rendre disponible au bon moment, ainsi que pour ses précieuses relectures de ce manuscrit.

Merci à mes autres coauteur·rices, Julie Cailler, Alexandre Clément, Sophie Tourret, et Renaud Vilmart, dont la contribution à nos différentes publications a été inestimable. Merci aussi à mes rapporteurs Chris Heunen et Peter Selinger, ainsi qu'aux autres membres de mon jury, Véronique Cortier, Mnacho Echenim, et Claudia Faggian.

Je ne remercierai jamais assez mes parents, pour la vie qu'ils m'ont offerte et, en particulier, la précieuse possibilité de faire les études de mon choix. Merci aussi à Maëlis et Sacha, ma fratrie dont je suis si fier. J'étends ces remerciements à mes grands-parents car les membres de ma famille sont les architectes de mon épanouissement.

Colossal merci à Nathan pour avoir partagé avec moi la ``Insane Colloc Max HD'' ainsi qu'un bureau opaque ces dernières années. Merci à lui et à Martin, mes deux compères qui ne sont pas frileux à l'idée de porter leurs croix. Merci à Ésaline et Zébulon pour le bonheur et l'amusement quotidiens que nous partageons. Merci aussi à Joe et Antoine pour les retraites d'écriture au bord de l'océan.

Pour finir, j'aimerais remercier tout particulièrement trois de mes enseignant·es qui ont eu un impact formidable sur ma vie. Merci à Hélène Simon d'avoir fait rayonner mes premières années de vie à l'école primaire. Merci à Xavier Martres de m'avoir fait découvrir les mathématiques de la meilleure manière possible. Merci à Olivier Hudry pour sa pédagogie hors du commun.
\thispagestyle{empty}

\begin{center}

    \vspace*{4cm}

    \Huge\textsc{Wielding Quantum Circuits}

    \vspace{1.5cm}

    \large by \\[0.5cm]
    \Large Noé Delorme

    \vspace{3cm}

    \large A thesis submitted to the \\
    University of Lorraine \\
    for the degree of \\
    \textsc{Doctor of Philosophy}

    \vfill

    \hfill Nancy, France \\
    \hfill 2026

\end{center}

\thispagestyle{empty}

\begin{center}

    \vspace*{15cm}

    In memory of Hélène Simon.

    \vfill

\end{center}

\tableofcontents

    \setboolean{english}{false}
    \setboolean{french}{true}
    \ifthenelse{\boolean{english}}{
    \chapter*{Introduction (English)}
    \markboth{Introduction (English)}{Introduction (English)}
    \addcontentsline{toc}{chapter}{Introduction (English)}
}{
    \chapter*{Introduction (French)}
    \markboth{Introduction (French)}{Introduction (French)}
    \addcontentsline{toc}{chapter}{Introduction (French)}
}

\ifthenelse{\boolean{english}}{
    \section*{Quantum computing}
}{
    \section*{L'informatique quantique}
}

\ifthenelse{\boolean{english}}{
    A fundamental question in theoretical computer science is to determine which functions can be automatically computed by a machine. Given a function, the goal is to know whether there exists an algorithm capable of computing its value for every possible input. However, not all functions admit such an algorithm: some are said to be uncomputable, since no automatic procedure allows their computation \cite{turing}. This limitation is in itself a surprising phenomenon that reveals certain characteristics of our world. In the 1930s, many independent models were proposed to mathematically formalize the notion of computability. For example, Turing machines are abstract devices that manipulate symbols written by a read/write head on an infinite tape according to simple instructions (for instance, if the machine is in state A and the current symbol is a $1$, then set the machine to state B, write the symbol $0$ and move the read/write head to the right). Although this kind of model is very rudimentary, it is entirely possible to implement any algorithm with it. It turns out that all these models of computation, defined in this way, coincide and are in fact equivalent \cite{cutland}. This reinforces our belief that the intuitive notion of computability has been correctly characterized. This foundational statement, commonly known as the physical Church-Turing thesis, is often stated as follows.

    \begin{center}
        \begin{minipage}{0.7\textwidth}
            \centering
            \vspace{0.5em}
            \emph{``Any computing device physically realizable in our world can be simulated by a Turing machine.''}
            \vspace{0.5em}
        \end{minipage}
    \end{center}

    This statement is very strong since the notion of ``physically realizable'' is very permissive. One can design computing devices that work with transistors, with DNA, with neurons, with atoms, or even with extraterrestrial elements. The idea of the Church-Turing thesis is to say that anything that is computable anywhere in the universe can be simulated by a simple Turing machine. For a long time, we believed that such simulations could always be carried out efficiently in the sense of complexity theory, that is, with a cost at most polynomial in terms of the number of elementary steps. Quantum computers, which constitute a new model of computation that could well be physically realizable \cite{preskill}, came to challenge this belief by offering, in certain specific cases, potential exponential efficiency gains over Turing machines.
}{
    Une question fondamentale en informatique théorique est de déterminer quelles fonctions peuvent être calculées automatiquement par une machine. Étant donné une fonction, l'objectif est de savoir s'il existe un algorithme capable de calculer sa valeur pour toute entrée possible. Cependant, toutes les fonctions n'admettent pas un tel algorithme : certaines sont dites non calculables, car aucune procédure automatique ne permet d'en effectuer le calcul \cite{turing}. Cette limitation est en elle-même un phénomène surprenant qui révèle certaines caractéristiques de notre monde. Dans les années 1930, de nombreux modèles indépendants sont proposés pour formaliser mathématiquement la notion de calculabilité. Par exemple, les machines de Turing sont des dispositifs abstraits qui permettent de manipuler des symboles écrits par une tête de lecture sur un ruban infini selon des instructions simples (par exemple, si la machine est dans l'état A et que le symbole actuel est un $1$, alors mettre la machine dans l'état B, écrire le symbole $0$ et déplacer la tête de lecture à droite). Bien que ce genre de modèle soit très rudimentaire, il est tout à fait possible d'implémenter n'importe quel algorithme avec. Il s'avère que tous ces modèles de calcul ainsi définis coïncident et sont en fait équivalents \cite{cutland}. Cela renforce notre croyance que la notion intuitive de calculabilité a été correctement caractérisée. Cette affirmation fondatrice, communément nommée thèse de Church-Turing physique, est souvent énoncée comme suit.
    \begin{center}
        \begin{minipage}{0.7\textwidth}
            \centering
            \vspace{0.5em}
            \emph{``Tout dispositif de calcul réalisable physiquement dans notre monde peut être simulé par une machine de Turing.''}
            \vspace{0.5em}
        \end{minipage}
    \end{center}
    Cette affirmation est très forte puisque la notion de ``physiquement réalisable'' est très permissive. On peut élaborer des dispositifs de calcul qui fonctionnent avec des transistors, avec de l'ADN, avec des neurones, avec des atomes, ou même avec des éléments extraterrestres. L'idée de la thèse de Church-Turing est de dire que tout ce qui est calculable quelque part dans l'univers peut être simulé par une simple machine de Turing. Pendant longtemps, nous avons pensé que de telles simulations pouvaient toujours être réalisées efficacement au sens de la théorie de la complexité, c'est-à-dire avec un coût au plus polynomial en termes de nombre d'étapes élémentaires. Les ordinateurs quantiques, qui constituent un nouveau modèle de calcul qui pourrait bien être physiquement réalisable \cite{preskill}, sont venus challenger cette croyance en proposant, dans certains cas très précis, des gains d'efficacité potentiellement exponentiels par rapport aux machines de Turing.
}

\ifthenelse{\boolean{english}}{
    Quantum mechanics, developed in the 1920s, is the study of the behavior of the smallest objects in the universe (atomic and subatomic scale) \cite{dirac}. In this model, the properties of objects (position, orientation, etc.) are not defined in an absolute way, rather, they are described by probability distributions. Thus, an object can be in a superposed state, that is, in several states at the same time. This may seem to be nothing more than a way of thinking, a way of describing things whose state we only partially know. It turns out that this is not the case, and that this principle of superposition is indeed real, since it makes it possible to produce experimentally measurable interferences \cite{alainaspect}. In the 1980s, physicists conceptualized quantum computers, in which bits are replaced by qubits (quantum bits) in an attempt to take advantage of the singular behavior of quantum mechanics \cite{feynman,deutsch85,benioff80}. Then, numerous contributions suggested that this new model could enable more efficient simulations, until Peter Shor, in 1994, developed an efficient quantum algorithm for prime factorization \cite{shor}. This provided a major motivation for quantum computers, since despite centuries of research, no one had ever found such an algorithm for a classical computer. Moreover, this could allow breaking many cryptographic systems currently widely used in society, such as the RSA protocol \cite{gerjuoy}. However, building a large-scale quantum computer remains a challenge. Current machines do not yet have a sufficient number of qubits, and many technological issues still need to be solved. Progress in the field is nonetheless rapid, particularly regarding error-correcting codes and fault-tolerant computing techniques. As an example, Craig Gidney's estimates of the resources needed to break RSA dropped from about twenty million physical qubits in 2019 \cite{gidney2019} to about one million in 2025 \cite{gidney2025}.
}{
    La mécanique quantique, développée dans les années 1920, est l'étude du comportement des tout petits objets de l'univers (échelle atomique et subatomique) \cite{dirac}. Dans ce modèle, les propriétés des objets (position, orientation, etc.) ne sont pas définies de manière absolue, elles sont plutôt décrites par des distributions de probabilité. Ainsi, un objet peut être dans un état superposé, c'est-à-dire, dans plusieurs états en même temps. Cela peut sembler n'être qu'une vue de l'esprit, un moyen de décrire des choses dont on ne connaît que partiellement l'état. Il se trouve que ce n'est pas le cas, et que ce principe de superposition est bel et bien réel, car il permet de produire des interférences qui sont mesurables expérimentalement \cite{alainaspect}. Dans les années 1980, les physiciens ont conceptualisé l'ordinateur quantique, dans lequel les bits sont remplacés par des qubits (bits quantiques) pour tenter de tirer profit du comportement singulier de la mécanique quantique \cite{feynman,deutsch85,benioff80}. Puis, de nombreuses contributions ont suggéré que ce nouveau modèle pourrait permettre des simulations plus efficaces, jusqu'à ce que Peter Shor, en 1994, élabore un algorithme quantique efficace pour la factorisation en facteurs premiers \cite{shor}. Cela fournit une motivation majeure pour l'ordinateur quantique, car malgré des siècles de recherche, personne n'a jamais trouvé un tel algorithme pour un ordinateur classique. De plus, cela pourrait permettre de casser de nombreux systèmes de cryptographie actuellement largement utilisés dans la société comme le protocole RSA \cite{gerjuoy}. Toutefois, la réalisation d'un ordinateur quantique à grande échelle reste un défi. Les machines actuelles ne disposent pas encore d'un nombre de qubits suffisant et de nombreuses problématiques technologiques doivent encore être résolues. Les progrès du domaine sont néanmoins rapides, notamment concernant les codes correcteurs d'erreurs et les techniques de calcul tolérant aux fautes. À titre d'exemple, les estimations de Craig Gidney concernant les ressources nécessaires pour casser RSA sont passées d'environ vingt millions de qubits physiques en 2019 \cite{gidney2019} à environ un million en 2025 \cite{gidney2025}.
}

\ifthenelse{\boolean{english}}{
    The mathematical formalism used to rigorously define quantum mechanics is linear algebra \cite{vonneumann,nielsenchuang}. Information is encoded with qubits whose state is described by a unit vector in a Hilbert space, and quantum operations, that is, algorithms, are encoded by complex unitary matrices. Since quantum systems can be in superposed states, these vectors and matrices are of exponential size with respect to the number of qubits, which raises two issues: on the one hand, manipulating matrices of exponential size is very costly; on the other hand, the matrix representation lacks intuition for humans. Graphical languages are then used to describe operations at a higher level of abstraction than matrices. This is often achieved by fixing a set of elementary primitives that can be combined to build complex operations. For example, in classical computing, algorithms can be described using the graphical language of Boolean circuits, in which operations are described as compositions of logical gates such as AND, OR, NOT, etc. Similarly, quantum circuits, introduced by David Deutsch in the 1980s \cite{deutsch89}, allow a first level of abstraction to be reached for quantum computing. At an even higher level of abstraction, and by adopting a purely syntactic approach, one can define programming languages that allow even more complex instructions to be written, such as conditions, loops, memory allocation, etc. There is a plethora of quantum programming languages, each with its own syntax and unique features \cite{quipper,protoquipper,sqrtpi,hadamardpi,qcarejustphase,silvaphdthesis}. Although in classical computing, programming languages are clearly more useful than Boolean circuits for designing complex algorithms, this is not necessarily the case in quantum computing. Indeed, the development of quantum algorithms is carried out at a lower level of abstraction. Perhaps this is because we are still at the early stages of these new technologies and our progress is still dictated by physical constraints, or perhaps it is because the efficiency gain promised by quantum computing lies at the atomic level. Either way, wielding quantum circuits is a crucial task in our quest for a high-performing quantum computer.
}{
    Le formalisme mathématique utilisé pour définir rigoureusement la mécanique quantique est l'algèbre linéaire \cite{vonneumann,nielsenchuang}. L'information est encodée avec des qubits dont l'état est décrit par un vecteur unitaire dans un espace de Hilbert, et les opérations quantiques, c'est-à-dire les algorithmes, sont encodées par des matrices unitaires complexes. Comme les systèmes quantiques peuvent être dans des états superposés, ces vecteurs et ces matrices sont de taille exponentielle par rapport au nombre de qubits, ce qui induit deux problématiques : d'une part, manipuler des matrices de taille exponentielle est très coûteux ; d'autre part, la représentation matricielle manque d'intuition pour les humains. On utilise alors des langages graphiques permettant de décrire les opérations avec un plus haut niveau d'abstraction que les matrices. Cela est souvent réalisé en se fixant un ensemble de primitives élémentaires que l'on peut combiner pour construire des opérations complexes. Par exemple, en informatique classique, on peut décrire les algorithmes en utilisant le langage graphique des circuits booléens, dans lequel les opérations sont décrites comme des compositions de portes logiques telles que ET, OU, NON, etc. De manière similaire, les circuits quantiques, introduits par David Deutsch dans les années 1980 \cite{deutsch89}, permettent de franchir un premier niveau d'abstraction pour l'informatique quantique. Avec un niveau d'abstraction encore plus haut, et en adoptant une approche purement syntaxique, on peut définir des langages de programmation permettant d'écrire des instructions encore plus complexes telles que des conditions, des boucles, de l'allocation de mémoire, etc. Il existe pléthore de langages de programmation quantiques, chacun avec sa syntaxe et ses spécificités \cite{quipper,protoquipper,sqrtpi,hadamardpi,qcarejustphase,silvaphdthesis}. Bien qu'en informatique classique, les langages de programmation soient clairement plus utiles que les circuits booléens dans la conception d'algorithmes complexes, ce n'est pas forcément le cas en informatique quantique. En effet, le développement des algorithmes quantiques est mené avec un plus bas niveau d'abstraction. Peut-être est-ce parce que nous sommes encore aux balbutiements de ces nouvelles technologies et que nos avancées sont encore dictées par les contraintes physiques, ou bien est-ce parce que le gain d'efficacité promis par l'informatique quantique se situe au niveau atomique. Quoi qu'il en soit, manier les circuits quantiques est une tâche cruciale dans notre quête d'un ordinateur quantique performant.
}

\ifthenelse{\boolean{english}}{
    \section*{Quantum circuits}
}{
    \section*{Les circuits quantiques}
}

\ifthenelse{\boolean{english}}{
    In a quantum circuit, qubits are represented by wires, and the elementary primitives (called quantum gates) are represented by boxes. By convention, circuits are read from left to right. In the following example, the circuit describes a quantum system with three qubits whose evolution is governed by well-known quantum gates: CNOT, Hadamard, Pauli Z, and Phase S.
    \begin{gather*}
        \tf{in/rewrite_example_left}
    \end{gather*}
    Note that one can stretch the wires, twist them, and even move the gates along the wires without changing the interpretation of the circuit. There are thus several ways of drawing the same circuit. To formalize this, we use the concept of a ``string diagram'', which is provided by category theory, and more precisely by the formalism of PROPs \cite{surveyselinger}. This allows us to define graphical languages from a set of generators corresponding to the elementary primitives, while also giving us the mathematical tools to reason graphically and rigorously at the same time. Below are examples of equalities that are valid by definition when using the formalism of PROPs.
    \begin{gather*}
        \tf{in/seqid_left}=\tf{in/seqid_right}, \hspace{2em}
        \tf{ca/inv_left}=\tf{ca/inv_right}, \hspace{2em}
        \tf{in/inter_left}=\tf{in/inter_right}.
    \end{gather*}
    Moreover, for the same reason that there are several ways to program an algorithm, there are several ways to compose quantum gates to achieve the same quantum operation. For example, the circuits
    \begin{gather*}
        \tf{in/eq_example_left}
        \hspace{2em}\text{and}\hspace{2em}
        \tf{in/eq_example_right}
    \end{gather*}
    are equivalent, in the sense that they implement the same unitary matrix. Yet they are very different, both in terms of the number of gates and in terms of the types of gates. In order to capture this kind of circuit equivalence, we use local rewrite rules that allow a circuit to be transformed into other equivalent circuits. These rules can be viewed as axioms governing the behavior of quantum gates. For example, given that the Hadamard gate \tf{qc/H} is self-inverse, the axiom $\tf{qc/hh_left}=\tf{qc/hh_right}$ is valid and can be used in the following transformation while preserving the interpretation of the circuit.
    \begin{gather*}
        \tf{in/rewrite_example_left}\longrightarrow\tf{in/rewrite_example_right}
    \end{gather*}
    It is therefore very natural to ask what the valid axioms are and how we can be certain that we have enough of them to characterize all possible equivalences. Formally, an axiomatization, that is, a set of axioms, is said to be complete when it guarantees that two equivalent quantum circuits can always be transformed into one another using its axioms. This property is very strong and is often very difficult to establish. In practice, there are essentially two ways of proving a completeness result for a graphical language: either one encodes the language into another one for which a completeness result already exists, and then tries to extract the necessary axioms; or one finds a self-contained proof, often based on a unique normal form to which all equivalent circuits can be reduced.
}{
    Dans un circuit quantique, les qubits sont représentés par des fils, et les primitives élémentaires (appelées portes quantiques) sont représentées par des boîtes. Par convention, les circuits se lisent de gauche à droite. Dans l'exemple suivant, le circuit décrit un système quantique comportant trois qubits dont l'évolution est régie par des portes quantiques bien connues : CNOT, Hadamard, Pauli Z, et Phase S.
    \begin{gather*}
        \tf{in/rewrite_example_left}
    \end{gather*}
    Remarquez que l'on peut étirer les fils, les tordre, et même bouger les portes le long des fils sans pour autant changer l'interprétation du circuit. Il y a donc plusieurs manières de dessiner un même circuit. Pour formaliser cela, on utilise le concept de ``diagramme de fils'' qui est fourni par la théorie des catégories, et plus précisément par le formalisme des PROPs \cite{surveyselinger}. Cela nous permet de définir des langages graphiques à partir d'un ensemble de générateurs correspondant aux primitives élémentaires, tout en nous offrant les outils mathématiques pour raisonner graphiquement et rigoureusement en même temps. Ci-dessous, des exemples d'égalités qui sont valides par définition quand on utilise le formalisme des PROPs.
    \begin{gather*}
        \tf{in/seqid_left}=\tf{in/seqid_right}, \hspace{2em}
        \tf{ca/inv_left}=\tf{ca/inv_right}, \hspace{2em}
        \tf{in/inter_left}=\tf{in/inter_right}.
    \end{gather*}
    De plus, pour la même raison qu'il existe plusieurs manières de programmer un algorithme, il existe plusieurs moyens de composer les portes quantiques pour réaliser une même opération quantique. Par exemple, les circuits
    \begin{gather*}
        \tf{in/eq_example_left}
        \hspace{2em}\text{et}\hspace{2em}
        \tf{in/eq_example_right}
    \end{gather*}
    sont équivalents, au sens où ils implémentent la même matrice unitaire. Pourtant, ils sont très différents, aussi bien en termes de nombre de portes qu'en termes de types de portes. Afin de capturer ce genre d'équivalence de circuits, on utilise des règles de réécriture locales qui permettent de transformer un circuit en d'autres circuits équivalents. Ces règles peuvent être perçues comme des axiomes gouvernant le comportement des portes quantiques. Par exemple, étant donné que la porte Hadamard \tf{qc/H} est auto-inverse, l'axiome $\tf{qc/hh_left}=\tf{qc/hh_right}$ est valide et on peut l'utiliser dans la transformation suivante tout en préservant l'interprétation du circuit.
    \begin{gather*}
        \tf{in/rewrite_example_left}\longrightarrow\tf{in/rewrite_example_right}
    \end{gather*}
    Il est donc très naturel de se demander quels sont les axiomes valides et comment être certain que nous en avons assez pour caractériser toutes les équivalences possibles. Formellement, on dit qu'une axiomatisation, c'est-à-dire un ensemble d'axiomes, est complète lorsqu'elle garantit que deux circuits quantiques équivalents peuvent toujours être transformés l'un en l'autre en utilisant ses axiomes. Cette propriété est très forte et bien souvent très difficile à établir. En pratique, il existe essentiellement deux manières de prouver un résultat de complétude pour un langage graphique : soit on encode notre langage dans un autre pour lequel il existe déjà un résultat de complétude, puis on essaye d'extraire les axiomes nécessaires ; soit on trouve une preuve autonome, souvent basée sur une forme normale unique vers laquelle tous les circuits équivalents peuvent se réduire.
}

\ifthenelse{\boolean{english}}{
    In addition to quantum circuits, there are many other quantum graphical languages. The most studied of these is undoubtedly the ZX-calculus \cite{coeckeduncan}. More expressive than quantum circuits, it can express all linear maps and its diagrams are more flexible (for example, wires can form loops). In fact, any quantum circuit can be regarded as a ZX-diagram, but the converse is not true \cite{pqs}. There are also many variants, such as the ZH-calculus, the ZW-calculus, and the ZXW-calculus \cite{zh,zw,zxw,zxwhrecipe}. These languages have been extensively studied and offer numerous applications ranging from quantum compilation to the design of error-correcting codes \cite{zxmbqc,zxflow,zxcode}. In particular, certain quantum circuit optimizations can be carried out using the ZX-calculus. The circuit is first represented as a ZX-diagram, on which various optimizations are applied to obtain an optimized ZX-diagram. It is then necessary to extract a quantum circuit from this diagram, a step that may be, however, particularly costly in terms of computation time and that can reduce the efficiency of the optimization \cite{qcoptizx,zxextraction}. In parallel, there are also graphical languages based on specific technologies, such as the PBS-calculus and the LOv-calculus based on quantum optics \cite{pbs,lov}. In this thesis, we focus exclusively on quantum circuits.
}{
    En plus des circuits quantiques, il existe de nombreux autres langages graphiques quantiques. Le plus étudié d'entre eux est sans doute le ZX-calcul \cite{coeckeduncan}. Plus expressif que les circuits quantiques, il permet d'exprimer toutes les applications linéaires et ses diagrammes sont plus flexibles (par exemple, les fils peuvent faire des boucles). En fait, n'importe quel circuit quantique peut être considéré comme un ZX-diagramme, mais l'inverse n'est pas vrai \cite{pqs}. Il existe aussi de nombreuses variantes comme le ZH-calcul, le ZW-calcul, ou encore le ZXW-calcul \cite{zh,zw,zxw,zxwhrecipe}. Ces langages ont été beaucoup étudiés et offrent de multiples applications allant de la compilation quantique jusqu'à la conception de codes correcteurs d'erreurs \cite{zxmbqc,zxflow,zxcode}. Notamment, certaines optimisations de circuits quantiques peuvent être réalisées à l'aide du ZX-calcul. Le circuit est tout d'abord représenté sous la forme d'un ZX-diagramme, sur lequel différentes optimisations sont appliquées afin d'obtenir un ZX-diagramme optimisé. Il est ensuite nécessaire d'extraire un circuit quantique à partir de ce diagramme, une étape qui peut être toutefois particulièrement coûteuse en temps de calcul et qui peut réduire l'efficacité de l'optimisation \cite{qcoptizx,zxextraction}. En parallèle, il existe aussi des langages graphiques basés sur des technologies précises, comme le PBS-calcul et le LOv-calcul basés sur l'optique quantique \cite{pbs,lov}. Dans cette thèse, nous nous intéressons exclusivement aux circuits quantiques.
}

\ifthenelse{\boolean{english}}{
    Depending on which quantum gates are allowed, circuits can express different classes of quantum operations. For example, if only the CNOT, Hadamard and Phase S gates are allowed, one can express exactly the fragment of so-called Clifford operations. Although this fragment is very useful in quantum computing, it is not sufficient to outperform classical computing. Indeed, the Gottesman-Knill theorem implies that any Clifford circuit can be efficiently simulated with a classical computer \cite{gottesman,nielsenchuang}. To reveal the full power of quantum computing, a non-Clifford gate must be added, such as the T gate, defining the Clifford+T fragment, which is approximately universal, that is, any quantum operation can be approximated as precisely as desired \cite{barenco,nielsenchuang}. In order to define an (exactly) universal graphical language, that is, one with which any quantum operation can be implemented exactly, parametrized gates must be used. For example, the rotation gates $Z(\alpha)$, parametrized by $\alpha\in\R$, form a universal set of gates when combined with the CNOT and Hadamard gates. Thus, a key goal in designing a graphical language is to achieve completeness while ensuring universality.
}{
    Selon les portes quantiques que l'on s'autorise, les circuits peuvent exprimer des classes d'opérations quantiques différentes. Par exemple, si on ne s'autorise que les portes CNOT, Hadamard et Phase S, on peut exprimer exactement le fragment d'opérations dites de Clifford. Bien que ce fragment soit très utile en informatique quantique, il n'est pas suffisant pour surpasser l'informatique classique. En effet, le théorème de Gottesman-Knill implique que n'importe quel circuit Clifford peut être simulé efficacement avec un ordinateur classique \cite{gottesman,nielsenchuang}. Pour révéler la pleine puissance de l'informatique quantique, il faut ajouter une porte qui n'est pas Clifford comme la porte T, définissant le fragment Clifford+T approximativement universel, c'est-à-dire que toute opération unitaire peut être approchée aussi précisément que souhaité \cite{barenco,nielsenchuang}. Afin de définir un langage graphique (exactement) universel, c'est-à-dire, avec lequel on peut implémenter exactement n'importe quelle opération quantique, on doit utiliser des portes paramétrées. Par exemple, les portes de rotation $Z(\alpha)$, paramétrées par $\alpha\in\R$, forment un ensemble de portes universel lorsqu'elles sont accompagnées des portes CNOT et Hadamard. Ainsi, l'un des principaux objectifs dans la conception d'un langage graphique est d'obtenir la complétude tout en garantissant l'universalité.
}

\ifthenelse{\boolean{english}}{
    Proving the completeness of a quantum graphical language turned out to be a difficult problem that took several decades to solve. This is why intermediate partial completeness results are often proved, restricted to non-universal fragments for which it is easier to establish normal forms. Thus, numerous completeness results have been established for non-universal fragments of quantum circuits: Clifford circuits \cite{clifford}, real Clifford circuits \cite{realclifford}, Clifford+T circuits on $2$ qubits \cite{2qubitscliffordt}, Clifford+CS circuits on $3$ qubits \cite{3qubitscliffordcs}, Clifford circuits for qutrits (the quantum analogue of trits, which can be in the states $0$, $1$ and $2$) \cite{qutritclifford}, Toffoli-Hadamard circuits on $3$ qubits \cite{toffolihadamard}, as well as multiple reversible fragments based on CNOTs \cite{cnot,tof,cnotrules,rev,cnotdihedral}. To date, completeness for Clifford+T circuits with an arbitrary number of qubits has not been established and remains an open problem of great importance. Despite the ubiquity of quantum circuits, the first completeness result for an approximately universal quantum graphical language was established for the ZX-calculus in 2017 \cite{zxcliffordt}. Since then, complete axiomatizations have been found for other (exactly) universal fragments of the ZX-calculus, as well as for its variants the ZH-calculus and the ZW-calculus \cite{zx,zxjournal,zxwang,zh,zw}. In parallel, completeness has been established independently for the PBS-calculus and the LOv-calculus \cite{pbs,lov}. It is only very recently, in 2023, that the first completeness result for a universal fragment of quantum circuits was established \cite{completeness}. This result marks the starting point of this thesis and stands as a major breakthrough, as it addresses a problem that has remained unresolved for about thirty years. It was obtained using a complex encoding/decoding procedure between quantum circuits and the optical circuits of the LOv-calculus.
}{
    Prouver la complétude d'un langage graphique quantique s'est avéré être un problème difficile qui a mis plusieurs décennies avant d'être résolu. C'est pourquoi on prouve souvent des résultats intermédiaires partiels de complétude qui se restreignent à des fragments non universels pour lesquels il est plus facile d'établir des formes normales. Ainsi, de nombreux résultats de complétude ont été établis pour des fragments non universels de circuits quantiques : les circuits Clifford \cite{clifford}, les circuits Clifford réels \cite{realclifford}, les circuits Clifford+T sur $2$ qubits \cite{2qubitscliffordt}, les circuits Clifford+CS sur $3$ qubits \cite{3qubitscliffordcs}, les circuits Clifford pour les qutrits (l'analogue quantique des trits pouvant être dans les états $0$, $1$ et $2$) \cite{qutritclifford}, les circuits Toffoli-Hadamard sur $3$ qubits \cite{toffolihadamard}, ou encore de multiples fragments réversibles basés sur les CNOTs \cite{cnot,tof,cnotrules,rev,cnotdihedral}. À ce jour, la complétude pour les circuits Clifford+T comportant un nombre arbitraire de qubits n'a pas été établie et reste un problème ouvert de grande importance. Malgré l'omniprésence des circuits quantiques, le premier résultat de complétude pour un langage graphique quantique approximativement universel a été établi pour le ZX-calcul en 2017 \cite{zxcliffordt}. Depuis lors, des axiomatisations complètes ont été trouvées pour d'autres fragments (exactement) universels du ZX-calcul ainsi que pour ses variantes ZH-calcul et ZW-calcul \cite{zx,zxjournal,zxwang,zh,zw}. En parallèle, la complétude a été établie de manière indépendante pour le PBS-calcul et le LOv-calcul \cite{pbs,lov}. Ce n'est que très récemment, en 2023, que le premier résultat de complétude pour un fragment universel de circuits quantiques a été établi \cite{completeness}. Ce résultat marque le point de départ de cette thèse, et fait figure de percée majeure, car il répond à un problème ouvert depuis une trentaine d'années. Il a été obtenu à l'aide d'une procédure complexe d'encodage/décodage entre les circuits quantiques et les circuits optiques du LOv-calcul.
}

\ifthenelse{\boolean{english}}{
    By the end of the 2010s, quantum computing had entered the NISQ era (Noisy Intermediate-Scale Quantum), characterized by inherent limitations on the size and depth of quantum circuits, the cost of particularly expensive gates, and the number of qubits that can be supported by experimental hardware. While advances in quantum error correction are initiating a transition toward the FTQ era (Fault-Tolerant Quantum), these constraints remain decisive today. Consequently, the degree of circuit optimization directly influences the range of applications of quantum computers \cite{preskill}. In quantum compilation, working with circuits by graphically manipulating their equivalences is a promising way to achieve such optimizations \cite{qccompilation,qcoptitemplate,qcoptinonclifford,qcopticmapping}. These transformations also make it possible to adapt a circuit to hardware architecture constraints, for example by respecting qubit connectivity \cite{qcoptitopology,qcoptinisq}. Quantum circuit equivalences also play an essential role in fault-tolerant computing protocols, where certain circuits must be transformed in order to be compatible with quantum error-correction schemes \cite{qcoptifaulttolerant}. Moreover, formally verifying and certifying circuit equivalences makes it possible to show that two circuits, possibly obtained through different compilation pipelines, do indeed implement the same quantum operation \cite{qcoptiverif}. However, these problems are generally complex, since from a theoretical point of view they belong to complexity classes known to be hard \cite{complexityqccompilation,identitycheckqma,identitycheckqmashort,identitycheckqmaexact,optiqcnphard,zxextraction}. This motivates the development of graphical languages that allow for diagrammatic reasoning.
}{
    À la fin des années 2010, l'informatique quantique est entrée dans l'ère NISQ (Noisy Intermediate-Scale Quantum), caractérisée par des limitations inhérentes à la taille, à la profondeur, au coût de portes particulièrement onéreuses, et au nombre de qubits des circuits quantiques pouvant être pris en charge par le matériel expérimental. Alors que les progrès de la correction d'erreurs quantiques amorcent une transition vers l'ère FTQ (Fault-Tolerant Quantum), ces contraintes restent aujourd'hui déterminantes. Par conséquent, le degré d'optimisation des circuits influe directement sur le champ d'application des ordinateurs quantiques \cite{preskill}. En compilation quantique, manier les circuits en manipulant graphiquement leurs équivalences est un moyen prometteur pour accomplir de telles optimisations \cite{qccompilation,qcoptitemplate,qcoptinonclifford,qcopticmapping}. Ces transformations permettent également d'adapter un circuit à des contraintes d'architecture matérielle, par exemple en respectant la connectivité des qubits \cite{qcoptitopology,qcoptinisq}. Les équivalences de circuits quantiques jouent aussi un rôle essentiel dans les protocoles de calcul tolérant aux fautes, où certains circuits doivent être transformés afin d'être compatibles avec des schémas de correction d'erreurs quantiques \cite{qcoptifaulttolerant}. D'autre part, vérifier et certifier formellement les équivalences de circuits permet de démontrer que deux circuits, éventuellement obtenus par des chaînes de compilation différentes, réalisent bien la même opération quantique \cite{qcoptiverif}. En revanche, ces problèmes sont en général complexes, car d'un point de vue théorique, ils appartiennent à des classes de complexité réputées difficiles \cite{complexityqccompilation,identitycheckqma,identitycheckqmashort,identitycheckqmaexact,optiqcnphard,zxextraction}. Cela motive le développement de langages graphiques permettant de raisonner diagrammatiquement.
}

\ifthenelse{\boolean{english}}{
    \section*{Contributions}
}{
    \section*{Contributions}
}

\ifthenelse{\boolean{english}}{
    In this thesis, we improve upon the universal completeness result obtained for quantum circuits \cite{completeness} in several ways: by providing a minimal complete axiomatization consisting only of simple axioms; by increasing the expressiveness of the language; by defining a new general formalism allowing control to be expressed as a constructor; and by laying foundations for formally verifying and certifying the equivalence of quantum circuits. The contributions of this thesis are thus divided into four parts corresponding to Chapters \ref{ch:qc}, \ref{ch:ex}, \ref{ch:cp}, and \ref{ch:tr} (Chapters \ref{ch:qm} and \ref{ch:ca} being introductory chapters recalling the essential definitions and fixing the mathematical notations needed for the rest of the thesis). More precisely, Chapters \ref{ch:qc} and \ref{ch:ex} correspond to the publications \cite{extensions,minimality}, while including new versions of the original proofs that have been improved. Then, Chapters \ref{ch:cp} and \ref{ch:tr} correspond to the publications \cite{controlledprop,controlledproplmcs} and \cite{trsverification,benchmarks} respectively. In what follows, we provide summaries of each of the main chapters, detailing their context and the contributions they contain. Also, the following diagram constitutes a synthetic overview of the various graphical languages defined and studied throughout this thesis, offering the reader a visual reference point to which they can refer throughout their reading. The notations in the first row correspond to the graphical languages, and those in the second row correspond to different classes of quantum operations. An arrow $x\hookrightarrow y$ indicates that the circuits of $x$ are also in $y$. An arrow $x\longrightarrow y$ labeled by $z$ indicates that the circuits of $x$ are interpreted as elements of $y$ via the function $z$.
    \begin{gather*}
        \ltf{in/sumup}
    \end{gather*}
}{
    Dans cette thèse, nous améliorons le résultat de complétude universelle obtenu pour les circuits quantiques \cite{completeness} de plusieurs manières : en fournissant une axiomatisation complète minimale ne comportant que des axiomes simples ; en augmentant l'expressivité du langage ; en définissant un nouveau formalisme général permettant d'exprimer le contrôle comme un constructeur ; et en établissant des fondations pour vérifier et certifier formellement les équivalences de circuits quantiques. Les contributions de cette thèse sont alors divisées en quatre parties correspondant aux chapitres \ref{ch:qc}, \ref{ch:ex}, \ref{ch:cp}, et \ref{ch:tr} (les chapitres \ref{ch:qm} et \ref{ch:ca} étant des chapitres introductifs rappelant les définitions essentielles, et fixant les notations mathématiques nécessaires pour le reste de la thèse). Plus précisément, les chapitres \ref{ch:qc} et \ref{ch:ex} correspondent aux publications \cite{extensions,minimality} tout en incluant de nouvelles versions de preuves originales et améliorées. Puis, les chapitres \ref{ch:cp} et \ref{ch:tr} correspondent aux publications \cite{controlledprop,controlledproplmcs} et \cite{trsverification,benchmarks} respectivement. Dans la suite, nous fournissons des résumés de chacun des chapitres principaux en détaillant leur contexte et les contributions qu'ils contiennent. Aussi, le diagramme suivant constitue un aperçu synthétique des différents langages graphiques définis et étudiés tout au long de cette thèse, offrant au lecteur un point de référence visuel auquel il pourra se référer tout au long de sa lecture. Les notations de la première ligne correspondent aux langages graphiques, et celles de la seconde ligne correspondent à différentes classes d'opérations quantiques. Une flèche $x\hookrightarrow y$ indique que les circuits de $x$ sont aussi dans $y$. Une flèche $x\longrightarrow y$ étiquetée par $z$ indique que les circuits de $x$ sont interprétés comme des éléments de $y$ via la fonction $z$.
    \begin{gather*}
        \ltf{in/sumup}
    \end{gather*}
}

\ifthenelse{\boolean{english}}{\subsubsection{\hyperref[ch:qc]{Chapter 3: Minimal axiomatization}}}{\subsubsection{\hyperref[ch:qc]{Chapitre 3 : Axiomatisation minimale}}}
\ifthenelse{\boolean{english}}{
    In this chapter, we focus on the most elementary class of quantum circuits that we will study in this thesis: \emph{unitary quantum circuits}, whose graphical language is $\catuni$. This type of circuit can express all unitary operations exactly, thus defining a universal language. As mentioned previously, these circuits have already been studied and equipped with a complete axiomatization via an elaborate procedure involving an encoding/decoding scheme between quantum circuits and optical circuits \cite{completeness}. Consequently, the resulting axiomatization contains residues of the technicalities encountered in the proofs. More precisely, it contains $19$ axioms, several of which are complex and offer little insight into their interpretation. Notably, the most complex of them---which we informally call the \emph{monster axiom}---involves $13$ parameters and an unbounded number of qubits. In fact, this axiom represents an infinite family of equations containing one instance for each number of qubits $n\in\N$. It is represented graphically as follows.
    \begin{gather*}
        \scalebox{0.8}{{\fontsize{10pt}{12pt}\selectfont\input{qc/on_etc_left.tikz}}}=\scalebox{0.8}{{\fontsize{10pt}{12pt}\selectfont\input{qc/on_etc_right.tikz}}}
    \end{gather*}
    
    We substantially improve upon the original completeness result by providing two new complete axiomatizations, each consisting of only $10$ simpler and more transparent axioms. In particular, the monster axiom is replaced by a new axiom, graphically represented as
    \begin{gather*}
        \scalebox{0.8}{{\fontsize{10pt}{12pt}\selectfont\input{qc/zn_etc_left.tikz}}}=\scalebox{0.8}{{\fontsize{10pt}{12pt}\selectfont\input{qc/zn_etc_right.tikz}}}
    \end{gather*}
    which also involves an unbounded number of qubits. However, its interpretation is trivial: Z rotations are $2\pi$-periodic, even when controlled by multiple qubits. To this end, we first establish intermediate completeness results for subclasses of unitary quantum circuits, before extending them to the whole language. In particular, we provide a normal form as well as a normalization procedure for one-qubit circuits, and extend this result to controlled gates. This not only helps clarify the structure of unitary quantum circuits, but also highlights the essential role played by each axiom.
    
    It is natural to ask whether our new axiomatizations can be further simplified. It turns out that both are minimal, meaning that no axiom can be removed without losing completeness, which implies that the axioms are independent of one another. Minimality is an essential property when designing a graphical language, as it helps identify the essential properties of the underlying structure (in our case, unitary quantum operations). It should be noted, however, that minimality does not imply optimality of the number of axioms. Indeed, it might be possible to merge two axioms into a single stronger one, possibly at the expense of intuition. In reality, the goal is to find a minimal axiomatization composed of axioms that admit simple and intuitive interpretations. Our new axiomatizations satisfy this criterion. It is nonetheless interesting to note that the presence of an axiom representing an infinite family of equations involving an arbitrary number of qubits is not desirable in itself. Yet we show that each instance of these equations is necessary to guarantee completeness, regardless of which other axioms are allowed. This result is surprising and can be generalized into an impossibility result: for any graphical language representing exactly the unitary operations, there is no complete axiomatization whose axioms involve a bounded number of qubits. This fundamental limitation is particularly troubling, since the purpose of such an axiomatization is to allow axioms to be applied locally, whereas in practice, the equivalence of two quantum circuits involving $n$ qubits sometimes requires the use of an axiom that itself involves $n$ qubits. This provides a natural motivation for the remainder of the thesis: defining graphical languages of quantum circuits that escape the conditions of this impossibility result.

    This is the first minimality result for a universal quantum graphical language. Indeed, while the first universal completeness results were obtained for the ZX-calculus \cite{zx,zxwang,zxjournal}, and despite considerable effort and significant progress in recent years, only near-minimal axiomatizations (that is, ones for which the necessity of most, but not all, of the axioms has been proved) have been introduced for the ZX-calculus \cite{eulernecessity,simplifiedzxstablizer,zxstablizer,simplifiedzxcliffordt,nearminimalzx} and its variants such as the ZH-calculus \cite{phasefreezh,nearminimalzh}. Only the PBS-calculus has been equipped with complete and minimal axiomatizations \cite{pbs,minimalpbs}. Note, however, that the PBS-calculus focuses on coherent control and can only represent certain specific evolutions based on oracles. Since the publication of our results, further minimality results have been established for certain non-universal fragments of quantum circuits and for certain ZX-type graphical languages \cite{blakesimplifications,minimalzw,minimalzxstablizer}, some of which build on our work. Together, completeness and minimality provide a more concise, more accessible, and more robust foundation for wielding unitary quantum circuits.
}{
    Dans ce chapitre, nous nous intéressons à la classe de circuits quantiques la plus élémentaire que nous étudierons dans cette thèse : les \emph{circuits quantiques unitaires}, dont le langage graphique est $\catuni$. Ce type de circuits permet d'exprimer toutes les opérations unitaires de manière exacte, définissant ainsi un langage universel. Comme indiqué précédemment, ces circuits ont déjà été étudiés et munis d'une axiomatisation complète via une procédure élaborée impliquant un schéma d'encodage/décodage entre circuits quantiques et circuits optiques \cite{completeness}. En conséquence, l'axiomatisation résultante contient des résidus des technicalités rencontrées dans les preuves. Plus précisément, elle contient $19$ axiomes, dont plusieurs sont complexes et ne permettent guère de comprendre leur interprétation. Notamment, le plus complexe d'entre eux---que nous nommons familièrement l'\emph{axiome monstre}---fait intervenir $13$ paramètres et un nombre non borné de qubits. En fait, cet axiome représente une famille infinie d'équations contenant une instance pour chaque nombre de qubits $n\in\N$. Il est représenté graphiquement comme suit.
    \begin{gather*}
        \scalebox{0.8}{{\fontsize{10pt}{12pt}\selectfont\input{qc/on_etc_left.tikz}}}=\scalebox{0.8}{{\fontsize{10pt}{12pt}\selectfont\input{qc/on_etc_right.tikz}}}
    \end{gather*}
    
    Nous améliorons considérablement le résultat de complétude original en fournissant deux nouvelles axiomatisations complètes ne comportant chacune que $10$ axiomes plus simples et plus transparents. En particulier, l'axiome monstre est remplacé par un nouvel axiome, représenté graphiquement par
    \begin{gather*}
        \scalebox{0.8}{{\fontsize{10pt}{12pt}\selectfont\input{qc/zn_etc_left.tikz}}}=\scalebox{0.8}{{\fontsize{10pt}{12pt}\selectfont\input{qc/zn_etc_right.tikz}}}
    \end{gather*}
    et faisant aussi intervenir un nombre non borné de qubits. Toutefois, son interprétation est triviale : les rotations Z sont $2\pi$-périodiques, et ce, même si elles sont contrôlées par de multiples qubits. À cette fin, nous établissons premièrement des résultats intermédiaires de complétude pour des sous-classes de circuits quantiques unitaires, avant de les étendre à l'ensemble du langage. Nous fournissons notamment une forme normale ainsi qu'une procédure de normalisation pour les circuits ne comportant qu'un seul qubit, et étendons ce résultat aux portes contrôlées. Cela permet non seulement de clarifier la structure des circuits quantiques unitaires, mais aussi de mettre en évidence le rôle essentiel de chaque axiome.
    
    Il est naturel de se demander si nos nouvelles axiomatisations peuvent être davantage simplifiées. Il se trouve qu'elles sont toutes deux minimales, c'est-à-dire qu'aucun axiome ne peut être supprimé sans perdre la complétude, impliquant que les axiomes sont indépendants les uns des autres. La minimalité est une propriété essentielle lors de la conception d'un langage graphique, car elle aide à identifier les propriétés essentielles de la structure sous-jacente (dans notre cas, les opérations quantiques unitaires). Il convient toutefois de noter que la minimalité n'implique pas l'optimalité du nombre d'axiomes. En effet, il se pourrait que nous puissions fusionner deux axiomes en un seul plus fort, et possiblement au détriment de l'intuition. En réalité, l'objectif est de trouver une axiomatisation minimale composée d'axiomes admettant de simples interprétations intuitives. Nos nouvelles axiomatisations satisfont ce critère. Il est néanmoins intéressant de noter que la présence d'un axiome représentant une famille infinie d'équations faisant intervenir un nombre arbitraire de qubits n'est pas désirable en soi. Pourtant, nous montrons que chaque instance de ces équations est nécessaire pour garantir la complétude, et ce quels que soient les autres axiomes que l'on s'autorise. Ce résultat est surprenant et peut être généralisé comme un résultat d'impossibilité\nobreakspace:\nobreakspace pour tout langage graphique représentant exactement les opérations unitaires, il n'existe pas d'axiomatisation complète dont les axiomes font intervenir un nombre borné de qubits. Cette limitation fondamentale est particulièrement dérangeante puisque l'objectif d'une telle axiomatisation est de permettre l'application locale des axiomes, alors qu'en pratique, l'équivalence de deux circuits quantiques impliquant $n$ qubits nécessite parfois l'utilisation d'un axiome impliquant lui aussi $n$ qubits. Cela fournit une motivation naturelle pour la suite de la thèse\nobreakspace:\nobreakspace définir des langages graphiques de circuits quantiques qui échappent aux conditions de ce résultat d'impossibilité.

    Il s'agit là du premier résultat de minimalité pour un langage graphique quantique universel. En effet, alors que les premiers résultats de complétude universelle ont été obtenus pour le ZX-calcul \cite{zx,zxwang,zxjournal}, et malgré des efforts considérables et des progrès significatifs ces dernières années, seules des axiomatisations quasi minimales (c'est-à-dire pour lesquelles la nécessité d'une majorité des axiomes, mais pas de tous, a été prouvée) ont été introduites pour le ZX-calcul \cite{eulernecessity,simplifiedzxstablizer,zxstablizer,simplifiedzxcliffordt,nearminimalzx} et ses variantes telles que le ZH-calcul \cite{phasefreezh,nearminimalzh}. Seul le PBS-calcul a été doté d'axiomatisations complètes et minimales \cite{pbs,minimalpbs}. Notons toutefois que le PBS-calcul se concentre sur le contrôle cohérent et ne peut représenter que certaines évolutions spécifiques basées sur des oracles. Depuis la publication de nos résultats, d'autres résultats de minimalité ont été établis pour certains fragments non universels de circuits quantiques et pour certains langages graphiques de type ZX \cite{blakesimplifications,minimalzw,minimalzxstablizer}, dont certains s'appuient sur nos travaux. Ensemble, la complétude et la minimalité constituent une base plus concise, plus accessible et plus solide pour manier les circuits quantiques unitaires.
}

\ifthenelse{\boolean{english}}{\subsubsection{\hyperref[ch:ex]{Chapter 4: Extensions}}}{\subsubsection{\hyperref[ch:ex]{Chapitre 4 : Extensions}}}
\ifthenelse{\boolean{english}}{
    In this chapter, we present three extensions of $\catuni$, defining three new graphical languages---$\catiso$, $\catanc$, and $\catdis$---corresponding to different classes of quantum circuits. For each of them, we provide a complete axiomatization, which essentially corresponds to an enriched version of the axiomatization for unitary quantum circuits established in Chapter \ref{ch:qc}, with additional axioms governing the behavior of new primitives specific to each language.

    The first extension, $\catiso$, represents \emph{isometric quantum circuits}, which allow expressing the initialization of qubits in a specific state. This language can thus implement more quantum operations than $\catuni$. Precisely, it can implement all isometric operations, of which unitary operations are a special case. Isometric operations are quantum transformations that preserve all the information contained in a state while allowing it to be encoded into a larger system. Although this extension is interesting in its own right, it is mostly useful to us as an intermediate step in developing the second extension, $\catanc$. This latter language represents \emph{ancillable quantum circuits}, which also express exactly the isometric operations. However, $\catanc$ additionally allows qubits to be released once they become unnecessary, and thus makes it possible to add auxiliary qubits---called \emph{ancillas}---to temporarily increase the workspace. In order to guarantee that the overall evolution remains isometric, a qubit can only be released if it is in a specific state. This type of quantum circuit has many practical applications, in particular in the construction of quantum oracles \cite{nielsenchuang}, or in the parallelization of quantum circuits, which often involves a trade-off between space and time.

    In the context of $\catanc$ (but not $\catiso$), one can escape the impossibility result established in Chapter \ref{ch:qc} and remove the axiom involving an arbitrary number of qubits. This yields a complete axiomatization for ancillable quantum circuits consisting only of local axioms involving at most $3$ qubits. This significant simplification can also be applied to our third extension, $\catdis$, representing \emph{discardable quantum circuits}. Indeed, one can use an already established construction to extend our completeness results to CPTP maps (Completely Positive Trace-Preserving maps) \cite{discardconstruction}, which form a more general class of quantum operations with which quantum measurements and hybrid classical/quantum computation can be expressed. In this graphical language, any qubit can be discarded, regardless of its state.
}{
    Dans ce chapitre, nous présentons trois extensions de $\catuni$, en définissant trois nouveaux langages graphiques---$\catiso$, $\catanc$, et $\catdis$---correspondant à des classes différentes de circuits quantiques. Pour chacun d'entre eux, nous fournissons une axiomatisation complète, qui correspond essentiellement à une version enrichie de l'axiomatisation des circuits quantiques unitaires établie dans le chapitre \ref{ch:qc}, avec des axiomes supplémentaires régissant le comportement de nouvelles primitives propres à chaque langage.

    La première extension, $\catiso$, représente les \emph{circuits quantiques isométriques}, qui permettent d'exprimer l'initialisation de qubits dans un état spécifique. Ainsi, ce langage permet d'implémenter davantage d'opérations quantiques que $\catuni$. Précisément, il permet d'implémenter toutes les opérations isométriques, dont les opérations unitaires constituent un cas particulier. Les opérations isométriques sont des transformations quantiques qui préservent toute l'information contenue dans un état tout en permettant de l'encoder dans un système de plus grande taille. Bien que cette extension soit intéressante en tant que telle, elle nous est surtout utile en tant qu'étape intermédiaire dans l'élaboration de la seconde extension $\catanc$. Cette dernière représente les \emph{circuits quantiques ancillables} qui expriment, eux aussi, exactement les opérations isométriques. En revanche, $\catanc$ permet aussi de libérer des qubits lorsqu'ils deviennent inutiles, et ainsi donne la possibilité d'ajouter des qubits auxiliaires---appelés \emph{ancillas}---pour augmenter temporairement l'espace de travail. Afin de garantir que l'évolution globale soit isométrique, on ne peut libérer un qubit que s'il se trouve dans un état spécifique. Ce type de circuits quantiques admet de nombreuses applications pratiques, notamment dans la construction d'oracles quantiques \cite{nielsenchuang}, ou dans la parallélisation de circuits quantiques qui implique souvent un compromis entre l'espace et le temps.

    Dans le contexte de $\catanc$ (mais pas de $\catiso$), on peut échapper au résultat d'impossibilité établi dans le chapitre \ref{ch:qc} et supprimer l'axiome faisant intervenir un nombre arbitraire de qubits. On obtient ainsi une axiomatisation complète pour les circuits quantiques ancillables ne comportant que des axiomes locaux qui impliquent au plus $3$ qubits. Cette simplification significative peut être aussi appliquée à notre troisième extension, $\catdis$, représentant les \emph{circuits quantiques jetables}. En effet, on peut utiliser une construction déjà établie pour étendre nos résultats de complétude aux opérations CPTP (en anglais, Completely Positive Trace-Preserving maps) \cite{discardconstruction}, qui forment une classe d'opérations quantiques plus générale avec laquelle on peut exprimer les mesures quantiques et le calcul hybride classique/quantique. Dans ce langage graphique, on peut faire disparaître un sous-système en jetant certains qubits. Contrairement à $\catanc$, n'importe quel qubit peut être jeté dans $\catdis$, quel que soit son état.
}

\ifthenelse{\boolean{english}}{\subsubsection{\hyperref[ch:cp]{Chapter 5: Control as a constructor}}}{\subsubsection{\hyperref[ch:cp]{Chapitre 5 : Le contrôle en tant que constructeur}}}
\ifthenelse{\boolean{english}}{
    In this chapter, we introduce a new formalism for defining graphical languages featuring control as a constructor. Controlled gates are a central concept in quantum and reversible models of computation. The idea is to condition the application of a gate on the state of an additional bit/qubit. For example, controlling a NOT gate gives the well-known CNOT gate, and adding another control gives the Toffoli gate. The previous chapters reveal that control lies at the heart of completeness proofs for quantum circuits. Although controlled gates are not directly elementary primitives of quantum circuits, we can implement them and treat them as shorthand notations. Considerable syntactic effort is thus invested, and the proofs concerning control are technical and sophisticated. In particular, the axiom involving an arbitrary number of qubits is described as a property of quantum control. Moreover, since control is a general concept that is not specific to quantum computing, it is natural to extract the part of the axiomatization that governs the behavior of control, in order to reveal the very essence of the structure of quantum circuits.

    Although the initial motivation comes from quantum circuits, and since control is a general and versatile concept, our new formalism is defined in full generality by extending the notion of PROP to the notion of \emph{controlled PROP (CPROP)}. Concretely, for any diagram $f$ with $n$ inputs and $n$ outputs, there is also a diagram $\ctrl(f)$ with $n+1$ inputs and $n+1$ outputs, corresponding to the control of $f$ by an additional wire. Thus, if we manage to prove an equation $f=g$, we obtain by construction a proof of $\ctrl(f)=\ctrl(g)$, whereas it might be difficult to establish such a proof in the context of standard PROPs. Formally, the constructor $\ctrl$ is defined as a \emph{control functor} satisfying a few simple axioms governing its elementary interactions with the other primitives of PROPs. We also highlight a fundamental property, namely the \emph{conjugation law}, which plays a central role when handling both control and reversible operations at the same time. Given an arbitrary operation $f$ and a reversible operation $g$, conjugating $f$ by $g$ gives the compute/uncompute pattern ``apply $g$, then $f$, then the inverse of $g$''. This pattern is widely used in algorithm design, for example for a change of basis, for the preparation and release of ancillas, for the implementation of oracles, and for circuit optimization \cite{protoquipper}. The control of such a pattern can be reduced to the control of $f$ alone. It is this property that we call the ``conjugation law'' and which yields the notion of \emph{conjugated controlled PROP (CCPROP)}. This law is graphically represented as follows, where $h$ represents the inverse of $g$.
    \begin{gather*}
        \tf{cp/conjugation_gfh_left}=\tf{cp/conjugation_gfh_right}
    \end{gather*}
    As an application, we show that CPROPs facilitate the diagrammatic reasoning about quantum circuits by defining $\catcuni$, the graphical language of \emph{controllable quantum circuits}. We provide an axiomatization for these circuits, and prove completeness by building on the results of Chapter \ref{ch:qc}. It is interesting to note that $\catcuni$, like $\catanc$, makes it possible to escape the impossibility result concerning the presence of axioms involving an arbitrary number of qubits. Indeed, the resulting axiomatization is composed of axioms involving at most $3$ qubits. Even more impressively, using CCPROPs yields a complete axiomatization containing only $5$ axioms and involving at most $2$ qubits.
}{
    Dans ce chapitre, nous introduisons un nouveau formalisme permettant de définir des langages graphiques avec le contrôle comme un constructeur. Les opérations contrôlées constituent un concept central dans les modèles de calcul quantiques et réversibles. L'idée est de conditionner l'application d'une opération selon l'état d'un bit/qubit additionnel. Par exemple, contrôler une porte NOT donne la porte bien connue CNOT, et l'ajout d'un autre contrôle donne la porte de Toffoli. Les chapitres précédents révèlent que le contrôle est au cœur des preuves de complétude pour les circuits quantiques. Bien que les opérations contrôlées ne soient pas directement des primitives élémentaires des circuits quantiques, nous pouvons les implémenter et les considérer comme des notations abrégées. Beaucoup d'efforts sont alors investis dans la syntaxe, tandis que les preuves à propos du contrôle sont techniques et sophistiquées. En particulier, l'axiome faisant intervenir un nombre arbitraire de qubits est décrit comme une propriété du contrôle quantique. De plus, comme le contrôle est un concept général qui n'est pas propre à l'informatique quantique, il est naturel d'extraire la partie de l'axiomatisation qui gouverne le comportement du contrôle, afin de révéler la substantifique moelle de la structure des circuits quantiques.

    Bien que la motivation initiale provienne des circuits quantiques, et comme le contrôle est un concept général et polyvalent, notre nouveau formalisme est défini en toute généralité en étendant la notion de PROP à la notion de \emph{PROP contrôlée (CPROP)}. Concrètement, pour tout diagramme $f$ admettant $n$ entrées et $n$ sorties, on a aussi un diagramme $\ctrl(f)$ admettant $n+1$ entrées et $n+1$ sorties, correspondant au contrôle de $f$ par un fil additionnel. Ainsi, si on parvient à prouver une équation $f=g$, on a par construction une preuve de $\ctrl(f)=\ctrl(g)$, alors qu'il pourrait être difficile d'établir une telle preuve dans le contexte des PROPs standards. Formellement, le constructeur $\ctrl$ est défini comme un \emph{foncteur de contrôle} satisfaisant quelques axiomes simples qui régissent ses interactions élémentaires avec les autres primitives des PROPs. Nous mettons aussi en évidence une propriété fondamentale, à savoir la \emph{loi de conjugaison}, qui joue un rôle central quand on manipule à la fois du contrôle et des opérations réversibles. Étant donné une opération quelconque $f$ et une opération réversible $g$, conjuguer $f$ par $g$ donne le pattern ``appliquer $g$, puis $f$, puis l'inverse de $g$''. Ce pattern est largement utilisé dans la conception d'algorithmes, par exemple pour un changement de base, pour la préparation et la libération d'ancillas, pour la mise en œuvre d'oracles, ainsi que pour l'optimisation de circuits \cite{protoquipper}. Le contrôle d'un tel pattern peut se réduire au contrôle de $f$ uniquement. C'est cette propriété que nous appelons ``loi de conjugaison'' et qui conduit à la notion de \emph{PROP contrôlée conjuguée (CCPROP)}. Cette loi est graphiquement représentée comme suit où $h$ représente l'inverse de $g$.
    \begin{gather*}
        \tf{cp/conjugation_gfh_left}=\tf{cp/conjugation_gfh_right}
    \end{gather*}
    À titre d'application, nous montrons que les CPROPs facilitent la manipulation de circuits quantiques en définissant $\catcuni$, le langage graphique des \emph{circuits quantiques contrôlables}. Nous fournissons une axiomatisation pour ces circuits, et prouvons la complétude en nous basant sur les résultats du chapitre \ref{ch:qc}. Il est intéressant de noter que $\catcuni$ permet, tout comme $\catanc$, d'échapper au résultat d'impossibilité concernant la présence d'axiomes faisant intervenir un nombre arbitraire de qubits. En effet, l'axiomatisation résultante est composée d'axiomes impliquant au plus $3$ qubits. De manière encore plus impressionnante, utiliser les CCPROPs permet d'obtenir une axiomatisation complète ne contenant que $5$ axiomes et au plus $2$ qubits.
}

\ifthenelse{\boolean{english}}{\subsubsection{\hyperref[ch:tr]{Chapter 6: Term-based verification}}}{\subsubsection{\hyperref[ch:tr]{Chapitre 6 : Vérification basée sur les termes}}}
\ifthenelse{\boolean{english}}{
    In this chapter, we focus on the verification and certification of quantum circuit equivalences which, as mentioned previously, constitutes both an important and difficult application for wielding quantum circuits. To achieve this, we need automatable methods that allow formally verifiable certificates to be generated. Recall that there are two possible types of rewrites: ``deformation'' rewrites, captured by the PROP formalism, which preserve the gates; and rewrites that use the axiomatization of the language and can change the gates. Our goal is to verify the equivalences induced by the first type of rewrite, which we call \emph{diagrammatic equivalences}.
    
    One possible approach is to represent circuits as specific graphs, such as directed acyclic graphs in which the order of the neighborhood matters. Then, the PROP formalism guarantees that two equivalent diagrams produce isomorphic graphs. This approach has already been studied \cite{stringdiagramtheoryii}. In this thesis, we tackle this problem with a different method: certifying equivalences as sequences of term rewrites. This allows providing certificates that are simpler, more conventional, and more easily verifiable with proof assistants such as Isabelle/HOL.

    We study two sub-problems of diagrammatic equivalence, laying the foundations for solving the general case in the future. In a sense, we split the structure of a PROP in two in order to bring out these two sub-problems. It turns out that a PROP can be seen as an enriched PRO, in which it is additionally possible to express wire permutations. In the first sub-problem, we restrict ourselves to an arbitrary PRO whose generators all have at least one input wire and one output wire. We define a \emph{normal form} as well as an associated normalizing rewrite system, and we prove termination and confluence. Thus, two diagrammatically equivalent terms can be rewritten into one another using the normalization procedure. In the second sub-problem, we restrict ourselves to a specific PRO that can express exactly all wire permutations. This structure exactly corresponds to the trivial PROP with no particular generators. Building on the previous normal form, we define a \emph{canonical form} and a canonizing rewrite system, for which we also prove termination and confluence. This guarantees the existence and uniqueness of the canonical form for any permutation, and provides a way to automate, certify, and verify diagrammatic equivalences for the sub-problems considered. These results have been implemented in Isabelle/HOL in \cite{trsisabelle}.
}{
    Dans ce chapitre, nous nous intéressons à la vérification et la certification d'équivalences de circuits quantiques qui, comme indiqué précédemment, constituent des applications à la fois importantes et difficiles pour manier les circuits quantiques. Pour y parvenir, nous avons besoin de méthodes automatisables qui permettent de générer des certificats vérifiables formellement. Rappelons qu'il existe deux types de réécritures possibles : des réécritures de ``déformation'' capturées par le formalisme des PROPs et qui préservent les portes ; et les réécritures qui utilisent l'axiomatisation du langage et qui peuvent changer les portes. Notre objectif est de vérifier les équivalences induites par le premier type de réécriture, que nous appelons \emph{équivalences diagrammatiques}.
    
    Une des approches possibles consiste à représenter les circuits comme des graphes spécifiques, tels que des graphes acycliques orientés dans lesquels l'ordre du voisinage a son importance. Alors, le formalisme des PROPs garantit que deux diagrammes équivalents produisent des graphes isomorphes. Cette approche a déjà été étudiée \cite{stringdiagramtheoryii}. Dans cette thèse, nous abordons ce problème avec une méthode différente : certifier les équivalences comme des séquences de réécritures de termes. Cela permet de fournir des certificats plus simples, plus conventionnels, et plus facilement vérifiables avec des assistants de preuve tels qu'Isabelle/HOL.

    Nous étudions deux sous-problèmes de l'équivalence diagrammatique, établissant ainsi une première étape qui pose les fondations pour résoudre le cas général dans le futur. En quelque sorte, nous divisons la structure de PROP en deux pour faire émerger ces deux sous-problèmes. Il se trouve qu'une PROP peut être vue comme une PRO enrichie, dans laquelle il est en outre possible d'exprimer les permutations de fils. Dans le premier sous-problème, nous nous restreignons à une PRO arbitraire dont les générateurs possèdent tous au moins un fil d'entrée et un fil de sortie. Nous définissons une \emph{forme normale} ainsi qu'un système de réécriture normalisant associé, et nous prouvons la terminaison et la confluence. Ainsi, deux termes diagrammatiquement équivalents peuvent être réécrits l'un en l'autre à l'aide de la procédure de normalisation. Dans le deuxième sous-problème, nous nous restreignons à une PRO particulière permettant d'exprimer exactement toutes les permutations de fils. Cette structure correspond exactement à la PROP triviale sans générateurs particuliers. En nous appuyant sur la forme normale précédente, nous définissons une \emph{forme canonique} et un système de réécriture canonisant dont nous prouvons également la terminaison et la confluence. Cela garantit l'existence et l'unicité de la forme canonique pour toute permutation. On obtient ainsi un moyen d'automatiser, de certifier, et de vérifier les équivalences diagrammatiques pour les sous-problèmes considérés. Ces résultats ont été implémentés en Isabelle/HOL dans \cite{trsisabelle}.
}

    \setboolean{english}{false}
    \setboolean{english}{true}

\part{Background}

\chapter{Quantum computing}\label{ch:qm}

\chaptertoc

\setboolean{english}{true}
\ifthenelse{\boolean{english}}{
    This chapter is a quick overview of quantum computing. We review the four postulates of quantum mechanics, recall all required mathematical definitions, and fix the notations for the rest of the thesis. Most of the material comes from the Nielsen \& Chuang book \cite{nielsenchuang} and the Kissinger \& van de Wetering book \cite{pqs}. For beginner readers, we recommend consulting one of the two books to fully grasp the concepts introduced here. Advanced readers, however, can safely skip this chapter without compromising their comprehension of the thesis.
}{
    \com{to translate from english version} 
}

\section{The postulates of quantum mechanics}\label{sec:qm:postulates}

Quantum mechanics serves as a rigorous mathematical framework for the study of quantum computing. This formalism relies on linear algebra, which provides the necessary tools for representing quantum states and quantum operations. The theory is defined by four fundamental postulates, which will guide us in introducing and reviewing the basics of quantum computing.

\index{Cartesian form}
\index{polar form}
\index{conjugate}
\index{modulus}
\index{argument}
Before going through the postulates of quantum mechanics, we fix some notations about complex numbers. The set of complex numbers is denoted $\C$ and the imaginary unit is denoted $\ii\defeq\sqrt{-1}$. The \emph{Cartesian form} of a complex number is $x+\ii y$ for some $x,y\in\R$, and the \emph{polar form} of a complex number is $re^{\ii\alpha}$ for some $r,\alpha\in\R$ such that $r\ge0$. Thanks to the formula $e^{\ii\alpha}=\cos(\alpha)+\ii\sin(\alpha)$, the two forms are related by $x=r\cos(\alpha)$ and $y=r\sin(\alpha)$. Given a complex number $a=x+\ii y=r e^{\ii\alpha}\in\C$, its \emph{conjugate} $a^*\in\C$ is defined by $a^*\defeq x-\ii y=r e^{-\ii\alpha}$; its \emph{modulus} $|a|$ is defined by $|a|\defeq\sqrt{|x|^2+|y|^2}=r$; and its \emph{argument} $\arg(a)\in[0,2\pi)$ is defined by $\arg(a)\defeq\alpha\bmod2\pi$ with the convention $\arg(0)\defeq0$, which yields the following table.

\begin{tabularx}{\linewidth}{|c|C{3cm}|Y|Y|}
    \hline
     & $x=0$ & $x>0$ & $x<0$\\
    \hline
    $y=0$ & $\arg(a)=0$ & $\arg(a)\defeq0$ & $\arg(a)=\pi$ \\
    \hline
    $y>0$ & $\arg(a)=\nicefrac{1}{2}\pi$ & $\arg(a)=\arctan(\nicefrac{y}{x})$ & $\arg(a)=\arctan(\nicefrac{y}{x})+\pi$\\
    \hline
    $y<0$ & $\arg(a)=\nicefrac{3}{2}\pi$ & $\arg(a)=\arctan(\nicefrac{y}{x})+2\pi$ & $\arg(a)=\arctan(\nicefrac{y}{x})+\pi$ \\
    \hline
\end{tabularx}

\subsection{Quantum states}

\index{qubit}
\index{superposition}
Classical data can be encoded as \emph{bits}. A bit can be either in the state $0$ or in the state $1$, and the state of $n\in\N$ bits can be represented by a vector of $\{0,1\}^{n}$. Similarly, quantum data is encoded as \emph{quantum bits}, a.k.a. \emph{qubits}. A qubit can be either in the state $0$ or in the state $1$, or in a superposition of both. This notion is known as \emph{superposition}. The first postulate of quantum mechanics states how to mathematically represent the state of multiple qubits, namely as vectors in a complex Hilbert space. 

\begin{postulate}
    \noindent\textbf{Postulate 1 \textnormal{(state of a quantum system)}.} The state of a quantum system is entirely described by a unit vector in a complex Hilbert space.
\end{postulate}

In this thesis we only consider finite-dimensional complex Hilbert spaces.

\begin{definition}[complex Hilbert space]
    \index{Hilbert space}
    \nomenclature{$\C^n$}{Hilbert space of dimension $n$}
    A (finite-dimensional) \emph{complex Hilbert space} is a complex vector space $\C^n$ together with an inner product $(\cdot):\C^n\times\C^n\to\C$ defined by $(\phi\cdot \psi)\defeq\sum_{k\in\natset{n}}(\phi_k)^*\psi_k$ for any $\phi,\psi\in\C^n$.
\end{definition}

\index{norm}
\index{unit vector}
\index{standard basis}
\index{diagonal basis}
The \emph{norm} of a vector $\phi=\vectwocol{a}{b}\in\C^2$ is defined as $||\phi||\defeq\sqrt{(\phi\cdot \phi)}$, and $\phi$ is said to be a \emph{unit vector} if $||\phi||=1$ (which implies $|a|^2+|b|^2=1$). In quantum mechanics, it is conventional to use the \emph{Dirac notation} where the vector $\phi$ is denoted $\ket{\phi}$. The vectors $\vectwocol{1}{0}$ and $\vectwocol{0}{1}$ are respectively denoted $\ket{0}$ and $\ket{1}$, and form the so-called \emph{standard basis}. Then, $\ket{\phi}$ can be described by $\ket{\phi}=a\ket{0}+b\ket{1}$. Moreover, the two vectors $\ket{+}\defeq\nicefrac{1}{\sqrt{2}}(\ket{0}+\ket{1})$ and $\ket{-}\defeq\nicefrac{1}{\sqrt{2}}(\ket{0}-\ket{1})$ are often used and form the \emph{diagonal basis}.

In the general case, the state of $n$ qubits is described by a unit vector of $\C^{2^n}$, meaning a vector of the form $\sum_{x\in\{0,1\}^n}a_{x}\ket{x}$ such that $\sum_{x\in\{0,1\}^n}|a_x|^2=1$ where $\ket{x}$ is the unit vector whose only non-zero component is the $(\dec(x)+1)$-th (where $\dec(x)$ denotes the decimal representation of the binary $x$). For instance, if $n=2$, then we have 
\begin{gather*}
    \ket{00}=\left[\begin{array}{c}
        1 \\
        0 \\
        0 \\
        0
    \end{array}\right], \hspace{2em}
    \ket{01}=\left[\begin{array}{c}
        0 \\
        1 \\
        0 \\
        0
    \end{array}\right], \hspace{2em}
    \ket{10}=\left[\begin{array}{c}
        0 \\
        0 \\
        1 \\
        0
    \end{array}\right], \hspace{2em}
    \ket{11}=\left[\begin{array}{c}
        0 \\
        0 \\
        0 \\
        1
    \end{array}\right].
\end{gather*}
and a state is described by $a_{00}\ket{00}+a_{01}\ket{01}+a_{10}\ket{10}+a_{11}\ket{11}$ for some $a_{ij}\in\C$ such that $|a_{00}|^2+|a_{01}|^2+|a_{10}|^2+|a_{11}|^2=1$.

\index{ket}
\index{bra}
The notation $\ket{\phi}$ is called a \emph{ket}. Similarly, we use the \emph{bra} notation $\bra{\phi}$ to represent the conjugate transpose of $\ket{\phi}$. For instance, we have $\bra{0}=\vectworow{1}{0}$, $\bra{1}=\vectworow{0}{1}$, and $\bra{\phi}=a^*\bra{0}+b^*\bra{1}$ for any $\ket{\phi}=a\ket{0}+b\ket{1}$. This is convenient as the inner product can be defined by $\ket{\phi}\cdot\ket{\psi}\defeq\bra{\phi}\ket{\psi}$ and simply denoted $\braket{\phi}{\psi}$.

\subsection{Composite quantum systems}

The second postulate of quantum mechanics states how to describe the state of a composite quantum system from the descriptions of its subsystems.

\begin{postulate}
    \noindent\textbf{Postulate 2 \textnormal{(state space of a composite quantum system)}.} The state space of a composite quantum system is the tensor product of the state spaces of its subsystems.
\end{postulate}

First recall the definition of the tensor product on vectors.

\begin{definition}[tensor product]\label{def:tensorproductvector}
    \index{tensor product}
    The \emph{tensor product} $\parop:\C^{n}\times\C^{m}\to\C^{nm}$ is defined on vectors as follows 
    \begin{gather*}
        \ket{\phi}\parop\ket{\psi}\defeq\left[\begin{array}{c}
            \phi_1\ket{\psi} \\
            \phi_2\ket{\psi} \\
            \vdots \\
            \phi_n\ket{\psi}
        \end{array}\right]\in\C^{nm}
    \end{gather*}
    for any $\ket{\phi}\in\C^{n}$ and $\ket{\psi}\in\C^{m}$. We may simply write $\ket{\phi}\ket{\psi}$ instead of $\ket{\phi}\parop\ket{\psi}$.
\end{definition}

Then, the tensor product can be straightforwardly extended to complex Hilbert spaces with $\C^n\parop\C^m\defeq\C^{nm}$; and the second postulate of quantum mechanics states that if $\C^{n_A}$ and $\C^{n_B}$ are the state spaces of two subsystems $A$ and $B$, then the state space of the whole system is $\C^{n_A}\parop\C^{n_B}=\C^{n_An_B}$.

\index{entanglement}
\index{Bell state}
Notice that the tensor product recovers the basis vectors $\ket{x}$ introduced previously. Indeed, we have $\ket{x}\parop\ket{y}=\ket{xy}$, where $xy$ denotes the concatenation of the two bit strings. For instance, $\ket{0}\parop\ket{1}=\ket{01}$. However, not every state of a composite system can be written as such a tensor product. A state $\ket{\phi}$ of a composite system is said to be \emph{entangled} when there exist no $\ket{\phi_A},\ket{\phi_B}$ such that $\ket{\phi}=\ket{\phi_A}\parop\ket{\phi_B}$. Intuitively, an entangled state cannot be described by giving an independent state to each subsystem and the subsystems remain correlated. Conversely, states that do admit such a decomposition are called product states (or separable).

\begin{example}
    A standard example of entanglement is the two-qubit state 
    \begin{gather*}
        \ket{\phi}=\nicefrac{1}{\sqrt{2}}(\ket{00}+\ket{11})
    \end{gather*}
    known as a \emph{Bell state}. Suppose, for the sake of contradiction, that $\ket{\phi}=\ket{\phi_A}\parop\ket{\phi_B}$ for some $\ket{\phi_A}=a\ket{0}+b\ket{1}$ and $\ket{\phi_B}=c\ket{0}+d\ket{1}$. Then $\ket{\phi}=\ket{\phi_A}\parop\ket{\phi_B}=ac\ket{00}+ad\ket{01}+bc\ket{10}+bd\ket{11}$, which would require $ad=bc=0$ while $ac=bd=\nicefrac{1}{\sqrt{2}}$. This is an impossible combination, since $ad=0$ forces $a=0$ or $d=0$, contradicting either $ac\ne 0$ or $bd\ne 0$. Hence, $\ket{\phi}$ is entangled.
\end{example}

\subsection{Quantum operations}

So far, we can only describe the state of static quantum systems. To perform computation, we need to understand how to transform such states. The third postulate of quantum mechanics explains how quantum states evolve in time. 

\begin{postulate}
    \noindent\textbf{Postulate 3 \textnormal{(quantum evolution)}.} The evolution of a closed quantum system is described by unitary transformations. 
\end{postulate}

First recall some usual definitions about linear algebra.

\begin{definition}[linear map]\label{def:linearmap}
    \index{linear map}
    \nomenclature{$\linmap{n}{m}$}{set of linear maps from $\C^n$ to $\C^m$}
    A \emph{linear map} between two Hilbert spaces $\C^n$ and $\C^m$ is a map $A:\C^n\to\C^m$ which is linear in its input, meaning
    \begin{gather*}
        A(\lambda\ket{\phi}+\mu\ket{\psi})=\lambda A\ket{\phi}+\mu A\ket{\psi}
    \end{gather*}
    for any $\lambda,\mu\in\C$, $\ket{\phi},\ket{\psi}\in\C^n$. The set of such linear maps is denoted $\linmap{n}{m}$.
\end{definition}

When it is clear from the context, we may identify $A:\C^n\to\C^m$ with its matrix representation as follows.
\begin{gather*}
    A\defeq\left[\begin{array}{cccc}
        A_{1,1} & A_{1,2} & \dots & A_{1,n} \\
        A_{2,1} & A_{2,2} & \dots & A_{2,n} \\
        \vdots & \vdots & \ddots & \vdots \\
        A_{m,1} & A_{m,2} & \dots & A_{m,n}
    \end{array}\right]\in\C^{m\times n}
\end{gather*}

\begin{definition}[adjoint]\label{def:adjoint}
    \index{adjoint}
    \nomenclature{$(\cdot)^\dagger$}{adjoint}
    The \emph{adjoint} of a linear map $A:\C^n\to\C^m$ is the unique linear map $A^\dagger:\C^m\to\C^n$ such that
    \begin{gather*}
        \ket{\phi}\cdot(A\ket{\psi})=(A^\dagger\ket{\phi})\cdot\ket{\psi}
    \end{gather*}
    for any $\phi\in\C^m$ and $\psi\in\C^n$.
\end{definition}

The adjoint of a linear map can be directly defined at the level of matrices where the matrix representation of $A^\dagger$ is the conjugate transpose of $A$.
\begin{gather*}
    A^\dagger\defeq\left[\begin{array}{cccc}
        A_{1,1}^* & A_{2,1}^* & \dots & A_{m,1}^* \\
        A_{1,2}^* & A_{2,2}^* & \dots & A_{m,2}^* \\
        \vdots & \vdots & \ddots & \vdots \\
        A_{1,n}^* & A_{2,n}^* & \dots & A_{m,n}^*
    \end{array}\right]\in\C^{n\times m}
\end{gather*}

Denoting $\idmat{n}$ the identity matrix of size $n\in\N$, we can define some specific classes of linear maps, namely \emph{isometries} and \emph{unitaries}.

\begin{definition}[isometric map]\label{def:isometries}
    \index{isometric map}
    \nomenclature{$\isomap{n}{m}$}{set of isometries from $\C^n$ to $\C^m$}
    Let $\isomap{n}{m}\defeq\{V\in\linmap{n}{m}:V^\dagger V=\idmat{n}\}$ be the set of \emph{isometric maps} (or simply \emph{isometries}) from $\C^n$ to $\C^m$.
\end{definition}

\begin{definition}[unitary map]\label{def:unitaries}
    \index{unitary map}
    \nomenclature{$\unimap{n}$}{set of unitaries from $\C^n$ to itself}
    Let $\unimap{n}\defeq\isomap{n}{n}$ be the set of \emph{unitary maps} (or simply \emph{unitaries}) from $\C^n$ to itself.
\end{definition}

\begin{lemma}
    For any $U\in\unimap{n}$, we have $U^\dagger U=\idmat{n}$ and $UU^\dagger=\idmat{n}$.
\end{lemma}
\begin{proof}
    First, $U^\dagger U=\idmat{n}$ holds by definition (see \cref{def:isometries,def:unitaries}). This implies $\det(U^\dagger U)=1$. Then, $\det(U)\ne0$ means that $U$ is invertible. Denoting $\invers{U}$ its inverse, we have that $U^\dagger U=\idmat{n}$ implies $U^\dagger=\invers{U}$ and $UU^\dagger=U\invers{U}=\idmat{n}$.
\end{proof}

Then, the third postulate of quantum mechanics states that the state $\ket{\phi}\in\C^{2^n}$ is transformed through time into a state $\ket{\phi'}=U\ket{\phi}$ for some $U\in\unimap{2^n}$. Unitary maps are the natural candidates to describe such an evolution: since they preserve the inner product, meaning $(U\ket{\phi})\cdot(U\ket{\psi})=\ket{\phi}\cdot\ket{\psi}$ for any $\ket{\phi},\ket{\psi}\in\C^{2^n}$, they in particular preserve the norm, so that a unit vector is always mapped to another unit vector.

Just like the state of a composite quantum system can sometimes be described using the tensor product, we can sometimes define a quantum operation acting on a composite quantum system as the tensor product of smaller operations acting on its subsystems. To do so, we generalize the tensor product to matrices.

\begin{definition}[tensor product]\label{def:tensorproduct}
    \index{tensor product}
    \nomenclature{$\parop$}{tensor product}
    The \emph{tensor product} $\parop:\C^{m\times n}\times\C^{p\times q}\to\C^{mp\times nq}$ is defined on matrices as follows 
    \begin{gather*}
        A\parop B\defeq\left[\begin{array}{cccc}
        A_{1,1}B & A_{1,2}B & \dots & A_{1,n}B \\
        A_{2,1}B & A_{2,2}B & \dots & A_{2,n}B \\
        \vdots & \vdots & \ddots & \vdots \\
        A_{m,1}B & A_{m,2}B & \dots & A_{m,n}B
    \end{array}\right]\in\C^{mp\times nq}
    \end{gather*}
    for any $A\in\C^{m\times n}$ and $B\in\C^{p\times q}$.
\end{definition}

If $\ket{\phi_1}\parop\dots\parop\ket{\phi_n}$ is the state of an $n$-qubit system, then $U_1\parop\dots\parop U_n$ is a quantum operation applying $U_k$ on the qubit whose state is described by $\ket{\phi_k}$.

\subsection{Quantum measurements}

\index{quantum measurement}
Quantum states describe closed systems with no interactions with the world and quantum evolutions change the state of the closed system in a reversible way. In order to perform useful computation, one would eventually need to read the state of the system. This step is essential, yet requires interaction with the system, making it no longer closed. These interactions are called \emph{quantum measurements} and change the state of the system in a non-reversible way.

\begin{postulate}
    \noindent\textbf{Postulate 4 \textnormal{(quantum measurement)}.} A quantum measurement on an $n$-qubit system is described by a collection of operators $M_m\in\C^{2^n\times 2^n}$ satisfying $\sum_m M_m^\dagger M_m=\idmat{2^n}$. The index $m$ refers to the measurement outcome that may occur. If the state of the quantum system is $\ket{\phi}$ before the measurement, then the probability of obtaining the outcome $m$ is given by $p(m)\defeq\bra{\phi}M_m^\dagger M_m\ket{\phi}$ and the state after the measurement (when $p(m)\ne0$) becomes
    \begin{gather*}
        \frac{M_m\ket{\phi}}{\sqrt{\bra{\phi}M_m^\dagger M_m\ket{\phi}}}.
    \end{gather*}
\end{postulate}

The condition $\sum_m M_m^\dagger M_m=\idmat{2^n}$ expresses the fact that probabilities of the outcomes sum to one, meaning
\begin{gather*}
    \textstyle\sum_mp(m)=\sum_m\bra{\phi}M_m^\dagger M_m\ket{\phi}=\bra{\phi}\left(\sum_mM_m^\dagger M_m\right)\ket{\phi}=\braket{\phi}{\phi}=1.
\end{gather*}

Notice that, contrary to unitary maps, the measurement operators $M_m$ are not required to preserve the inner product. This is precisely why a measurement can transform the state $\ket{\phi}$ in a non-reversible way, unlike the evolution described by Postulate 3.

\begin{example}
    The most common example is the so-called \emph{measurement in the standard basis} whose measurement operators are $M_0=\ketbra{0}{0}$ and $M_1=\ketbra{1}{1}$. If the system is in the state $a\ket{0}+b\ket{1}$, then the probability to obtain $0$ is $p(0)=|a|^2$ and the state after the measurement is collapsed to $\nicefrac{a}{|a|}\ket{0}$; and the probability to obtain $1$ is $p(1)=|b|^2$ and the state after the measurement is collapsed to $\nicefrac{b}{|b|}\ket{1}$.
\end{example}

\section{Gate-based computation}\label{sec:qm:gatebased}

Algorithm design, whether classical or quantum, relies on decomposing complex computations into a sequence of elementary operations. Classical computing achieves this with logical gates such as AND, OR, or NOT, from which any Boolean function can be built. Quantum computing follows the same gate-based paradigm: instead of combining logical gates, one combines the unitary operations of \cref{def:unitaries}.

These compositions are conveniently depicted using \emph{quantum circuits}, a graphical language in which each qubit is represented by a horizontal wire, and each gate by a box acting on the wires it is applied to. Reading a circuit from left to right corresponds to composing operations through time: two gates placed one after the other on the same wires are composed using the standard matrix product (where the order of the composition is reversed), while gates placed on separate wires are composed using the tensor product (see \cref{def:tensorproduct}). Moreover, as the identity matrix does not change the state of qubits, it is not depicted as a box but directly as a wire. For instance, 
\begin{gather*}
    \idmat{2}=\tf{qm/id}, \hspace{2em}
    \idmat{4}=\tf{qm/idid}, \hspace{2em}
    U_2U_1=\tf{qm/sequ1u2}, \hspace{2em}
    U_1\parop U_2=\tf{qm/paru1u2}.
\end{gather*}

Notice however that not every multi-qubit operation can be constructed as a tensor product of smaller operations. A standard example is the SWAP gate, which exchanges the states of two qubits and that can be depicted as swapping wires.
\begin{gather*}
    \tf{qm/swap}\defeq\begin{bmatrix}
        1 & 0 & 0 & 0 \\
        0 & 0 & 1 & 0 \\
        0 & 1 & 0 & 0 \\
        0 & 0 & 0 & 1
    \end{bmatrix}
\end{gather*}

While any unitary can in principle be used as a gate in a quantum circuit, it is often convenient to restrict to a fixed set of well-understood local gates, out of which more complex unitaries can be built. In the following, we review the usual quantum gates, starting with those acting on a single qubit, before turning to controlled gates acting on several qubits.

\subsection{One-qubit gates}

\index{global phase}
Gates involving no qubits are called \emph{global phases}. They correspond to the unitaries of size $1$, i.e. the complex numbers of the form $e^{\ii\alpha}$ for some $\alpha\in\R$. While such gates do not affect measurement outcomes, it is convenient to consider them as gates on their own in order to be able to rigorously express any unitary. 

\index{Pauli gates}
Among all one-qubit gates, the simplest ones are surely the identity gate and the \emph{Pauli gates}, defined as
\begin{gather*}
    \idmat{2}=\begin{bmatrix}
        1 & 0 \\
        0 & 1
    \end{bmatrix}, \hspace{2em}
    X\defeq\begin{bmatrix}
        0 & 1 \\
        1 & 0
    \end{bmatrix}, \hspace{2em}
    Z\defeq\begin{bmatrix}
        1 & 0 \\
        0 & -1
    \end{bmatrix}, \hspace{2em}
    Y\defeq\begin{bmatrix}
        0 & -\ii \\
        \ii & 0
    \end{bmatrix}.
\end{gather*}
Intuitively, the $X$ gate flips the qubit state from $\ket{0}$ to $\ket{1}$ and vice versa; the $Z$ gate applies a phase flip to $\ket{1}$ (meaning $Z\ket{1}=-\ket{1}$) without altering the state $\ket{0}$; and the $Y$ gate combines the effects of $X$ and $Z$ up to a global phase (meaning $Y=\ii XZ$). Moreover, the Pauli gates are self-inverse (meaning $X^2=Y^2=Z^2=\idmat{2}$).

A nice way of writing gates to reveal their behavior is to use the Dirac notation. For instance the Pauli gates can be defined as 
\begin{gather*}
    X=\ketbra{1}{0}+\ketbra{0}{1}, \hspace{2em}
    Y=i\ketbra{1}{0}-i\ketbra{0}{1}, \hspace{2em}
    Z=\ketbra{0}{0}-\ketbra{1}{1}.
\end{gather*}
\index{Hadamard gate}
Another very common gate is the \emph{Hadamard} gate $H$, defined as
\begin{gather*}
    H\defeq\ketbra{+}{0}+\ketbra{-}{1}=\frac{1}{\sqrt{2}}\begin{bmatrix}
        1 & 1 \\
        1 & -1
    \end{bmatrix}.
\end{gather*}
The Hadamard gate sends the standard basis to the diagonal basis, creating an equal superposition of $\ket{0}$ and $\ket{1}$ (meaning $H\ket{0}=\ket{+}$ and $H\ket{1}=\ket{-}$).

\index{rotation gate}
\nomenclature{$X(\alpha)$}{X-rotation gate with parameter $\alpha$}
\nomenclature{$Y(\alpha)$}{Y-rotation gate with parameter $\alpha$}
\nomenclature{$Z(\alpha)$}{Z-rotation gate with parameter $\alpha$}
\nomenclature{$R_X(\alpha)$}{X-rotation gate with parameter $\alpha$}
\nomenclature{$R_Y(\alpha)$}{Y-rotation gate with parameter $\alpha$}
\nomenclature{$R_Z(\alpha)$}{Z-rotation gate with parameter $\alpha$}
The Pauli gates can be seen as particular instances of more general parametrized gates, namely the X-, Y-, and Z-rotation gates defined as
\begin{gather*}
    X(\alpha)\defeq\frac{1}{2}\begin{bmatrix}
        1+e^{\ii\alpha} & 1-e^{\ii\alpha} \\
        1-e^{\ii\alpha} & 1+e^{\ii\alpha}
    \end{bmatrix}, \hspace{1em}
    Y(\alpha)\defeq\frac{1}{2}\begin{bmatrix}
        1+e^{\ii\alpha} & i(e^{\ii\alpha}-1) \\
        i(1-e^{\ii\alpha}) & 1+e^{\ii\alpha}
    \end{bmatrix}, \hspace{1em}
    Z(\alpha)\defeq\begin{bmatrix}
    1 & 0 \\
    0 & e^{\ii \alpha}
    \end{bmatrix},
\end{gather*}
for any $\alpha\in\R$. Then, we have $P=P(\pi)$ for any $P\in\{X,Y,Z\}$. Alternatively, depending on the context, it may be simpler to use variants of those rotation gates, equal up to a global phase, and defined as
\begin{gather*}
    R_P(\alpha)\defeq e^{-\ii\nicefrac{\alpha}{2}}P(\alpha)=\cos(\nicefrac{\alpha}{2})\idmat{2}-\ii \sin(\nicefrac{\alpha}{2})P
\end{gather*}
for any $P\in\{X,Y,Z\}$, which yields
\begin{gather*}
    R_X(\alpha)=\begin{bmatrix}
        \cos(\frac{\alpha}{2}) & -\ii\sin(\frac{\alpha}{2}) \\
        -\ii\sin\left(\frac{\alpha}{2}\right) & \cos(\frac{\alpha}{2})
    \end{bmatrix}, \hspace{0.5em}
    R_Y(\alpha)=\begin{bmatrix}
        \cos(\frac{\alpha}{2}) & -\sin(\frac{\alpha}{2}) \\
        \sin(\frac{\alpha}{2}) & \cos(\frac{\alpha}{2})
    \end{bmatrix}, \hspace{0.5em}
    R_Z(\alpha)=\begin{bmatrix}
        e^{-\ii\frac{\alpha}{2}} & 0 \\
        0 & e^{\ii\frac{\alpha}{2}}
    \end{bmatrix}.
\end{gather*}

In this thesis, we prefer the gates $P(\cdot)$ rather than $R_P(\cdot)$ for multiple reasons: they are closer to the Pauli gates; they are also used in ZX-calculus; and they are $2\pi$-periodic whereas the $R_P(\cdot)$ gates are $4\pi$-periodic.

Here are some equations explaining their underlying algebra.
\begin{gather}
    X(\alpha)=HZ(\alpha)H \\
    Y(\alpha)=Z(\nicefrac{\pi}{2})X(\alpha)Z(-\nicefrac{\pi}{2})=X(-\nicefrac{\pi}{2})Z(\alpha)X(\nicefrac{\pi}{2}) \\
    Z(\alpha)=HX(\alpha)H \\
    ZX(\alpha)Z=e^{\ii\alpha}X(-\alpha) \\
    HY(\alpha)H=XY(\alpha)X=ZY(\alpha)Z=e^{\ii\alpha}Y(-\alpha) \\
    XZ(\alpha)X=e^{\ii\alpha}Z(-\alpha)
\end{gather}
Therefore, two of those rotations---say X- and Z-rotations---together with global phases are enough to express all the other gates that we reviewed. In fact, such a set of gates is even powerful enough to express any one-qubit unitary. This kind of universality property is often stated as the \emph{Euler decomposition}.

\begin{lemma}[\cite{nielsenchuang}]\label{lem:eulerdecomposition}
    \index{Euler decomposition}
    Given $U\in\unimap{2}$, the \emph{Euler decomposition} states that there exist $\beta_0,\beta_1,\beta_2,\beta_3\in\R$ such that $U=e^{\ii\beta_0}Z(\beta_3)X(\beta_2)Z(\beta_1)$.
\end{lemma}
\begin{proof}
    The unitarity of $U$ ensures that its rows and columns are orthonormal, implying that there exist $\beta_0,\beta_1,\beta_2,\beta_3\in\R$ such that
    \begin{gather*}
        U=\begin{bmatrix}
            e^{\ii(\beta_0+\nicefrac{\beta_2}{2})}\cos(\nicefrac{\beta_2}{2}) & e^{\ii(\beta_0+\beta_1+\nicefrac{\beta_2}{2}-\nicefrac{\pi}{2})}\sin(\nicefrac{\beta_2}{2}) \\
            e^{\ii(\beta_0+\beta_3+\nicefrac{\beta_2}{2}-\nicefrac{\pi}{2})}\sin(\nicefrac{\beta_2}{2}) & e^{\ii(\beta_0+\beta_1+\beta_3+\nicefrac{\beta_2}{2})}\cos(\nicefrac{\beta_2}{2})
        \end{bmatrix},
    \end{gather*}
    which exactly corresponds to the product $e^{\ii\beta_0}Z(\beta_3)X(\beta_2)Z(\beta_1)$.
\end{proof}

\subsection{Controlled gates}\label{sec:qm:control}

\index{controlled gates}
\index{control}
\index{target}
Instructions of the form ``if $A$ then $B$'' are widespread in computer science, and quantum computing is no exception. The general idea of a \emph{controlled gate} is to conditionally apply a gate to a subsystem, called \emph{target}, depending on the state of an external qubit, called \emph{control}. Formally, given $U\in\unimap{2}$, the corresponding controlled-$U$ gate, denoted $\hat{U}\in\unimap{4}$, acts as $U$ on the target qubit when the control qubit is in state $\ket{1}$, and as the identity when the control qubit is in state $\ket{0}$. Additionally, controlled gates admit a nice matrix decomposition that uses the \emph{direct sum} defined as follows.

\begin{definition}[direct sum]
    \index{direct sum}
    \nomenclature{$\dirop$}{direct sum}
    The \emph{direct sum} $\dirop:\C^{m\times n}\times\C^{p\times q}\to\C^{(m+p)\times (n+q)}$ is defined on matrices as follows 
    \begin{gather*}
        A\dirop B\defeq\left[\begin{array}{c|c}
            A & 0 \\
            \hline
            0 & B
    \end{array}\right]\in\C^{(m+p)\times (n+q)}
    \end{gather*}
    for any $A\in\C^{m\times n}$ and $B\in\C^{p\times q}$.
\end{definition}

\index{CNOT}
Then, controlling a unitary operation $U\in\unimap{2}$ is nothing but $\idmat{2}\dirop U$. For instance, a controlled-$X$ gate, better known as the \emph{CNOT} gate, can be defined as follows.

\begin{gather*}
    CNOT\defeq\hat{X}=\idmat{2}\dirop X
    =\begin{bmatrix}
        1 & 0 & 0 & 0 \\
        0 & 1 & 0 & 0 \\
        0 & 0 & 0 & 1 \\
        0 & 0 & 1 & 0
    \end{bmatrix}
\end{gather*}

The quantum circuit representation of controlled gates uses the standard bullet-based notation, where the control qubit is depicted as a bullet. For instance, 
\begin{gather*}
    X=\tf{qm/not}, \hspace{2em}
    CNOT=\tf{qc/CNOT}, \hspace{2em}
    U=\tf{qm/U}, \hspace{2em}
    \hat{U}=\tf{qm/cU}.
\end{gather*}

It turns out that, once we have a universal set of gates for one-qubit unitaries, we can just add the CNOT gate to ensure universality for arbitrary unitaries~\cite{universality}. This raises a natural question: given a target unitary $U \in \mathsf{Uni}(\mathbb{C}^2)$, how can the controlled-$U$ gate be decomposed explicitly in terms of one-qubit gates and CNOT? The following lemma answers this question using the \emph{ABC decomposition}.

\begin{lemma}\label{lem:abcunitary}
    \index{ABC decomposition}
    Given $U\in\unimap{2}$, the \emph{ABC decomposition} states that there exist $\alpha\in\R$ and $A,B,C\in\unimap{2}$ such that $CBA=\idmat{2}$ and $U=e^{\ii\alpha}CXBXA$.
\end{lemma}
\begin{proof}
    According to \cref{lem:eulerdecomposition}, there exist some parameters $\beta_0,\beta_1,\beta_2,\beta_3\in\R$ such that $U=e^{\ii\beta_0}Z(\beta_3)X(\beta_2)Z(\beta_1)$. Let
    \begin{gather*}
        \alpha= \beta_0+\nicefrac{\beta_1}{2}+\nicefrac{\beta_2}{2}+\nicefrac{\beta_3}{2}, \hspace{2em}
        A\defeq Z\left(\nicefrac{\pi}{2}\right)X\left(\nicefrac{\beta_2}{2}\right)Z\left(\beta_1\right), \\
        B\defeq Z\left(-\nicefrac{\beta_1}{2}-\nicefrac{\beta_3}{2}+\nicefrac{\pi}{2}\right)X\left(-\nicefrac{\beta_2}{2}\right)Z\left(-\nicefrac{\pi}{2}\right), \hspace{2em}
        C\defeq Z\left(-\nicefrac{\beta_1}{2}+\nicefrac{\beta_3}{2}-\nicefrac{\pi}{2}\right).
    \end{gather*}
    Then, the statement follows directly using the fact that $XZ(x)X=e^{\ii x}Z(-x)$ and $ZX(x)Z=e^{\ii x}X(-x)$ for any $x\in\R$.
\end{proof}

Using \cref{lem:abcunitary} together with the fact that a $Z(\alpha)$ gate can be seen as a controlled global phase $e^{\ii\alpha}$, we get the following implementation of a controlled-$U$ gate.
\begin{gather*}
    \tf{qm/abcdecomposition_left}=\tf{qm/abcdecomposition_right}
\end{gather*}

We accompany the ABC decomposition lemma with another lemma characterizing the unitaries $A,B,C$ in the case where $U$ is the identity. It turns out that this lemma will prove to be very useful in the rest of the thesis.
\begin{lemma}\label{lem:abcidentity}
    Given $\alpha\in\R$ and $A,B,C\in\unimap{2}$ such that $CBA=e^{\ii\alpha}CXBXA=\idmat{2}$, there exist $x\in\{0,1\}$ and $\beta,\gamma\in\R$ such that
    \begin{gather*}
        \alpha=x\pi\bmod 2\pi, \hspace{2em}
        B=e^{\ii\beta}Z(x\pi)X(\gamma), \hspace{2em}
        AC=e^{-\ii\beta}X(-\gamma)Z(x\pi).
    \end{gather*}
\end{lemma}
\begin{proof}
    First, $CBA=e^{\ii\alpha}CXBXA$ and $\det(e^{\ii\alpha}CXBXA)=e^{\ii2\alpha}\det(CBA)$ imply $\alpha=x\pi\bmod 2\pi$ for some  $x\in\{0,1\}$. Second, $B=e^{\ii x\pi}XBX$ implies $B=e^{\ii\beta}Z(x\pi)X(\gamma)$ for some $\beta,\gamma\in\R$. Finally, $CBA=\idmat{2}$ implies $AC=B^\dagger$, which concludes the proof.
\end{proof}

\section{Mixed states}\label{sec:qm:cptp}

\index{pure state}
\index{mixed state}
In \cref{sec:qm:postulates}, we reviewed the postulates of quantum mechanics. This mathematical framework, which we refer to as \emph{pure} in this section, is based on state vectors and unitary maps to represent quantum states and quantum evolutions respectively. This formalism is elegant to describe computations on a closed quantum system, but, in the real world, quantum systems interact with their environment and may be noisy. In these settings, the correct mathematical framework is that of \emph{mixed states}.

The idea of mixed states is to describe quantum systems whose state is not entirely known. Instead of storing a state vector representing a specific state, we store a probability distribution over state vectors in which the quantum system may be. Formally, the mixed state used to describe a pure state $\ket{\phi}$ is $\ketbra{\phi}{\phi}$, and in general, if the quantum system is in the state $\ket{\phi_k}$ with probability $p_k\ge0$, then the corresponding mixed state is given by
\begin{gather*}
    \textstyle\rho=\sum_kp_k\ketbra{\phi_k}{\phi_k}
\end{gather*}
where the $p_k$s must add up to $1$. To characterize mixed states, we first recall a standard notion in linear algebra.

\begin{definition}[positive semi-definite matrix]\label{def:pos-semi-def}
    \index{positive semi-definite}
    \nomenclature{$\possdmaps{n}$}{set of positive semi-definite matrices of size $n$}
    A matrix $A\in\C^{n \times n}$ is called \emph{positive semi-definite} when $A^\dagger=A$ and $\bra{\phi}A\ket{\phi}\ge0$ for any $\ket{\phi}\in\C^n$.
    The set of positive semi-definite matrices of size $n$ is denoted $\possdmaps{n}$.
\end{definition}

Given $\rho\in\C^{2^n \times 2^n}$, a necessary and sufficient condition
for $\rho$ to represent a mixed state is to satisfy $\rho\in\possdmaps{2^n}$ and $\trace(\rho)=1$, where $\trace$ is the usual trace of matrices. Moreover, the mixed state of a composite quantum system of two subsystems whose mixed states are $\rho_A=\sum_kp_k\ketbra{\phi_k}{\phi_k}$ and $\rho_B=\sum_\ell q_\ell\ketbra{\varphi_\ell}{\varphi_\ell}$ is, once again, the tensor product of the two, meaning $\rho_A\otimes\rho_B=\sum_{k,\ell}p_kq_\ell\ketbra{\phi_k\varphi_\ell}{\phi_k\varphi_\ell}$.

\index{superoperator}
A \emph{superoperator} is a linear map $F:\C^{n\times n}\to\C^{m\times m}$ whose domain and codomain are themselves spaces of matrices (rather than spaces of vectors). The notion of linear map extends naturally to this setting, since $\C^{n\times n}$ and $\C^{m\times m}$ are themselves complex vector spaces. The identity superoperator on $\C^{k \times k}$ is denoted $\id{\C^{k \times k}}$. Moreover, applying a unitary evolution $U$ to each state $\ket{\phi_k}$ is performed at the level of mixed states with the superoperator defined as
\begin{gather*}
    \textstyle\rho\mapsto \sum_kp_kU\ketbra{\phi_k}{\phi_k}U^\dagger=U\left(\sum_kp_k\ketbra{\phi_k}{\phi_k}\right)U^\dagger=U\rho U^\dagger.
\end{gather*}

\index{partial trace}
Another operation that we can apply to mixed states is the \emph{partial trace}. It allows computing the mixed state of subsystems of a composite system. Formally, if the mixed state of two systems $A$ and $B$ is $\rho_{AB}$, then the mixed state of the subsystem $A$ is given by $\rho_A=\trace_B(\rho_{AB})$ where $\trace_B$ is the partial trace defined as
\begin{gather*}
    \trace_B(\ketbra{\phi_A}{\phi_A}\otimes\ketbra{\phi_B}{\phi_B})\defeq\trace(\ketbra{\phi_B}{\phi_B})\ketbra{\phi_A}{\phi_A}
\end{gather*}
for product states and generalized for all states by linearity in its inputs.   

We now turn to the general class of operations that can be applied to mixed states.

\begin{definition}[CPTP map]\label{def:cptp}
    \index{CPTP map}
    \nomenclature{$\cptpmaps{n}{m}$}{set of CPTP maps from $\C^{n\times n}$ to $\C^{m\times m}$}
    A \emph{CPTP map} (\emph{Completely Positive Trace-Preserving map}) is a superoperator $F:\C^{n\times n}\to\C^{m\times m}$ such that: (1) $F$ is \emph{completely positive}, meaning $F \otimes \id{\C^{k \times k}}$ maps $\possdmaps{nk}$ into $\possdmaps{mk}$ for any $k\in\N$; and (2) $F$ is \emph{trace-preserving}, meaning $\trace(F(\rho)) = \trace(\rho)$ for any $\rho \in \mathbb{C}^{n \times n}$. The set of CPTP maps from $\C^{n\times n}$ to $\C^{m\times m}$ is denoted $\cptpmaps{n}{m}$.
\end{definition}
 
Complete positivity is, in general, difficult to check directly from
Definition~\ref{def:cptp} since it requires testing positivity for every $k$. The
following characterization gives an operational description of CPTP maps that avoids
this issue entirely.
 
\begin{lemma}[\cite{nielsenchuang}]\label{lem:kraus}
    \index{Kraus decomposition}
    \index{Kraus operators}
    Given a superoperator $F:\C^{n\times n}\to\C^{m\times m}$, the \emph{Kraus decomposition} states that $F$ is a CPTP map if and only if there exist finitely many operators $A_1,\dots,A_r\in\C^{m \times n}$, called \emph{Kraus operators}, such
    that
    \begin{gather*}
        \textstyle F(\rho)=\sum_k A_k\rho (A_k)^\dagger
        \hspace{2em}\text{and}\hspace{2em}
        \sum_k (A_k)^\dagger A_k=\idmat{n}.
    \end{gather*}
\end{lemma}
 
Notice that the unitary evolution $\rho\mapsto U\rho U^\dagger$ is the special case of a
single Kraus operator $A_1 = U$, and the partial trace $\trace_B$ is described with the Kraus operators $\idmat{2^n}\parop\bra{k}$ for any $k\in\{0,1\}^m$ where $n$ and $m$ are the numbers of qubits of the systems $A$ and $B$ respectively. Additionally, the operators $M_m$ described in Postulate 4 are directly the Kraus operators of a quantum measurement when the measurement outcome is discarded.

\section{Higher dimensions}\label{sec:qm:qudits}

Most quantum circuits are based on two-level systems (qubits). However, the physical systems that support these qubits often have higher dimensions. In such cases, a qubit represents only a part of the larger system. Using the remaining unused dimensions can help reduce the resources required for quantum circuits \cite{qcoptiqutrit}.

\index{qudit}
Just like bits can be generalized to \emph{dits} for arbitrary dimension $d\ge2$, qubits can be generalized to \emph{qudits}. Qubits being the particular case $d = 2$, the framework introduced throughout this chapter lifts directly to qudits. Formally, the state of a qudit is expressed by a unit vector in $\C^d$. The standard basis is composed of the states $\ket{k}$ for $k\in\{0,\dots,d-1\}$, so that a qudit state can always be written as
\begin{gather*}
    a_0\ket{0}+\dots +a_{d-1}\ket{d-1}
\end{gather*}
where $|a_0|^2+\dots+|a_{d-1}|^2=1$. More generally, the state of an $n$-qudit system is a unit vector of $\C^{d^n}$, and is written as $\sum_{x\in\{0,\dots,d-1\}^n} a_x \ket{x}$ where $\ket{x}\in\C^{d^n}$ denotes the standard basis defined in the same way as in \cref{sec:qm:postulates} with
\begin{gather*}
    \ket{0}=\left[\begin{array}{c}
        1 \\
        0 \\
        0 \\
        \vdots \\
        0
    \end{array}\right], \hspace{2em}
    \ket{1}=\left[\begin{array}{c}
        0 \\
        1 \\
        0 \\
        \vdots \\
        0
    \end{array}\right], \hspace{2em}
    \dots, \hspace{2em}
    \ket{d-1}=\left[\begin{array}{c}
        0 \\
        \vdots \\
        0 \\
        0 \\
        1
    \end{array}\right].
\end{gather*}

In particular, gates can also be generalized to qudits. For instance, the Hadamard
gate generalizes as follows.

\begin{example}
    The Hadamard gate can be generalized to arbitrary dimension $d\ge2$ as the \emph{qudit Hadamard gate} $H_d\in\unimap{d}$ defined as
    \begin{gather*}
        H_d=\frac{1}{\sqrt{d}}\sum_{k=0}^{d-1}\sum_{\ell=0}^{d-1}\omega^{k\ell}\ketbra{k}{\ell}=\frac{1}{\sqrt{d}}\begin{bmatrix}
            1 & 1 & 1 & \dots & 1 \\
            1 & \omega & \omega^2 & \dots & \omega^{d-1} \\
            1 & \omega^2 & \omega^4 & \dots & \omega^{2(d-1)} \\
            \vdots & \vdots & \vdots & \ddots & \vdots \\
            1 & \omega^{d-1} & \omega^{(d-1)2} & \dots & \omega^{(d-1)(d-1)}
        \end{bmatrix}
    \end{gather*}
    where $\omega\defeq e^{\ii\nicefrac{2\pi}{d}}$.
\end{example}
\chapter{Category theory}\label{ch:ca}

\chaptertoc

\setboolean{english}{true}
\ifthenelse{\boolean{english}}{
    Many mathematical structures share similarities, such as collections of things, relations and mappings between them, etc. To formally capture these abstract structures, we employ the well-established category theory, which provides a suitable set of tools. It turns out that a particular kind of category, namely PROPs, admits a nice graphical representation as string diagrams, allowing to describe processes, how they compose, and how they interact in space and time. Such a formalism is widely used to define graphical languages in computer science, such as ZX-calculus \cite{abramskycoecke}, classical circuits \cite{cnot,tof}, digital circuits \cite{kayephdthesis}, and in our case, quantum circuits. This chapter, whose aim is to review the category-theoretic background required in this thesis, is based on the very comprehensive collaborative wiki nLab \cite{nlab} together with Peter Selinger's survey of graphical languages for monoidal categories \cite{surveyselinger}.
}{
    \com{to translate from english version} 
}

\section{Monoidal categories}\label{sec:ca:mc}

\subsection{Categories}

Maybe the most elementary abstract structure that one can think of is a \emph{monoid} representing a bunch of things that can be composed to form new things.

\begin{definition}[monoid]\label{def:monoid}
    \index{monoid}
    \nomenclature{$S^*$}{monoid associated to the set $S$}
    A \emph{monoid} $(S,\bullet,e)$ is a set $S$ equipped with an associative binary operation $\bullet:S\times S\to S$ and an identity element $e\in S$, meaning that
    \begin{gather*}
        e\bullet x=x, \hspace{2em}
        x\bullet e=x, \hspace{2em}
        (x\bullet y)\bullet z=x\bullet (y\bullet z).
    \end{gather*}
\end{definition}

In some sense, \emph{categories} generalize the notion of monoid. Here is the definition.

\begin{definition}[category]\label{def:c}
    \index{category}
    \index{object}
    \index{morphism}
    \index{sequential composition}
    \index{domain}
    \index{codomain}
    \index{identity morphism}
    \nomenclature{$\obj(\cat{C})$}{collection of objects of $\cat{C}$}
    \nomenclature{$\cat{C}(A,B)$}{collection of morphisms of type $A\to B$ in $\cat{C}$}
    \nomenclature{$\seqop$}{sequential composition}
    \nomenclature{$\id{A}$}{identity morphism associated with the object $A$}
    \nomenclature{$\dom$}{domain}
    \nomenclature{$\cod$}{codomain}
    A \emph{category} $\cat{C}$ consists of a collection of \emph{objects} $\obj(\cat{C})$, collections of \emph{morphisms} $\cat{C}(A,B)$ for any pair of objects $A,B\in\obj(\cat{C})$, and a \emph{sequential composition} $(\seqop):\cat{C}(A,B)\times\cat{C}(B,C)\to\cat{C}(A,C)$. 
    We may write $f:A\to B$ when $f\in\cat{C}(A,B)$, and we let $\dom(f)\defeq A$ and $\cod(f)\defeq B$ be the \emph{domain} and the \emph{codomain} of $f$ respectively.
    Moreover, there exists an \emph{identity morphism} $\id{A}:A\to A$ for any object $A\in\obj(\cat{C})$ and $\seqop$ is associative, meaning that
    \begin{gather*}
        \id{A}\seqop f=f=f\seqop\id{B} \hspace{2em}\text{and}\hspace{2em}
        (f\seqop g)\seqop h=f\seqop(g\seqop h)
    \end{gather*}
    are satisfied whenever $f:A\to B$, $\cod(f)=\dom(g)$ and $\cod(g)=\dom(h)$.
\end{definition}

\begin{remark}
    \nomenclature{$\cirop$}{reversed sequential composition}
    It is common to denote the sequential composition with the symbol $\cirop$ where $g\cirop f=f\seqop g$. In this thesis, we chose to use $\seqop$ to match the diagrammatic order of composition ``$f$ followed by $g$''.
\end{remark}

We may write $f\in\cat{C}$ instead of $f\in\cat{C}(A,B)$ when the domain and codomain of $f$ are not relevant or when it is clear from the context. Notice that the notion of category is abstract and can express a wide range of mathematical structures.

\begin{example}
    \nomenclature{$\cat{Set}$}{category of sets and functions}
    Consider the category $\cat{Set}$ whose objects are sets and whose morphisms are functions between these sets, together with the usual composition of functions as sequential composition. For example, $\N\in\obj(\cat{Set})$ and any function $f:\N\to\N$ involving natural numbers is a morphism of $\cat{Set}(\N,\N)$.
\end{example}

\begin{example}
    Let $(A,\le)$ be a preordered set, meaning that the set $A$ is equipped with a binary relation $\le$ that is \emph{reflexive}, i.e. $x\le x$ for any $x\in A$, and \emph{transitive}, i.e. if $x\le y$ and $y\le z$ then $x\le z$ for any  $x,y,z\in A$. From $A$, we can construct the category $\cat{A}$ whose objects are the elements of $A$, and where there exists a unique morphism $f:x\to y$ if and only if $x\le y$ for any objects $x,y\in A$. The fact that $\cat{A}$ is indeed a category follows directly from the properties of the preorder. More precisely, reflexivity implies that there is exactly one morphism in $\cat{A}(x,x)$ for any $x\in A$, which serves as the identities, and transitivity gives the composition.
\end{example}

\index{string diagram}
Morphisms of a category can be depicted graphically as string diagrams. This representation will make even more sense when considering categories with additional structures in the following sections. Yet, we can still diagrammatically interpret the sequential composition nicely. To do so, we draw labeled wires to depict objects and labeled boxes to depict morphisms. Moreover, the identity morphisms are directly depicted as wires. For instance, the diagrammatic representations of $\id{A}:A\to A$, $f:A\to B$, $g:B\to C$ and $f\seqop g:A\to C$ are
\begin{gather*}
    \tf{ca/idAA}, \hspace{2em}
    \tf{ca/fAB}, \hspace{2em}
    \tf{ca/gBC}, \hspace{2em}
    \tf{ca/fseqgAC}.
\end{gather*}

\index{coherence laws}
When it is clear from the context, we can omit the label on the wires. Moreover, the equations $\id{A}\seqop f=f=f\seqop\id{B}$ and $(f\seqop g)\seqop h=f\seqop(g\seqop h)$ used to define categories are called the \emph{coherence laws}, and we will complement them with additional laws in the following to define more specific categorical structures. The main advantage of the diagrammatic representation of morphisms is that such coherence laws directly hold graphically. Indeed, their corresponding diagrams are
\begin{gather*}
    \tf{ca/seqid_left}=\tf{ca/seqid_mid}=\tf{ca/seqid_right}
    \hspace{2em}\text{and}\hspace{2em}
    \tf{ca/seqasso_left}=\tf{ca/seqasso_right}
\end{gather*}
where the gray dashed lines are only drawn to emphasize the connection with the syntax. Then, equal morphisms are depicted with the same string diagram. This allows reasoning directly on diagrams, avoiding the cumbersome nature of the syntactic notation with compositions and parentheses.

\nomenclature{$\cat{C}\vdash \cdot=\cdot$}{equivalence relation associated to \cat{C}}
By viewing the coherence laws as axioms governing the behavior of morphisms in categories, we can witness equivalence of syntactically distinct morphisms. Formally, we write $\cat{C}\vdash f=g$ when the morphisms $f$ and $g$ are equal in $\cat{C}$, meaning that $f$ can be rewritten into $g$ using the coherence laws and vice versa. When it is clear from the context we can simply write $f=g$.

The following two definitions explain how we can extract or combine categories from already existing ones.

\begin{definition}[subcategory]\label{def:subcategory}
    \index{subcategory}
    \nomenclature{$\cat{D}\hookrightarrow\cat{C}$}{$\cat{D}$ is a subcategory of $\cat{C}$}
    Given a category $\cat{C}$, a \emph{subcategory} $\cat{D}$ is a category such that $\obj(\cat{D})\subseteq\obj(\cat{C})$ and $\cat{D}(A,B)\subseteq\cat{C}(A,B)$ while ensuring
    \begin{gather*}
        A\in\obj(\cat{D})\implies \id{A}\in\cat{D}(A,A), \hspace{2em}
        f\in\cat{D}(A,B)\implies A,B\in\obj(\cat{D}), \\
        f\in\cat{D}(A,B),g\in\cat{D}(B,C)\implies f\seqop g\in\cat{D}(A,C),
    \end{gather*}
    and, when it is the case, we write $\cat{D}\hookrightarrow\cat{C}$.
\end{definition}

\begin{definition}[product category]\label{def:productcategory}
    \index{product category}
    \nomenclature{$\cat{C}\times\cat{D}$}{product category of $\cat{C}$ and $\cat{D}$}
    Given two categories $\cat{C}$ and $\cat{D}$, the \emph{product category} $\cat{C}\times\cat{D}$ is the category whose objects are pairs of the form $(A,B)$ for some $A\in\obj(\cat{C})$ and $B\in\obj(\cat{D})$, and whose morphisms are pairs of the form $(f,g):(A,B)\to(C,D)$ for some $f\in\cat{C}(A,C)$ and $g\in\cat{D}(B,D)$. Moreover, the sequential composition is defined by
    \begin{gather*}
        (f_1,f_2)\seqop(g_1,g_2)\defeq(f_1\seqop g_1,f_2\seqop g_2)
    \end{gather*}
    whenever $\cod(f_1)=\dom(g_1)$ and $\cod(f_2)=\dom(g_2)$.
\end{definition}

\subsection{Functors}

Now that we can define and diagrammatically represent categories, we introduce the main tool to link categories one to the other and compare them.

\begin{definition}[functor]\label{def:functor}
    \index{functor}
    A \emph{functor} $F:\cat{C}\to\cat{D}$ between two categories $\cat{C}$ and $\cat{D}$ is a map that assigns to each object $A\in\obj(\cat{C})$ an object $F(A)\in\obj(\cat{D})$, and assigns to each morphism $f\in\cat{C}(A,B)$ a morphism $F(f)\in\cat{D}(F(A),F(B))$ such that
    \begin{gather*}
        F(\id{A})=\id{F(A)} \hspace{2em}\text{and}\hspace{2em}
        F(f\seqop g)=F(f)\seqop F(g)
    \end{gather*}
    are satisfied whenever $\cod(f)=\dom(g)$.
\end{definition}

\index{identity-on-objects}
\index{bifunctor}
A functor between two categories with the same objects is called \emph{identity-on-objects} when it acts as the identity on objects, sending each object to itself. Moreover, a \emph{bifunctor} is a functor from a product category (see \cref{def:productcategory}) to a category.

Functors can be used to relate two categories and to study their structural similarities, constructively mapping one to the other. In particular, there are two important properties, namely \emph{fullness} and \emph{faithfulness}, that a functor $F:\cat{C}\to\cat{D}$ may satisfy, expressing the fact that the induced maps $F_{A,B}:\cat{C}(A,B)\to\cat{D}(F(A),F(B))$ are surjective and injective.

\begin{definition}[full functor]\label{def:fullness}
    \index{full functor}
    A functor $F:\cat{C}\to\cat{D}$ is \emph{full} if for any $A,B\in\obj(\cat{C})$ and any $g\in\cat{D}(F(A),F(B))$, there exists a morphism $f\in\cat{C}(A,B)$ such that $F(f)=g$.
\end{definition}

\begin{definition}[faithful functor]\label{def:faithfulness}
    \index{faithful functor}
    A functor $F:\cat{C}\to\cat{D}$ is \emph{faithful} if for any $A,B\in\obj(\cat{C})$ and any $f,g:A\to B$, we have that $F(f)=F(g)$ implies $f=g$.
\end{definition}

\index{fully faithful functor}
When a functor is full and faithful, we say that it is \emph{fully faithful}. This means that the induced maps $F_{A,B}$ are bijective.

\subsection{The category of categories}

In order to compare categories, we want to define the category of categories. To avoid self-inclusion paradoxes, we only define the category of small categories, the difference being that all involved collections are sets.

\begin{definition}[small category]
    \index{small category}
    A category $\cat{C}$ is \emph{small} if the collection $\obj(\cat{C})$ and the collections $\cat{C}(A,B)$ are sets.
\end{definition}

\begin{definition}[category of small categories]
    \nomenclature{$\cat{Cat}$}{category of small categories}
    Let $\cat{Cat}$ be the category whose objects are the small categories and whose morphisms are functors.
\end{definition}

The concept of \emph{isomorphism} between two categories $\cat{C}$ and $\cat{D}$ generalizes the concept of bijection. This means that both the objects and the morphisms of $\cat{C}$ and $\cat{D}$ stand in a one-to-one correspondence with each other. Roughly speaking, two isomorphic categories have the same compositional structure. For all practical purposes, they are identical and differ only in the notation of their objects and morphisms.

\begin{definition}[category isomorphism]
    \index{category isomorphism}
    \nomenclature{$\simeq$}{category isomorphism}
    Two categories $\cat{C}$ and $\cat{D}$ are \emph{isomorphic}, and we write $\cat{C}\simeq\cat{D}$, if there exist functors $F:\cat{C}\to\cat{D}$ and $G:\cat{D}\to\cat{C}$ which are inverse to each other, meaning $F\seqop G=\id{\cat{C}}$ and $G\seqop F=\id{\cat{D}}$.
\end{definition}

There is a basic, yet very useful, characterization of isomorphism of categories using a single fully faithful functor.

\begin{lemma}[\cite{maclane}]\label{lem:maclane}
    Two categories $\cat{C}$ and $\cat{D}$ are isomorphic if and only if there exists a fully faithful functor $F:\cat{C}\to\cat{D}$ which is also bijective on objects.
\end{lemma}

\subsection{Monoidal categories}

The next step is to consider categories with another compositional structure. While the sequential composition can be interpreted as a time-composition (one morphism, then the other), the new composition, namely the \emph{parallel composition}, can be interpreted as a space-composition (two morphisms acting on separate subsystems).

\begin{definition}[monoidal category]\label{def:mc}
    \index{monoidal category}
    \index{MC}
    \index{parallel composition}
    \index{tensor product}
    \index{neutral object}
    \nomenclature{$\parop$}{parallel composition}
    A (strict) \emph{monoidal category (MC)} $\cat{C}$ is a category equipped with a bifunctor $\parop:\cat{C}\times\cat{C}\to\cat{C}$ called \emph{parallel composition} or \emph{tensor product} together with a neutral object $I\in\obj(\cat{C})$ such that $\parop$ is associative, and the two compositions $\seqop$ and $\parop$ are compatible, meaning that
    \begin{gather*}
        A\parop I=A=I\parop A, \hspace{2em}
        (A\parop B)\parop C=A\parop(B\parop C), \\
        (f\parop g)\parop h=f\parop(g\parop h), \hspace{2em}
        \id{A\parop B}=\id{A}\parop\id{B}, \hspace{2em}
        f\parop\id{I}=f=\id{I}\parop f, \\
        (f_1\seqop g_1)\parop(f_2\seqop g_2)=(f_1\parop f_2)\seqop(g_1\parop g_2)
    \end{gather*}
    are satisfied whenever $\cod(f_1)=\dom(g_1)$ and $\cod(f_2)=\dom(g_2)$.
\end{definition}

\begin{remark}
    Throughout this thesis, we only consider \emph{strict} monoidal categories. In the general case of monoidal categories, the equalities of \cref{def:mc} only hold up to natural isomorphisms. In any case, every monoidal category is monoidally equivalent to a strict one (this result is known as the \emph{strictification theorem}) \cite{maclane,nlab}.
\end{remark}

\begin{example}\label{ex:catlinmap}
    \nomenclature{$\catlinmapall$}{category of linear maps}
    The category $\catlinmapall$ whose objects are the complex Hilbert spaces and whose morphisms are the linear maps, is an MC with respect to the usual tensor product (see \cref{def:tensorproductvector,def:tensorproduct}). That is, $\obj(\catlinmapall)=\{\C^n:n\in\N\}$ and $\catlinmapall(\C^n,\C^m)=\linmap{n}{m}$ for any $n,m\in\N$. Notice that the tensor product is defined on objects with $\C^n\parop\C^m\defeq\C^{nm}$, and the unit object is $\C$.
\end{example}

\begin{example}
    \nomenclature{$\catisomapall$}{category of isometries}
    \nomenclature{$\catunimapall$}{category of unitaries}
    The subcategories $\catunimapall\hookrightarrow\catisomapall\hookrightarrow\catlinmapall$ whose morphisms are respectively restricted to unitaries and isometries, are also MCs.
\end{example}

\begin{example}
    \nomenclature{$\cat{CPTP}$}{category of CPTP maps}
    The category $\cat{CPTP}$ whose objects are $\C^{n\times n}$ for $n\in\N$ and whose morphisms are the CPTP maps (see Definition~\ref{def:cptp}), is an MC with respect to the tensor product of superoperators. That is, $\obj(\cat{CPTP})=\{\C^{n\times n}:n\in\N\}$ and $\catcptpmapall(\C^{n\times n},\C^{m\times m})=\cptpmaps{n}{m}$. Notice that the tensor product is defined on objects with $\C^{n\times n}\parop\C^{m\times m}\defeq\C^{nm\times nm}$, and the unit object is $\C^{1\times 1}$.
\end{example}

String diagrams are even more useful in the context of monoidal categories. This is because we can take advantage of the second dimension of drawings to depict the parallel composition vertically. More precisely, the parallel composition of two morphisms is depicted as two boxes one on top of the other. Additionally, the identity morphism $\id{I}$ corresponding to the neutral object $I$ can be depicted as the empty diagram (that we often represent using dashed gray lines). That is, the diagrammatic representation of $\id{I}:I\to I$ and $f\parop g:A\parop C\to B\parop D$ (where $f:A\to B$ and $g:C\to D$) are
\begin{gather*}
    \tf{ca/empty} \hspace{2em}\text{and}\hspace{2em}
    \tf{ca/fpargABCD}.
\end{gather*}

Again, the diagrammatic representation is quite useful to reason on morphisms because the coherence laws of monoidal categories directly hold graphically. For instance,
\begin{gather*}
    \tf{ca/parasso_left}=\tf{ca/parasso_right}
    \hspace{2em}\text{and}\hspace{2em}
    \tf{ca/inter_left}=\tf{ca/inter_right}.
\end{gather*}

There are specific kinds of morphisms called \emph{state} and \emph{effect}.

\begin{definition}[state and effect]\label{def:stateeffect}
    \index{state}
    \index{effect}
    A morphism $f$ in a monoidal category is called a \emph{state} (resp. an \emph{effect}) when its domain (resp. codomain) is the neutral object.
\end{definition}

\index{state-and-effect-free monoidal category}
A monoidal category containing no state and no effect (except for the identity morphism associated with the neutral object) is said to be \emph{state-and-effect-free}.

\subsection{Symmetric monoidal categories}

In order to allow wires to be swapped, we refine the notion of monoidal categories (see \cref{def:mc}) even further.

\begin{definition}[symmetric monoidal category]\label{def:smc}
    \index{symmetric monoidal category}
    \index{SMC}
    \nomenclature{$\swap{A,B}$}{swap morphism}
    A (strict) \emph{symmetric monoidal category (SMC)} $\cat{C}$ is a (strict) monoidal category containing particular morphisms, called \emph{swaps} and denoted $\swap{A,B}:A\parop B\to B\parop A$ for any $A,B\in\obj(\cat{C})$ such that
    \begin{gather*}
        \swap{A,I}=\id{A}=\swap{I,A}, \hspace{2em}
        \swap{A,B}\seqop\swap{B,A}=\id{A\parop B}, \hspace{2em}
        (f\parop g)\seqop\swap{B,D}=\swap{A,C}\seqop(g\parop f), \\
        \swap{A\parop B,C}=(\id{A}\parop\swap{B,C})\seqop(\swap{A,C}\parop\id{B}), \hspace{2em}
        \swap{A,B\parop C}=(\swap{A,B}\parop\id{C})\seqop(\id{B}\parop\swap{A,C}),
    \end{gather*}
    are satisfied whenever $f:A\to B$ and $g:C\to D$.
\end{definition}

\begin{example}\label{ex:mclinmap}
    The MCs $\catlinmapall$, $\catisomapall$, and $\catunimapall$ are in fact SMCs because the swap morphisms $\swap{\C^n,\C^m}=\sum_{x,y}\ketbra{yx}{xy}$ satisfy all the coherence laws. 
\end{example}

\begin{example}
    The MC $\catcptpmapall$ is also an SMC with respect to the swap morphisms defined by $\swap{\C^{n\times n},\C^{m\times m}}=\rho\mapsto(\swap{\C^n,\C^m})\rho(\swap{\C^n,\C^m})^\dagger$ (see \cref{ex:mclinmap}).
\end{example}

The diagrammatic representation of the swap morphism $\swap{A,B}:A\parop B\to B\parop A$ is
\begin{gather*}
    \tf{ca/symAB},
\end{gather*}
and, once again, the coherence laws directly hold graphically. For instance,
\begin{gather*}
    \tf{ca/inv_left}=\tf{ca/inv_right}, \hspace{2em}
    \tf{ca/nat_left}=\tf{ca/nat_right}, \hspace{2em}
    \tf{ca/symbot_left}=\tf{ca/symbot_right}.
\end{gather*} 

The following result, known as the \emph{coherence theorem}, relates morphism equalities to diagrammatic equivalences.

\begin{theorem}[\cite{surveyselinger,joyalstreet}]
    An equation between two morphisms in a symmetric monoidal category follows from the coherence laws of symmetric monoidal categories if and only if the corresponding string diagrams are isomorphic.
\end{theorem}

\subsection{PROs and PROPs}

The most specialized categories we discuss in this chapter are \emph{PROs} and \emph{PROPs}, which stand for \emph{PROduct categories} and \emph{PROduct and Permutation categories} respectively. PROs are a particular kind of MC, and PROPs are the analogous kind for SMC. In particular, this means that every PROP is a PRO, but the reverse is not true.

\begin{definition}[PRO]
    \index{PRO}
    A \emph{PRO} is a (strict) monoidal category whose objects are the natural numbers with addition as tensor product.
\end{definition}

\begin{definition}[PROP]
    \index{PROP}
    A \emph{PROP} is a (strict) symmetric monoidal category whose objects are the natural numbers with addition as tensor product.
\end{definition}

Equivalently, a PRO (resp. a PROP) is an MC (resp. an SMC) whose objects are generated by a single object as well as the neutral object. Indeed, if $A$ is the unique object, then we can identify $A^{\parop n}=A\parop\dots\parop A$ with $n\in\N$ with the convention $A^{\parop 0}=I$.

\index{defect}
\nomenclature{$\defect$}{defect}
PROs and PROPs are particularly of interest because their objects have a nice interpretation in terms of diagrams: a morphism $f:n\to m$ can be interpreted as a diagram with $n$ input wires and $m$ output wires. In particular, if $f:n\to m$ and $g:p\to q$, then $f\parop g:n+p\to m+q$ has $n+p$ inputs and $m+q$ outputs. When it is clear from the context, we may write \tf{ca/idn}, \tf{ca/idbar}, or even \tf{ca/id} instead of drawing $n$ wires in parallel to simplify diagrams. Moreover, it is convenient to define the \emph{defect} of a morphism $f$ as $\defect(f)\defeq\dom(f)-\cod(f)$.

\begin{example}\label{ex:booleanfunctions}
    \nomenclature{$\cat{Bool}$}{category of Boolean functions}
    Let $\cat{Bool}$ be the category whose objects are the sets of the form $\{0,1\}^n$ for some $n\in\N$ and whose morphisms are the Boolean functions. The sequential composition is defined as $f\seqop g\defeq g\cirop f$ where $\cirop$ is the usual composition of functions. The parallel composition is defined as $\{0,1\}^n\parop\{0,1\}^m\defeq\{0,1\}^{n+m}$ on objects and as $(f\parop g)(x,y)=(f(x),g(y))$ on morphisms. Then, $\cat{Bool}$ forms a PROP where each object $\{0,1\}^n$ is identified with $n\in\N$ and where the swap morphisms are the Boolean functions of the form $(x,y)\mapsto(y,x)$.
\end{example}

\begin{example}\label{ex:proplinisouni}
    \nomenclature{$\catlinmap{d}$}{PROP of linear maps of dimension $d$}
    \nomenclature{$\catisomap{d}$}{PROP of isometries of dimension $d$}
    \nomenclature{$\catunimap{d}$}{PROP of unitaries of dimension $d$}
    While the SMC $\catlinmapall$ is not a PROP, its restriction to Hilbert spaces of dimension $d^n$ for a fixed $d\in\N$ is a PROP. More precisely, let $\catlinmap{d}\hookrightarrow\catlinmapall$ be the subcategory whose objects are restricted to those of the form $\C^{d^n}$ for some $n\in\N$. In these settings, since the objects are in one-to-one correspondence with natural numbers we can simply write $\catlinmap{d}(n,m)$ instead of $\catlinmap{d}(\C^{d^n},\C^{d^m})$. The same restriction is applied to $\catisomapall$ and $\catunimapall$ yielding the PROPs $\catisomap{d}$ and $\catunimap{d}$, where the latter represents the unitary operations on qudits (see \cref{sec:qm:qudits}).
\end{example}

\begin{example}\label{ex:propcptp}
    \nomenclature{$\catcptpmap{d}$}{PROP of CPTP maps of dimension $d$}
    The restriction of \cref{ex:proplinisouni} can also be applied to the SMC $\catcptpmapall$, yielding the PROPs $\catcptpmap{d}$ such that $\catcptpmap{d}(n,m)=\catcptpmapall(\C^{d^n\times d^n},\C^{d^m\times d^m})$.
\end{example}

The notion of functor can be extended to the notion of \emph{PROP functor} where the parallel composition and the symmetries are also preserved.
\begin{definition}[PROP functor]
    \index{PROP functor}
    A \emph{PROP functor} $F:\cat{P}\to\cat{Q}$ between two PROPs $\cat{P}$ and $\cat{Q}$ is a functor such that
    \begin{gather*}
        F(0)=0, \hspace{2em}
        F(n+m)=F(n)+F(m), \\
        F(f\parop g)=F(f)\parop F(g), \hspace{2em}
        F(\swap{n,m})=\swap{F(n),F(m)}.
    \end{gather*}
\end{definition}

Some PROPs ensure that every morphism $f:n\to m$ admits a morphism $f^\dagger:m\to n$ such that $(f^\dagger)^\dagger=f$. These PROPs, called \emph{$\dagger$-PROPs}, are particularly useful to embed reversible computation.

\begin{definition}[$\dagger$-PROP]\label{def:daggerprop}
    \index{$\dagger$-PROP}
    \nomenclature{$(\cdot)^\dagger$}{functor of a $\dagger$-PROP}
    A \emph{$\dagger$-PROP} (or \emph{dagger PROP}) is a PROP $\cat{P}$ equipped with an identity-on-objects involutive and contravariant functor $(\cdot)^\dagger:\cat{P}\to\cat{P}$, meaning that each morphism $f:n\to m$ is mapped to a morphism $f^\dagger:m\to n$ such that
    \begin{gather*}
        (f^\dagger)^\dagger=f, \hspace{2em}
        (f\seqop g)^\dagger=g^\dagger\seqop f^\dagger, \hspace{2em}
        (f\parop g)^\dagger=f^\dagger\parop g^\dagger, \hspace{2em}
        \swap{n,m}^\dagger=\swap{m,n}.
    \end{gather*}
\end{definition}

\begin{example}
    $\catlinmap{d}$ and $\catunimap{d}$ (but not $\catisomap{d}$) are $\dagger$-PROPs (see \cref{def:adjoint}).
\end{example}

Notice that endomorphisms of $\cat{P}$ form a sub-PROP $\cat{P}_\textup{endo}$ defined by $\cat{P}_\textup{endo}(n,n)=\cat{P}(n,n)$ and $\cat{P}_\textup{endo}(n,m)=\varnothing$ when $n\ne m$. Then, when a PROP contains only endomorphisms we have $\cat{P}=\cat{P}_\textup{endo}$. Moreover, a $\dagger$-PROP of endomorphisms is called \emph{unitary} when every morphism is the inverse of its dagger and vice versa.

\begin{definition}[unitary PROP]\label{def:unitaryprop}
    \index{unitary PROP}
    A \emph{unitary PROP} is a $\dagger$-PROP $\cat{P}$ containing only endomorphisms (meaning $\cat{P}=\cat{P}_\textup{endo}$) such that 
    \begin{gather*}
        f\seqop f^\dagger=f^\dagger\seqop f=\id{n}
    \end{gather*}
    is satisfied for any $f\in\cat{P}(n,n)$.
\end{definition}

\begin{example}
    $\catunimap{d}$ is a unitary PROP (see \cref{def:unitaries}).
\end{example}

\section{Graphical languages}\label{sec:ca:gl}

In this thesis, we define \emph{graphical languages} from sets of elementary primitives, called \emph{generators}, together with sets of rewrite equations, called \emph{axioms}. This section is dedicated to rigorously defining such a structure using the formalism of PROPs. Roughly speaking, a graphical language is a PROP whose morphisms are equivalence classes of freely generated terms modulo the coherence laws (see \cref{fig:coherencelawsprop}) and the axioms.

\subsection{Terms and contexts}

The first step in designing a graphical language is to fix a set of elementary primitives that will serve as its building blocks. This yields the notion of \emph{signature}.

\begin{definition}[signature]
    \index{signature}
    \index{generator}
    \nomenclature{$\sig$}{signature}
    A \emph{signature} is a set of \emph{generators} $\sig$ equipped with two functions $\textup{dom},\textup{cod}:\sig\to\N$, respectively called \emph{domain} and \emph{codomain}.
\end{definition}

\begin{example}\label{ex:sigswap}
    \nomenclature{$\sigid$}{identity signature}
    \nomenclature{$\sigswap$}{swap signature}
    The two signatures
    \begin{gather*}
        \sigid\defeq\{\id{n}:n\in\N\}
        \hspace{2em}\text{and}\hspace{2em}
        \sigswap\defeq\{\swap{n,m}:n,m\in\N\},
    \end{gather*}
    where $\dom(\id{n})=\cod(\id{n})=n$ and $\dom(\swap{n,m})=\cod(\swap{n,m})=n+m$, are respectively called \emph{identity signature} and \emph{swap signature}. They are very common as they represent the simplest generators that a PROP may contain.
\end{example}

Then, a signature can be used to define a PROP. To make this possible, the signature must contain all the identities and all the swaps as generators.

\begin{definition}[PROP-signature]
    \index{PROP-signature}
    A \emph{PROP-signature} is a signature $\sig$ containing all the identities and all the swaps as generators, meaning $\sigid\subseteq\sig$ and $\sigswap\subseteq\sig$.
\end{definition}

Given a signature, we can freely generate \emph{terms} using sequential and parallel composition. To ensure that sequential compositions are meaningful in the context of categories, terms are typed with domain and codomain.

\begin{definition}[terms]\label{def:terms}
    \index{term}
    \nomenclature{$\terms{\sig}$}{set of terms induced by $\sig$}
    Given an arbitrary signature $\sig$, let $\terms{\sig}$ be the set of \emph{terms} freely generated as
    \begin{gather*}
        \infer{g:\dom(g)\to \cod(g)\in\terms{\sig}}{g\in\sig}\;\raisebox{10pt}{,} \\[0.5em]
        \infer{f\seqop g:n\to m\in\terms{\sig}}{f:n\to p\in\terms{\sig} & g:p\to m\in\terms{\sig}}\;\raisebox{10pt}{,} \hspace{2em}
        \infer{f\parop g:n+p\to m+q\in\terms{\sig}}{f:n\to m\in\terms{\sig} & g:p\to q\in\terms{\sig}}\;\raisebox{10pt}{.}
    \end{gather*}
    Moreover, let $\terms{\sig}(n,m)$ be the subset of terms of type $n\to m$.
\end{definition}

Terms are a way to describe the morphisms of a PROP. Yet, several of them correspond to a given morphism. To make the two notions coincide, we must quotient terms by the coherence laws of PROPs (see \cref{fig:coherencelawsprop}). To this end, we explain how to locally rewrite terms using a set of axioms.

\begin{definition}[axiomatization]\label{def:axiomatization}
    \index{axiomatization}
    \nomenclature{$\ax$}{axiomatization}
    Given a signature $\sig$, an \emph{axiomatization} $A$ for $\terms{\sig}$ is a set of well-typed equations, called \emph{axioms}, between terms of $\terms{\sig}$. That is, each element of $A$ is of the form $L=R$ for some $n,m\in\N$ and $L,R\in \terms{\sig}(n,m)$.
\end{definition}

We define \emph{contextualized terms}, simply called \emph{contexts}, to express terms with a \emph{hole} inside them. This allows for substitutions, which correspond to local rewriting.

\begin{definition}[contexts]\label{def:contexts}
    \index{context}
    \index{hole}
    \nomenclature{$[\cdot]$}{hole}
    \nomenclature{$\contexts{\terms{\sig}}{r,s}$}{set of contexts for $\terms{\sig}$ with hole $r\to s$}
    Given a signature $\sig$ and $r,s\in\N$, let $\contexts{\terms{\sig}}{r,s}$ be the set of \emph{contexts} for $\terms{\sig}$ with \emph{hole} of type $r\to s$ inductively defined as
    \begin{gather*}
        \small\infer{[\cdot]:r\to s\in\contexts{\terms{\sig}}{r,s}}{}\;\raisebox{10pt}{,} \\[0.5em]
        \small\infer{f\seqop K[\cdot]:n\to m\in\contexts{\terms{\sig}}{r,s}}{f:n\to p\in \terms{\sig} & K[\cdot]:p\to m\in\contexts{\terms{\sig}}{r,s}}\;\raisebox{10pt}{,}\hspace{1em}
        \infer{K[\cdot]\seqop g:n\to m\in\contexts{\terms{\sig}}{r,s}}{K[\cdot]:n\to p\in\contexts{\terms{\sig}}{r,s} & g:p\to m\in \terms{\sig}}\;\raisebox{10pt}{,} \\[0.5em]
        \small\infer{f\parop K[\cdot]:n+p\to m+q\in\contexts{\terms{\sig}}{r,s}}{f:n\to m\in \terms{\sig} & K[\cdot]:p\to q\in\contexts{\terms{\sig}}{r,s}}\;\raisebox{10pt}{,}\hspace{1em}
        \infer{K[\cdot]\parop g:n+p\to m+q\in\contexts{\terms{\sig}}{r,s}}{K[\cdot]:n\to m\in\contexts{\terms{\sig}}{r,s} & g:p\to q\in \terms{\sig}}\;\raisebox{10pt}{.}
    \end{gather*}
\end{definition}

\begin{definition}[substitution]\label{def:substitution}
    \index{substitution}
    Given a context $K[\cdot]:n\to m\in\contexts{\terms{\sig}}{r,s}$ and a term $t:r\to s\in \terms{\sig}$, let $K[t]:n\to m\in \terms{\sig}$ be the \emph{substitution} of $t$ in $K[\cdot]$, defined as the term where the unique hole in $K[\cdot]$ has been replaced by $t$.
\end{definition}

Substitutions allow to locally rewrite terms. For instance, an axiom $L=R$, where $L,R\in\terms{\sig}(n,m)$, can be used to rewrite a term $t_1\in\terms{\sig}$ into a term $t_2\in\terms{\sig}$ if there exists a context $K[\cdot]\in\contexts{\terms{\sig}}{n,m}$ such that $t_1=K[L]$ and $t_2=K[R]$.

\subsection{Freely generated PROPs}

\begin{figure}[t!]
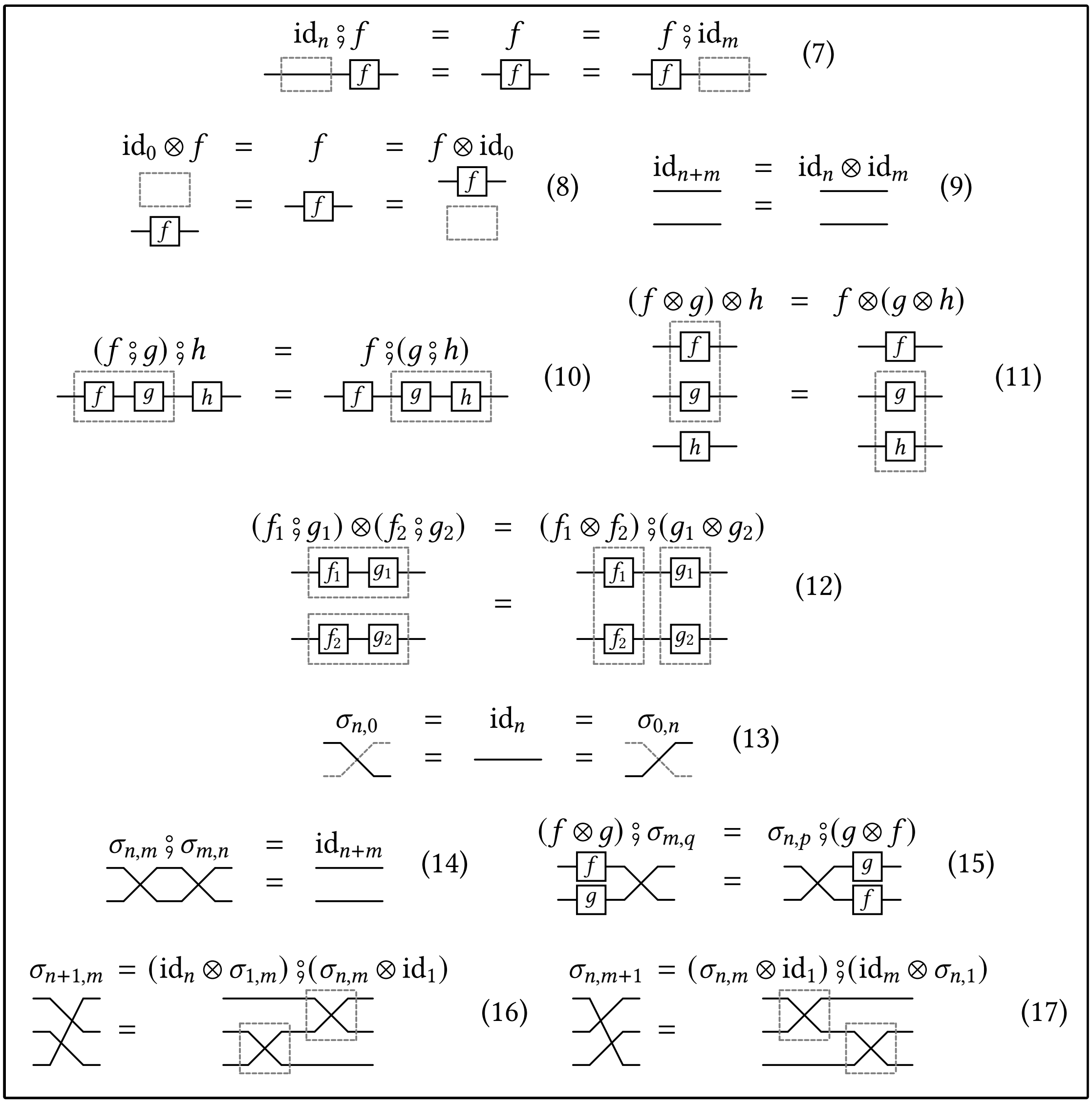

    \begin{figurebox}\begin{center}
        \vspace{-1.5em}
        \hspace{-1em}\begin{subfigure}{8.2cm}
            \begin{equation}\label{eq:seqid}
                \begin{array}{ccccc}
                    \id{n}\seqop f&=&f&=&f\seqop\id{m} \\
                    \tf{ca/seqid_left}&=&\tf{ca/seqid_mid}&=&\tf{ca/seqid_right}
                \end{array}
            \end{equation}
        \end{subfigure}

        \hspace{-1em}\begin{subfigure}{6.6cm}
            \begin{equation}\label{eq:parid}
                \begin{array}{ccccc}
                    \id{0}\parop f&=&f&=&f\parop\id{0} \\
                    \tf{ca/parid_left}&=&\tf{ca/parid_mid}&=&\tf{ca/parid_right}
                \end{array}
            \end{equation}
        \end{subfigure}\hspace{1em}
        \begin{subfigure}{4.8cm}
            \begin{equation}\label{eq:sum}
                \begin{array}{ccc}
                    \id{n+m}&=&\id{n}\parop\id{m} \\
                    \tf{ca/sum_left}&=&\tf{ca/sum_right}
                \end{array}
            \end{equation}
        \end{subfigure}

        \hspace{-1em}\begin{subfigure}{7.7cm}
            \begin{equation}\label{eq:seqasso}
                \begin{array}{ccc}
                    (f\seqop g)\seqop h&=&f\seqop (g\seqop h) \\
                    \tf{ca/seqasso_left}&=&\tf{ca/seqasso_right}
                \end{array}
            \end{equation}
        \end{subfigure}\hspace{0em}
        \begin{subfigure}{6.0cm}
            \begin{equation}\label{eq:parasso}
                \begin{array}{ccc}
                    (f\parop g)\parop h&=&f\parop (g\parop h) \\
                    \tf{ca/parasso_left}&=&\tf{ca/parasso_right}
                \end{array}
            \end{equation}
        \end{subfigure}

        \hspace{-1em}\begin{subfigure}{8.4cm}
            \begin{equation}\label{eq:inter}
                \begin{array}{ccc}
                    (f_1\seqop g_1)\parop(f_2\seqop g_2)&=&(f_1\parop f_2)\seqop(g_1\parop g_2) \\
                    \tf{ca/inter_left}&=&\tf{ca/inter_right}
                \end{array}
            \end{equation}
        \end{subfigure}

        \hspace{-1em}\begin{subfigure}{6.7cm}
            \begin{equation}\label{eq:symid}
                \begin{array}{ccccc}
                    \swap{n,0}&=&\id{n}&=&\swap{0,n} \\
                    \tf{ca/symid_left}&=&\tf{ca/symid_mid}&=&\tf{ca/symid_right}
                \end{array}
            \end{equation}
        \end{subfigure}

        \hspace{-1em}\begin{subfigure}{5.4cm}
            \begin{equation}\label{eq:inv}
                \begin{array}{ccc}
                    \swap{n,m}\seqop\swap{m,n}&=&\id{n+m} \\
                    \tf{ca/inv_left}&=&\tf{ca/inv_right}
                \end{array}
            \end{equation}
        \end{subfigure}\hspace{1em}
        \begin{subfigure}{6.6cm}
            \begin{equation}\label{eq:nat}
                \begin{array}{ccc}
                    (f\parop g)\seqop\swap{m,q}&=&\swap{n,p}\seqop(g\parop f) \\
                    \tf{ca/nat_left}&=&\tf{ca/nat_right}
                \end{array}
            \end{equation}
        \end{subfigure}

        \hspace{-2em}\begin{subfigure}{7.2cm}
            \begin{equation}\label{eq:symtop}
                \begin{array}{ccc}
                    \swap{n+1,m}&\!\!\!=\!\!\!&(\id{n}\parop\swap{1,m})\seqop(\swap{n,m}\parop\id{1}) \\
                    \tf{ca/symtop_left}&\!\!\!=\!\!\!&\tf{ca/symtop_right}
                \end{array}
            \end{equation}
        \end{subfigure}\hspace{0em}
        \begin{subfigure}{7.2cm}
            \begin{equation}\label{eq:symbot}
                \begin{array}{ccc}
                    \swap{n,m+1}&\!\!\!=\!\!\!&(\swap{n,m}\parop\id{1})\seqop(\id{m}\parop\swap{n,1}) \\
                    \tf{ca/symbot_left}&\!\!\!=\!\!\!&\tf{ca/symbot_right}
                \end{array}
            \end{equation}
        \end{subfigure}\hspace{-1em}
        
    \end{center}\end{figurebox}
    \caption{\label{fig:coherencelawsprop}Coherence laws of PROPs.}
\end{figure}

When the terms freely generated by a PROP-signature are quotiented by the coherence laws (see \cref{fig:coherencelawsprop}), the resulting structure is a PROP. Then, the morphisms are equivalence classes of terms and each string diagram represents a unique equivalence class. Formally, this yields the notion of \emph{freely generated PROP}, where the notation $\{\text{\labelcref{eq:seqid,eq:parid,eq:sum,eq:seqasso,eq:parasso,eq:inter,eq:symid,eq:inv,eq:nat,eq:symtop,eq:symbot}}\}$ includes all well-typed instances of \labelcref{eq:seqid,eq:parid,eq:sum,eq:seqasso,eq:parasso,eq:inter,eq:symid,eq:inv,eq:nat,eq:symtop,eq:symbot} defined in \cref{fig:coherencelawsprop}.

\begin{definition}[freely generated PROP]\label{def:freeprop}
    \index{freely generated PROP}
    \nomenclature{$\cat{PROP}_\sig/\ax$}{freely generated PROP}
    Given a PROP-signature $\sig$ and an axiomatization $\ax$ for $\terms{\sig}$, let $\cat{P}\defeq\cat{PROP}_\sig/\ax$ be the \emph{freely generated PROP} defined as the PROP whose collection of morphisms $\cat{P}(n,m)$ is the set of terms $\terms{\sig}(n,m)$ quotiented by the coherence laws \labelcref{eq:seqid,eq:parid,eq:sum,eq:seqasso,eq:parasso,eq:inter,eq:symid,eq:inv,eq:nat,eq:symtop,eq:symbot} together with the axioms of $\ax$. That is, the relation $\cat{P}\vdash \cdot=\cdot$ is the smallest congruence relation on $\terms{\sig}$ containing the equations $\ax\cup\{\text{\labelcref{eq:seqid,eq:parid,eq:sum,eq:seqasso,eq:parasso,eq:inter,eq:symid,eq:inv,eq:nat,eq:symtop,eq:symbot}}\}$, meaning
    \begin{gather*}
        \infer{\cat{P}\vdash t=t}{t\in\terms{\sig}}\;\raisebox{10pt}{,} \hspace{2em}
        \infer{\cat{P}\vdash t_2=t_1}{\cat{P}\vdash t_1=t_2}\;\raisebox{10pt}{,} \hspace{2em}
        \infer{\cat{P}\vdash t_1=t_3}{\cat{P}\vdash t_1=t_2 & \cat{P}\vdash t_2=t_3}\;\raisebox{10pt}{,} \\[0.5em]
        \infer{\cat{P}\vdash L=R}{(L=R)\in\ax\cup\{\text{\labelcref{eq:seqid,eq:parid,eq:sum,eq:seqasso,eq:parasso,eq:inter,eq:symid,eq:inv,eq:nat,eq:symtop,eq:symbot}}\}}\;\raisebox{10pt}{,} \hspace{2em}
        \infer{\cat{P}\vdash K[t_1]=K[t_2]}{\cat{P}\vdash t_1=t_2 & K[\cdot]\in\contexts{\terms{\sig}}{\dom(t_i),\cod(t_i)}}\;\raisebox{10pt}{.}
    \end{gather*}
\end{definition}

Since the relation $\cat{P}\vdash \cdot=\cdot$ is a congruence, the compositions $\seqop$ and $\parop$ are well-defined on equivalence classes: the classes corresponding to $\id{n}$ and $\swap{n,m}$ are the identity and swap morphisms; and the coherence laws \labelcref{eq:seqid,eq:parid,eq:sum,eq:seqasso,eq:parasso,eq:inter,eq:symid,eq:inv,eq:nat,eq:symtop,eq:symbot} hold in the quotient since they belong to the relation. This ensures that $\cat{P}$ is a PROP.

\begin{remark}
    Alternatively, PROP-signatures could also be defined as signatures containing the three generators $\id{0}$, $\id{1}$, and $\swap{1,1}$ (instead of all the $\id{n}$ and $\swap{n,m}$ for any $n,m\in\N$). This would yield a slightly different, yet equivalent, definition of freely generated PROP where $\id{n}$ and $\swap{n,m}$ would be shorthand notations and where the coherence laws \labelcref{eq:sum,eq:symid,eq:symtop,eq:symbot} would be definitions.
\end{remark}

When there are no axioms in the axiomatization, meaning $\ax=\varnothing$, we may write $\cat{PROP}_\sig$ instead of $\cat{PROP}_\sig/\ax$.

It turns out that any PROP can be characterized by generators and axioms. This is a well-established result in category theory, and this motivates the use of PROPs as the natural mathematical framework for graphical languages.

\begin{lemma}[\cite{fongspivak}]
    Any PROP $\cat{P}$ is isomorphic to a freely generated PROP $\cat{PROP}_\sig/\ax$ for some PROP-signature $\sig$ and some axiomatization $\ax$ for $\terms{\sig}$.
\end{lemma}

In particular, given a PROP $\cat{S}$, we can try to find a signature $\sig$ and an axiomatization $\ax$ to capture its structure as the freely generated PROP $\cat{PROP}_\sig/\ax$. To reveal the structural similarities between $\cat{PROP}_\sig/\ax$ and $\cat{S}$, we additionally need a functor $\interp{\cdot}:\cat{PROP}_\sig\to\cat{S}$ allowing to interpret the elements of $\cat{PROP}_\sig$ as elements of $\cat{S}$. This yields a precise definition for \emph{graphical languages}.

\begin{definition}[graphical language]\label{def:graphicallanguage}
    \index{graphical language}
    \index{semantic domain}
    \index{standard interpretation}
    \nomenclature{$\cat{P}/\ax$}{graphical language}
    \nomenclature{$\interp{\cdot}$}{standard interpretation}
    \nomenclature{$\cat{P}/\ax\vdash \cdot=\cdot$}{equivalence relation of $\cat{P}/\ax$}
    A \emph{graphical language} is a triplet 
    \begin{gather*}
        \left(\sig\;,\;\ax\;,\;\interp{\vphantom{\llbracket}\cdot}:\cat{PROP}_\sig\to\cat{S}\right),
    \end{gather*}
    where $\sig$ is a PROP-signature; $\ax$ is an axiomatization for $\terms{\sig}$; $\cat{S}$ is a PROP called \emph{semantic domain}; and $\interp{\cdot}:\cat{PROP}_\sig\to\cat{S}$ is an identity-on-objects PROP functor called \emph{standard interpretation} from the freely generated PROP $\cat{PROP}_\sig$ to $\cat{S}$.
\end{definition}

In this thesis, we often consider multiple axiomatizations for the same signature. This yields, in principle, multiple graphical languages with the same standard interpretation. Thus, given a PROP-signature $\sig$, we may fix $\cat{P}\defeq\cat{PROP}_\sig$ and write $\cat{P}/\ax_1$ and  $\cat{P}/\ax_2$ to respectively denote the graphical languages
\begin{gather*}
    \left(\sig\;,\;\ax_1\;,\;\interp{\vphantom{\llbracket}\cdot}:\cat{P}\to\cat{S}\right)
    \hspace{2em}\text{and}\hspace{2em}
    \left(\sig\;,\;\ax_2\;,\;\interp{\vphantom{\llbracket}\cdot}:\cat{P}\to\cat{S}\right).
\end{gather*}

Moreover, to present axiomatizations, we do not have to explicitly give equations between syntactic terms with compositions and parentheses. Instead, we can simply present the equations with their corresponding diagrams. This is without ambiguity because terms are quotiented by the coherence laws anyway.

Thanks to \cref{lem:maclane}, studying the standard interpretation gives insights about the similarities between a graphical language and its semantic domain. In particular, an important property is that all elements of the semantic domain can be implemented by some diagrams in the language. This property corresponds to the fullness (see \cref{def:fullness}) of the standard interpretation functor. Equivalently, it can be defined as a property of the graphical language itself as follows.

\begin{definition}[universality]
    \index{universality}
    Given a graphical language $\cat{P}/\ax$ whose standard interpretation is $\interp{\cdot}:\cat{P}\to\cat{S}$, and a subclass of morphisms $S_0\subseteq\cat{S}$, we say that $\cat{P}/\ax$ is \emph{universal for $S_0$} if for any $s\in S_0$ there exists $C\in\cat{P}$ such that $\interp{C}=s$. Moreover, we say that $\cat{P}/\ax$ is \emph{universal} when it is universal for $\cat{S}$.
\end{definition}

To ensure that the graphical language we design makes sense, it is important to verify that any provable equation $L=R$ in this language is \emph{sound}, meaning that $\interp{L}=\interp{R}$. Otherwise, this could lead to inconsistency issues. This property is generalized to the whole language as follows.

\begin{definition}[soundness]
    \index{soundness}
    Given a graphical language $\cat{P}/\ax$ whose standard interpretation is $\interp{\cdot}:\cat{P}\to\cat{S}$, we say that $\cat{P}/\ax$ is \emph{sound} if $\cat{P}/\ax\vdash C_1=C_2$ implies $\interp{C_1}=\interp{C_2}$ for any $C_1,C_2\in \cat{P}$.
\end{definition}

Soundness ensures that we can extend $\interp{\cdot}:\cat{P}\to\cat{S}$ to $\interp{\cdot}:\cat{P}/\ax\to\cat{S}$ without ambiguity. Moreover, notice that, as the standard interpretation is a functor, it is enough to check that $\interp{L}=\interp{R}$ for any axiom $(L=R)\in\ax$ to prove the soundness of $\cat{P}/\ax$. Hence, it is generally easy to construct a sound graphical language. On the contrary, the converse of soundness, which we call \emph{completeness}, is much harder to prove. That is why we very often consider partial completeness results as an intermediate step. Completeness corresponds to the faithfulness (see \cref{def:faithfulness}) of the functor $\interp{\cdot}:\cat{P}/\ax\to\cat{S}$, and can equivalently be defined as follows.

\begin{definition}[completeness]
    \index{completeness}
    Given a graphical language $\cat{P}/\ax$ whose standard interpretation is $\interp{\cdot}:\cat{P}\to\cat{S}$, and a subclass of morphisms $P_0\subseteq\cat{P}$, we say that $\cat{P}/\ax$ is \emph{complete for $P_0$} if $\interp{C_1}=\interp{C_2}$ implies $\cat{P}/\ax\vdash C_1=C_2$ for any $C_1,C_2\in P_0$. Moreover, we say that $\cat{P}/\ax$ is \emph{complete} when it is complete for $\cat{P}$.
\end{definition}

By stretching the terms a bit, instead of saying that the graphical language $\cat{P}/\ax$ is complete, we may say that its axiomatization $\ax$ is complete. This is without ambiguity when the language is clear from the context, yet it is convenient when considering multiple axiomatizations for the same language.

As stated in the following lemma, which is a direct consequence of \cref{lem:maclane}, universality and completeness admit a nice functorial characterization.

\begin{lemma}
    Given a sound graphical language $\cat{P}/\ax$ whose standard interpretation is denoted $\interp{\cdot}$, if $\interp{\cdot}:\cat{P}/\ax\to\cat{S}$ is fully faithful, then $\cat{P}/\ax$ is universal and complete.
\end{lemma}

As an illustrative example, we discuss the case of a subclass of Boolean circuits.

\begin{example}\label{ex:booleancircuits}
    \nomenclature{$\cat{NOT}$}{PROP of NOT and CNOT gates}
    \nomenclature{$\axnot$}{axiomatization of NOT and CNOT gates}
    Let $\cat{NOT}$ be the freely generated PROP whose signature contains the generators $\tf{qm/not}:1\to1$ and $\tf{qc/smallCNOT}:2\to2$. Let $\axnot$ be the axiomatization made of the five axioms
    \begin{gather*}
        \tf{ca/NOTNOT_left}=\tf{ca/NOTNOT_right}\;(c_1), \hspace{2em}
        \tf{ca/CNOTCNOT_left}=\tf{ca/CNOTCNOT_right}\;(c_2), \hspace{2em}
        \tf{ca/wCNOT_left}=\tf{ca/wCNOT_right}\;(c_3), \\[0.5em]
        \tf{ca/CNOTSWAP_left}=\tf{ca/CNOTSWAP_right}\;(c_4), \hspace{2em}
        \tf{ca/CNOT_left}=\tf{ca/CNOT_right}\;(c_5).
    \end{gather*}
    The standard interpretation $\intnot{\cdot}:\cat{NOT}\to\cat{Bool}$ maps each diagram of $\cat{NOT}$ to a Boolean function (see \cref{ex:booleanfunctions}) and is inductively defined as
    \begin{gather*}
        \intnot{C_1\seqop C_2}\defeq\intnot{C_1}\seqop\intnot{C_2}, \hspace{2em}
        \intnot{C_1\parop C_2}\defeq\intnot{C_1}\parop\intnot{C_2}, \\[0.5em]
        \intnot{\id{n}}\defeq x\mapsto x, \hspace{2em}
        \textstyle\intnot{\swap{n,m}}\defeq (x,y)\mapsto(y,x), \\[0.5em]
        \intnot{\tf{qm/not}}=x\mapsto 1\dirop x, \hspace{2em}
        \intnot{\tf{qc/CNOT}}=(x,y)\mapsto (x,x\dirop y),
    \end{gather*}
    where $\dirop$ denotes the XOR operation. As all axioms are sound, the whole graphical language $\cat{NOT}/\axnot$ is sound. However, it is not universal because there are Boolean functions that cannot be implemented by a diagram of $\cat{NOT}$. Still, we can perform diagrammatic rewriting in $\cat{NOT}/\axnot$. Here is an example.
    \begin{gather*}
        \cat{NOT}/\axnot\vdash\tf{ca/CNOT_example_01}
        \overset{(c_3)}{=}\tf{ca/CNOT_example_02}
        \overset{(c_1)}{=}\tf{ca/CNOT_example_03} \\[0.5em]
        \eqeqref{eq:inv}\tf{ca/CNOT_example_04}
        \overset{(c_2)}{=}\tf{ca/CNOT_example_05}
        \overset{(c_4)}{=}\tf{ca/CNOT_example_06}
    \end{gather*}
    Notice that, as the diagrams involved act on two wires, and as no rewrite step can change the number of wires, the axiom $(c_5)$ can never be applied.
\end{example}

\subsection{Freely generated PROs}

Everything we discussed in the previous sections can straightforwardly be extended to PROs. The only difference is that the swap generators $\swap{n,m}$ are not required and that the coherence laws \labelcref{eq:symid,eq:inv,eq:nat,eq:symtop,eq:symbot} are not considered.

\begin{definition}[PRO-signature]
    \index{PRO-signature}
    A \emph{PRO-signature} is a signature $\sig$ containing all the identities as generators, meaning $\sigid\subseteq\sig$.
\end{definition}

\begin{definition}[freely generated PRO]\label{def:freepro}
    \index{freely generated PRO}
    \nomenclature{$\cat{PRO}_\sig/\ax$}{freely generated PRO}
    Given a PRO-signature $\sig$ and an axiomatization $\ax$ for $\terms{\sig}$, let $\cat{P}\defeq\cat{PRO}_\sig/\ax$ be the \emph{freely generated PRO} defined as the PRO whose collection of morphisms $\cat{P}(n,m)$ is the set of terms $\terms{\sig}(n,m)$ quotiented by the coherence laws \labelcref{eq:seqid,eq:parid,eq:sum,eq:seqasso,eq:parasso,eq:inter} together with the axioms of $\ax$. That is, $\cat{P}\vdash \cdot=\cdot$ is the smallest congruence relation on $\terms{\sig}$ containing the equations $\ax\cup\{\text{\labelcref{eq:seqid,eq:parid,eq:sum,eq:seqasso,eq:parasso,eq:inter}}\}$, meaning
    \begin{gather*}
        \infer{\cat{P}\vdash t=t}{t\in\terms{\sig}}\;\raisebox{10pt}{,} \hspace{2em}
        \infer{\cat{P}\vdash t_2=t_1}{\cat{P}\vdash t_1=t_2}\;\raisebox{10pt}{,} \hspace{2em}
        \infer{\cat{P}\vdash t_1=t_3}{\cat{P}\vdash t_1=t_2 & \cat{P}\vdash t_2=t_3}\;\raisebox{10pt}{,} \\[0.5em]
        \infer{\cat{P}\vdash L=R}{(L=R)\in\ax\cup\{\text{\labelcref{eq:seqid,eq:parid,eq:sum,eq:seqasso,eq:parasso,eq:inter}}\}}\;\raisebox{10pt}{,} \hspace{2em}
        \infer{\cat{P}\vdash K[t_1]=K[t_2]}{\cat{P}\vdash t_1=t_2 & K[\cdot]\in\contexts{\terms{\sig}}{\dom(t_i),\cod(t_i)}}\;\raisebox{10pt}{.}
    \end{gather*}
\end{definition}

As stated in the following lemma, a freely generated PROP can be seen as a freely generated PRO whose axiomatization is augmented by the coherence laws \labelcref{eq:symid,eq:inv,eq:nat,eq:symtop,eq:symbot}.

\begin{lemma}\label{lem:propsarepros}
    Any freely generated PROP $\cat{PROP}_{\sig}/\ax$ is isomorphic to the freely generated PRO $\cat{PRO}_{\sig}/\ax_+$ where $\ax_+\defeq\ax\cup\{\text{\labelcref{eq:symid,eq:inv,eq:nat,eq:symtop,eq:symbot}}\}$.
\end{lemma}

\part{Quantum circuits}

\chapter{Minimal axiomatization}\label{ch:qc}

\chaptertoc

\setboolean{english}{true}
\ifthenelse{\boolean{english}}{
    In this chapter, we focus on the most elementary class of quantum circuits that we will study in this thesis: \emph{unitary quantum circuits}, whose graphical language is $\catuni$. This type of circuit can express all unitary operations exactly, thus defining a universal language. As mentioned previously, these circuits have already been studied and equipped with a complete axiomatization via an elaborate procedure involving an encoding/decoding scheme between quantum circuits and optical circuits \cite{completeness}. Consequently, the resulting axiomatization contains residues of the technicalities encountered in the proofs. More precisely, it contains $19$ axioms, several of which are complex and offer little insight into their interpretation. Notably, the most complex of them---which we informally call the \emph{monster axiom}---involves $13$ parameters and an unbounded number of qubits. In fact, this axiom represents an infinite family of equations containing one instance for each number of qubits $n\in\N$. It is represented graphically as follows.
    \begin{gather*}
        \scalebox{0.8}{{\fontsize{10pt}{12pt}\selectfont\input{qc/on_etc_left.tikz}}}=\scalebox{0.8}{{\fontsize{10pt}{12pt}\selectfont\input{qc/on_etc_right.tikz}}}
    \end{gather*}
    
    We substantially improve upon the original completeness result by providing two new complete axiomatizations, each consisting of only $10$ simpler and more transparent axioms. In particular, the monster axiom is replaced by a new axiom, graphically represented as
    \begin{gather*}
        \scalebox{0.8}{{\fontsize{10pt}{12pt}\selectfont\input{qc/zn_etc_left.tikz}}}=\scalebox{0.8}{{\fontsize{10pt}{12pt}\selectfont\input{qc/zn_etc_right.tikz}}}
    \end{gather*}
    which also involves an unbounded number of qubits. However, its interpretation is trivial: Z rotations are $2\pi$-periodic, even when controlled by multiple qubits. To this end, we first establish intermediate completeness results for subclasses of unitary quantum circuits, before extending them to the whole language. In particular, we provide a normal form as well as a normalization procedure for one-qubit circuits, and extend this result to controlled gates. This not only helps clarify the structure of unitary quantum circuits, but also highlights the essential role played by each axiom.
    
    It is natural to ask whether our new axiomatizations can be further simplified. It turns out that both are minimal, meaning that no axiom can be removed without losing completeness, which implies that the axioms are independent of one another. Minimality is an essential property when designing a graphical language, as it helps identify the essential properties of the underlying structure (in our case, unitary quantum operations). It should be noted, however, that minimality does not imply optimality of the number of axioms. Indeed, it might be possible to merge two axioms into a single stronger one, possibly at the expense of intuition. In reality, the goal is to find a minimal axiomatization composed of axioms that admit simple and intuitive interpretations. Our new axiomatizations satisfy this criterion. It is nonetheless interesting to note that the presence of an axiom representing an infinite family of equations involving an arbitrary number of qubits is not desirable in itself. Yet we show that each instance of these equations is necessary to guarantee completeness, regardless of which other axioms are allowed. This result is surprising and can be generalized into an impossibility result: for any graphical language representing exactly the unitary operations, there is no complete axiomatization whose axioms involve a bounded number of qubits. This fundamental limitation is particularly troubling, since the purpose of such an axiomatization is to allow axioms to be applied locally, whereas in practice, the equivalence of two quantum circuits involving $n$ qubits sometimes requires the use of an axiom that itself involves $n$ qubits. This provides a natural motivation for the remainder of the thesis: defining graphical languages of quantum circuits that escape the conditions of this impossibility result.

    This is the first minimality result for a universal quantum graphical language. Indeed, while the first universal completeness results were obtained for the ZX-calculus \cite{zx,zxwang,zxjournal}, and despite considerable effort and significant progress in recent years, only near-minimal axiomatizations (that is, ones for which the necessity of most, but not all, of the axioms has been proved) have been introduced for the ZX-calculus \cite{eulernecessity,simplifiedzxstablizer,zxstablizer,simplifiedzxcliffordt,nearminimalzx} and its variants such as the ZH-calculus \cite{phasefreezh,nearminimalzh}. Only the PBS-calculus has been equipped with complete and minimal axiomatizations \cite{pbs,minimalpbs}. Note, however, that the PBS-calculus focuses on coherent control and can only represent certain specific evolutions based on oracles. Since the publication of our results, further minimality results have been established for certain non-universal fragments of quantum circuits and for certain ZX-type graphical languages \cite{blakesimplifications,minimalzw,minimalzxstablizer}, some of which build on our work. Together, completeness and minimality provide a more concise, more accessible, and more robust foundation for wielding unitary quantum circuits.
}{
    Dans ce chapitre, nous nous intéressons à la classe de circuits quantiques la plus élémentaire que nous étudierons dans cette thèse : les \emph{circuits quantiques unitaires}, dont le langage graphique est $\catuni$. Ce type de circuits permet d'exprimer toutes les opérations unitaires de manière exacte, définissant ainsi un langage universel. Comme indiqué précédemment, ces circuits ont déjà été étudiés et munis d'une axiomatisation complète via une procédure élaborée impliquant un schéma d'encodage/décodage entre circuits quantiques et circuits optiques \cite{completeness}. En conséquence, l'axiomatisation résultante contient des résidus des technicalités rencontrées dans les preuves. Plus précisément, elle contient $19$ axiomes, dont plusieurs sont complexes et ne permettent guère de comprendre leur interprétation. Notamment, le plus complexe d'entre eux---que nous nommons familièrement l'\emph{axiome monstre}---fait intervenir $13$ paramètres et un nombre non borné de qubits. En fait, cet axiome représente une famille infinie d'équations contenant une instance pour chaque nombre de qubits $n\in\N$. Il est représenté graphiquement comme suit.
    \begin{gather*}
        \scalebox{0.8}{{\fontsize{10pt}{12pt}\selectfont\input{qc/on_etc_left.tikz}}}=\scalebox{0.8}{{\fontsize{10pt}{12pt}\selectfont\input{qc/on_etc_right.tikz}}}
    \end{gather*}
    
    Nous améliorons considérablement le résultat de complétude original en fournissant deux nouvelles axiomatisations complètes ne comportant chacune que $10$ axiomes plus simples et plus transparents. En particulier, l'axiome monstre est remplacé par un nouvel axiome, représenté graphiquement par
    \begin{gather*}
        \scalebox{0.8}{{\fontsize{10pt}{12pt}\selectfont\input{qc/zn_etc_left.tikz}}}=\scalebox{0.8}{{\fontsize{10pt}{12pt}\selectfont\input{qc/zn_etc_right.tikz}}}
    \end{gather*}
    et faisant aussi intervenir un nombre non borné de qubits. Toutefois, son interprétation est triviale : les rotations Z sont $2\pi$-périodiques, et ce, même si elles sont contrôlées par de multiples qubits. À cette fin, nous établissons premièrement des résultats intermédiaires de complétude pour des sous-classes de circuits quantiques unitaires, avant de les étendre à l'ensemble du langage. Nous fournissons notamment une forme normale ainsi qu'une procédure de normalisation pour les circuits ne comportant qu'un seul qubit, et étendons ce résultat aux portes contrôlées. Cela permet non seulement de clarifier la structure des circuits quantiques unitaires, mais aussi de mettre en évidence le rôle essentiel de chaque axiome.
    
    Il est naturel de se demander si nos nouvelles axiomatisations peuvent être davantage simplifiées. Il se trouve qu'elles sont toutes deux minimales, c'est-à-dire qu'aucun axiome ne peut être supprimé sans perdre la complétude, impliquant que les axiomes sont indépendants les uns des autres. La minimalité est une propriété essentielle lors de la conception d'un langage graphique, car elle aide à identifier les propriétés essentielles de la structure sous-jacente (dans notre cas, les opérations quantiques unitaires). Il convient toutefois de noter que la minimalité n'implique pas l'optimalité du nombre d'axiomes. En effet, il se pourrait que nous puissions fusionner deux axiomes en un seul plus fort, et possiblement au détriment de l'intuition. En réalité, l'objectif est de trouver une axiomatisation minimale composée d'axiomes admettant de simples interprétations intuitives. Nos nouvelles axiomatisations satisfont ce critère. Il est néanmoins intéressant de noter que la présence d'un axiome représentant une famille infinie d'équations faisant intervenir un nombre arbitraire de qubits n'est pas désirable en soi. Pourtant, nous montrons que chaque instance de ces équations est nécessaire pour garantir la complétude, et ce quels que soient les autres axiomes que l'on s'autorise. Ce résultat est surprenant et peut être généralisé comme un résultat d'impossibilité\nobreakspace:\nobreakspace pour tout langage graphique représentant exactement les opérations unitaires, il n'existe pas d'axiomatisation complète dont les axiomes font intervenir un nombre borné de qubits. Cette limitation fondamentale est particulièrement dérangeante puisque l'objectif d'une telle axiomatisation est de permettre l'application locale des axiomes, alors qu'en pratique, l'équivalence de deux circuits quantiques impliquant $n$ qubits nécessite parfois l'utilisation d'un axiome impliquant lui aussi $n$ qubits. Cela fournit une motivation naturelle pour la suite de la thèse\nobreakspace:\nobreakspace définir des langages graphiques de circuits quantiques qui échappent aux conditions de ce résultat d'impossibilité.

    Il s'agit là du premier résultat de minimalité pour un langage graphique quantique universel. En effet, alors que les premiers résultats de complétude universelle ont été obtenus pour le ZX-calcul \cite{zx,zxwang,zxjournal}, et malgré des efforts considérables et des progrès significatifs ces dernières années, seules des axiomatisations quasi minimales (c'est-à-dire pour lesquelles la nécessité d'une majorité des axiomes, mais pas de tous, a été prouvée) ont été introduites pour le ZX-calcul \cite{eulernecessity,simplifiedzxstablizer,zxstablizer,simplifiedzxcliffordt,nearminimalzx} et ses variantes telles que le ZH-calcul \cite{phasefreezh,nearminimalzh}. Seul le PBS-calcul a été doté d'axiomatisations complètes et minimales \cite{pbs,minimalpbs}. Notons toutefois que le PBS-calcul se concentre sur le contrôle cohérent et ne peut représenter que certaines évolutions spécifiques basées sur des oracles. Depuis la publication de nos résultats, d'autres résultats de minimalité ont été établis pour certains fragments non universels de circuits quantiques et pour certains langages graphiques de type ZX \cite{blakesimplifications,minimalzw,minimalzxstablizer}, dont certains s'appuient sur nos travaux. Ensemble, la complétude et la minimalité constituent une base plus concise, plus accessible et plus solide pour manier les circuits quantiques unitaires.
}

\section{Unitary quantum circuits}\label{sec:qc:defitions}

\subsection{The PROP $\catuni$}

Readers are advised to consult \cref{sec:ca:gl} to review the notations and the precise definitions of the concepts used in this chapter, such as \emph{freely generated PROP}, \emph{graphical languages}, \emph{completeness}, \emph{universality}, etc. That being said, we define the graphical language of \emph{unitary quantum circuits} as the freely generated PROP (see \cref{def:freeprop}) whose PROP-signature $\siguni$ contains the four kinds of generators
\begin{gather*}
    \tf{qc/palpha}:0\to 0, \hspace{2em}
    \tf{qc/Zalpha}:1\to 1, \hspace{2em}
    \tf{qc/H}:1\to 1, \hspace{2em}
    \tf{qc/CNOT}:2\to 2,
\end{gather*}
where the first two are parametrized by $\alpha\in\R$. All generators correspond to usual quantum gates, namely global phases, Z-rotations, Hadamard, and CNOT (see \cref{sec:qm:gatebased}). Also, we may write \tf{qc/Zdot} and \tf{qc/pdot} when we do not want to specify the parameters and when it is clear from the context.

\begin{definition}[unitary quantum circuits]\label{def:qc}
    \index{unitary quantum circuits}
    \nomenclature{$\catuni$}{PROP of unitary quantum circuits}
    \nomenclature{$\siguni$}{signature of unitary quantum circuits}
    $\catuni\defeq\cat{PROP}_{\siguni}$.
\end{definition}

Unitary quantum circuits are interpreted as unitary maps (see \cref{def:unitaries,ex:proplinisouni}) with their standard interpretation $\intuni{\cdot}:\catuni\to\catunimap{2}$. 

\begin{definition}[standard interpretation]\label{def:qcinterpretation}
    \nomenclature{$\intuni{\cdot}$}{standard interpretation of unitary quantum circuits}
    Let $\intuni{\cdot}:\catuni\to\catunimap{2}$ be the \emph{standard interpretation} of unitary quantum circuits, inductively defined as
    \begin{gather*}
        \intuni{C_1\seqop C_2}\defeq\intuni{C_1}\seqop\intuni{C_2}, \hspace{2em}
        \intuni{C_1\parop C_2}\defeq\intuni{C_1}\parop\intuni{C_2}, \\[0.5em]
        \intuni{\id{n}}\defeq\idmat{2^n}, \hspace{2em}
        \textstyle\intuni{\swap{n,m}}\defeq\sum_{x\in\{0,1\}^n,y\in\{0,1\}^m}\ketbra{yx}{xy}, \hspace{2em}
        \intuni{\tf{qc/palpha}}=e^{\ii\alpha}, \\[0.5em]
        \intuni{\tf{qc/Zalpha}}=\ketbra{0}{0}+e^{\ii\alpha}\ketbra{1}{1}, \hspace{2em}
        \intuni{\tf{qc/H}}=\ketbra{+}{0}+\ketbra{-}{1}, \\[0.5em]
        \textstyle\intuni{\tf{qc/CNOT}}=\ketbra{00}{00}+\ketbra{01}{01}+\ketbra{10}{11}+\ketbra{11}{10}.
    \end{gather*}
\end{definition}

Notice that $\siguni$ contains infinitely many generators. This is required to ensure that any unitary $U\in\catunimap{2}$ can be implemented with a circuit $C\in\catuni$, meaning $\intuni{C}=U$.

\begin{proposition}\label{prop:qcuniversality}
    $\catuni$ is universal for $\catunimap{2}$.
\end{proposition}
\begin{proof}
    It is widely known that any entangling two-qubit gate, such as the CNOT gate, together with arbitrary one-qubit unitaries is universal for unitaries on $n$ qubits \cite{universality,nielsenchuang}. Moreover, universality for one-qubit unitaries is a direct consequence of \cref{def:qcinterpretation,lem:eulerdecomposition} together with the fact that $X(\alpha)=HZ(\alpha)H$.
\end{proof}

Unitary quantum circuits are generated by only four kinds of generators. However, it is often useful to use other gates, such as X-rotations or Pauli gates. Universality ensures that we can express all gates as compositions of the generators. Thus, we introduce shorthand notations. To do so properly, for any composite gate $g$ that we want to use (not necessarily a generator), we define the unitary quantum circuit $\short(g)\in\catuni$. Then, we may use $g$ instead of $\short(g)$ in the graphical representation of circuits without ambiguity. The shorthand notations that will be used throughout this thesis are defined as follows, where $\short(g)\defeq g$ is fixed for any generator $g\in\siguni$.

\begin{definition}[shorthand notations]\label{def:shorthand}
    \nomenclature{$\short$}{shorthand notation map}
    For any $\alpha\in\R$, we define
    \begin{gather*}
        \short(\tf{qc/idpalpha})\defeq\tf{qc/palphaid}, \\[0.5em]
        \short(\tf{qc/Xalpha})\defeq\tf{qc/Xalphadef}, \hspace{2em}
        \short(\tf{qc/RXalpha})\defeq\tf{qc/RXalphadef}, \\[0.5em]
        \short(\tf{qc/X})\defeq\tf{qc/Xpi}, \hspace{2em}
        \short(\tf{qc/Z})\defeq\tf{qc/Zpi}, \\[0.5em]
        \short(\tf{qc/S})\defeq\tf{qc/Sdef}, \hspace{2em}
        \short(\tf{qc/T})\defeq\tf{qc/Tdef}.
    \end{gather*}
\end{definition}

\begin{remark}
    While global phases \tf{qc/palpha} have no inputs and no outputs (i.e. they are morphisms of type $0\to0$), it is convenient to consider \tf{qc/idpalpha} as shorthand notation  (see \cref{def:shorthand}). The main technical reason for this is that we will extensively use controlled gates (see \cref{sec:qc:ctrl}) and that, while the equation $\tf{qc/shortalphaC}=\tf{qc/shortCalpha}$ trivially holds in the PROP formalism, controlling these two circuits yields different implementations. To avoid ambiguity, it is then clearer to write $\tf{qc/palphaC}$ and $\tf{qc/Calpha}$ when dealing with control.
\end{remark}

Moreover, although the CNOT gate acts on two consecutive qubits, the coherence laws of PROPs (see \cref{fig:coherencelawsprop}) allow stretching the line or even reversing the entire gate as desired without ambiguity. That is,
\begin{gather*}
    \short\left(\tf{qc/splittedCNOT}\right)\defeq\tf{qc/splittedCNOTdef}, \hspace{2em}
    \short\left(\tf{qc/reversedsplittedCNOT}\right)\defeq\tf{qc/reversedsplittedCNOTdef}.
\end{gather*}

\begin{figure}[t!]
    \begin{figurebox}\begin{center}
        \vspace{-1.5em}
        \hspace{-1em}\begin{subfigure}{2.9cm}
            \begin{equation}\label{eq:p}\tag{$\textup{p}$}
                \tf{qc/p_left}=\tf{qc/p_right}
            \end{equation}
        \end{subfigure}\hspace{2em}
        \begin{subfigure}{4.3cm}
            \begin{equation}\label{eq:pplus}\tag{$\textup{p}+$}
                \tf{qc/pplus_left}=\tf{qc/pplus_right}
            \end{equation}
        \end{subfigure}\hspace{2em}
        \begin{subfigure}{4.2cm}
            \begin{equation}\label{eq:z}\tag{$\textup{z}$}
                \tf{ex/z_left}=\tf{ex/z_right}
            \end{equation}
        \end{subfigure}

        \hspace{-1em}\begin{subfigure}{4.6cm}
            \begin{equation}\label{eq:hh}\tag{$\textup{hh}$}
                \tf{qc/hh_left}=\tf{qc/hh_right}
            \end{equation}
        \end{subfigure}\hspace{2em}
        \begin{subfigure}{7.5cm}
            \begin{equation}\label{eq:h}\tag{$\textup{h}$}
                \tf{qc/h_left}=\tf{qc/h_right}
            \end{equation}
        \end{subfigure}

        \hspace{-1em}\begin{subfigure}{9.5cm}
            \begin{equation}\label{eq:e}\tag{$\textup{e}$}
                \tf{qc/e_left}=\tf{qc/e_right}
            \end{equation}
        \end{subfigure}

        \hspace{-1em}\begin{subfigure}{4.6cm}
            \begin{equation}\label{eq:bg}\tag{$\textup{bg}$}
                \tf{qc/bg_left}=\tf{qc/bg_right}
            \end{equation}
        \end{subfigure}\hspace{2em}
        \begin{subfigure}{5.2cm}
            \begin{equation}\label{eq:cx}\tag{$\textup{cx}$}
                \tf{qc/cx_left}=\tf{qc/cx_right}
            \end{equation}
        \end{subfigure}

        \hspace{-1em}\begin{subfigure}{7.6cm}
            \begin{equation}\label{eq:cz}\tag{$\textup{cz}$}
                \tf{qc/cz_left}=\tf{qc/cz_right}
            \end{equation}
        \end{subfigure}\hspace{2em}
        \begin{subfigure}{5.1cm}
            \begin{equation}\label{eq:zn}\tag{$\textup{z}_n$}
                \tf{qc/zn_left}=\tf{qc/zn_right}
            \end{equation}
        \end{subfigure}
    \end{center}\end{figurebox}
\caption{Axiomatization $\axuni$ for $\catuni$. \label{fig:axuni}}
\end{figure}

\nomenclature{$\axuni$}{axiomatization of unitary quantum circuits}
The PROP $\catuni$ is equipped with the axiomatization $\axuni$ depicted in \cref{fig:axuni}, yielding the graphical language $\catuni/\axuni$. Each axiom is simple and admits a meaningful interpretation:
\labelcref{eq:p,,eq:pplus} show that global phase gates form a group and their parameters are $2\pi$-periodic; \labelcref{eq:z} shows that Z-rotation gates are $2\pi$-periodic; \labelcref{eq:hh} shows that the Hadamard gate is self-inverse; \labelcref{eq:h} shows the decomposition of the Hadamard gate into Z- and X-rotations; \labelcref{eq:e} relates two possible decompositions into Z- and X-rotations; \labelcref{eq:bg} shows that a swap can be implemented with three CNOTs; \labelcref{eq:cx} shows that the CNOT gate is self-inverse (when $\alpha=0$) and that Z-rotations commute on the control qubit of a CNOT; \labelcref{eq:cz} shows two different implementations of the controlled-$Z$ gate, using either one or two CNOTs; and finally \labelcref{eq:zn} is a generalization of \labelcref{eq:z} where the gate is controlled by $n$ qubits. So far, controlled gates have not been defined in $\catuni$; they will be introduced in \cref{sec:qc:ctrl} as shorthand notations. Notice that \labelcref{eq:zn} describes an infinite number of equations: there is an instance \labelcref{eq:zn} in $\axuni$ for any number of control qubits $n\in\N$ such that $n\ge2$.

Surely, the most powerful axiom of $\axuni$ is \labelcref{eq:e}. Roughly speaking, \labelcref{eq:e} follows from the well-known Euler decomposition (see \cref{lem:eulerdecomposition}) stating that any one-qubit unitary can be decomposed, up to a global phase, into X- and Z-rotations. It also represents an infinite family of equations where the parameters $\alpha_1,\alpha_2,\alpha_3$ are arbitrary in $\R$ and the parameters $\beta_0,\beta_1,\beta_2,\beta_3$ are restricted to $[0,2\pi)$ and computed with a map $\euler:\R^3\to[0,2\pi)^4$ such that $\euler(\alpha_1,\alpha_2,\alpha_3)=(\beta_0,\beta_1,\beta_2,\beta_3)$. This version of \labelcref{eq:e} was first introduced in the context of the ZX-calculus \cite{zx2qubitscliffordt,nearminimalzx}.

\begin{definition}[Euler decomposition map]\label{def:eulermap}
    \nomenclature{$\euler$}{Euler decomposition map}
    Let $\euler:\R^3\to[0,2\pi)^4$ be the \emph{Euler decomposition map} defined by
    \begin{gather*}
        \euler(\alpha_1,\alpha_2,\alpha_3)=(\beta_0,\beta_1,\beta_2,\beta_3)=(b_0\bmod2\pi,b_1\bmod2\pi,b_2\bmod2\pi,b_3\bmod2\pi)
    \end{gather*}
    where $b_0,b_1,b_2,b_3\in\R$ are computed as follows using the intermediate complex numbers $u,v\in\C$.
    \begin{gather*}
        u\defeq \cos\left(\frac{\alpha_2}{2}\right)\cos\left(\frac{\alpha_1+\alpha_3}{2}\right)+\ii\sin\left(\frac{\alpha_2}{2}\right)\cos\left(\frac{\alpha_1-\alpha_3}{2}\right) \\
        v\defeq \cos\left(\frac{\alpha_2}{2}\right)\sin\left(\frac{\alpha_1+\alpha_3}{2}\right)-\ii\sin\left(\frac{\alpha_2}{2}\right)\sin\left(\frac{\alpha_1-\alpha_3}{2}\right) \\[0.2em]
        b_0\defeq\frac{(\alpha_1+\alpha_2+\alpha_3-b_1-b_2-b_3)}{2}
    \end{gather*}
    \begin{center}
    \begin{tabular}{c|c|c|c}
        & $b_1$ & $b_2$ & $b_3$ \\
        \hline
        if $v=0$  & $2\arg(u)$ & $0$ & $0$\\
        \hline
        if $u=0$ & $2\arg(v)$ & $\pi$ & $0$\\
        \hline
        otherwise & $\arg(u)+\arg(v)$ & $2\arg(\ii+\left\lvert\nicefrac{u}{v}\right\rvert)$ & $\arg(u)-\arg(v)$
    \end{tabular}
    \end{center}
\end{definition}

\begin{figure}[t!]
    \newcommand{\z}{0}
    \newcommand{\hpi}{\nicefrac{\pi}{2}}
    \newcommand{\pii}{\pi}
    \newcommand{\tpi}{\nicefrac{3\pi}{2}}
    \newcommand{\qpi}{\nicefrac{\pi}{4}}
    \newcommand{\fqpi}{\nicefrac{3\pi}{4}}
    \newcommand{\fpi}{\nicefrac{5\pi}{4}}
    \newcommand{\spi}{\nicefrac{7\pi}{4}}

    \newcommand{\zeropiovertwo}{0}
    \newcommand{\onepiovertwo}{\nicefrac{\pi}{2}}
    \newcommand{\twopiovertwo}{\pi}
    \newcommand{\threepiovertwo}{\nicefrac{3\pi}{2}}
    \newcommand{\onepioverfour}{\nicefrac{\pi}{4}}
    \newcommand{\threepioverfour}{\nicefrac{3\pi}{4}}
    \newcommand{\fivepioverfour}{\nicefrac{5\pi}{4}}
    \newcommand{\sevenpioverfour}{\nicefrac{7\pi}{4}}
    \begin{figurebox}\begin{center}
        \small
        \hspace{-0.5em}\begin{subfigure}{0.48\textwidth}
            \begin{tabular}{ccccccc}
                $\alpha_1$ & $\alpha_2$ & $\alpha_3$ & $\beta_0$ & $\beta_1$ & $\beta_2$ & $\beta_3$ \\
                \midrule
                $\zeropiovertwo$ & $\zeropiovertwo$ & $\zeropiovertwo$ & $\zeropiovertwo$ & $\zeropiovertwo$ & $\zeropiovertwo$ & $\zeropiovertwo$ \\
                $\zeropiovertwo$ & $\zeropiovertwo$ & $\onepiovertwo$ & $\zeropiovertwo$ & $\zeropiovertwo$ & $\onepiovertwo$ & $\zeropiovertwo$ \\
                $\zeropiovertwo$ & $\zeropiovertwo$ & $\twopiovertwo$ & $\zeropiovertwo$ & $\zeropiovertwo$ & $\twopiovertwo$ & $\zeropiovertwo$ \\
                $\zeropiovertwo$ & $\zeropiovertwo$ & $\threepiovertwo$ & $\threepiovertwo$ & $\twopiovertwo$ & $\onepiovertwo$ & $\twopiovertwo$ \\
                $\zeropiovertwo$ & $\onepiovertwo$ & $\zeropiovertwo$ & $\zeropiovertwo$ & $\onepiovertwo$ & $\zeropiovertwo$ & $\zeropiovertwo$ \\
                $\zeropiovertwo$ & $\onepiovertwo$ & $\onepiovertwo$ & $\zeropiovertwo$ & $\onepiovertwo$ & $\onepiovertwo$ & $\zeropiovertwo$ \\
                $\zeropiovertwo$ & $\onepiovertwo$ & $\twopiovertwo$ & $\zeropiovertwo$ & $\onepiovertwo$ & $\twopiovertwo$ & $\zeropiovertwo$ \\
                $\zeropiovertwo$ & $\onepiovertwo$ & $\threepiovertwo$ & $\threepiovertwo$ & $\threepiovertwo$ & $\onepiovertwo$ & $\twopiovertwo$ \\
                $\zeropiovertwo$ & $\twopiovertwo$ & $\zeropiovertwo$ & $\zeropiovertwo$ & $\twopiovertwo$ & $\zeropiovertwo$ & $\zeropiovertwo$ \\
                $\zeropiovertwo$ & $\twopiovertwo$ & $\onepiovertwo$ & $\zeropiovertwo$ & $\twopiovertwo$ & $\onepiovertwo$ & $\zeropiovertwo$ \\
                $\zeropiovertwo$ & $\twopiovertwo$ & $\twopiovertwo$ & $\zeropiovertwo$ & $\twopiovertwo$ & $\twopiovertwo$ & $\zeropiovertwo$ \\
                $\zeropiovertwo$ & $\twopiovertwo$ & $\threepiovertwo$ & $\threepiovertwo$ & $\zeropiovertwo$ & $\onepiovertwo$ & $\twopiovertwo$ \\
                $\zeropiovertwo$ & $\threepiovertwo$ & $\zeropiovertwo$ & $\zeropiovertwo$ & $\threepiovertwo$ & $\zeropiovertwo$ & $\zeropiovertwo$ \\
                $\zeropiovertwo$ & $\threepiovertwo$ & $\onepiovertwo$ & $\zeropiovertwo$ & $\threepiovertwo$ & $\onepiovertwo$ & $\zeropiovertwo$ \\
                $\zeropiovertwo$ & $\threepiovertwo$ & $\twopiovertwo$ & $\zeropiovertwo$ & $\threepiovertwo$ & $\twopiovertwo$ & $\zeropiovertwo$ \\
                $\zeropiovertwo$ & $\threepiovertwo$ & $\threepiovertwo$ & $\threepiovertwo$ & $\onepiovertwo$ & $\onepiovertwo$ & $\twopiovertwo$ \\
                $\onepiovertwo$ & $\zeropiovertwo$ & $\zeropiovertwo$ & $\zeropiovertwo$ & $\zeropiovertwo$ & $\onepiovertwo$ & $\zeropiovertwo$ \\
                $\onepiovertwo$ & $\zeropiovertwo$ & $\onepiovertwo$ & $\zeropiovertwo$ & $\zeropiovertwo$ & $\twopiovertwo$ & $\zeropiovertwo$ \\
                $\onepiovertwo$ & $\zeropiovertwo$ & $\twopiovertwo$ & $\threepiovertwo$ & $\twopiovertwo$ & $\onepiovertwo$ & $\twopiovertwo$ \\
                $\onepiovertwo$ & $\zeropiovertwo$ & $\threepiovertwo$ & $\zeropiovertwo$ & $\zeropiovertwo$ & $\zeropiovertwo$ & $\zeropiovertwo$ \\
                $\onepiovertwo$ & $\onepiovertwo$ & $\zeropiovertwo$ & $\zeropiovertwo$ & $\zeropiovertwo$ & $\onepiovertwo$ & $\onepiovertwo$ \\
                $\onepiovertwo$ & $\onepiovertwo$ & $\onepiovertwo$ & $\zeropiovertwo$ & $\onepiovertwo$ & $\onepiovertwo$ & $\onepiovertwo$ \\
                $\onepiovertwo$ & $\onepiovertwo$ & $\twopiovertwo$ & $\zeropiovertwo$ & $\twopiovertwo$ & $\onepiovertwo$ & $\onepiovertwo$ \\
                $\onepiovertwo$ & $\onepiovertwo$ & $\threepiovertwo$ & $\zeropiovertwo$ & $\threepiovertwo$ & $\onepiovertwo$ & $\onepiovertwo$ \\
                $\onepiovertwo$ & $\twopiovertwo$ & $\zeropiovertwo$ & $\zeropiovertwo$ & $\zeropiovertwo$ & $\onepiovertwo$ & $\twopiovertwo$ \\
                $\onepiovertwo$ & $\twopiovertwo$ & $\onepiovertwo$ & $\onepiovertwo$ & $\twopiovertwo$ & $\zeropiovertwo$ & $\zeropiovertwo$ \\
                $\onepiovertwo$ & $\twopiovertwo$ & $\twopiovertwo$ & $\onepiovertwo$ & $\twopiovertwo$ & $\onepiovertwo$ & $\zeropiovertwo$ \\
                $\onepiovertwo$ & $\twopiovertwo$ & $\threepiovertwo$ & $\onepiovertwo$ & $\twopiovertwo$ & $\twopiovertwo$ & $\zeropiovertwo$ \\
                $\onepiovertwo$ & $\threepiovertwo$ & $\zeropiovertwo$ & $\zeropiovertwo$ & $\zeropiovertwo$ & $\onepiovertwo$ & $\threepiovertwo$ \\
                $\onepiovertwo$ & $\threepiovertwo$ & $\onepiovertwo$ & $\onepiovertwo$ & $\threepiovertwo$ & $\onepiovertwo$ & $\threepiovertwo$ \\
                $\onepiovertwo$ & $\threepiovertwo$ & $\twopiovertwo$ & $\twopiovertwo$ & $\twopiovertwo$ & $\onepiovertwo$ & $\threepiovertwo$ \\
                $\onepiovertwo$ & $\threepiovertwo$ & $\threepiovertwo$ & $\threepiovertwo$ & $\onepiovertwo$ & $\onepiovertwo$ & $\threepiovertwo$ \\
            \end{tabular}
        \end{subfigure}\hspace{1em}
        \begin{subfigure}{0.48\textwidth}
            \begin{tabular}{ccccccc}
                $\alpha_1$ & $\alpha_2$ & $\alpha_3$ & $\beta_0$ & $\beta_1$ & $\beta_2$ & $\beta_3$ \\
                \midrule
                $\twopiovertwo$ & $\zeropiovertwo$ & $\zeropiovertwo$ & $\zeropiovertwo$ & $\zeropiovertwo$ & $\twopiovertwo$ & $\zeropiovertwo$ \\
                $\twopiovertwo$ & $\zeropiovertwo$ & $\onepiovertwo$ & $\threepiovertwo$ & $\twopiovertwo$ & $\onepiovertwo$ & $\twopiovertwo$ \\
                $\twopiovertwo$ & $\zeropiovertwo$ & $\twopiovertwo$ & $\zeropiovertwo$ & $\zeropiovertwo$ & $\zeropiovertwo$ & $\zeropiovertwo$ \\
                $\twopiovertwo$ & $\zeropiovertwo$ & $\threepiovertwo$ & $\zeropiovertwo$ & $\zeropiovertwo$ & $\onepiovertwo$ & $\zeropiovertwo$ \\
                $\twopiovertwo$ & $\onepiovertwo$ & $\zeropiovertwo$ & $\onepiovertwo$ & $\threepiovertwo$ & $\twopiovertwo$ & $\zeropiovertwo$ \\
                $\twopiovertwo$ & $\onepiovertwo$ & $\onepiovertwo$ & $\zeropiovertwo$ & $\onepiovertwo$ & $\onepiovertwo$ & $\twopiovertwo$ \\
                $\twopiovertwo$ & $\onepiovertwo$ & $\twopiovertwo$ & $\onepiovertwo$ & $\threepiovertwo$ & $\zeropiovertwo$ & $\zeropiovertwo$ \\
                $\twopiovertwo$ & $\onepiovertwo$ & $\threepiovertwo$ & $\onepiovertwo$ & $\threepiovertwo$ & $\onepiovertwo$ & $\zeropiovertwo$ \\
                $\twopiovertwo$ & $\twopiovertwo$ & $\zeropiovertwo$ & $\twopiovertwo$ & $\twopiovertwo$ & $\twopiovertwo$ & $\zeropiovertwo$ \\
                $\twopiovertwo$ & $\twopiovertwo$ & $\onepiovertwo$ & $\onepiovertwo$ & $\zeropiovertwo$ & $\onepiovertwo$ & $\twopiovertwo$ \\
                $\twopiovertwo$ & $\twopiovertwo$ & $\twopiovertwo$ & $\twopiovertwo$ & $\twopiovertwo$ & $\zeropiovertwo$ & $\zeropiovertwo$ \\
                $\twopiovertwo$ & $\twopiovertwo$ & $\threepiovertwo$ & $\twopiovertwo$ & $\twopiovertwo$ & $\onepiovertwo$ & $\zeropiovertwo$ \\
                $\twopiovertwo$ & $\threepiovertwo$ & $\zeropiovertwo$ & $\threepiovertwo$ & $\onepiovertwo$ & $\twopiovertwo$ & $\zeropiovertwo$ \\
                $\twopiovertwo$ & $\threepiovertwo$ & $\onepiovertwo$ & $\twopiovertwo$ & $\threepiovertwo$ & $\onepiovertwo$ & $\twopiovertwo$ \\
                $\twopiovertwo$ & $\threepiovertwo$ & $\twopiovertwo$ & $\threepiovertwo$ & $\onepiovertwo$ & $\zeropiovertwo$ & $\zeropiovertwo$ \\
                $\twopiovertwo$ & $\threepiovertwo$ & $\threepiovertwo$ & $\threepiovertwo$ & $\onepiovertwo$ & $\onepiovertwo$ & $\zeropiovertwo$ \\
                $\threepiovertwo$ & $\zeropiovertwo$ & $\zeropiovertwo$ & $\threepiovertwo$ & $\twopiovertwo$ & $\onepiovertwo$ & $\twopiovertwo$ \\
                $\threepiovertwo$ & $\zeropiovertwo$ & $\onepiovertwo$ & $\zeropiovertwo$ & $\zeropiovertwo$ & $\zeropiovertwo$ & $\zeropiovertwo$ \\
                $\threepiovertwo$ & $\zeropiovertwo$ & $\twopiovertwo$ & $\zeropiovertwo$ & $\zeropiovertwo$ & $\onepiovertwo$ & $\zeropiovertwo$ \\
                $\threepiovertwo$ & $\zeropiovertwo$ & $\threepiovertwo$ & $\zeropiovertwo$ & $\zeropiovertwo$ & $\twopiovertwo$ & $\zeropiovertwo$ \\
                $\threepiovertwo$ & $\onepiovertwo$ & $\zeropiovertwo$ & $\threepiovertwo$ & $\twopiovertwo$ & $\onepiovertwo$ & $\threepiovertwo$ \\
                $\threepiovertwo$ & $\onepiovertwo$ & $\onepiovertwo$ & $\zeropiovertwo$ & $\onepiovertwo$ & $\onepiovertwo$ & $\threepiovertwo$ \\
                $\threepiovertwo$ & $\onepiovertwo$ & $\twopiovertwo$ & $\onepiovertwo$ & $\zeropiovertwo$ & $\onepiovertwo$ & $\threepiovertwo$ \\
                $\threepiovertwo$ & $\onepiovertwo$ & $\threepiovertwo$ & $\twopiovertwo$ & $\threepiovertwo$ & $\onepiovertwo$ & $\threepiovertwo$ \\
                $\threepiovertwo$ & $\twopiovertwo$ & $\zeropiovertwo$ & $\threepiovertwo$ & $\twopiovertwo$ & $\onepiovertwo$ & $\zeropiovertwo$ \\
                $\threepiovertwo$ & $\twopiovertwo$ & $\onepiovertwo$ & $\threepiovertwo$ & $\twopiovertwo$ & $\twopiovertwo$ & $\zeropiovertwo$ \\
                $\threepiovertwo$ & $\twopiovertwo$ & $\twopiovertwo$ & $\twopiovertwo$ & $\zeropiovertwo$ & $\onepiovertwo$ & $\twopiovertwo$ \\
                $\threepiovertwo$ & $\twopiovertwo$ & $\threepiovertwo$ & $\threepiovertwo$ & $\twopiovertwo$ & $\zeropiovertwo$ & $\zeropiovertwo$ \\
                $\threepiovertwo$ & $\threepiovertwo$ & $\zeropiovertwo$ & $\threepiovertwo$ & $\twopiovertwo$ & $\onepiovertwo$ & $\onepiovertwo$ \\
                $\threepiovertwo$ & $\threepiovertwo$ & $\onepiovertwo$ & $\threepiovertwo$ & $\threepiovertwo$ & $\onepiovertwo$ & $\onepiovertwo$ \\
                $\threepiovertwo$ & $\threepiovertwo$ & $\twopiovertwo$ & $\threepiovertwo$ & $\zeropiovertwo$ & $\onepiovertwo$ & $\onepiovertwo$ \\
                $\threepiovertwo$ & $\threepiovertwo$ & $\threepiovertwo$ & $\threepiovertwo$ & $\onepiovertwo$ & $\onepiovertwo$ & $\onepiovertwo$ \\
            \end{tabular}
        \end{subfigure}
    \end{center}\end{figurebox}
    \caption{Values of $\euler(\alpha_1,\alpha_2,\alpha_3)=(\beta_0,\beta_1,\beta_2,\beta_3)$ for $\alpha_i=0\bmod\nicefrac{\pi}{2}$. \label{fig:eulerclifford}}
\end{figure}

\begin{remark}
    Notice that $\euler$ is not linear and can yield highly non-trivial parameters. In particular, the fragment of rotations with parameters multiples of $\nicefrac{\pi}{4}$ (which corresponds to the Clifford+T fragment) is not closed under $\euler$. For instance,
    \begin{gather*}
        \euler(\nicefrac{\pi}{4},\nicefrac{\pi}{2},\nicefrac{\pi}{4})=(\nicefrac{\pi}{3}-\arctan(\sqrt{2}),\arctan(\sqrt{2}),\nicefrac{\pi}{3},\arctan(\sqrt{2})).
    \end{gather*}
    However, notice that the fragment of rotations with parameters multiples of $\nicefrac{\pi}{2}$ (which corresponds to the Clifford fragment) is closed under $\euler$. More precisely, as $\euler$ is $2\pi$-periodic in each of its arguments, there are only finitely many instances to verify. All such instances are computed in \cref{fig:eulerclifford}.
\end{remark}

\begin{proposition}\label{prop:qcsoundness}
    $\catuni/\axuni$ is sound.
\end{proposition}
\begin{proof}
    It is enough to check that $\intuni{L}=\intuni{R}$ for any $(L=R)\in\axuni$, which is done by direct computation. Only the case of \labelcref{eq:e} is difficult and has been treated in \cite{zx2qubitscliffordt}.
\end{proof}

\subsection{Controlled gates}\label{sec:qc:ctrl}

As explained in \cref{sec:qm:control}, an $n$-controlled operation acts on $n$ control qubits and one target qubit. If the control qubits are all in the state $\ket{1}$, then the gate is applied, otherwise the identity is applied. Controlled gates are important building blocks for quantum circuits as they allow implementing if/then structures.

\nomenclature{$\ctrlgateset$}{combined set of controllable gates}
\nomenclature{$\ctrloldgateset$}{old set of controllable gates}
\nomenclature{$\ctrlnewgateset$}{new set of controllable gates}
For technical purposes, the original completeness result extensively uses the shorthand gate \tf{qc/RXalpha} whereas, in this thesis, we prefer using \tf{qc/Xalpha}. These gates are very similar (their interpretations differ only by a global phase, see \cref{def:shorthand}), but wielding \tf{qc/Xalpha} together with \tf{qc/Zalpha} is, somehow, more symmetric. To deal with this change properly, we let $\ctrlgateset\defeq\ctrloldgateset\cup\ctrlnewgateset$ be the sets of gates defined as
\begin{gather*}
    \ctrloldgateset\defeq\cup_{\alpha\in\R}\{\tf{qc/idpalpha},\tf{qc/Zalpha},\tf{qc/RXalpha}\}, \hspace{2em}
    \ctrlnewgateset\defeq\cup_{\alpha\in\R}\{\tf{qc/idpalpha},\tf{qc/Zalpha},\tf{qc/Xalpha}\}.
\end{gather*}
Sequences of gates are then defined as elements of the monoid $\ctrlgateset^*$ (or the monoids $\ctrloldgateset^*$ and $\ctrlnewgateset^*$ depending on the context) whose identity element is $\id{1}$ and whose composition is $\seqop$ (see \cref{def:monoid}). We straightforwardly extend $\short$ to sequences of shorthand gates with $\short(\id{1})\defeq\id{1}$ and $\short(S_1\seqop S_2)\defeq\short(S_1)\seqop\short(S_2)$.

In the following, we define shorthand notations for controlled gates with the map $\lambda^n:\ctrlgateset^*\to\catuni(n+1,n+1)$  taking a sequence of gates $S\in\ctrlgateset^*$  and outputting a unitary quantum circuit $\lambda^n(S)$ implementing the $n$-controlled version of $S$.

We use the standard bullet-based notation for controlled gates. That is, control qubits are represented with a bullet \tf{qc/bcontrol} connected to the target gate. A bullet applied on a register wire \tf{qc/nbcontrol} means that each wire is controlled. Moreover, just as for the CNOT gate, we can stretch the line when a controlled gate acts on non-consecutive wires. This is illustrated in the following examples.
\begin{gather*}
    \lambda^2(S)=\tf{qc/ccS}, \hspace{3em}
    \tf{qc/cnS_left}=\tf{qc/cnS_right}, \hspace{3em}
    \tf{qc/cS_sparse_left}=\tf{qc/cS_sparse_right}.
\end{gather*}

\begin{definition}[controlled gates]\label{def:ctrl}
    \nomenclature{$\lambda^n$}{$n$-control map}
    Given $n\in\N$, let $\lambda^n:\ctrlgateset^*\to\catuni(n+1,n+1)$ be the \emph{$n$-control map} inductively defined as
    \begin{gather*}
        \lambda^0(S)\defeq\short(S), \hspace{2em}
        \lambda^n(\id{1})\defeq\id{n+1}, \hspace{2em}
        \lambda^n(S_1\seqop S_2)\defeq\lambda^n(S_1)\seqop\lambda^n(S_2), \\[0.5em]
        \tf{qc/ctrlRXdef_left}\!\defeq\!\tf{qc/ctrlRXdef_right}, \hspace{1.5em}
        \tf{qc/ctrlZdef_left}\defeq\tf{qc/ctrlZdef_right}, \\[0.5em]
        \tf{qc/ctrlphasedef_left}\defeq\tf{qc/ctrlphasedef_right}, \hspace{2em}
        \tf{qc/ctrlXdef_left}\defeq\tf{qc/ctrlXdef_right}.
    \end{gather*}
\end{definition}

The definition ensures that we can draw a controlled sequence of gates as a sequence of controlled gates without ambiguity, meaning $\lambda^n(S_1\seqop S_2)\defeq\lambda^n(S_1)\seqop\lambda^n(S_2)$, which can be graphically depicted as follows.
\begin{gather*}
    \tf{qc/cS1seqS2_left}=\tf{qc/cS1seqS2_right}
\end{gather*}

This notion of control can be seen as positive control (the gate is applied if the control qubits are in state $\ket{1}$). Similarly, we can define negative control (the gate is applied if the control qubits are in state $\ket{0}$). Graphically, this is depicted as a white bullet \tf{qc/wcontrol} and we may combine positive and negative controls. For instance,
\begin{gather*}
    \tf{qc/bcwcS}
\end{gather*}
represents the sequence of gates $S$ positively controlled by the first qubit and negatively controlled by the second qubit. In fact, a negative control is nothing but a positive control conjugated by the NOT gate \tf{qc/X}. Formally, this yields the notion of generalized controlled gates.
\begin{definition}[generalized controlled gates]\label{def:generalizedctrl}
    \nomenclature{$\Lambda^x_y$}{$(x,y)$-control map}
    Given $x\in\{0,1\}^k$, $y\in\{0,1\}^\ell$, let $\Lambda^x_y:\ctrlgateset^*\to \catuni(k+1+\ell,k+1+\ell)$ be the \emph{$(x,y)$-control map} defined as
    \begin{gather*}
        \Lambda^{x}_{y}(S)\defeq(\id{k}\parop\swap{1,\ell})\seqop(X_{xy}(\pi)\parop\id{1})\seqop\lambda^{k+\ell}(S)\seqop(X_{xy}(\pi)\parop\id{1})\seqop(\id{k}\parop\swap{\ell,1}), \\
        \text{where}\;X_b(\pi)\defeq \tf{qc/Xs1pi}\parop\cdots\parop \tf{qc/Xsnpi}\;\text{for any}\;b\in\{0,1\}^n. \\
        \tf{qc/mixedpolarityctrlalt_left}\defeq\tf{qc/mixedpolarityctrlalt_right}
    \end{gather*}
\end{definition}

Notice that $\Lambda^{x}_{y}$ is a monoid homomorphism, meaning that the compositional structure of $\ctrlgateset^*$ is preserved under $\Lambda^{x}_{y}$. That is, $\catuni/\axuni\vdash\Lambda^{x}_{y}(S_1\seqop S_2)=\Lambda^{x}_{y}(S_1)\seqop\Lambda^{x}_{y}(S_2)$, which is a direct consequence of \labelcref{eq:X0,,eq:XX} (proved in \cref{sec:qc:onequbitcompleteness}).

As stated in the following proposition, generalized controlled gates semantically correspond to the notion of controlled operation in quantum computing.

\begin{proposition}
    Given $x,a\in\{0,1\}^k$, $b\in\{0,1\}$, and $y,c\in\{0,1\}^\ell$,
    \begin{gather*}
        \intuni{\Lambda^x_y(S)}=\ket{a}\ket{b}\ket{c}\mapsto\begin{cases}
            \ket{a}(\intuni{\short(S)}\ket{b})\ket{c} & \text{if}\;ac=xy \\
            \ket{a}\ket{b}\ket{c} & \text{otherwise}
        \end{cases}
    \end{gather*}
\end{proposition}
\begin{proof}
    By direct computation.
\end{proof}

\section{Completeness}\label{sec:qc:completeness}

\nomenclature{$\axold$}{old axiomatization of unitary quantum circuits}
Let $\axold$ be the axiomatization depicted in \cref{fig:axold}. Compared to $\axuni$, the set $\axold$ does not contain only simple and intuitive axioms. In particular, \labelcref{eq:huge2,,eq:huge3,,eq:on} are quite intricate and require some explanation. On the one hand \labelcref{eq:huge2,,eq:huge3} are residues of the original completeness proof \cite{completeness}, and are in fact base cases of some inductive proof involving controlled gates. On the other hand, \labelcref{eq:on} is even harder to understand, especially as it involves 13 parametrized controlled gates. The relations between the parameters do not really matter as we will eventually show that this equation is always provable in $\catuni/\axuni$ (see \cref{rem:parametersdonotmatter}). Just like \labelcref{eq:zn}, the axiom \labelcref{eq:on} represents an infinite family of equations: there is an instance of this axiom in $\axold$ for any number of control qubits $n\ge2$. Once the controlled gates are unfolded (see \cref{def:ctrl}), this axiom becomes huge and contains exponentially many generators. As stated in the following theorem, $\catuni/\axold$ has been proved to be complete in \cite{completeness}.
\begin{theorem}[\cite{completeness}]
    $\catuni/\axold$ is complete.
\end{theorem}

To prove the completeness of $\catuni/\axuni$, we prove that all axioms of $\axold$ are actually  provable in $\catuni/\axuni$. To this end, we first prove partial completeness results for one-qubit circuits (see \cref{sec:qc:onequbitcompleteness}) and for controlled one-qubit circuits (see \cref{sec:qc:controlledonequbitcompleteness}).

\begin{figure}[t!]
    \begin{figurebox}\begin{center}
        \vspace{-1.5em}
        \hspace{-1em}\begin{subfigure}{2.9cm}
            \begin{equation*}\tag{$\textup{p}$}
                \tf{qc/p_left}=\tf{qc/p_right}
            \end{equation*}
        \end{subfigure}\hspace{2em}
        \begin{subfigure}{3.0cm}
            \begin{equation}\label{eq:p0}\tag{$\textup{p}0$}
                \tf{qc/p0_left}=\tf{qc/p0_right}
            \end{equation}
        \end{subfigure}\hspace{2em}
        \begin{subfigure}{4.1cm}
            \begin{equation*}\tag{$\textup{p}+$}
                \tf{qc/pplus_left}=\tf{qc/pplus_right}
            \end{equation*}
        \end{subfigure}

        \hspace{-1em}\begin{subfigure}{4.5cm}
            \begin{equation*}\tag{$\textup{hh}$}
                \tf{qc/hh_left}=\tf{qc/hh_right}
            \end{equation*}
        \end{subfigure}\hspace{2em}
        \begin{subfigure}{4.2cm}
            \begin{equation}\label{eq:Z0}\tag{$\textup{z}0$}
                \tf{qc/Z0_left}=\tf{qc/Z0_right}
            \end{equation}
        \end{subfigure}

        \hspace{-1em}\begin{subfigure}{6.5cm}
            \begin{equation}\label{eq:Zplus}\tag{$\textup{z}+$}
                \tf{qc/Zplus_left}=\tf{qc/Zplus_right}
            \end{equation}
        \end{subfigure}\hspace{1.5em}
        \begin{subfigure}{6.6cm}
            \begin{equation}\label{eq:Zminus}\tag{$\textup{z}-$}
                \tf{qc/Zminus_left}=\tf{qc/Zminus_right}
            \end{equation}
        \end{subfigure}

        \hspace{-1em}\begin{subfigure}{7.3cm}
            \begin{equation*}\tag{$\textup{h}$}
                \tf{qc/h_left}=\tf{qc/h_right}
            \end{equation*}
        \end{subfigure}

        \hspace{-1em}\begin{subfigure}{10.2cm}
            \begin{equation}\label{eq:eold}\tag{$\textup{e}_\textup{old}$}
                \tf{qc/eold_left}=\tf{qc/eold_right}
            \end{equation}
        \end{subfigure}

        \hspace{-1em}\begin{subfigure}{3.8cm}
            \begin{equation}\label{eq:CNOTCNOT}
                \tf{qc/CNOTCNOT_left}=\tf{qc/CNOTCNOT_right}
            \end{equation}
        \end{subfigure}\hspace{2em}
        \begin{subfigure}{4.5cm}
            \begin{equation}\label{eq:bgold}
                \tf{qc/bgold_left}=\tf{qc/bgold_right}
            \end{equation}
        \end{subfigure}
        
        \hspace{-1em}\begin{subfigure}{5.2cm}
            \begin{equation}\label{eq:ZCNOT}
                \tf{qc/ZCNOT_left}=\tf{qc/ZCNOT_right}
            \end{equation}
        \end{subfigure}\hspace{2em}
        \begin{subfigure}{5.5cm}
            \begin{equation}\label{eq:wCNOT}
                \tf{qc/wCNOT_left}=\tf{qc/wCNOT_right}
            \end{equation}
        \end{subfigure}

        \hspace{-1em}\begin{subfigure}{7.6cm}
            \begin{equation*}\tag{$\textup{cz}$}
                \tf{qc/cz_left}=\tf{qc/cz_right}
            \end{equation*}
        \end{subfigure}

        \hspace{-1em}\begin{subfigure}{4.8cm}
            \begin{equation}\label{eq:w}\tag{$\textup{w}$}
                \tf{qc/w_left}=\tf{qc/w_right}
            \end{equation}
        \end{subfigure}\hspace{2em}
        \begin{subfigure}{4.4cm}
            \begin{equation}\label{eq:CNOTctrlcom}
                \tf{qc/CNOTctrlcom_left}=\tf{qc/CNOTctrlcom_right}
            \end{equation}
        \end{subfigure}

        \hspace{-1em}\begin{subfigure}{10.1cm}
            \begin{equation}\label{eq:huge2}
                \stf{qc/huge2_left}=\stf{qc/huge2_right}
            \end{equation}
        \end{subfigure}

        \hspace{-1.6em}\begin{subfigure}{14.2cm}
            \begin{equation}\label{eq:huge3}
                    \stf{qc/huge3_left}=\stf{qc/huge3_right}
            \end{equation}
        \end{subfigure}\hspace{-1em}

        \hspace{-1em}\begin{subfigure}{12.7cm}
            \begin{equation}\label{eq:on}\tag{$\textup{o}_n$}
                \stf{qc/on_left}=\stf{qc/on_right}
            \end{equation}
        \end{subfigure}

    \end{center}\end{figurebox}
\caption{Axiomatization $\axold$ for $\catuni$. \label{fig:axold}}
\end{figure}

\subsection{One-qubit completeness}\label{sec:qc:onequbitcompleteness}

The first step toward proving the completeness of $\catuni/\axuni$ is to prove the partial completeness for one-qubit circuits, i.e.~for the subclass $\catuni(1,1)$. This is achieved by introducing a normal form inspired by the Euler decomposition (see \cref{lem:eulerdecomposition}). We prove that this normal form is unique and always exists, meaning that any circuit $C\in\catuni(1,1)$ can be transformed into its normal form $N\in\catuni(1,1)$ using a normalization procedure yielding $\catuni/\axuni\vdash C=N$.

\begin{definition}[one-qubit normal form]\label{def:qcnf}
    \index{one-qubit normal form}
    \nomenclature{$\catuninf$}{set of one-qubit normal forms}
    A one-qubit unitary quantum circuit $C\in\catuni(1,1)$ is in \emph{normal form} if it is of the form
    \begin{gather*}
        C=\tf{qc/e_right}
    \end{gather*}
    such that $\beta_0,\beta_1,\beta_3\in[0,2\pi)$, $\beta_2\in[0,\pi]$ and $\beta_2\in\{0,\pi\}\implies\beta_3=0$.
    Moreover, let $\catuninf\subset\catuni(1,1)$ be the set of circuits in normal form.
\end{definition}

\begin{lemma}\label{lem:qcnfeulerright}
    The right-hand-side circuit of \labelcref{eq:e} is in normal form.
\end{lemma}
\begin{proof}
    The condition $\beta_0,\beta_1,\beta_3\in[0,2\pi)$ is satisfied by definition of $\euler$ (see \cref{def:eulermap}). Moreover, $u=0$ or $v=0$ directly implies $\beta_2\in\{0,\pi\}$ and $\beta_3=0$; and  $u\ne0\ne v$ implies $\beta_2=2\arg(i+x)\in\;(0,\pi)$ for some $x>0$.
\end{proof}

\begin{lemma}\label{lem:qcnfuniqueness}
    Given a one-qubit unitary $U\in\catunimap{2}(1,1)$, if there exists a circuit in normal form $N\in\catuninf$ such that $\intuni{N}=U$, then $N$ is unique.
\end{lemma}
\begin{proof}
    Assume, for the sake of contradiction, that there exist two circuits in normal form $N=\tf{qc/qcnfuniquenessbeta},M=\tf{qc/qcnfuniquenessgamma}\in\catuninf$ such that $\intuni{N}=\intuni{M}=U$. Then, $U$ can be expressed as
    \begin{gather*}
        U=\begin{bmatrix}
            e^{\ii(x_0+\nicefrac{x_2}{2})}\cos(\nicefrac{x_2}{2}) & e^{\ii(x_0+x_1+\nicefrac{x_2}{2}-\nicefrac{\pi}{2})}\sin(\nicefrac{x_2}{2}) \\
            e^{\ii(x_0+x_3+\nicefrac{x_2}{2}-\nicefrac{\pi}{2})}\sin(\nicefrac{x_2}{2}) & e^{\ii(x_0+x_1+x_3+\nicefrac{x_2}{2})}\cos(\nicefrac{x_2}{2})
        \end{bmatrix}
    \end{gather*}
    where $x\in\{\beta,\gamma\}$. This yields four equations whose parameters are the $\beta_i$s and the $\gamma_i$s. Any of these equations, together with the fact that $x_2\in[0,\pi]$, implies $\beta_2=\gamma_2$. Then, $\beta_0=\gamma_0$, $\beta_1=\gamma_1$, and $\beta_3=\gamma_3$ are direct consequences of the four equations together with the conditions $x_0,x_1,x_3\in[0,2\pi)$ and $x_2\in\{0,\pi\}\implies x_3=0$. Hence, $N$ and $M$ are in fact the same circuit in normal form.
\end{proof}

It remains to prove that any circuit can be transformed into its normal form. To this end, we provide a normalization procedure that uses the axioms of $\axuni$ and \labelcref{eq:p0,,eq:Z0,,eq:Zplus} together with some additional equations depicted in \cref{fig:xidentities}. The proofs of all involved equations are given below in order of dependency.

\begin{figure}[t!]
    \begin{figurebox}\begin{center}
        \vspace{-1.5em}
        \hspace{-1em}\begin{subfigure}{4.2cm}
            \begin{equation}\label{eq:X0}\tag{$\textup{x}0$}
                \tf{qc/X0_01}=\tf{qc/X0_03}
            \end{equation}
        \end{subfigure}\hspace{1em}
        \begin{subfigure}{4.3cm}
            \begin{equation}\label{eq:X2pi}\tag{$\textup{x}$}
                \tf{qc/X2pi_01}=\tf{qc/X2pi_03}
            \end{equation}
        \end{subfigure}\hspace{1em}
        \begin{subfigure}{4.4cm}
            \begin{equation}\label{eq:XX}\tag{$\textup{xx}$}
                \tf{qc/XX_01}=\tf{qc/XX_04}
            \end{equation}
        \end{subfigure}

        \hspace{-1em}\begin{subfigure}{6.5cm}
            \begin{equation}\label{eq:Xplus}\tag{$\textup{x}+$}
                \tf{qc/Xplus_01}=\tf{qc/Xplus_04}
            \end{equation}
        \end{subfigure}\hspace{1em}
        \begin{subfigure}{6.5cm}
            \begin{equation}\label{eq:Xminus}\tag{$\textup{x}-$}
                \tf{qc/Xminus_01}=\tf{qc/Xminus_04}
            \end{equation}
        \end{subfigure}
    \end{center}\end{figurebox}
\caption{Some equations provable in $\catuni/\axuni$. \label{fig:xidentities}}
\end{figure}

\begin{proof}[Proof of \cref{eq:p0} in $\catuni/\axuni$]
    \begin{gather*}
        \tf{qc/p0_01}
        \eqeqref{eq:p}\tf{qc/p0_02}
        \eqeqref{eq:pplus}\tf{qc/p0_03}
        \eqeqref{eq:p}\tf{qc/p0_04}
    \end{gather*}
\end{proof}

\begin{proof}[Proof of \cref{eq:X2pi} in $\catuni/\axuni$]
    \begin{gather*}
        \tf{qc/X2pi_01}
        \eqcref{def:shorthand}\tf{qc/X2pi_02}
       \eqeqref{eq:z,eq:hh}\tf{qc/X2pi_03}
    \end{gather*}
\end{proof}

\begin{proof}[Proof of \cref{eq:Zplus} in $\catuni/\axuni$]
    \begin{gather*}
        \tf{qc/Zplus_01}
        \eqeqref{eq:hh,eq:z}\tf{qc/Zplus_02} \\[0.5em]
        \eqcref{def:shorthand}\tf{qc/Zplus_03}
        \eqeqref{eq:e}\tf{qc/Zplus_04} \\[0.5em]
        \eqeqrefcref{eq:e}{lem:qcnfeulerright,lem:qcnfuniqueness}\tf{qc/Zplus_05}
        \eqeqref{eq:z,eq:X2pi}\tf{qc/Zplus_06} \\[0.5em]
        \eqeqrefcref{eq:hh}{def:shorthand}\tf{qc/Zplus_07}
    \end{gather*}
    Here, \cref{lem:qcnfeulerright,lem:qcnfuniqueness} are used to justify that the parameters $\beta_0,\beta_1,\beta_2,\beta_3$ introduced by \labelcref{eq:e} are the same when computed from the circuits
    \begin{gather*}
        \tf{qc/Zplus_hint_left}
        \hspace{2em}\text{and}\hspace{2em}
        \tf{qc/Zplus_hint_right}
    \end{gather*}
    which are semantically equal.
\end{proof}

\begin{proof}[Proof of \cref{eq:Z0} in $\catuni/\axuni$]
    \begin{gather*}
        \tf{qc/Z0_01}
        \eqeqref{eq:z}\tf{qc/Z0_02}
        \eqeqref{eq:Zplus}\tf{qc/Z0_03}
        \eqeqref{eq:z}\tf{qc/Z0_04}
    \end{gather*}
\end{proof}

\begin{proof}[Proof of \cref{eq:X0} in $\catuni/\axuni$]
    \begin{gather*}
        \tf{qc/X0_01}
        \eqcref{def:shorthand}\tf{qc/X0_02}
        \eqeqref{eq:Z0,eq:hh}\tf{qc/X0_03}
    \end{gather*}
\end{proof}

\begin{proof}[Proof of \cref{eq:Zminus} in $\catuni/\axuni$]
    \begin{gather*}
        \tf{qc/Zminus_01}
        \eqcref{def:shorthand}\tf{qc/Zminus_02}
        \eqeqref{eq:e}\tf{qc/Zminus_03} \\[0.5em]
        \eqeqref{eq:Z0,eq:X0}\tf{qc/Zminus_04}
        \eqeqref{eq:p,eq:pplus,eq:z,eq:Zplus}\tf{qc/Zminus_05}
    \end{gather*}
\end{proof}

\begin{proof}[Proof of \cref{eq:Xplus} in $\catuni/\axuni$]
    \begin{gather*}
        \tf{qc/Xplus_01}
        \eqeqrefcref{eq:hh}{def:shorthand}\tf{qc/Xplus_02}
        \eqeqref{eq:Zplus}\tf{qc/Xplus_03} \\[0.5em]
        \eqcref{def:shorthand}\tf{qc/Xplus_04}
    \end{gather*}
\end{proof}

\begin{proof}[Proof of \cref{eq:Xminus} in $\catuni/\axuni$]
    \begin{gather*}
        \tf{qc/Xminus_01}
        \eqeqrefcref{eq:hh}{def:shorthand}\tf{qc/Xminus_02}
        \eqeqref{eq:Zminus}\tf{qc/Xminus_03} \\[0.5em]
        \eqcref{def:shorthand}\tf{qc/Xminus_04}
    \end{gather*}
\end{proof}

\begin{proof}[Proof of \cref{eq:XX} in $\catuni/\axuni$]
    \begin{gather*}
        \tf{qc/XX_01}
        \eqcref{def:shorthand}\tf{qc/XX_02}
        \eqeqref{eq:Xplus}\tf{qc/XX_03}
        \eqeqref{eq:X2pi}\tf{qc/XX_04}
    \end{gather*}
\end{proof}

\begin{lemma}\label{lem:qcnfexistence}
    For any one-qubit circuit $C\in\catuni(1,1)$, there exists a circuit in normal form $N\in\catuninf$ such that $\catuni/\axuni\vdash C=N$.
\end{lemma}
\begin{proof}
    We introduce a procedure that turns any one-qubit circuit into a normal form. Starting from the circuit $\tf{qc/C}$, made of $\tf{qc/H}$, $\tf{qc/Zdot}$ and $\tf{qc/pdot}$, transform $\tf{qc/C}$ into $\tf{qc/CZ0X0Z0}$ using \labelcref{eq:p0,,eq:Z0,,eq:X0}. Then, using \labelcref{eq:h}, replace all $\tf{qc/H}$, which yields a circuit made of $\tf{qc/Zdot}$, $\tf{qc/Xdot}$ and $\tf{qc/pdot}$ satisfying: (i) each $\tf{qc/Xdot}$ has a parameter in $[0,\pi]$; and (ii) each pair of $\tf{qc/Xdot}$ is separated by at least one $\tf{qc/Zdot}$. Then, repeatedly use \labelcref{eq:e,,eq:Zplus} to decrease the number of $\tf{qc/Xdot}$ and the total number of gates, while preserving (i) and (ii). Finally, merge all $\tf{qc/pdot}$ into a single one using \labelcref{eq:pplus}. At the end of this process, we get a circuit of the form $\tf{qc/e_right}$, and we only need to make the parameters fit the normal form conditions. To do so, we apply the following derivation when $\beta_2=0$,
    \begin{gather*}
        \tf{qc/normalform_casebeta2eq0_00}
        \eqeqref{eq:X0}\tf{qc/normalform_casebeta2eq0_01}
        \eqeqref{eq:Zplus}\tf{qc/normalform_casebeta2eq0_02} \\[0.5em]
        \eqeqref{eq:Z0,eq:X0}\tf{qc/normalform_casebeta2eq0_03}
        \eqeqref{eq:z,eq:Zplus}\tf{qc/normalform_casebeta2eq0_04} \\[0.5em]
        \eqeqref{eq:p,eq:pplus}\tf{qc/normalform_casebeta2eq0_05}
    \end{gather*}
    and we apply the following derivation when $\beta_2=\pi$.
    \begin{gather*}
        \tf{qc/normalform_casebeta2eqpi_00}
        \eqeqref{eq:X0,eq:Xplus}\tf{qc/normalform_casebeta2eqpi_01} \\[0.5em]
        \eqeqref{eq:e,eq:pplus}\tf{qc/normalform_casebeta2eqpi_02} \\[0.5em]
        \eqeqref{eq:Zplus}\tf{qc/normalform_casebeta2eqpi_03} 
        \eqeqref{eq:Z0,eq:X0}\tf{qc/normalform_casebeta2eqpi_04} \\[0.5em]
        \eqeqref{eq:z,eq:Zplus}\tf{qc/normalform_casebeta2eqpi_05} \\[0.5em]
        \eqeqref{eq:p,eq:pplus}\tf{qc/normalform_casebeta2eqpi_06}
    \end{gather*}
    When $\beta_2\notin\{0,\pi\}$, we can simply use \labelcref{eq:p,,eq:pplus,,eq:z,,eq:Zplus} to restrict $\beta_0,\beta_1,\beta_3$ to $[0,2\pi)$.
    Notice that the number of steps of this procedure is linear in the number of gates of the original circuit except the last stage (restriction to $[0,2\pi)$), which depends on the actual value of the parameters.
\end{proof}

\begin{theorem}\label{th:onequbitcompleteness}
    $\catuni/\axuni$ is complete for $\catuni(1,1)$.
\end{theorem}
\begin{proof}
    Let $C_1,C_2\in\catuni(1,1)$ such that $\intuni{C_1}=\intuni{C_2}$. \cref{lem:qcnfexistence,lem:qcnfuniqueness} imply that both circuits can be transformed into the same normal form $N\in\catuninf$, which yields $\catuni/\axuni\vdash C_1=N=C_2$.
\end{proof}

\subsection{Eliminating redundant axioms}\label{sec:qc:removingaxioms}

The completeness of $\catuni/\axuni$ for one-qubit circuits (see \cref{th:onequbitcompleteness}) implies that any equation involving a single qubit is provable in $\catuni/\axuni$. In particular, all such axioms of $\axold$, namely \labelcref{eq:hh,,eq:Z0,,eq:Zplus,eq:Zminus,,eq:h,,eq:eold}, are provable using the axioms of $\axuni$. In this section, we prove in $\catuni/\axuni$ all other axioms of $\axold$ except \labelcref{eq:on}, which will be proved later. To do so, it is useful to define the adjoint $C^\dagger$ of any circuit $C\in\catuni$ and prove that all unitary quantum circuits are provably reversible using the axioms of $\axuni$, meaning that $\catuni/\axuni$ is a unitary PROP  (see \cref{def:unitaryprop}).

\begin{lemma}\label{lem:qcunitary}
    $\catuni/\axuni$ is a unitary PROP where $(\cdot)^\dagger:\catuni\to\catuni$ is defined as
    \begin{gather*}
        (C_1\seqop C_2)^\dagger\defeq C_2^\dagger\seqop C_1^\dagger, \hspace{2em}
        (C_1\parop C_2)^\dagger\defeq C_1^\dagger\parop C_2^\dagger, \\[0.5em]
        \id{n}^\dagger\defeq \id{n}, \hspace{2em}
        \swap{n,m}^\dagger\defeq \swap{m,n}, \hspace{2em}
        \left(\tf{qc/palpha}\right)^\dagger\defeq\tf{qc/minusalpha}, \\[0.5em]
        \left(\tf{qc/Zalpha}\right)^\dagger\defeq\tf{qc/Zminusalpha}, \hspace{2em}
        \left(\tf{qc/H}\right)^\dagger\defeq\tf{qc/H}, \hspace{2em}
        \left(\tf{qc/CNOT}\right)^\dagger\defeq\tf{qc/CNOT}.
    \end{gather*}
\end{lemma}
\begin{proof}
    First, we prove 
    \begin{gather*}
        \catuni/\axuni\vdash C\seqop C^\dagger=\id{n}=C^\dagger\seqop C
    \end{gather*}
    for any $C\in\catuni(n,n)$. We do so by induction on $C$ where the base cases are proved by \labelcref{eq:pplus,,eq:p0,,eq:Zplus,,eq:Z0,,eq:hh,,eq:CNOTCNOT}. The induction step for the first equality is proved as follows (the induction step for the second is symmetric).
    \begin{gather*}
        (C_1\seqop C_2)\seqop (C_1\seqop C_2)^\dagger
        = C_1\seqop C_2\seqop C_2^\dagger\seqop C_1^\dagger
        \eqihref C_1\seqop C_1^\dagger
        \eqihref \id{n} \\
        (C_1\parop C_2)\seqop (C_1\parop C_2)^\dagger
        = (C_1\parop C_2)\seqop (C_1^\dagger\parop C_2^\dagger)
        \eqeqref{eq:inter} (C_1\seqop C_1^\dagger)\parop (C_2\seqop C_2^\dagger)
        \eqihref \id{n}
    \end{gather*}
    Then, it only remains to prove $\catuni/\axuni\vdash C_1=C_2\implies\catuni/\axuni\vdash C_1^\dagger=C_2^\dagger$ to ensure that $\catuni/\axuni$ is a $\dagger$-PROP (see \cref{def:daggerprop}), which is achieved as follows.
    \begin{gather*}
        \catuni/\axuni\vdash C_1^\dagger=C_1^\dagger\seqop C_2\seqop C_2^\dagger=C_1^\dagger\seqop C_1\seqop C_2^\dagger=C_2^\dagger
    \end{gather*}
\end{proof}

A consequence of \cref{lem:qcunitary} is that we may prove $\catuni/\axuni\vdash C_1\seqop C_{\smash{2}}^{\smash{\dagger}}=\id{n}$ instead of proving $\catuni/\axuni\vdash C_1=C_2$, because we have $\catuni/\axuni\vdash C_1=C_1\seqop C_{\smash{2}}^{\smash{\dagger}}\seqop C_2=C_2$. This proves very useful in practice to get simpler proofs.

In the following, we prove all the axioms of $\axold$ acting on more than one qubit and that are not in $\axuni$ except \labelcref{eq:on}, namely \labelcref{eq:CNOTCNOT,,eq:bgold,,eq:ZCNOT,,eq:wCNOT,,eq:w,,eq:CNOTctrlcom,,eq:huge2,,eq:huge3}. To make the proofs simpler, we also prove the equations of \cref{fig:qcidentities} as intermediate steps. The proofs are given in order of dependency.

\begin{figure}[t!]
    \begin{figurebox}\begin{center}
        \vspace{-1.5em}
        \hspace{-1em}\begin{subfigure}{5.2cm}
            \begin{equation}\label{eq:XCNOT}
                \tf{qc/XCNOT_01}=\tf{qc/XCNOT_06} 
            \end{equation}
        \end{subfigure}\hspace{2em}
        \begin{subfigure}{5cm}
            \begin{equation}\label{eq:HHCNOT}
                \tf{qc/HHCNOT_01}=\tf{qc/HHCNOT_06}
            \end{equation}
        \end{subfigure}

        \hspace{-1em}\begin{subfigure}{6cm}
            \begin{equation}\label{eq:Zgadget}
                \tf{qc/Zgadget_01}=\tf{qc/Zgadget_04}
            \end{equation}
        \end{subfigure}\hspace{2em}
        \begin{subfigure}{6cm}
            \begin{equation}\label{eq:Xgadget}
                \tf{qc/Xgadget_01}=\tf{qc/Xgadget_06}
            \end{equation}
        \end{subfigure}

        \hspace{-1em}\begin{subfigure}{6.8cm}
            \begin{equation}\label{eq:cZalphadef}
                \tf{qc/cZalphadef_01}=\tf{qc/cZalphadef_04}
            \end{equation}
        \end{subfigure}\hspace{2em}
        \begin{subfigure}{4.3cm}
            \begin{equation}\label{eq:cZ2pi}\tag{$\textup{z}_1$}
                \tf{qc/cZ2pi_01}=\tf{qc/cZ2pi_07}
            \end{equation}
        \end{subfigure}

        \hspace{-1em}\begin{subfigure}{4.5cm}
            \begin{equation}\label{eq:cZminuspi}
                \tf{qc/cZminuspi_01}=\tf{qc/cZminuspi_06}
            \end{equation}
        \end{subfigure}\hspace{2em}
        \begin{subfigure}{4.0cm}
            \begin{equation}\label{eq:CNOTcXpi}
                \tf{qc/CNOTcXpi_01}=\tf{qc/CNOTcXpi_08}
            \end{equation}
        \end{subfigure}

        \hspace{-1em}\begin{subfigure}{7.7cm}
            \begin{equation}\label{eq:ccZalphadef}
                \tf{qc/ccZalphadef_01}=\tf{qc/ccZalphadef_06}
            \end{equation}
        \end{subfigure}\hspace{2em}
        \begin{subfigure}{4.3cm}
            \begin{equation}\label{eq:CNOTtrgtcom}
                \tf{qc/CNOTtrgtcom_01}=\tf{qc/CNOTtrgtcom_04}
            \end{equation}
        \end{subfigure}
    \end{center}\end{figurebox}
\caption{Some equations provable in $\catuni/\axuni$. \label{fig:qcidentities}}
\end{figure}

\begin{proof}[Proof of \cref{eq:CNOTCNOT} in $\catuni/\axuni$]
    \begin{gather*}
        \tf{qc/CNOTCNOT_01}
        \eqeqref{eq:Z0}\tf{qc/CNOTCNOT_02}
        \eqeqref{eq:cx}\tf{qc/CNOTCNOT_03}
        \eqeqref{eq:Z0}\tf{qc/CNOTCNOT_04}
    \end{gather*}
\end{proof}

\begin{proof}[Proof of \cref{eq:bgold} in $\catuni/\axuni$]
    \begin{gather*}
        \tf{qc/bgold_01}
        \eqeqref{eq:bg}\tf{qc/bgold_02}
        \eqeqref{eq:CNOTCNOT}\tf{qc/bgold_03}
    \end{gather*}
\end{proof}

\begin{proof}[Proof of \cref{eq:ZCNOT} in $\catuni/\axuni$]
    \begin{gather*}
        \tf{qc/ZCNOT_01}
        \eqeqref{eq:CNOTCNOT}\tf{qc/ZCNOT_02}
        \eqeqref{eq:cx}\tf{qc/ZCNOT_03}
    \end{gather*}
\end{proof}

\begin{proof}[Proof of \cref{eq:Zgadget} in $\catuni/\axuni$]
    \begin{gather*}
        \tf{qc/Zgadget_01}
        \eqeqref{}\tf{qc/Zgadget_02}
        \eqeqref{eq:bg}\tf{qc/Zgadget_03}
        \eqeqref{eq:cx}\tf{qc/Zgadget_04}
    \end{gather*}
\end{proof}

\begin{proof}[Proof of \cref{eq:HHCNOT} in $\catuni/\axuni$]
    \begin{gather*}
        \tf{qc/HHCNOT_01}
        \eqeqref{eq:hh}\tf{qc/HHCNOT_02}
        \eqeqref{eq:cz}\tf{qc/HHCNOT_03} \\[0.5em]
        \eqeqref{eq:Zgadget}\tf{qc/HHCNOT_04}
        \eqeqref{eq:cz}\tf{qc/HHCNOT_05}
        \eqeqref{eq:hh}\tf{qc/HHCNOT_06}
    \end{gather*}
\end{proof}

\begin{proof}[Proof of \cref{eq:XCNOT} in $\catuni/\axuni$]
    \begin{gather*}
        \tf{qc/XCNOT_01}
        \eqeqref{eq:hh}\tf{qc/XCNOT_02}
        \eqeqrefcref{eq:HHCNOT,eq:hh}{def:shorthand}\tf{qc/XCNOT_03} \\[0.5em]
        \eqeqref{eq:ZCNOT}\tf{qc/XCNOT_04}
        \eqeqrefcref{eq:HHCNOT,eq:hh}{def:shorthand}\tf{qc/XCNOT_05}
        \eqeqref{eq:hh}\tf{qc/XCNOT_06}
    \end{gather*}
\end{proof}

\begin{proof}[Proof of \cref{eq:Xgadget} in $\catuni/\axuni$]
    \begin{gather*}
        \tf{qc/Xgadget_01}
        \eqeqref{eq:hh}\tf{qc/Xgadget_02}
        \eqeqrefcref{eq:HHCNOT,eq:hh}{def:shorthand}\tf{qc/Xgadget_03} \\[0.5em]
        \eqeqref{eq:Zgadget}\tf{qc/Xgadget_04}
        \eqeqrefcref{eq:HHCNOT,eq:hh}{def:shorthand}\tf{qc/Xgadget_05}
        \eqeqref{eq:hh}\tf{qc/Xgadget_06}
    \end{gather*}
\end{proof}

\begin{proof}[Proof of \cref{eq:cZalphadef} in $\catuni/\axuni$]
    \begin{gather*}
        \tf{qc/cZalphadef_01}
        \eqcref{def:ctrl}\tf{qc/cZalphadef_02} \\[0.5em]
        \eqeqrefcref{eq:HHCNOT,eq:hh}{def:shorthand}\tf{qc/cZalphadef_03}
        \eqeqref{eq:pplus,eq:p0}\tf{qc/cZalphadef_04}
    \end{gather*}
\end{proof}

\begin{proof}[Proof of \cref{eq:ccZalphadef} in $\catuni/\axuni$]
    \begin{gather*}
        \tf{qc/ccZalphadef_01}
        \eqcref{def:ctrl}\tf{qc/ccZalphadef_02} \\[0.5em]
        \eqeqrefcref{eq:HHCNOT,eq:hh}{def:shorthand}\tf{qc/ccZalphadef_03} \\[0.5em]
        \eqeqref{eq:pplus,eq:p0}\tf{qc/ccZalphadef_04} \\[0.5em]
        \eqeqref{eq:Z0,eq:Zplus,eq:ZCNOT}\tf{qc/ccZalphadef_05} \\[0.5em]
        \eqeqref{eq:cZalphadef}\tf{qc/ccZalphadef_06}
    \end{gather*}
\end{proof}

\begin{proof}[Proof of \cref{eq:cZ2pi} in $\catuni/\axuni$]
    \begin{gather*}
        \tf{qc/cZ2pi_01}
        \eqeqref{eq:cZalphadef}\tf{qc/cZ2pi_02}
        \eqeqref{eq:Zplus}\tf{qc/cZ2pi_03} \\[0.5em]
        \eqeqref{eq:CNOTCNOT}\tf{qc/cZ2pi_04} \\[0.5em]
        \eqeqref{eq:ZCNOT,eq:Zgadget}\tf{qc/cZ2pi_05} \\[0.5em]
        \eqeqref{eq:cz}\tf{qc/cZ2pi_06}
        \eqeqref{eq:hh,eq:CNOTCNOT}\tf{qc/cZ2pi_07}
    \end{gather*}
\end{proof}

\begin{proof}[Proof of \cref{eq:cZminuspi} in $\catuni/\axuni$]
    \begin{gather*}
        \tf{qc/cZminuspi_01}
        \eqeqref{eq:cZ2pi}\tf{qc/cZminuspi_02}
        \eqeqref{eq:cZalphadef}\tf{qc/cZminuspi_03} \\[0.5em]
        \eqeqref{eq:ZCNOT,eq:Zgadget}\tf{qc/cZminuspi_04}
        \eqeqref{eq:CNOTCNOT,eq:Zplus}\tf{qc/cZminuspi_05} \\[0.5em]
        \eqeqref{eq:cZalphadef}\tf{qc/cZminuspi_06}
    \end{gather*}
\end{proof}

\begin{proof}[Proof of \cref{eq:CNOTcXpi} in $\catuni/\axuni$]
    \begin{gather*}
        \tf{qc/CNOTcXpi_01}
        \eqeqref{eq:hh}\tf{qc/CNOTcXpi_02}
        \eqeqref{eq:cz}\tf{qc/CNOTcXpi_03} \\[0.5em]
        \eqeqref{eq:hh,eq:HHCNOT}\tf{qc/CNOTcXpi_04} \\[0.5em]
        \eqeqref{eq:p0,eq:pplus}\tf{qc/CNOTcXpi_05} \\[0.5em]
        \eqcref{def:shorthand}\tf{qc/CNOTcXpi_06}
        \eqcref{def:ctrl}\tf{qc/CNOTcXpi_07}
        \eqcref{def:ctrl}\tf{qc/CNOTcXpi_08}
    \end{gather*}
\end{proof}

\begin{proof}[Proof of \cref{eq:wCNOT} in $\catuni/\axuni$]
    \begin{gather*}
        \tf{qc/wCNOT_01}
        \eqeqref{eq:XX,eq:CNOTCNOT}\tf{qc/wCNOT_02}
        \eqeqref{eq:XCNOT}\tf{qc/wCNOT_03} \\[0.5em]
        \eqeqref{eq:Xgadget}\tf{qc/wCNOT_04}
        \eqeqref{eq:XCNOT}\tf{qc/wCNOT_05} \\[0.5em]
        \eqeqref{eq:hh}\tf{qc/wCNOT_06} \\[0.5em]
        \eqeqrefcref{eq:HHCNOT,eq:hh}{def:shorthand}\tf{qc/wCNOT_08} \\[0.5em]
        \eqeqref{eq:z,eq:Zplus}\tf{qc/wCNOT_09}
        \eqeqref{eq:cZalphadef}\tf{qc/wCNOT_10} \\[0.5em]
        \eqeqref{eq:cZ2pi,eq:hh}\tf{qc/wCNOT_11}
    \end{gather*}
\end{proof}

\begin{proof}[Proof of \cref{eq:w} in $\catuni/\axuni$]
    \begin{gather*}
        \tf{qc/w_01}
        \eqeqref{eq:CNOTCNOT}\tf{qc/w_02}
        \eqeqref{}\tf{qc/w_03} \\[0.5em]
        \eqeqref{eq:hh}\tf{qc/w_04} \\[0.5em]
        \eqeqref{eq:hh,eq:HHCNOT}\tf{qc/w_05} \\[0.5em]
        \eqeqrefcref{eq:cZalphadef,eq:cz}{def:ctrl}\tf{qc/w_06} \\[0.5em]
        \eqeqref{eq:cZminuspi}\tf{qc/w_07} 
        \eqeqref{eq:ccZalphadef}\tf{qc/w_08} \\[0.5em]
        \eqeqref{eq:zn,eq:hh}\tf{qc/w_09}
    \end{gather*}
\end{proof}

\begin{proof}[Proof of \cref{eq:CNOTtrgtcom} in $\catuni/\axuni$]
    \begin{gather*}
        \tf{qc/CNOTtrgtcom_01}
        \eqeqref{eq:CNOTCNOT}\tf{qc/CNOTtrgtcom_02}
        \eqeqref{eq:w}\tf{qc/CNOTtrgtcom_03}
        \eqeqref{eq:CNOTCNOT}\tf{qc/CNOTtrgtcom_04}
    \end{gather*}
\end{proof}

\begin{proof}[Proof of \cref{eq:CNOTctrlcom} in $\catuni/\axuni$]
    \begin{gather*}
        \tf{qc/CNOTctrlcom_01}
        \eqeqref{eq:hh}\tf{qc/CNOTctrlcom_02}
        \eqeqref{eq:HHCNOT}\tf{qc/CNOTctrlcom_03}
        \eqeqref{eq:CNOTtrgtcom}\tf{qc/CNOTctrlcom_04} \\[0.5em]
        \eqeqref{eq:HHCNOT}\tf{qc/CNOTctrlcom_05}
        \eqeqref{eq:hh}\tf{qc/CNOTctrlcom_06}
    \end{gather*}
\end{proof}

While not easy to find, the above proofs are direct and simple applications of the axioms of $\axuni$. On the contrary, proving \labelcref{eq:huge2} requires more work and some non-trivial application of \labelcref{eq:e}. Fortunately, we may use the completeness of $\catuni/\axuni$ for one-qubit circuits (see \cref{th:onequbitcompleteness}), together with \cref{lem:abcidentity}.

\begin{proof}[Proof of \cref{eq:huge2} in $\catuni/\axuni$]
    We use the following derivation scheme where the \tf{qc/star} are shorthands for arbitrary one-qubit circuits, and where the \tf{qc/Z} and \tf{qc/X} are shorthands for some \tf{qc/Zalpha} and \tf{qc/Xalpha} for arbitrary $\alpha\in\R$. Notice that this uses the one-qubit completeness (\cref{th:onequbitcompleteness}), and that global phase gates are not represented as they can be included in the \tf{qc/star} gates.
    \begin{equation}\tag{$\diamond$}
        \begin{gathered}
            \tf{qc/huge2_help_01} \\[0.5em]
            \eqcref{lem:eulerdecomposition,th:onequbitcompleteness}\tf{qc/huge2_help_02} \\[0.5em]
            \eqeqref{eq:XCNOT}\tf{qc/huge2_help_03}
            \eqeqref{eq:Zgadget}\tf{qc/huge2_help_04} \\[0.5em]
            \eqcref{lem:eulerdecomposition,th:onequbitcompleteness}\tf{qc/huge2_help_05} \\[0.5em]
            \eqeqref{eq:ZCNOT}\tf{qc/huge2_help_06}
            \eqeqref{eq:Zgadget}\tf{qc/huge2_help_07} \\[0.5em]
            \eqeqref{eq:XCNOT,eq:CNOTCNOT}\tf{qc/huge2_help_08}
            \eqeqref{}\tf{qc/huge2_help_09}
        \end{gathered}
    \end{equation}
    Let $L$ and $R$ represent the left-hand-side and right-hand-side circuits of \cref{eq:huge2} respectively. Thanks to \cref{lem:qcunitary}, proving $\catuni/\axuni\vdash L=R$ is equivalent to proving $\catuni/\axuni\vdash L\seqop R^\dagger=\id{2}$, which is achieved as follows.
    \begin{gather*}
        L\seqop R^\dagger
        \eqcref{lem:qcunitary}\mtf{qc/huge2_01} \\[0.5em]
        \eqeqrefcref{eq:pplus,eq:p0}{def:shorthand}\mtf{qc/huge2_02} \\[0.5em]
        \eqeqrefcref{eq:hh,eq:HHCNOT}{def:shorthand}\mtf{qc/huge2_03} \\[0.5em]
        \eqeqref{eq:ZCNOT,eq:Zgadget}\mtf{qc/huge2_04} \\[0.5em]
        \overset{(\diamond)}{=}\mtf{qc/huge2_05}
        \eqcref{lem:qcunitary}\mtf{qc/huge2_06} \\[0.5em]
        \eqcref{lem:abcidentity,th:onequbitcompleteness}\mtf{qc/huge2_07} \\[0.5em]
        \eqeqref{eq:XCNOT,eq:Xplus,eq:X0}\mtf{qc/huge2_08}
        \eqeqref{eq:Z0,eq:CNOTCNOT}\mtf{qc/huge2_09}
        \eqeqrefcref{eq:hh}{lem:qcunitary}\mtf{qc/huge2_10}
    \end{gather*}
    Notice that \cref{lem:abcidentity} is applicable because, by soundness of \cref{eq:huge2}, we have the following semantical equality
    \begin{gather*}
        \intuni{\tf{qc/huge2_abc_01}}=\intuni{\tf{qc/huge2_abc_02}}
    \end{gather*}
    which implies $\intuni{\tf{qc/huge2_abc_03}}=\intuni{\tf{qc/huge2_abc_04}}=\idmat{2}$. Moreover, this yields $\alpha=x\pi=0$, which implies $x=0$.
\end{proof}

As \labelcref{eq:huge2,,eq:huge3} are in $\axold$ for the same reason, and as the proof of \labelcref{eq:huge2} is quite non-trivial, we may think that proving \labelcref{eq:huge3} would be even harder. Interestingly, it turns out that we can actually prove \labelcref{eq:huge3} using two applications of \labelcref{eq:huge2}. The resulting proof contains many steps, yet it only involves simple transformations.

\begin{proof}[Proof of \cref{eq:huge3} in $\catuni/\axuni$]
    \begin{gather*}
        \mtf{qc/huge3_01} \\[0.5em]
        \eqeqref{eq:w,eq:CNOTtrgtcom}\mtf{qc/huge3_02} \\[0.5em]
        \eqeqref{eq:CNOTCNOT,eq:bg}\mtf{qc/huge3_03} \\[0.5em]
        \eqeqref{eq:CNOTtrgtcom,eq:XCNOT}\mtf{qc/huge3_04} \\[0.5em]
        \eqeqref{eq:HHCNOT,eq:CNOTCNOT}\mtf{qc/huge3_05} \\[0.5em]
        \eqeqref{}\mtf{qc/huge3_06} \\[0.5em]
        \eqeqref{eq:XCNOT,eq:Xgadget}\mtf{qc/huge3_07} \\[0.5em]
        \eqeqref{eq:CNOTtrgtcom,eq:XCNOT}\mtf{qc/huge3_08} \\[0.5em]
        \eqeqref{eq:XCNOT,eq:Xgadget,eq:hh}\mtf{qc/huge3_09} \\[0.5em]
        \eqeqref{eq:huge2}\mtf{qc/huge3_10} \\[0.5em]
        \eqeqref{eq:hh,eq:HHCNOT}\mtf{qc/huge3_11} \\[0.5em]
        \eqeqref{eq:XCNOT,eq:Xgadget}\mtf{qc/huge3_12} \\[0.5em]
        \eqeqref{eq:CNOTtrgtcom}\mtf{qc/huge3_13} \\[0.5em]
        \eqeqref{eq:XCNOT,eq:Xgadget}\mtf{qc/huge3_14} \\[0.5em]
        \eqeqref{eq:CNOTtrgtcom,eq:XCNOT}\mtf{qc/huge3_15} \\[0.5em]
        \eqeqref{}\mtf{qc/huge3_16} \\[0.5em]
        \eqeqref{eq:CNOTCNOT,eq:HHCNOT}\mtf{qc/huge3_17} \\[0.5em]
        \eqeqref{eq:CNOTtrgtcom,eq:XCNOT}\mtf{qc/huge3_18} \\[0.5em]
        \eqeqref{eq:bg,eq:CNOTCNOT}\mtf{qc/huge3_19} \\[0.5em]
        \eqeqref{eq:w,eq:CNOTtrgtcom}\mtf{qc/huge3_20}
    \end{gather*}
\end{proof}

\nomenclature{$\axoldminuso$}{restricted old axiomatization of unitary quantum circuits}
\nomenclature{$\axunik{k}$}{restricted axiomatization of unitary quantum circuits}
The above proofs together with the completeness of $\catuni/\axuni$ for one-qubit circuits (see \cref{th:onequbitcompleteness}) imply that all axioms of $\axold$ except \labelcref{eq:on} are provable using the axioms of $\axuni$. This means that any derivation performed in $\catuni/\axold$ without using \labelcref{eq:on} can also be performed in $\catuni/\axuni$. In fact, we only used axioms of $\axuni$ involving at most three qubits (only \eqrefzn{2} has been used among all instances of \labelcref{eq:zn}). This is stated as the following theorem where $\axoldminuso$ denotes the set of all axioms of $\axold$ except \labelcref{eq:on}, and where $\axunik{3}$ denotes the subset of axioms of $\axuni$ involving at most three qubits.

\begin{theorem}\label{th:etoldsimulation}
    $\catuni/\axoldminuso\vdash C_1=C_2\implies\catuni/\axunik{3}\vdash C_1=C_2$.
\end{theorem}
\begin{proof}
    All axioms of $\axoldminuso$ are either axioms of $\axunik{3}$ or provable in $\catuni/\axunik{3}$. 
\end{proof}

\subsection{Properties of controlled gates}\label{sec:qc:ctrlproperties}

In the previous sections, we eliminated all axioms of $\axold$ that are not in $\axuni$ except \labelcref{eq:on}. This last axiom is, by far, the most intricate one as it involves 13 parametrized controlled gates. That is why eliminating \labelcref{eq:on} requires deep insight into the behavior of controlled gates. In this section we review such behavior by stating a certain number of properties as in the lemmas below. These properties have already been proved using $\catuni/\axoldminuso$ in \cite{completeness} and \cref{th:etoldsimulation} implies that we can use those lemmas as desired in $\catuni/\axunik{3}$. 

Additionally, we prove the equations of \cref{fig:ctrlidentities} in $\catuni/\axunik{3}$. In particular, \labelcref{eq:ctrlZaltdef,,eq:ctrlXaltdef} give self-contained definitions of controlled \tf{qc/Zalpha} and \tf{qc/Xalpha} gates (without using any \tf{qc/RXalpha}), and \labelcref{eq:ctrlRXaltdef} allows transforming any controlled gate of $\ctrlgateset$ into a controlled gate in $\ctrlnewgateset$.

\begin{figure}[t!]
    \begin{figurebox}\begin{center}
        \vspace{-1.5em}
        \hspace{-1em}\begin{subfigure}{4.2cm}
            \begin{equation}\label{eq:ctrlp0}
                \tf{qc/ctrlp0_left}=\tf{qc/ctrlp0_right}
            \end{equation}
        \end{subfigure}\hspace{2em}
        \begin{subfigure}{5.5cm}
            \begin{equation}\label{eq:ctrlpplus}
                \tf{qc/ctrlpplus_left}=\tf{qc/ctrlpplus_right}
            \end{equation}
        \end{subfigure}

        \hspace{-1em}\begin{subfigure}{4.4cm}
            \begin{equation}\label{eq:ctrlZ0}
                \tf{qc/ctrlZ0_left}=\tf{qc/ctrlZ0_right}
            \end{equation}
        \end{subfigure}\hspace{2em}
        \begin{subfigure}{6.5cm}
            \begin{equation}\label{eq:ctrlZplus}
                \tf{qc/ctrlZplus_left}=\tf{qc/ctrlZplus_right}
            \end{equation}
        \end{subfigure}

        \hspace{-1em}\begin{subfigure}{4.4cm}
            \begin{equation}\label{eq:ctrlX0}
                \tf{qc/ctrlX0_left}=\tf{qc/ctrlX0_right}
            \end{equation}
        \end{subfigure}\hspace{2em}
        \begin{subfigure}{6.5cm}
            \begin{equation}\label{eq:ctrlXplus}
                \tf{qc/ctrlXplus_left}=\tf{qc/ctrlXplus_right}
            \end{equation}
        \end{subfigure}

        \hspace{-1em}\begin{subfigure}{4.4cm}
            \begin{equation}\label{eq:ctrlRX0}
                \tf{qc/ctrlRX0_left}=\tf{qc/ctrlRX0_right}
            \end{equation}
        \end{subfigure}\hspace{2em}
        \begin{subfigure}{7cm}
            \begin{equation}\label{eq:ctrlRXplus}
                \tf{qc/ctrlRXplus_left}=\tf{qc/ctrlRXplus_right}
            \end{equation}
        \end{subfigure}

        \hspace{-1em}\begin{subfigure}{8cm}
            \begin{equation}\label{eq:ctrlZaltdef}
                \tf{qc/ctrlZaltdef_01}=\tf{qc/ctrlZaltdef_06}
            \end{equation}
        \end{subfigure}\hspace{0.5em}
        \begin{subfigure}{5.7cm}
            \begin{equation}\label{eq:ctrlXaltdef}
                \tf{qc/ctrlXaltdef_01}=\tf{qc/ctrlXaltdef_04}
            \end{equation}
        \end{subfigure}

        \hspace{-1em}\begin{subfigure}{5.8cm}
            \begin{equation}\label{eq:ctrlZCNOT}
                \tf{qc/ctrlZCNOT_01}=\tf{qc/ctrlZCNOT_04} 
            \end{equation}
        \end{subfigure}\hspace{1em}
        \begin{subfigure}{5.8cm}
            \begin{equation}\label{eq:ctrlXCNOT}
                \tf{qc/ctrlXCNOT_01}=\tf{qc/ctrlXCNOT_04} 
            \end{equation}
        \end{subfigure}

        \hspace{-1em}\begin{subfigure}{6.7cm}
            \begin{equation}\label{eq:ctrlZgadget}
                \tf{qc/ctrlZgadget_01}=\tf{qc/ctrlZgadget_04}
            \end{equation}
        \end{subfigure}\hspace{1em}
        \begin{subfigure}{6.7cm}
            \begin{equation}\label{eq:ctrlXgadget}
                \tf{qc/ctrlXgadget_01}=\tf{qc/ctrlXgadget_04}
            \end{equation}
        \end{subfigure}

        \hspace{-1em}\begin{subfigure}{6.7cm}
            \begin{equation}\label{eq:ctrlRXgadget}
                \tf{qc/ctrlRXgadget_01}=\tf{qc/ctrlRXgadget_04}
            \end{equation}
        \end{subfigure}\hspace{1em}
        \begin{subfigure}{6.1cm}
            \begin{equation}\label{eq:ctrlRXaltdef}
                \tf{qc/ctrlRXaltdef_01}=\tf{qc/ctrlRXaltdef_03}
            \end{equation}
        \end{subfigure}
    \end{center}\end{figurebox}
\caption{Some equations provable in $\catuni/\axunik{3}$. \label{fig:ctrlidentities}}
\end{figure}

\begin{lemma}\label{lem:ctrlswap}
    It is provable in $\catuni/\axunik{3}$ that control qubits can be swapped. This is illustrated by the following examples.
    \begin{gather*}
        \tf{qc/ctrlswap_ex1_left}=\tf{qc/ctrlswap_ex1_right} \hspace{3em}
        \tf{qc/ctrlswap_ex2_left}=\tf{qc/ctrlswap_ex2_right}
    \end{gather*}
\end{lemma}

\begin{lemma}\label{lem:ctrlbwremove}
    It is provable in $\catuni/\axunik{3}$ that combining a positive control and a negative control on the same qubit makes the evolution independent of this qubit. This is illustrated by the following examples.
    \begin{gather*}
        \tf{qc/ctrlbwremove_ex1_left}=\tf{qc/ctrlbwremove_ex1_right} \hspace{3em}
        \tf{qc/ctrlbwremove_ex2_left}=\tf{qc/ctrlbwremove_ex2_right}
    \end{gather*}
\end{lemma}

\begin{lemma}\label{lem:ctrlbwcommute}
    It is provable in $\catuni/\axunik{3}$ that positively controlled gates commute with negatively controlled gates (even if their target qubits are not the same). This is illustrated by the following examples.
    \begin{gather*}
        \tf{qc/ctrlbwcommute_ex1_left}=\tf{qc/ctrlbwcommute_ex1_right} \hspace{3em}
        \tf{qc/ctrlbwcommute_ex2_left}=\tf{qc/ctrlbwcommute_ex2_right}
    \end{gather*}
\end{lemma}

\begin{lemma}\label{lem:ctrlcontrolcommute}
    It is provable in $\catuni/\axunik{3}$ that two controlled gates commute when they only share control qubits.
    This is illustrated by the following examples.
    \begin{gather*}
        \tf{qc/ctrlcontrolcommute_ex1_left}=\tf{qc/ctrlcontrolcommute_ex1_right} \hspace{3em}
        \tf{qc/ctrlcontrolcommute_ex2_left}=\tf{qc/ctrlcontrolcommute_ex2_right}
    \end{gather*}
\end{lemma}

\begin{lemma}\label{lem:ctrlzlift}
    It is provable in $\catuni/\axunik{3}$ that the target qubit of a controlled \tf{qc/Zalpha} gate is equivalent to its control qubits. This is illustrated by the following examples.
    \begin{gather*}
        \tf{qc/ctrlzlift_ex1_left}=\tf{qc/ctrlzlift_ex1_right} \hspace{3em}
        \tf{qc/ctrlzlift_ex2_left}=\tf{qc/ctrlzlift_ex2_right}
    \end{gather*}
\end{lemma}

\begin{lemma}\label{lem:ctrlzzcommute}
    It is provable in $\catuni/\axunik{3}$ that any controlled \tf{qc/Zalpha} and \tf{qc/Zbeta} gates always commute. This is illustrated by the following examples.
    \begin{gather*}
        \tf{qc/ctrlzzcommute_ex1_left}=\tf{qc/ctrlzzcommute_ex1_right} \hspace{3em}
        \tf{qc/ctrlzzcommute_ex2_left}=\tf{qc/ctrlzzcommute_ex2_right}
    \end{gather*}
\end{lemma}

\begin{lemma}\label{lem:ctrlzothercommute}
    It is provable in $\catuni/\axunik{3}$ that a controlled \tf{qc/Zalpha} gate commutes with any controlled gate whose target qubit is neither a control nor the target qubit of the controlled \tf{qc/Zalpha} gate. This is illustrated by the following examples.
    \begin{gather*}
        \tf{qc/ctrlzothercommute_ex1_left}=\tf{qc/ctrlzothercommute_ex1_right} \hspace{3em}
        \tf{qc/ctrlzothercommute_ex2_left}=\tf{qc/ctrlzothercommute_ex2_right}
    \end{gather*}
\end{lemma}

Notice that, as stated in the following equation, \cref{lem:ctrlzothercommute} implies that controlled global phases commute with any sequence of controlled gates.
\begin{gather}\label{eq:ctrlpcommute}
    \tf{qc/ctrlpcommute_left}=\tf{qc/ctrlpcommute_right}
\end{gather}

\begin{proof}[Proof of \cref{lem:ctrlswap,lem:ctrlbwremove,lem:ctrlbwcommute,lem:ctrlcontrolcommute,lem:ctrlzlift,lem:ctrlzzcommute,lem:ctrlzothercommute,eq:ctrlp0,eq:ctrlZ0,eq:ctrlX0,eq:ctrlRX0,eq:ctrlpplus,eq:ctrlZplus,eq:ctrlXplus,eq:ctrlRXplus}]
    These properties have already been proved using the axioms of $\axoldminuso$ for gates in $\ctrloldgateset$ \cite{completeness}, and can be extended to gates in $\ctrlgateset$ (\tf{qc/Xalpha} being equal to \tf{qc/RXalpha} up to a global phase). Moreover, thanks to \cref{th:etoldsimulation}, this also holds using the axioms of $\axunik{3}$.
\end{proof}

\begin{proof}[Proof of \cref{eq:ctrlZaltdef} in $\catuni/\axunik{3}$]
    \begin{gather*}
        \tf{qc/ctrlZaltdef_01}
        \eqcref{def:ctrl}\tf{qc/ctrlZaltdef_02} \\[0.5em]
        \eqcref{def:ctrl}\tf{qc/ctrlZaltdef_03} \\[0.5em]
        \eqeqref{eq:hh,eq:HHCNOT}\tf{qc/ctrlZaltdef_04} \\[0.5em]
        \eqeqref{eq:ctrlp0,eq:ctrlpplus,eq:ctrlpcommute}\tf{qc/ctrlZaltdef_05} \\[0.5em]
        \eqcref{def:ctrl}\tf{qc/ctrlZaltdef_06}
    \end{gather*}
\end{proof}

\begin{proof}[Proof of \cref{eq:ctrlXaltdef} in $\catuni/\axunik{3}$]
    \begin{gather*}
        \tf{qc/ctrlXaltdef_01}
        \eqcref{def:ctrl}\tf{qc/ctrlXaltdef_02}
        \eqeqref{eq:hh}\tf{qc/ctrlXaltdef_03} \\[0.5em]
        \eqcref{def:ctrl}\tf{qc/ctrlXaltdef_04}
    \end{gather*}
\end{proof}

\begin{proof}[Proof of \cref{eq:ctrlRXaltdef} in $\catuni/\axunik{3}$]
    \begin{gather*}
        \tf{qc/ctrlRXaltdef_01}
        \eqeqref{eq:ctrlZ0,eq:ctrlZplus}\tf{qc/ctrlRXaltdef_02}
        \eqcref{def:ctrl}\tf{qc/ctrlRXaltdef_03}
    \end{gather*}
\end{proof}

\begin{proof}[Proof of \cref{eq:ctrlZCNOT} in $\catuni/\axunik{3}$]
    \begin{gather*}
        \tf{qc/ctrlZCNOT_01}
        \eqeqref{eq:CNOTcXpi}\tf{qc/ctrlZCNOT_02}
        \eqcref{lem:ctrlzothercommute}\tf{qc/ctrlZCNOT_03}
        \eqeqref{eq:CNOTcXpi}\tf{qc/ctrlZCNOT_04}
    \end{gather*}
\end{proof}

\begin{proof}[Proof of \cref{eq:ctrlXCNOT} in $\catuni/\axunik{3}$]
    \begin{gather*}
        \tf{qc/ctrlXCNOT_01}
        \eqeqref{eq:hh,eq:ctrlXaltdef,eq:HHCNOT}\tf{qc/ctrlXCNOT_02}
        \eqeqref{eq:ctrlZCNOT}\tf{qc/ctrlXCNOT_03} \\[0.5em]
        \eqeqref{eq:hh,eq:ctrlXaltdef,eq:HHCNOT}\tf{qc/ctrlXCNOT_04}
    \end{gather*}
\end{proof}

\begin{proof}[Proof of \cref{eq:ctrlZgadget} in $\catuni/\axunik{3}$]
    \begin{gather*}
        \tf{qc/ctrlZgadget_01}
        \eqeqref{}\tf{qc/ctrlZgadget_02}
        \eqeqref{eq:bg}\tf{qc/ctrlZgadget_03} \\[0.5em]
        \eqeqref{eq:ctrlZCNOT,eq:CNOTCNOT}\tf{qc/ctrlZgadget_04}
    \end{gather*}
\end{proof}

\begin{proof}[Proof of \cref{eq:ctrlXgadget} in $\catuni/\axunik{3}$]
    \begin{gather*}
        \tf{qc/ctrlXgadget_01}
        \eqeqref{eq:hh,eq:ctrlXaltdef,eq:HHCNOT}\tf{qc/ctrlXgadget_02}
        \eqeqref{eq:ctrlZgadget}\tf{qc/ctrlXgadget_03} \\[0.5em]
        \eqeqref{eq:hh,eq:ctrlXaltdef,eq:HHCNOT}\tf{qc/ctrlXgadget_04}
    \end{gather*}
\end{proof}

\begin{proof}[Proof of \cref{eq:ctrlRXgadget} in $\catuni/\axunik{3}$]
    \begin{gather*}
        \tf{qc/ctrlRXgadget_01}
        \eqeqrefcref{eq:ctrlRXaltdef}{def:ctrl}\tf{qc/ctrlRXgadget_02}
        \eqeqrefcref{eq:ctrlXgadget}{def:ctrl}\tf{qc/ctrlRXgadget_03} \\[0.5em]
        \eqeqrefcref{eq:ctrlRXaltdef}{def:ctrl}\tf{qc/ctrlRXgadget_04}
    \end{gather*}
\end{proof}

Furthermore, we show that $(\cdot)^\dagger$ and $\lambda^n(\cdot)$ interact as expected, namely that taking the adjoint of a controlled gate is provably the same as controlling the adjoint of this gate. This is stated as the following lemma.

\begin{lemma}\label{lem:ctrldagger}
    $\catuni/\axunik{3}\vdash\lambda^n(S)^\dagger=\lambda^n(S^\dagger)$ for any $S\in\ctrlgateset^*$.
\end{lemma}
\begin{proof}
    By induction on $S$, where the base case $S=\tf{qc/Zalpha}$ is proved as follows
    \begin{gather*}
        \left(\tf{qc/ctrlZdagger_01}\right)^\dagger
        \overset{\textup{\labelcref{eq:ctrlZaltdef}, \crefabbrev{lem:qcunitary} and IH}}{=}\tf{qc/ctrlZdagger_02} \\[0.5em]
        \eqeqrefcref{eq:ctrlZCNOT}{lem:ctrlzzcommute}\tf{qc/ctrlZdagger_03}
        \eqeqref{eq:ctrlZgadget}\tf{qc/ctrlZdagger_04} \\[0.5em]
        \eqeqref{eq:ctrlZCNOT}\tf{qc/ctrlZdagger_05}
        \eqeqref{eq:ctrlZgadget}\tf{qc/ctrlZdagger_06}
        \eqeqref{eq:ctrlZaltdef}\tf{qc/ctrlZdagger_07}
    \end{gather*}
    and where the other base cases follow directly using \labelcref{eq:ctrlXaltdef,,eq:ctrlRXaltdef} and \cref{lem:ctrlzothercommute}. The inductive case is proved as follows.
    \begin{gather*}
        \lambda^n(S_1\seqop S_2)^\dagger
        \eqcref{def:ctrl}(\lambda^n(S_1)\seqop\lambda^n(S_2))^\dagger
        \eqcref{lem:qcunitary}\lambda^n(S_2)^\dagger\seqop\lambda^n(S_1)^\dagger
        \eqihref\lambda^n(S_2^\dagger)\seqop\lambda^n(S_1^\dagger) \\
        \eqcref{def:ctrl}\lambda^n(S_2^\dagger\seqop S_1^\dagger)
        \eqcref{lem:qcunitary}\lambda^n((S_1\seqop S_2)^\dagger)
    \end{gather*}
\end{proof}

So far, all properties of controlled gates have been proved in $\axunik{3}$, meaning without using \labelcref{eq:zn}. It turns out that $\axunik{3}$ is not enough to prove some equations such as the periodicity of the parametrized controlled gates, which requires using \labelcref{eq:zn}. In particular, the equations depicted in \cref{fig:ctrlperiodicity} are provable in $\catuni/\axuni$ but not in $\catuni/\axunik{3}$.

\begin{figure}[t!]
    \begin{figurebox}\begin{center}
        \vspace{-1.5em}
        \hspace{-1em}\begin{subfigure}{4.2cm}
            \begin{equation}\label{eq:ctrlp2pi}
                \tf{qc/ctrlp2pi_01}=\tf{qc/ctrlp2pi_02}
            \end{equation}
        \end{subfigure}\hspace{1em}
        \begin{subfigure}{4.3cm}
            \begin{equation}\label{eq:ctrlX2pi}
                \tf{qc/ctrlX2pi_01}=\tf{qc/ctrlX2pi_04}
            \end{equation}
        \end{subfigure}\hspace{1em}
        \begin{subfigure}{4.5cm}
            \begin{equation}\label{eq:ctrlRX4pi}
                \tf{qc/ctrlRX4pi_01}=\tf{qc/ctrlRX4pi_07}
            \end{equation}
        \end{subfigure}
    \end{center}\end{figurebox}
\caption{Some equations provable in $\catuni/\axuni$. \label{fig:ctrlperiodicity}}
\end{figure}

\begin{proof}[Proof of \cref{eq:ctrlp2pi} in $\catuni/\axuni$]
    \begin{gather*}
        \tf{qc/ctrlp2pi_01}
        \eqeqrefcref{eq:p,eq:z,eq:zn}{def:ctrl}\tf{qc/ctrlp2pi_02}
    \end{gather*}
\end{proof}

\begin{proof}[Proof of \cref{eq:ctrlX2pi} in $\catuni/\axuni$]
    \begin{gather*}
        \tf{qc/ctrlX2pi_01}
        \eqeqref{eq:ctrlXaltdef}\tf{qc/ctrlX2pi_02}
        \eqeqref{eq:z,eq:zn}\tf{qc/ctrlX2pi_03}
        \eqeqref{eq:hh}\tf{qc/ctrlX2pi_04}
    \end{gather*}
\end{proof}

\begin{proof}[Proof of \cref{eq:ctrlRX4pi} in $\catuni/\axuni$]
    \begin{gather*}
        \tf{qc/ctrlRX4pi_01}
        \eqeqref{eq:ctrlRXaltdef}\tf{qc/ctrlRX4pi_02}
        \eqeqref{eq:ctrlXplus}\tf{qc/ctrlRX4pi_03}
        \eqeqref{eq:ctrlX2pi}\tf{qc/ctrlRX4pi_04} \\[0.5em]
        \eqeqref{eq:ctrlp2pi}\tf{qc/ctrlRX4pi_05}
        \eqeqref{eq:ctrlpplus}\tf{qc/ctrlRX4pi_06}
        \eqeqref{eq:ctrlp0}\tf{qc/ctrlRX4pi_07}
    \end{gather*}
\end{proof}

\subsection{Controlled one-qubit completeness}\label{sec:qc:controlledonequbitcompleteness}

\nomenclature{$\lambda^n(\ctrlgateset^*)$}{subclass of $n$-controlled one-qubit unitary quantum circuits}
Given $n\in\N$, the unitary quantum circuits of the form $\lambda^n(S)$ for some $S\in\ctrlgateset^*$ form the subclass of \emph{$n$-controlled one-qubit unitary quantum circuits}, denoted $\lambda^n(\ctrlgateset^*)$. Notice that $\lambda^n(\ctrlgateset^*)$ is closed under sequential composition because $\lambda^n(S_1\seqop S_2)\defeq\lambda^n(S_1)\seqop\lambda^n(S_2)$ holds by definition (see \cref{def:ctrl}).

In this section, we generalize the completeness result for the subclass of one-qubit unitary quantum circuits $\catuni(1,1)$ (see \cref{th:onequbitcompleteness}) to the subclass of all controlled one-qubit unitary quantum circuits $\cup_{n\in\N}\lambda^{n}(\ctrlgateset^*)$. That is, we prove that for any $n\in\N$ and any $\lambda^n(S_1),\lambda^n(S_2)\in\lambda^{n}(\ctrlgateset^*)$ we have 
\begin{gather*}
    \intuni{\lambda^n(S_1)}=\intuni{\lambda^n(S_2)}\implies\catuni/\axuni\vdash\lambda^n(S_1)=\lambda^n(S_2).
\end{gather*}

The following equations \eqrefen{n}, parametrized by $n\in\N$, represent the $n$-controlled version of \labelcref{eq:e}. Each involves $n+1$ qubits, where the last qubit is controlled by the first $n$ qubits, and where the parameters $\beta_0,\beta_1,\beta_2,\beta_3$ are computed as in \labelcref{eq:e} (see \cref{def:eulermap}).
\begin{gather}\label{eq:en}\tag{$\textup{e}_n$}
    \tf{qc/ctrleuler_left}=\tf{qc/ctrleuler_right}
\end{gather}

\nomenclature{$\axuniplusen{n}$}{augmented axiomatization of unitary quantum circuits}
Given $n\in\N$, let $\axuniplusen{n}$ be the axiomatization $\axuni$ augmented by \eqrefen{n}. With a slight abuse of notation, we have $\axuniplusen{0}=\axuni$ because \eqrefen{0} exactly corresponds to \labelcref{eq:e}. 

As a first step, we prove that $\catuni/\axuniplusen{n}$ is complete for the subclass $\lambda^n(\ctrlgateset^*)$. To do so, we extend the normalization procedure of \cref{lem:qcnfexistence} to controlled gates. This is not trivial at all as controlled gates are defined inductively and contain a huge number of generators (see \cref{def:ctrl}). In particular, this amounts to proving the controlled versions of many equations (see \cref{sec:qc:ctrlproperties}).

\begin{lemma}\label{lem:ctrlnf}
    Given $S\in\ctrlgateset^*$, there exists $N=\tf{qc/ctrlnflemma}\in\ctrlgateset^*$ such that $\short(N)$ is the normal form of $\short(S)$; moreover $N$ is unique and
    \begin{gather*}
        \catuni/\axuniplusen{n}\vdash\tf{qc/ctrlnflemma_left}=\tf{qc/ctrlnflemma_right}.
    \end{gather*}
\end{lemma}
\begin{proof}
    \cref{lem:qcnfexistence,lem:qcnfuniqueness} prove the statement for $n=0$. To prove the general case $n\in\N$, first we transform $\lambda^n(S)$ into $\lambda^n(S')$ for some $S'\in\ctrlnewgateset^*$ using \labelcref{eq:ctrlRXaltdef}. Then, we generalize the normalization procedure explained in \cref{lem:qcnfexistence} to controlled gates. This amounts to proving the controlled versions of all involved equations, namely \labelcref{eq:p0,,eq:Z0,,eq:X0,,eq:p,,eq:pplus,,eq:z,,eq:Zplus,,eq:Xplus,,eq:e}, which is done in \cref{sec:qc:ctrlproperties} (except \labelcref{eq:e} which corresponds to \labelcref{eq:en}). Notice that, compared to \cref{lem:qcnfexistence}, we additionally have to extensively use \labelcref{eq:ctrlpcommute} to commute the controlled global phases.
\end{proof}

\begin{proposition}\label{prop:controlledonequbitcompleteness}
    $\catuni/\axuniplusen{n}$ is complete for $\lambda^n(\ctrlgateset^*)$.
\end{proposition}
\begin{proof}
    \cref{lem:ctrlnf} is a generalization of \cref{lem:qcnfexistence,lem:qcnfuniqueness} and proves existence and uniqueness of a normal form in $\lambda^n(\ctrlgateset^*)$. Then, if $\lambda^n(S_1),\lambda^n(S_2)\in\lambda^n(\ctrlgateset^*)$ are such that $\intuni{\lambda^n(S_1)}=\intuni{\lambda^n(S_2)}$, then they admit the same normal form $\lambda^n(N)$ while satisfying $\catuni/\axuniplusen{n}\vdash \lambda^n(S_1)=\lambda^n(N)=\lambda^n(S_2)$.
\end{proof}

In order to lift the completeness of $\catuni/\axuniplusen{n}$ to $\catuni/\axuni$, it remains to prove that \eqrefen{n} is provable in $\catuni/\axuni$ for any $n\in\N$. To do so, we prove that $\catuni/\axuniplusen{n}$ is complete for the subclass $\lambda^{n+1}(\ctrlgateset^*)$, which implies, in particular, that \eqrefen{n+1} is provable in $\catuni/\axuniplusen{n}$. Interestingly, this uses \cref{lem:abcidentity} and follows a similar proof technique to the one used to prove \labelcref{eq:huge2} (see \cref{sec:qc:removingaxioms}). The following lemma is based on the ABC decomposition of one-qubit unitaries (see \cref{lem:abcunitary}) and explains how to provably decompose $(n+1)$-controlled gates in $\catuni/\axuniplusen{n}$.

\begin{lemma}\label{lem:ctrlabc}
    For any $S\in\ctrlgateset^*$, there exist $\alpha\in\R$ and $A,B,C\in\ctrlgateset^*$ such that
    \begin{gather*}
        \catuni/\axuniplusen{n}\vdash\tf{qc/ctrlreducelemma_left}=\tf{qc/ctrlreducelemma_right}.
    \end{gather*}
\end{lemma}
\begin{proof}
    Assume w.l.o.g. that $S\in\ctrlnewgateset^*$ (if not, just apply \labelcref{eq:ctrlRXaltdef}). Then, we proceed by induction on $S$. The case $S=\tf{qc/idpalpha}$ is proved using \labelcref{eq:CNOTCNOT}. The case $S=\tf{qc/Zalpha}$ is proved using \labelcref{eq:ctrlZaltdef}. The case $S=\tf{qc/Xalpha}$ is proved as follows, where we write \tf{qc/bwcontrol} to represent the composition of all control sequences containing at least one negative control.
    \begin{gather*}
        \tf{qc/ctrlreducelemmaXcase_01}
        \eqeqref{eq:ctrlXaltdef}\tf{qc/ctrlreducelemmaXcase_02}
        \eqeqref{eq:ctrlZaltdef}\tf{qc/ctrlreducelemmaXcase_03} \\[0.5em]
        \eqeqref{eq:hh,eq:ctrlXaltdef}\tf{qc/ctrlreducelemmaXcase_04} \\[0.5em]
        \eqeqref{eq:cz,eq:ctrlZaltdef}\tf{qc/ctrlreducelemmaXcase_05} \\[0.5em]
        \eqcref{lem:ctrlbwremove}\tf{qc/ctrlreducelemmaXcase_06} \\[0.5em]
        \eqeqrefcref{eq:XX,eq:ctrlZplus,eq:zn}{lem:ctrlbwcommute}\tf{qc/ctrlreducelemmaXcase_07} \\[0.5em]
        \eqeqref{eq:ctrlZaltdef}\tf{qc/ctrlreducelemmaXcase_08} \\[0.5em]
        \eqeqrefcref{eq:ctrlZCNOT,eq:ctrlZplus}{lem:ctrlzothercommute}\tf{qc/ctrlreducelemmaXcase_09} \\[0.5em]
        \eqeqrefcref{eq:ctrlZgadget,eq:ctrlZCNOT}{lem:ctrlzzcommute}\tf{qc/ctrlreducelemmaXcase_10} \\[0.5em]
        \eqeqref{eq:ctrlXCNOT,eq:CNOTCNOT}\tf{qc/ctrlreducelemmaXcase_11}
    \end{gather*}
    Finally, the case $S=S_1\seqop S_2$ is proved using the induction hypothesis together with the following derivation scheme (which is a generalization of the proof of \labelcref{eq:huge2}, see \cref{sec:qc:removingaxioms}) where the \tf{qc/star} are shorthands for some elements of $\ctrlgateset^*$, and where the \tf{qc/phase}, \tf{qc/Z} and \tf{qc/X} are shorthands for some \tf{qc/idpalpha}, \tf{qc/Zalpha} and \tf{qc/Xalpha} with arbitrary parameters $\alpha\in\R$.
    \begin{gather*}
        \tf{qc/ctrlreducelemma_03} \\[0.5em]
        \eqcref{prop:controlledonequbitcompleteness}\tf{qc/ctrlreducelemma_04} \\[0.5em]
        \eqeqref{eq:ctrlpcommute}\tf{qc/ctrlreducelemma_05} \\[0.5em]
        \eqeqref{eq:ctrlXCNOT}\tf{qc/ctrlreducelemma_06} \\[0.5em]
        \eqcref{prop:controlledonequbitcompleteness}\tf{qc/ctrlreducelemma_07} \\[0.5em]
        \eqeqref{eq:ctrlpcommute}\tf{qc/ctrlreducelemma_08} \\[0.5em]
        \eqeqref{eq:ctrlZgadget}\tf{qc/ctrlreducelemma_09}
        \eqeqref{eq:ctrlZCNOT}\tf{qc/ctrlreducelemma_10} \\[0.5em]
        \eqeqref{eq:ctrlZgadget}\tf{qc/ctrlreducelemma_11}
        \eqeqref{eq:ctrlXCNOT}\tf{qc/ctrlreducelemma_12} \\[0.5em]
        \eqeqref{eq:CNOTCNOT}\tf{qc/ctrlreducelemma_13}
    \end{gather*}
\end{proof}

\begin{proposition}\label{prop:controlledonequbitcompletenessinduction}
    $\catuni/\axuniplusen{n}$ is complete for $\lambda^{n+1}(\ctrlgateset^*)$.
\end{proposition}
\begin{proof}
    First we prove
    \begin{gather*}\tag{$\diamond$}
        \intuni{\lambda^{n+1}(S)}=\idmat{2^{n+2}}
        \implies
        \catuni/\axuniplusen{n}\vdash\lambda^{n+1}(S)=\id{n+2}
    \end{gather*}
    using \cref{lem:abcidentity} in the following derivation.
    \begin{gather*}
        \tf{qc/ctrlidentitylemma_01}
        \eqcref{lem:ctrlabc}\tf{qc/ctrlidentitylemma_02} \\[0.5em]
        \eqcref{lem:qcunitary,lem:ctrldagger}\tf{qc/ctrlidentitylemma_03} \\[0.5em]
        \eqcref{lem:ctrlcontrolcommute}\tf{qc/ctrlidentitylemma_04} \\[0.5em]
        \eqcref{lem:abcidentity,prop:controlledonequbitcompleteness}\tf{qc/ctrlidentitylemma_05} \\[0.5em]
        \eqeqrefcref{eq:ctrlpplus,eq:ctrlp0}{lem:ctrlzothercommute}\tf{qc/ctrlidentitylemma_06} \\[0.5em]
        \eqeqref{eq:ctrlXCNOT,eq:ctrlXplus,eq:ctrlX0}\tf{qc/ctrlidentitylemma_07} \\[0.5em]
        \eqeqref{eq:z,eq:zn,eq:ctrlZplus}\tf{qc/ctrlidentitylemma_08} \\[0.5em]
        \eqeqref{eq:ctrlZaltdef}\tf{qc/ctrlidentitylemma_09}
        \eqeqref{eq:z,eq:zn,eq:ctrlZ0}\tf{qc/ctrlidentitylemma_10}
        \eqcref{lem:qcunitary,lem:ctrldagger}\tf{qc/ctrlidentitylemma_11}
    \end{gather*}

    Finally, given $\lambda^{n+1}(S_1),\lambda^{n+1}(S_2)\in\lambda^{n+1}(\ctrlgateset^*)$ such that $\intuni{\lambda^{n+1}(S_1)}=\intuni{\lambda^{n+1}(S_2)}$, we have $\intuni{\lambda^{n+1}(S_1\seqop S_2^\dagger)}=\idmat{2^{n+2}}$ and completeness is proved as follows.
    \begin{gather*}
        \catuni/\axuniplusen{n}\vdash\lambda^{n+1}(S_1)
        \eqcref{lem:qcunitary}\lambda^{n+1}(S_1)\seqop(\lambda^{n+1}(S_2))^\dagger\seqop\lambda^{n+1}(S_2) \\
        \eqcref{lem:ctrldagger}\lambda^{n+1}(S_1)\seqop\lambda^{n+1}(S_2^\dagger)\seqop\lambda^{n+1}(S_2)
        =\lambda^{n+1}(S_1\seqop S_2^\dagger)\seqop\lambda^{n+1}(S_2)
        \overset{(\diamond)}{=}\lambda^{n+1}(S_2)
    \end{gather*}
\end{proof}

\begin{corollary}\label{cor:ctrleuler}
    \eqrefen{n} is provable in $\catuni/\axuni$ for any $n\in\N$.
\end{corollary}
\begin{proof}
    By induction on $n$. The base case $n=0$ is trivial because \eqrefen{0} exactly corresponds to \labelcref{eq:e}, which is an axiom of $\axuni$. Suppose \eqrefen{n} is provable in $\catuni/\axuni$, then \cref{prop:controlledonequbitcompletenessinduction} implies that \eqrefen{n+1} is also provable.
\end{proof}

\begin{theorem}\label{th:controlledonequbitcompleteness}
    $\catuni/\axuni$ is complete for $\cup_{n\in\N}\lambda^{n}(\ctrlgateset^*)$.
\end{theorem}
\begin{proof}
    Direct consequence of \cref{prop:controlledonequbitcompleteness,cor:ctrleuler}.
\end{proof}

\cref{th:controlledonequbitcompleteness} is very powerful and can be directly used to perform big rewriting steps. Indeed, it allows transforming any circuit of the form $\lambda^n(S)$ for some $S\in\ctrlgateset^*$ into a circuit $\lambda^n(S')$ where $S'\in\ctrlgateset^*$ satisfies $\intuni{\short(S)}=\intuni{\short(S')}$. In particular, this will prove very useful for eliminating the last equation \labelcref{eq:on}.

\subsection{Eliminating the last axiom}

We are finally ready to prove the completeness of $\catuni/\axuni$ for the whole language. In the previous sections we proved that all axioms of $\axold$ except \labelcref{eq:on} are provable using the axioms of $\axuni$, and we established various results about the behavior of controlled gates. It remains to  prove \labelcref{eq:on} in $\catuni/\axuni$. To do so, we need to investigate where this axiom comes from and what it has been used for.

\index{optical circuit}
\index{phase-shifter}
\index{beam-splitter}
\nomenclature{$\catlopp$}{PROP of optical circuits}
As already mentioned, the original completeness result has been proved using an encoding/decoding procedure between optical circuits and quantum circuits \cite{completeness}. Just as quantum circuits, optical circuits form a quantum graphical language $\catlopp$ defined as the freely generated PROP whose generators are
\begin{gather*}
    \tf{qc/phaseshifter}:1\to 1
    \hspace{2em}\text{and}\hspace{2em}
    \tf{qc/beamsplitter}:2\to 2
\end{gather*}
respectively called \emph{phase-shifter} and \emph{beam-splitter}. The main difference between quantum circuits and optical circuits is that they do not share the same monoidal structure, meaning that their parallel compositions differ: $\catuni$ uses the tensor product $\parop$ whereas $\catlopp$ uses the direct sum $\dirop$. In particular, this means that an optical circuit $C:n\to n$ is interpreted as a unitary map $\intlopp{C}:\C^{n}\to\C^{n}$ (compared to $\intuni{C}:\C^{2^n}\to\C^{2^n}$ in the case of quantum circuits). 

\nomenclature{$\axlopp$}{axiomatization of LOPP}
An axiomatization $\axlopp$ making $\catlopp/\axlopp$ complete has been introduced in \cite{lov}, and then simplified in \cite{heurtellopp}. This completeness result relies on a normal form together with a normalization procedure. The completeness of $\catuni/\axold$ has been established with an encoding/decoding procedure proving that any rewrite performed in $\catlopp/\axlopp$ can be translated into a rewrite performed in $\catuni/\axold$. The structural difference between the two graphical languages makes this process very tedious, the main step being to decode each axiom of $\axlopp$. In particular the axiom \labelcref{eq:lov} in $\axlopp$ has directly been decoded as the axiom \labelcref{eq:on} in $\axold$.
\begin{gather}
    \tf{qc/lov_old_left}=\tf{qc/lov_old_right} \label{eq:lov}\tag{$\textup{lov}$} \\[0.5em]
    \mtf{qc/on_left}=\mtf{qc/on_right} \tag{$\textup{o}_n$}
\end{gather}
It has been shown in \cite{heurtellopp} that the axiom \labelcref{eq:lov} can actually be replaced by the following axiom \labelcref{eq:lovprime}, which is decoded as \labelcref{eq:onprime}.
\begin{gather}
    \tf{qc/lov_new_left}=\tf{qc/lov_new_right}\label{eq:lovprime}\tag{$\textup{lov}'$} \\[0.5em]
    \tf{qc/onzfree_left}=\tf{qc/onzfree_right}\label{eq:onprime}\tag{$\textup{o}_n'$}
\end{gather}
Then, in order to replace \labelcref{eq:on} by \labelcref{eq:onprime} in $\axold$, we need to identify all the equations that have been proved using \labelcref{eq:on} in the original proof of completeness of $\catuni/\axold$. Fortunately, there are only two such equations, namely \labelcref{eq:zn,,eq:ctrleoldn}. Then, if $\axold'$ denotes the axiomatization $\axold$ where \labelcref{eq:on} is replaced by \labelcref{eq:onprime,,eq:zn,,eq:ctrleoldn}, then $\catuni/\axold'$ is complete.
\begin{gather}\label{eq:ctrleoldn}
    \tf{qc/ctrleulerold_left}=\tf{qc/ctrleulerold_right}
\end{gather}

Notice that \labelcref{eq:zn} is directly an axiom of $\axuni$, and that \labelcref{eq:ctrleoldn} is provable in $\catuni/\axuni$ using \cref{th:controlledonequbitcompleteness}. Hence, for our purpose, namely proving the completeness of $\catuni/\axuni$, it only remains to prove \labelcref{eq:onprime}.

\begin{proof}[Proof of \cref{eq:onprime} in $\catuni/\axuni$]
    \begin{gather*}
        \mtf{qc/onzfree_01} \\[0.5em]
        \eqcref{def:ctrl,lem:ctrlswap}\mtf{qc/onzfree_02} \\[0.5em]
        \eqeqref{eq:ctrlRXgadget}\mtf{qc/onzfree_03} \\[0.5em]
        \eqeqref{eq:ctrlRXaltdef,eq:ctrlXCNOT}\mtf{qc/onzfree_04} \\[0.5em]
        \eqeqref{eq:HHCNOT,eq:CNOTCNOT}\mtf{qc/onzfree_05} \\[0.5em]
        \eqcref{lem:ctrlcontrolcommute}\mtf{qc/onzfree_06} \\[0.5em]
        \eqeqrefcref{eq:ctrlRXaltdef,eq:ctrlXaltdef,eq:ctrlpplus,eq:ctrlp0}{lem:ctrlzothercommute}\mtf{qc/onzfree_08} \\[0.5em]
        \eqcref{th:controlledonequbitcompleteness}\mtf{qc/onzfree_09} \\[0.5em]
        \eqeqrefcref{eq:ctrlpplus,eq:ctrlp0}{lem:ctrlzothercommute}\mtf{qc/onzfree_10} \\[-0.2em]
        \eqeqrefstackcref{eq:ctrlRXaltdef,eq:ctrlXaltdef,eq:ctrlpplus,eq:ctrlp0}{lem:ctrlzothercommute}\mtf{qc/onzfree_11} \\[0.5em]
        \eqcref{lem:ctrlcontrolcommute}\mtf{qc/onzfree_12} \\[0.5em]
        \eqeqref{eq:HHCNOT,eq:hh}\mtf{qc/onzfree_13} \\[0.5em]
        \eqeqref{eq:CNOTCNOT,eq:HHCNOT}\mtf{qc/onzfree_14} \\[0.5em]
        \eqeqref{eq:ctrlRXaltdef,eq:ctrlXCNOT}\mtf{qc/onzfree_15} \\[0.5em]
        \eqeqref{eq:ctrlRXgadget}\mtf{qc/onzfree_16} \\[0.5em]
        \eqcref{def:ctrl,lem:ctrlswap}\mtf{qc/onzfree_17}
    \end{gather*}
\end{proof}

\begin{remark}\label{rem:parametersdonotmatter}
    The relations between the parameters in \labelcref{eq:on,,eq:onprime} could have been defined with a map as in \labelcref{eq:e}. For instance, the relations of \labelcref{eq:onprime} can be made explicit with $\euler(\nicefrac{\gamma_1}{2},-\nicefrac{\gamma_3}{2},\nicefrac{\gamma_4}{2})=(\delta_0,-\nicefrac{\delta_3}{2},\nicefrac{\delta_4}{2},-\nicefrac{\delta_6}{2})$ for some $\delta_0\in\R$. Nevertheless, these relations do not matter as we proved \labelcref{eq:onprime} whenever it is sound according to $\intuni{\cdot}$. In other words, by invoking \cref{th:controlledonequbitcompleteness} in the proof of \labelcref{eq:onprime}, we proved all possible instances of \labelcref{eq:onprime}, no matter which ones are in $\axold'$.
\end{remark}

\begin{theorem}\label{th:qccompleteness}
    $\catuni/\axuni$ is complete.
\end{theorem}
\begin{proof}
    $\catuni/\axold'$ is complete and all axioms of $\axold'$ are provable in $\catuni/\axuni$.
\end{proof}

An alternative way of proving the completeness of $\catuni/\axuni$ is to directly prove \labelcref{eq:on} in $\catuni/\axuni$, which has been done in \cite[Proposition~3.10]{minimality}. In some sense, this would yield a more self-contained proof. However, in this thesis, we proposed a new proof to emphasize that \labelcref{eq:on} is just a residue of the translation between quantum circuits and optical circuits and that it is not particularly useful on its own.

\section{Minimality}\label{sec:qc:minimality}

In this section, we show that the axiomatization $\axuni$ is \emph{minimal}, meaning that its axioms are independent and none can be removed without losing completeness.

\begin{definition}[minimality]
    \index{minimality}
    Given a complete graphical language $\cat{P}/\ax$, we say that $\ax$ is \emph{minimal} when each of its axioms is necessary, meaning that for any strict subset of axioms $\axbot\subset\ax$, the graphical language $\cat{P}/\axbot$ is not complete.
\end{definition}

\subsection{Isolating interpretations}

\index{isolating interpretation}
Given a graphical language $\cat{PROP}_\sig/\ax$ and an interpretation $\intexample{\cdot}:\cat{PROP}_\sig\to\cat{S}$, we say that an equation $C_1=C_2$ \emph{respects} $\intexample{\cdot}$ when $\intexample{C_1}=\intexample{C_2}$ and we say that $C_1=C_2$ \emph{violates} $\intexample{\cdot}$ when $\intexample{C_1}\ne\intexample{C_2}$.

One way to prove that an axiom $(\textup{a})$ is necessary in an axiomatization $\ax$ is to find an \emph{isolating interpretation} that excludes this axiom. More precisely, if we manage to find a PROP $\cat{S}$ and a PROP functor $\intexample{\cdot}:\cat{PROP}_\sig\to \cat{S}$ such that the axiom $(\textup{a})$ violates $\intexample{\cdot}$ whereas all other axioms respect it, then $(\textup{a})$ is necessary and we say that $\intexample{\cdot}$ \emph{isolates} $(\textup{a})$. Indeed, any rewrite sequence that does not use $(\textup{a})$ would preserve $\intexample{\cdot}$. Notice that, if every generator $g\in\sig$ is an endomorphism, i.e.~$\dom(g)=\cod(g)$, and we want to isolate an axiom involving $n$ qubits, then we only have to check that the isolating interpretation $\intexample{\cdot}$ is respected by all other axioms involving at most $n$ qubits. Indeed, only these axioms can be used to rewrite circuits acting on $n$ qubits.

Notice that $\cat{S}$ can be anything. Very often, it is not necessary for $\cat{S}$ to be formally defined as a PROP. Rather, we can simply define the isolating interpretation directly on terms with a map $\intexample{\cdot}:\terms{\sig}\to S$ where $S$ is a set. In this case, we additionally have to check that all coherence laws (see \cref{fig:coherencelawsprop}) respect $\intexample{\cdot}$ and that $\intexample{\cdot}$ is preserved under context, meaning
\begin{gather*}
    \intexample{t_1}=\intexample{t_2} \implies \intexample{K[t_1]}=\intexample{K[t_2]}
\end{gather*}
for any terms $t_1,t_2:n\to m\in\terms{\sig}$ and any context $K[\cdot]\in\contexts{\terms{\sig}}{n,m}$.

As stated in the following lemmas, each axiom of $\axuni$ except \labelcref{eq:e,,eq:zn} can be proved necessary with a simple isolating interpretation with a very intuitive meaning and where $S=\{0,1\}$. In fact, the isolating interpretations used for \labelcref{eq:p,,eq:pplus,,eq:hh,,eq:cx} witness the presence of certain generators, while  the isolating interpretations used for \labelcref{eq:z,,eq:h,,eq:bg,,eq:cz} witness the parity of the number of certain generators.

\begin{lemma}\label{lem:necessityp}
    \nomenclature{$\intalt{\cdot}{eq:p}$}{isolating interpretation for \labelcref{eq:p}}
    \labelcref{eq:p} is necessary in $\axuni$.
\end{lemma}
\begin{proof}
    Let $\intalt{\cdot}{eq:p}:\terms{\siguni}\to\{0,1\}$ be the interpretation inductively defined as
    \begin{gather*}
        \intalt{C_1\seqop C_2}{eq:p}\defeq\intalt{C_1\parop C_2}{eq:p}\defeq\max\left(\intalt{C_1}{eq:p},\intalt{C_2}{eq:p}\right), \hspace{2em}
        \intalt{\tf{qc/palpha}}{eq:p}\defeq1, \\[0.5em]
        \intalt{g}{eq:p}\defeq0 \;\text{for any other generator}\;g.
    \end{gather*}
    Intuitively, we have $\intalt{C}{eq:p}=1$ iff there are some global phase gates in $C$. Then, \labelcref{eq:p} violates $\intalt{\cdot}{eq:p}$ whereas \labelcref{eq:pplus} (the only other axiom involving $0$ qubits) as well as all the coherence laws respect it. Hence, $\intalt{\cdot}{eq:p}$ isolates \labelcref{eq:p}.
\end{proof}

\begin{lemma}\label{lem:necessitypplus}
    \nomenclature{$\intalt{\cdot}{eq:pplus}_{x}$}{isolating interpretation for \labelcref{eq:pplus}}
    \labelcref{eq:pplus} is necessary in $\axuni$.
\end{lemma}
\begin{proof}
    Given $x\in\R\backslash\{0,2\pi\}$, let $\intalt{\cdot}{eq:pplus}_{x}:\terms{\siguni}\to\{0,1\}$ be the interpretation inductively defined as
    \begin{gather*}
        \intalt{C_1\seqop C_2}{eq:pplus}_{\smash{x}}\defeq\intalt{C_1\parop C_2}{eq:pplus}_{\smash{x}}\defeq\max\left(\intalt{C_1}{eq:pplus}_{\smash{x}},\intalt{C_2}{eq:pplus}_{\smash{x}}\right), \hspace{2em}
        \intalt{\tf{qc/palpha}}{eq:pplus}_{\smash{x}}\defeq\begin{cases}
            1 & \text{if}\,\alpha=x \\
            0 & \text{otherwise}
        \end{cases}, \\[0em]
        \intalt{g}{eq:pplus}_{\smash{x}}\defeq0 \;\text{for any other generator}\;g.
    \end{gather*}
    Intuitively, we have $\intalt{C}{eq:pplus}_{\smash{x}}=1$ iff there are some \tf{qc/px} gates in $C$. Then, the instances of \labelcref{eq:pplus} containing the parameter $x$ on only one side violate $\intalt{\cdot}{eq:pplus}_{\smash{x}}$ whereas \labelcref{eq:p} and all other instances of \labelcref{eq:pplus} as well as all the coherence laws respect it. Hence, $\intalt{\cdot}{eq:pplus}_{\smash{x}}$ isolates the instances of \labelcref{eq:pplus} containing exactly one parameter $x$, which implies that at least one instance of \labelcref{eq:pplus} is necessary in $\axuni$ for any $x\in\R\backslash\{0,2\pi\}$.
\end{proof}

\begin{lemma}\label{lem:necessityz}
    \nomenclature{$\intalt{\cdot}{eq:z}$}{isolating interpretation for \labelcref{eq:z}}
    \labelcref{eq:z} is necessary in $\axuni$.
\end{lemma}
\begin{proof}
    Let $\intalt{\cdot}{eq:z}:\terms{\siguni}\to\{0,1\}$ be the interpretation inductively defined as
    \begin{gather*}
        \intalt{C_1\seqop C_2}{eq:z}\defeq\intalt{C_1\parop C_2}{eq:z}\defeq\intalt{C_1}{eq:z}+\intalt{C_2}{eq:z}\bmod 2, \hspace{2em}
        \intalt{\tf{qc/H}}{eq:z}\defeq\intalt{\tf{qc/Zalpha}}{eq:z}\defeq 1, \\[0.5em]
        \intalt{g}{eq:z}\defeq0 \;\text{for any other generator}\;g.
    \end{gather*}
    Intuitively, $\intalt{C}{eq:z}$ is the parity of the number of Hadamard and Z-rotation gates in $C$. Then, \labelcref{eq:z} violates $\intalt{\cdot}{eq:z}$ whereas all other axioms of $\axuni$ involving at most $1$ qubit as well as all the coherence laws respect it. Hence, $\intalt{\cdot}{eq:z}$ isolates \labelcref{eq:z}.
\end{proof}

\begin{lemma}\label{lem:necessityhh}
    \nomenclature{$\intalt{\cdot}{eq:hh}$}{isolating interpretation for \labelcref{eq:hh}}
    \labelcref{eq:hh} is necessary in $\axuni$.
\end{lemma}
\begin{proof}
    Let $\intalt{\cdot}{eq:hh}:\terms{\siguni}\to\{0,1\}$ be the interpretation inductively defined as
    \begin{gather*}
        \intalt{C_1\seqop C_2}{eq:hh}\defeq\intalt{C_1\parop C_2}{eq:hh}\defeq\max\left(\intalt{C_1}{eq:hh},\intalt{C_2}{eq:hh}\right), \hspace{2em}
        \intalt{\tf{qc/H}}{eq:hh}\defeq1, \\[0.5em]
        \intalt{g}{eq:hh}\defeq0 \;\text{for any other generator}\;g.
    \end{gather*}
    Intuitively, we have $\intalt{C}{eq:hh}=1$ iff there are some Hadamard gates in $C$. Then, \labelcref{eq:hh} violates $\intalt{\cdot}{eq:hh}$ whereas all other axioms of $\axuni$ involving at most $1$ qubit as well as all the coherence laws respect it. Hence, $\intalt{\cdot}{eq:hh}$ isolates \labelcref{eq:hh}.
\end{proof}

\begin{lemma}\label{lem:necessityh}
    \nomenclature{$\intalt{\cdot}{eq:h}$}{isolating interpretation for \labelcref{eq:h}}
    \labelcref{eq:h} is necessary in $\axuni$.
\end{lemma}
\begin{proof}
    Let $\intalt{\cdot}{eq:h}:\terms{\siguni}\to\{0,1\}$ be the interpretation inductively defined as
    \begin{gather*}
        \intalt{C_1\seqop C_2}{eq:h}\defeq\intalt{C_1\parop C_2}{eq:h}\defeq\intalt{C_1}{eq:h}+\intalt{C_2}{eq:h}\bmod 2, \hspace{2em}
        \intalt{\tf{qc/H}}{eq:h}\defeq1, \\[0.5em]
        \intalt{g}{eq:h}\defeq0 \;\text{for any other generator}\;g.
    \end{gather*}
    Intuitively, $\intalt{C}{eq:h}$ is the parity of the number of Hadamard gates in $C$. Then, \labelcref{eq:h} violates $\intalt{\cdot}{eq:h}$ whereas all other axioms of $\axuni$ as well as all the coherence laws respect it. Hence, $\intalt{\cdot}{eq:h}$ isolates \labelcref{eq:h}.
\end{proof}

\begin{lemma}\label{lem:necessitybg}
    \nomenclature{$\intalt{\cdot}{eq:bg}$}{isolating interpretation for \labelcref{eq:bg}}
    \labelcref{eq:bg} is necessary in $\axuni$.
\end{lemma}
\begin{proof}
    Let $\intalt{\cdot}{eq:bg}:\terms{\siguni}\to\{0,1\}$ be the interpretation inductively defined as
    \begin{gather*}
        \intalt{C_1\seqop C_2}{eq:bg}\defeq\intalt{C_1\parop C_2}{eq:bg}\defeq\intalt{C_1}{eq:bg}+\intalt{C_2}{eq:bg}\bmod 2, \hspace{2em}
        \intalt{\swap{n,m}}{eq:bg}\defeq nm\bmod2, \hspace{2em}\\[0.5em]
        \intalt{g}{eq:bg}\defeq0 \;\text{for any other generator}\;g.
    \end{gather*}
    Intuitively, $\intalt{C}{eq:bg}$ is the parity of the number of $\swap{1,1}$ gates in $C$. Then, \labelcref{eq:bg} violates $\intalt{\cdot}{eq:bg}$ whereas all other axioms of $\axuni$ as well as all the coherence laws respect it. Hence, $\intalt{\cdot}{eq:bg}$ isolates \labelcref{eq:bg}.
\end{proof}

\begin{lemma}\label{lem:necessitycx}
    \nomenclature{$\intalt{\cdot}{eq:cx}$}{isolating interpretation for \labelcref{eq:cx}}
    \labelcref{eq:cx} is necessary in $\axuni$.
\end{lemma}
\begin{proof}
    Let $\intalt{\cdot}{eq:cx}:\terms{\siguni}\to\{0,1\}$ be the interpretation inductively defined as
    \begin{gather*}
        \intalt{C_1\seqop C_2}{eq:cx}\defeq\intalt{C_1\parop C_2}{eq:cx}\defeq\max\left(\intalt{C_1}{eq:cx},\intalt{C_2}{eq:cx}\right), \hspace{2em}
        \intalt{\tf{qc/CNOT}}{eq:cx}\defeq 1, \\[0em]
        \intalt{g}{eq:cx}\defeq0 \;\text{for any other generator}\;g.
    \end{gather*}
    Intuitively, we have $\intalt{C}{eq:cx}=1$ iff there are some CNOT gates in $C$. Then, \labelcref{eq:cx} violates $\intalt{\cdot}{eq:cx}$ whereas all other axioms of $\axuni$ involving at most $2$ qubits as well as all the coherence laws respect it. Hence, $\intalt{\cdot}{eq:cx}$ isolates \labelcref{eq:cx}.
\end{proof}

\begin{lemma}\label{lem:necessitycz}
    \nomenclature{$\intalt{\cdot}{eq:cz}$}{isolating interpretation for \labelcref{eq:cz}}
    \labelcref{eq:cz} is necessary in $\axuni$.
\end{lemma}
\begin{proof}
    Let $\intalt{\cdot}{eq:cz}:\terms{\siguni}\to\{0,1\}$ be the interpretation inductively defined as
    \begin{gather*}
        \intalt{C_1\seqop C_2}{eq:cz}\defeq\intalt{C_1\parop C_2}{eq:cz}\defeq\intalt{C_1}{eq:cz}+\intalt{C_2}{eq:cz}\bmod 2, \hspace{2em}
        \intalt{\swap{n,m}}{eq:cz}\defeq nm\bmod2, \\[0em]
        \intalt{\tf{qc/CNOT}}{eq:cz}\defeq 1, \hspace{2em}
        \intalt{g}{eq:cz}\defeq0 \;\text{for any other generator}\;g.
    \end{gather*}
    Intuitively, $\intalt{C}{eq:cz}$ is the parity of the number of CNOT and $\swap{1,1}$ gates in $C$. Then, \labelcref{eq:cz} violates $\intalt{\cdot}{eq:cz}$ whereas all other axioms of $\axuni$ involving at most $2$ qubits as well as all the coherence laws respect it. Hence, $\intalt{\cdot}{eq:cz}$ isolates \labelcref{eq:cz}.
\end{proof}

\begin{lemma}\label{lem:necessitye}
    \nomenclature{$\intalt{\cdot}{eq:e}$}{isolating interpretation for \labelcref{eq:e}}
    \labelcref{eq:e} is necessary in $\axuni$.
\end{lemma}
\begin{proof}
    Let $\intalt{\cdot}{eq:e}:\terms{\siguni}\to\catunimap{2}$ be the interpretation inductively defined as
    \begin{gather*}
        \intalt{C_1\seqop C_2}{eq:e}\defeq\intalt{C_1}{eq:e}\seqop\intalt{C_2}{eq:e}, \hspace{2em}
        \intalt{C_1\parop C_2}{eq:e}\defeq\intalt{C_1}{eq:e}\parop\intalt{C_2}{eq:e}, \\[0.5em]
        \intalt{\tf{qc/palpha}}{eq:e}\defeq\intuni{\tf{qc/p7alpha}}, \hspace{2em}
        \intalt{\tf{qc/Zalpha}}{eq:e}\defeq\intuni{\tf{qc/Z3alpha}}, \\[0.5em]
        \intalt{g}{eq:e}\defeq\intuni{g} \;\text{for any other generator}\;g.
    \end{gather*}
    Intuitively, $\intalt{C}{eq:e}$ is the standard interpretation of $C$ where every parameter is multiplied by $3$ or $7$. Then, \labelcref{eq:e} violates $\intalt{\cdot}{eq:e}$ whereas all other axioms of $\axuni$ as well as all the coherence laws respect it. In particular, the fact that \labelcref{eq:h} respects $\intalt{\cdot}{eq:e}$ follows from the following derivation.
    \begin{gather*}
        \intalt{\tf{qc/necessitye_01}}{eq:e}
        \eqeqref{}\intuni{\tf{qc/necessitye_01}}
        \eqeqrefcref{eq:h}{lem:qcunitary}\intuni{\tf{qc/necessitye_02}} \\[0.5em]
        \eqeqref{eq:p,eq:pplus,eq:z,eq:Zplus,eq:X2pi,eq:Xplus}\intuni{\tf{qc/necessitye_03}} \\[0.5em]
        \eqeqref{}\intuni{\tf{qc/necessitye_04}}
        \eqeqref{}\intalt{\tf{qc/necessitye_05}}{eq:e}
    \end{gather*}
    Hence, $\intalt{\cdot}{eq:e}$ isolates \labelcref{eq:e}.
\end{proof}

\begin{remark}
    Somehow, \labelcref{eq:e} is a sophisticated axiom as it involves non-trivial relations between its parameters (see \cref{def:eulermap}). While \cref{lem:necessitye} is sufficient to prove that \labelcref{eq:e} is necessary in $\axuni$, it does not imply that the inherent complexity of its relations is required at all. It could be the case that \labelcref{eq:e} is only necessary to recover simpler equations such as the instances of \labelcref{eq:Zplus,,eq:Zminus}. It turns out that the sophistication of \labelcref{eq:e} is essential for completeness. Intuitively, this is because \labelcref{eq:e} is the only axiom involving non-linear computation on its parameters. This has been formalized using a stronger statement than \cref{lem:necessitye} in \cite[Lemma~4.1]{minimality}.
\end{remark}

\subsection{Necessity of \labelcref{eq:zn}}

Proving that \labelcref{eq:zn} is necessary in $\axuni$ for any $n\ge2$ requires more work. In particular, as we need to prove that each instance of \labelcref{eq:zn} is necessary, we have to define an infinite family of isolating interpretations.

\begin{definition}\label{def:intargdet}
    \nomenclature{$\intargdet{\cdot}{k}$}{isolating interpretation for \labelcref{eq:zn}}
    Given $k\in\N$, let $\intargdet{\cdot}{k}:\terms{\siguni}\to[0,2\pi)$ be the interpretation inductively defined as
    \begin{gather*}
        \intargdet{C_1\seqop C_2}{k}\defeq\intargdet{C_1\parop C_2}{k}\defeq\intargdet{C_1}{k}+\intargdet{C_2}{k}\bmod 2\pi, \hspace{2em}
        \intargdet{\id{n}}{k}\defeq0, \\[0.5em]
        \intargdet{\swap{n,m}}{k}\defeq\begin{cases}
            2^{k-2}\pi\bmod2\pi & \text{if}\;n=m=1\\
            0 & \text{otherwise}
        \end{cases}, \\[0.5em]
        \intargdet{\tf{qc/palpha}}{k}\defeq2^{k}\alpha\bmod2\pi, \hspace{2em}
        \intargdet{\tf{qc/Zalpha}}{k}\defeq2^{k-1}\alpha\bmod2\pi, \\[0.5em]
        \intargdet{\tf{qc/H}}{k}\defeq2^{k-1}\pi\bmod2\pi, \hspace{2em}
        \intargdet{\tf{qc/CNOT}}{k}\defeq2^{k-2}\pi\bmod2\pi.
    \end{gather*}
\end{definition}

As stated in the following lemma, which can be seen as a partial characterization of the interpretation $\intargdet{\cdot}{k}$, the value of $\intargdet{C}{k}$ is closely related to the determinant of $\intuni{C}$. 

\begin{lemma}\label{lem:intargdet}
    Given $k,n\in\N$ and $C\in\catuni(n,n)$, if $k\ge n$ then
    \begin{gather*}
        \intargdet{C}{k}=2^{k-n}\arg\left(\det\left(\intuni{C}\right)\right)\bmod2\pi.
    \end{gather*}
\end{lemma}
\begin{proof}
    By induction on $C$, where the base cases are checked by direct computation and where the induction cases are proved as follows.
    \begin{gather*}
        \intargdet{C_1\seqop C_2}{k} 
        = \intargdet{C_1}{k}+\intargdet{C_2}{k}\bmod 2\pi \\
        = 2^{k-n}\arg\left(\det\left(\intuni{C_1}\right)\right)+2^{k-n}\arg\left(\det\left(\intuni{C_2}\right)\right) \bmod 2\pi \\
        = 2^{k-n}\arg\left(\det\left(\intuni{C_1}\right)\det\left(\intuni{C_2}\right)\right) \bmod 2\pi \\
        = 2^{k-n}\arg\left(\det\left(\intuni{C_1}\seqop\intuni{C_2}\right)\right) \bmod 2\pi
        = 2^{k-n}\arg\left(\det\left(\intuni{C_1\seqop C_2}\right)\right) \bmod 2\pi 
    \end{gather*}
    \begin{gather*}
        \intargdet{C_1\parop C_2}{k} 
        = \intargdet{C_1}{k}+\intargdet{C_2}{k}\bmod 2\pi \\
        = 2^{k-n_1}\arg\left(\det\left(\intuni{C_1}\right)\right)+2^{k-n_2}\arg\left(\det\left(\intuni{C_2}\right)\right) \bmod 2\pi \\
        = 2^{k-n}2^{n_2}\arg\left(\det\left(\intuni{C_1}\right)\right)+2^{k-n}2^{n_1}\arg\left(\det\left(\intuni{C_2}\right)\right) \bmod 2\pi \\
        = 2^{k-n}\arg\left(\det\left(\intuni{C_1}\right)^{2^{n_2}}\right)+2^{k-n}\arg\left(\det\left(\intuni{C_2}\right)^{2^{n_1}}\right) \bmod 2\pi \\
        = 2^{k-n}\arg\left(\det\left(\intuni{C_1}\right)^{2^{n_2}}\det\left(\intuni{C_2}\right)^{2^{n_1}}\right) \bmod 2\pi \\
        = 2^{k-n}\arg\left(\det\left(\intuni{C_1}\otimes\intuni{C_2}\right)\right) \bmod 2\pi
        = 2^{k-n}\arg\left(\det\left(\intuni{C_1\otimes C_2}\right)\right) \bmod 2\pi
    \end{gather*}
\end{proof}

A direct consequence of \cref{lem:intargdet} is that, for $k\ge n$, if an equation involving $n$ qubits respects $\intuni{\cdot}$, then it also respects $\intargdet{\cdot}{k}$.
\begin{corollary}\label{cor:intargdet}
    Given $k,n\in\N$ and $C_1,C_2\in\catuni(n,n)$, if $k\ge n$ then
    \begin{gather*}
        \intuni{C_1}=\intuni{C_2}\implies\intargdet{C_1}{k}=\intargdet{C_2}{k}.
    \end{gather*}
\end{corollary}
\begin{proof}
    This is a direct consequence of \cref{lem:intargdet}.
\end{proof}

Notice that \cref{cor:intargdet} does not apply when $k<n$, which is exactly what is used to prove the necessity of \labelcref{eq:zn}.

\begin{lemma}\label{lem:necessityzn}
    \labelcref{eq:zn} is necessary in $\axuni$ for any $n\ge2$.
\end{lemma}
\begin{proof}
    \cref{lem:intargdet} yields
    \begin{gather*}
        \intargdet{\tf{qc/h}}{n}=0, \hspace{2em}
        \intargdet{\tf{qc/CNOT}}{n}=2^{n-2}\pi\bmod 2\pi, \hspace{2em}
        \intargdet{\tf{qc/SWAP}}{n}=2^{n-2}\pi\bmod 2\pi, \\[0.5em]
        \intargdet{\tf{qc/nminus1ctrlZalphaover2}}{n}=\nicefrac{\alpha}{2}\bmod2\pi, \hspace{2em}
        \intargdet{\tf{qc/nminus1ctrlRXalphaover2}}{n}=0,
    \end{gather*}
    which implies
    \begin{gather*}
        \intargdet{\tf{qc/necessityzn_left}}{n}
        \eqcref{def:ctrl}\intargdet{\tf{qc/necessityzn_right}}{n}
        \eqcref{lem:intargdet}\nicefrac{\alpha}{2}\bmod2\pi.
    \end{gather*}
    Then, \labelcref{eq:zn} violates $\intargdet{\cdot}{n}$ because $\intargdet{L}{n}=\pi\ne0=\intargdet{R}{n}$ where $L$ and $R$ denote the left-hand-side and right-hand-side circuits of \labelcref{eq:zn} respectively. Moreover, thanks to \cref{cor:intargdet}, all other axioms of $\axuni$ involving at most $n+1$ qubits as well as all the coherence laws respect it. Hence, $\intargdet{\cdot}{n}$ isolates \labelcref{eq:zn}.
\end{proof}

\begin{theorem}\label{th:qcminimal}
    $\axuni$ is minimal.
\end{theorem}
\begin{proof}
    \cref{lem:necessityp,lem:necessitypplus,lem:necessityz,lem:necessityhh,lem:necessityh,lem:necessitye,lem:necessitybg,lem:necessitycx,lem:necessitycz,lem:necessityzn} prove that each axiom is necessary.
\end{proof}

\subsection{General consequences}

\cref{th:qcminimal} proves that the axiomatization $\axuni$ is optimal in the sense that we can no longer remove an axiom without losing completeness. Of course, it may be possible to find an alternative axiomatization containing fewer axioms. For instance, one could try to fuse two axioms together or replace some axioms by more powerful ones. However, this kind of modification often sacrifices simplicity and human readability. 

The axiomatization $\axuni$ is simple and made of intuitive and meaningful axioms. Nevertheless, the number of qubits involved in its axioms is unbounded, meaning that there is an axiom involving $n$ qubits for any $n\in\N$. This is somewhat inconvenient, as we would prefer to rely on local axioms involving a finite number of qubits. It turns out that this is impossible. In fact, the isolating interpretation $\intargdet{\cdot}{k}$ allows proving a stronger result than \cref{th:qcminimal}, namely that there is no complete axiomatization for unitary quantum circuits involving a bounded number of qubits.

\begin{theorem}\label{th:unboundedness}
    Any complete axiomatization of $\catuni$ contains at least one axiom involving $n$ qubits for any $n\in\N$.
\end{theorem}
\begin{proof}
    Since there are some non-trivial equations involving generators acting on $0$, $1$, and $2$ qubits in $\catuni$ (for instance \labelcref{eq:p,,eq:z,,eq:cx}), any complete axiomatization for $\catuni$ must contain at least one axiom involving $n$ qubits for any $n\in\{0,1,2\}$. Then, for the sake of contradiction, suppose that $\catuni/\axbot$ is complete and that the axiomatization $\axbot$ contains no axioms involving exactly $n_0+1$ qubits for a fixed $n_0\ge2$. \cref{cor:intargdet} implies that all axioms of $\axbot$ involving at most $n_0$ qubits respect $\intargdet{\cdot}{n_0}$ whereas the proof of \cref{lem:necessityzn} implies that \eqrefzn{n_0} violates $\intargdet{\cdot}{n_0}$. Hence, \eqrefzn{n_0} cannot be proved in $\catuni/\axbot$, which is a contradiction.
\end{proof}

This can be seen as an impossibility theorem: it is impossible to find a complete axiomatization involving a bounded number of qubits. Thus, one could try to circumvent it by changing the set of generators or even considering other fragments of quantum circuits. It turns out that we can prove an even stronger statement than \cref{th:unboundedness} stating that, as soon as we can express $Z(\nicefrac{2\pi}{2^\ell})$ gates together with the CNOT gate in a universally complete graphical language for a fragment of unitary operations, at least one axiom involving $\ell+1$ qubits is necessary. Roughly speaking, this is because the following equation \labelcref{eq:ctrlZ2piover2m} can always be isolated by a generalization of $\intargdet{\cdot}{k}$.
\begin{gather}\label{eq:ctrlZ2piover2m}
    \tf{qc/generalizedunboundedness_01}=\tf{qc/generalizedunboundedness_02}
\end{gather}

\begin{theorem}\label{th:generalizedunboundedness}
    \nomenclature{$\intargdetgen{\cdot}{k}$}{abstract isolating interpretation}
    Given a PROP $\cat{PROP}_\sig$ interpreted by $\interp{\cdot}:\cat{PROP}_\sig\to\cat{S}$ where $\cat{S}$ is a sub-PROP of $\catunimap{2}$ such that $Z(\nicefrac{2\pi}{2^\ell})\in\cat{S}(1,1)$ and $CNOT\in\cat{S}(2,2)$, if $\ax$ is an axiomatization such that $\cat{PROP}_\sig/\ax$ is universal and complete, then $\ax$ contains at least one axiom involving $k$-qubit circuits for any $k\in\natset{\ell+1}$.
\end{theorem}
\begin{proof}
    By universality, there exists $A_m\in\cat{PROP}_\sig(1,1)$ such that $\interp{A_m}=Z(\nicefrac{2\pi}{2^m})$ for any $m\in\N$ satisfying $m\le\ell$. Similarly, by universality there exists $B\in\cat{PROP}_\sig(2,2)$ such that $\interp{B}=CNOT$. The equations $A_0=\id{1}$ and $B\seqop B=\id{2}$ being sound, $\ax$ must contain at least one equation involving $k$ qubits for $k\in\{1,2\}$. To prove the remaining cases, we generalize \cref{def:intargdet} for any signature $\sig$ with the alternative interpretation $\intargdetgen{\cdot}{k}:\cat{PROP}_\sig\to[0,2\pi)$ satisfying
    \begin{gather*}
        \intargdetgen{g}{k}=2^{k-n}\arg\left(\det\left(\interp{g}\right)\right)\bmod2\pi
    \end{gather*}
    for any $g:n\to n\in\sig$. Similarly to \cref{th:unboundedness}, we prove for any $k\in\N$ satisfying $2\le k\le \ell$ that (i) any equation involving at most $k$ qubits respects $\intargdetgen{\cdot}{k}$; and that (ii) there exists a sound equation involving $(k+1)$ qubits that violates $\intargdetgen{\cdot}{k}$. \cref{lem:intargdet,cor:intargdet} are straightforwardly extended to $\intargdetgen{\cdot}{k}$, which proves (i). To prove (ii) we construct the circuit $C_{n,m}\in\cat{PROP}_\sig(n+1,n+1)$ for any $n,m\in\N$ satisfying $n+m\le\ell$ as $C_{0,m}\defeq A_m$ and
    \begin{gather*}
        \tf{qc/generalizedunboundedness_03}\defeq\tf{qc/generalizedunboundedness_04}.
    \end{gather*}
    Notice that \labelcref{eq:ctrlZ2piover2m} implies that $\interp{C_{n,m}}=\intuni{\lambda^{n}(\tf{qc/Z2piover2m})}$. Finally, for $2\le k\le\ell$, we have $\interp{C_{k,0}}=\interp{\id{k+1}}$ whereas $\intargdetgen{C_{k,0}}{k}=\pi\ne0=\intargdetgen{\id{k+1}}{k}$, which proves (ii).
\end{proof}

As a consequence, we generalize \cref{th:unboundedness} to any universal graphical language for unitary operations as follows.
\begin{corollary}
    A complete and universal graphical language for $\catunimap{2}$ must contain at least one axiom involving $n$ qubits for any $n\in\N$ in its axiomatization.
\end{corollary}

\cref{th:generalizedunboundedness} can also be applied to specific classes of quantum circuits such as the well-known Clifford and Clifford+T fragments. These fragments correspond to the case where the parameters are multiples of $\nicefrac{\pi}{2}$ and $\nicefrac{\pi}{4}$ respectively.

\begin{corollary}
    A complete and universal graphical language for the Clifford fragment must contain at least one axiom involving $3$ qubits in its axiomatization.
\end{corollary}

\begin{corollary}\label{cor:4qubitscliffordplust}
    A complete and universal graphical language for the Clifford+T fragment must contain at least one axiom involving $4$ qubits in its axiomatization.
\end{corollary}

Notice that a complete axiomatization for the Clifford fragment has already been established and contains axioms involving at most $3$ qubits \cite{clifford}. In this sense, optimality is already reached. On the contrary, no complete axiomatization for the Clifford+T fragment is known to this day. Only partial completeness for $2$-qubit circuits has been established \cite{2qubitscliffordt}. Nevertheless, \cref{cor:4qubitscliffordplust} proves that at least one axiom involving $4$ qubits is necessary, which implies that the already-known axioms are not sufficient. An interesting open question is to decide whether the Clifford+T fragment requires axioms involving arbitrarily many qubits or whether $4$ qubits are enough.

\begin{remark}
    \nomenclature{$\intargdet{\cdot}{d,k}$}{qudit isolating interpretation}
    \cref{th:unboundedness,th:generalizedunboundedness} can also be extended to qudit quantum circuits with the alternative interpretation $\intargdet{\cdot}{d,k}$ satisfying
    \begin{gather*}
        \intargdet{g}{d,k}=d^{k-n}\arg\left(\det\left(\interp{g}\right)\right)\bmod2\pi
    \end{gather*}
    for any generator $g:n\to n$ interpreted as $\interp{g}\in\catunimap{d}(n,n)$. This would imply that any complete axiomatization of universal qudit quantum circuits must contain at least one axiom involving $n$ qudits for any $n\in\N$.
\end{remark}

\section{An alternative axiomatization}\label{sec:qc:alternativeaxiomatization}

\nomenclature{$\euler'$}{alternative Euler decomposition map}
There exists a simpler variant of \labelcref{eq:e}, namely \labelcref{eq:eprime}, involving one fewer parameter in the left-hand-side circuit.
\begin{gather}\label{eq:eprime}\tag{$\textup{e}'$}
    \tf{qc/eprime_left}=\tf{qc/eprime_right}
\end{gather}
Its right-hand-side parameters are computed with the map $\euler':\R^2\to[0,2\pi)^4$ such that $\euler'(\alpha_1,\alpha_2)=(\beta_0,\beta_1,\beta_2,\beta_3)$ and defined as
\begin{gather*}
    \euler^\prime(\alpha_1,\alpha_2)\defeq(b_0\bmod2\pi,b_1\bmod2\pi,b_2\bmod2\pi,b_3\bmod2\pi),\\
    \text{where}\;\;(b_0,b_1,b_2,b_3)\defeq\euler(\alpha_1+\nicefrac{\pi}{2},\nicefrac{\pi}{2},\alpha_2+\nicefrac{\pi}{2})+(-\nicefrac{\pi}{4},0,0,0).
\end{gather*}

\begin{remark}\label{rem:eulerprimeuv}
    We can give a self-contained definition of $\euler'$ using the following complex numbers $u,v\in\C$ (see \cref{def:eulermap}).
    \begin{gather*}
        u\defeq -\sin\left(\frac{\alpha_1+\alpha_2}{2}\right)+\ii\cos\left(\frac{\alpha_1-\alpha_2}{2}\right), \hspace{2em}
        v\defeq \cos\left(\frac{\alpha_1+\alpha_2}{2}\right)-\ii\sin\left(\frac{\alpha_1-\alpha_2}{2}\right).
    \end{gather*}
\end{remark}

\nomenclature{$\axuniprime$}{alternative axiomatization for unitary quantum circuits}
This new axiom \labelcref{eq:eprime} yields an alternative axiomatization $\axuniprime$ for unitary quantum circuits, depicted in \cref{fig:axuniprime}. The difference between $\axuni$ and $\axuniprime$ is that \labelcref{eq:h,,eq:e} are replaced by \labelcref{eq:Zplus,,eq:eprime}.

\subsection{Completeness}

In the following, we prove that $\catuni/\axuniprime$ is complete. To do so, we first prove some intermediate equations. The proofs are given below in order of dependency.

\begin{figure}[t!]
    \begin{figurebox}\begin{center}
        \vspace{-1.5em}
        \hspace{-1em}\begin{subfigure}{2.9cm}
            \begin{equation*}\tag{$\textup{p}$}
                \tf{qc/p_left}=\tf{qc/p_right}
            \end{equation*}
        \end{subfigure}\hspace{2em}
        \begin{subfigure}{4.3cm}
            \begin{equation*}\tag{$\textup{p}+$}
                \tf{qc/pplus_left}=\tf{qc/pplus_right}
            \end{equation*}
        \end{subfigure}\hspace{2em}
        \begin{subfigure}{4.2cm}
            \begin{equation*}\tag{$\textup{z}$}
                \tf{ex/z_left}=\tf{ex/z_right}
            \end{equation*}
        \end{subfigure}

        \hspace{-1em}\begin{subfigure}{4.6cm}
            \begin{equation*}\tag{$\textup{hh}$}
                \tf{qc/hh_left}=\tf{qc/hh_right}
            \end{equation*}
        \end{subfigure}\hspace{2em}
        \begin{subfigure}{6.5cm}
            \begin{equation*}\tag{$\textup{z}+$}
                \tf{qc/Zplus_left}=\tf{qc/Zplus_right}
            \end{equation*}
        \end{subfigure}

        \hspace{-1em}\begin{subfigure}{9.0cm}
            \begin{equation*}\tag{$\textup{e}'$}
                \tf{qc/eprime_left}=\tf{qc/eprime_right}
            \end{equation*}
        \end{subfigure}

        \hspace{-1em}\begin{subfigure}{4.6cm}
            \begin{equation*}\tag{$\textup{bg}$}
                \tf{qc/bg_left}=\tf{qc/bg_right}
            \end{equation*}
        \end{subfigure}\hspace{2em}
        \begin{subfigure}{5.2cm}
            \begin{equation*}\tag{$\textup{cx}$}
                \tf{qc/cx_left}=\tf{qc/cx_right}
            \end{equation*}
        \end{subfigure}

        \hspace{-1em}\begin{subfigure}{7.6cm}
            \begin{equation*}\tag{$\textup{cz}$}
                \tf{qc/cz_left}=\tf{qc/cz_right}
            \end{equation*}
        \end{subfigure}\hspace{2em}
        \begin{subfigure}{5.1cm}
            \begin{equation*}\tag{$\textup{z}_n$}
                \tf{qc/zn_left}=\tf{qc/zn_right}
            \end{equation*}
        \end{subfigure}
    \end{center}\end{figurebox}
\caption{Axiomatization $\axuniprime$ for $\catuni$. \label{fig:axuniprime}}
\end{figure}

\begin{proof}[Proof of \cref{eq:Z0} in $\catuni/\axuniprime$]
    \begin{gather*}
        \tf{qc/Z0_01}
        \eqeqref{eq:z}\tf{qc/Z0_02}
        \eqeqref{eq:Zplus}\tf{qc/Z0_03}
        \eqeqref{eq:z}\tf{qc/Z0_04}
    \end{gather*}
\end{proof}

\begin{proof}[Proof of \cref{eq:X0} in $\catuni/\axuniprime$]
    \begin{gather*}
        \tf{qc/X0_01}
        \eqcref{def:shorthand}\tf{qc/X0_02}
        \eqeqref{eq:Z0,eq:hh}\tf{qc/X0_03}
    \end{gather*}
\end{proof}

\begin{proof}[Proof of \cref{eq:X2pi} in $\catuni/\axuniprime$]
    \begin{gather*}
        \tf{qc/X2pi_01}
        \eqcref{def:shorthand}\tf{qc/X2pi_02}
       \eqeqref{eq:z,eq:hh}\tf{qc/X2pi_03}
    \end{gather*}
\end{proof}

\begin{proof}[Proof of \cref{eq:h} in $\catuni/\axuniprime$]
    \begin{gather*}
        \tf{qc/h_01}
        \eqeqref{eq:X0}\tf{qc/h_02}
        \eqeqref{eq:eprime}\tf{qc/h_03} \\[0.5em]
        \eqeqref{eq:pplus,eq:p}\tf{qc/h_04}
    \end{gather*}
\end{proof}

\begin{proof}[Proof of \cref{eq:Xplus} in $\catuni/\axuniprime$]
    \begin{gather*}
        \tf{qc/Xplus_01}
        \eqeqrefcref{eq:hh}{def:shorthand}\tf{qc/Xplus_02}
        \eqeqref{eq:Zplus}\tf{qc/Xplus_03} \\[0.5em]
        \eqcref{def:shorthand}\tf{qc/Xplus_04}
    \end{gather*}
\end{proof}

\begin{proof}[Proof of \cref{eq:Zminus} in $\catuni/\axuniprime$]
    \begin{gather*}
        \tf{qc/Zminusprime_01}
        \eqeqrefcref{eq:hh}{def:shorthand}\tf{qc/Zminusprime_02} \\[0.5em]
        \eqeqref{eq:eprime}\tf{qc/Zminusprime_03} \\[0.5em]
        \eqeqrefcref{eq:p,eq:pplus,eq:z,eq:Zplus}{def:shorthand}\tf{qc/Zminusprime_04} \\[0.5em]
        \eqeqref{eq:h}\tf{qc/Zminusprime_05}
        \eqeqref{eq:hh}\tf{qc/Zminusprime_06}
    \end{gather*}
\end{proof}

\begin{proof}[Proof of \cref{eq:Xminus} in $\catuni/\axuniprime$]
    \begin{gather*}
        \tf{qc/Xminus_01}
        \eqeqrefcref{eq:hh}{def:shorthand}\tf{qc/Xminus_02}
        \eqeqref{eq:Zminus}\tf{qc/Xminus_03} \\[0.5em]
        \eqcref{def:shorthand}\tf{qc/Xminus_04}
    \end{gather*}
\end{proof}

\begin{proof}[Proof of \cref{eq:e} in $\catuni/\axuniprime$]
    We follow a proof that has been introduced in the context of the ZX-calculus for the same purpose \cite{nearminimalzx}.
    \begin{gather*}
        \tf{qc/e_01}
        \eqeqref{eq:Zplus}\tf{qc/e_02} \\[0.5em]
        \eqeqrefcref{eq:hh}{def:shorthand}\tf{qc/e_03} \\[0.5em]
        \eqeqref{eq:eprime}\tf{qc/e_04} \\[0.5em]
        \eqeqref{eq:pplus,eq:Zplus}\tf{qc/e_05}
    \end{gather*}
    Considering $x$ as a variable, there always exists $x\in\R$ such that $\gamma_3+\delta_1=0\bmod\pi$ \cite{nearminimalzx}. If $\gamma_3+\delta_1=0\bmod2\pi$, then we continue the proof as follows.
    \begin{gather*}
        \tf{qc/e_01}
        \eqeqref{}\tf{qc/e_case0_01} \\[0.5em]
        \eqeqref{eq:z,eq:Zplus}\tf{qc/e_case0_02}
        \eqeqref{eq:Xplus}\tf{qc/e_case0_03}
    \end{gather*}
    If $\gamma_3+\delta_1=\pi\bmod2\pi$, then we continue the proof as follows.
    \begin{gather*}
        \tf{qc/e_01}
        \eqeqref{}\tf{qc/e_case2pi_01} \\[0.5em]
        \eqeqref{eq:z,eq:Zplus}\tf{qc/e_case2pi_02} \\[0.5em]
        \eqeqref{eq:Xminus}\tf{qc/e_case2pi_03} \\[0.5em]
        \eqeqref{eq:pplus,eq:Xplus}\tf{qc/e_case2pi_04}
    \end{gather*}
    In both cases we get a circuit of the form \tf{qc/e_right}. Thanks to \cref{lem:qcnfeulerright,lem:qcnfuniqueness}, it only remains to make the parameters fit the normal form conditions (see \cref{def:qcnf}). To do so, we use a similar procedure to the proof of \cref{lem:qcnfexistence}. The first thing that we need to do is to restrict $\beta_2$ to $[0,\pi]$. To this end, we apply the following derivation parametrized by $y\in\{0,1\}$.
    \begin{gather*}
        \tf{qc/normalform_prime_restrictbeta2_01}
        \eqeqref{eq:X2pi,eq:Xplus}\tf{qc/normalform_prime_restrictbeta2_02} \\[0.5em]
        \eqeqref{eq:Xminus,eq:p0,eq:Z0}\tf{qc/normalform_prime_restrictbeta2_03} \\[0.5em]
        \eqeqref{eq:pplus,eq:Zplus}\tf{qc/normalform_prime_restrictbeta2_04} \\[0.5em]
        \eqeqref{eq:X2pi,eq:Xplus,eq:X0}\tf{qc/normalform_prime_restrictbeta2_05} \\[0.5em]
        \eqeqref{}\tf{qc/normalform_prime_restrictbeta2_06}
    \end{gather*}
    By choosing $y=0$ or $y=1$ depending on the value of $\beta_2\bmod2\pi$, we can always ensure $\beta_2'\in[0,\pi]$. Then, to satisfy the other normal form conditions, we apply the following derivation when $\beta_2'=0$,
    \begin{gather*}
        \tf{qc/normalform_prime_casebeta2eq0_00}
        \eqeqref{eq:X0}\tf{qc/normalform_prime_casebeta2eq0_01}
        \eqeqref{eq:Zplus}\tf{qc/normalform_prime_casebeta2eq0_02} \\[0.5em]
        \eqeqref{eq:Z0,eq:X0}\tf{qc/normalform_prime_casebeta2eq0_03}
        \eqeqref{eq:z,eq:Zplus}\tf{qc/normalform_prime_casebeta2eq0_04} \\[0.5em]
        \eqeqref{eq:p,eq:pplus}\tf{qc/normalform_prime_casebeta2eq0_05}
    \end{gather*}
    and we apply the following derivation when $\beta_2'=\pi$.
    \begin{gather*}
        \tf{qc/normalform_prime_casebeta2eqpi_00}
        \eqeqref{eq:X2pi,eq:Xplus}\tf{qc/normalform_prime_casebeta2eqpi_01} \\[0.5em]
        \eqeqref{eq:Zminus,eq:pplus}\tf{qc/normalform_prime_casebeta2eqpi_02} \\[0.5em]
        \eqeqref{eq:Zplus}\tf{qc/normalform_prime_casebeta2eqpi_03} 
        \eqeqref{eq:z,eq:Zplus}\tf{qc/normalform_prime_casebeta2eqpi_04} \\[0.5em]
        \eqeqref{eq:p,eq:pplus}\tf{qc/normalform_prime_casebeta2eqpi_05}
    \end{gather*}
    Finally, when $\beta_2'\notin\{0,\pi\}$, we can simply use \labelcref{eq:p,,eq:pplus,,eq:z,,eq:Zplus} to restrict $\beta_0,\beta_1,\beta_3$ to $[0,2\pi)$.
\end{proof}

\begin{theorem}\label{th:qcprimecompleteness}
    $\catuni/\axuniprime$ is complete.
\end{theorem}
\begin{proof}
    It is sufficient to prove \labelcref{eq:h,,eq:e} in $\catuni/\axuniprime$ (all other axioms of $\axuni$ are also in $\axuniprime$), which has been done above.
\end{proof}

\subsection{Minimality}
We also prove that $\axuniprime$ is minimal. Most of the necessity proofs established for $\axuni$ also hold for $\axuniprime$; only \labelcref{eq:z} requires a new necessity proof.

\begin{lemma}\label{lem:necessityzprime}
    \nomenclature{$\intalt{\cdot}{eq:z}_{\prime}$}{isolating interpretation for \labelcref{eq:z}}
    \labelcref{eq:z} is necessary in $\axuniprime$.
\end{lemma}
\begin{proof}
    Let $\intalt{\cdot}{eq:z}_{\prime}:\terms{\siguni}\to\{0,1\}$ be the interpretation inductively defined as
    \begin{gather*}
        \intalt{C_1\seqop C_2}{eq:z}_{\prime}\defeq\intalt{C_1\parop C_2}{eq:z}_{\prime}\defeq\max\left(\intalt{C_1}{eq:z}_{\prime},\intalt{C_2}{eq:z}_{\prime}\right), \hspace{2em}
        \intalt{\tf{qc/Zalpha}}{eq:z}_{\prime}\defeq1, \\[0.5em]
        \intalt{g}{eq:z}_{\prime}\defeq0 \;\text{for any other generator}\;g.
    \end{gather*}
    Intuitively, we have $\intalt{C}{eq:z}_{\prime}=1$ iff there are some Z-rotation gates in $C$. Then, \labelcref{eq:z} violates $\intalt{\cdot}{eq:z}_{\prime}$ whereas all other axioms of $\axuniprime$ involving at most $1$ qubit as well as all the coherence laws respect it. Hence, $\intalt{\cdot}{eq:z}_{\prime}$ isolates \labelcref{eq:z}.
\end{proof}

In order to prove the minimality of $\axuniprime$, we also need necessity proofs for the new axioms \labelcref{eq:Zplus,,eq:eprime}. First, we prove the following lemma, stating that $\euler'$ preserves the Clifford fragment in both directions. This is useful to prove the necessity of \labelcref{eq:Zplus} because it is the only axiom of $\axuniprime$ that does not preserve the Clifford fragment.

\begin{lemma}\label{lem:eprimeclifford}
    Given $\alpha_1,\alpha_2\in\R$ such that $\euler'(\alpha_1,\alpha_2)=(\beta_0,\beta_1,\beta_2,\beta_3)$, then
    \begin{gather*}
        \forall k\in\{1,2\}:\alpha_k=0\bmod\nicefrac{\pi}{2}
        \Longleftrightarrow
        \forall \ell\in\{1,2,3\}:\beta_\ell=0\bmod\nicefrac{\pi}{2}.
    \end{gather*}
\end{lemma}
\begin{proof}
    The left-to-right implication is proved by direct computation of $\euler'$. This can be easily checked because, as $\euler'$ is $2\pi$-periodic in each of its arguments, there are only a finite number of instances to verify (see \cref{fig:eulerclifford}). The right-to-left implication is more tedious to prove because $\euler'$ is not invertible. \\

    Notice that $\beta_2\in[0,\pi]$ together with $\beta_2=0\bmod\nicefrac{\pi}{2}$ implies $\beta_2\in\{0,\nicefrac{\pi}{2},\pi\}$. If $\beta_2=0$ then $v=0$ (because $2\arg\left(i+|\nicefrac{u}{v}|\right)\ne0$), and if $\beta_2=\pi$ then $u=0$ (because $2\arg\left(i+|\nicefrac{u}{v}|\right)=\pi$ implies $|u|=0$). In both cases, this implies $\alpha_1+\alpha_2=0\bmod\pi$ and $\alpha_1-\alpha_2=0\bmod\pi$ (see \cref{rem:eulerprimeuv}), which forces $\alpha_1=0\bmod\nicefrac{\pi}{2}$ and $\alpha_2=0\bmod\nicefrac{\pi}{2}$. Finally, if $\beta_2=\nicefrac{\pi}{2}$, then $\arg\left(i+|\nicefrac{u}{v}|\right)=\nicefrac{\pi}{4}$, and this implies
    \begin{gather*}
        |u|=|v| \\[0.5em]
        \implies\sqrt{\sin^2\left(\frac{\alpha_1+\alpha_2}{2}\right)+\cos^2\left(\frac{\alpha_1-\alpha_2}{2}\right)}=\sqrt{\cos^2\left(\frac{\alpha_1+\alpha_2}{2}\right)+\sin^2\left(\frac{\alpha_1-\alpha_2}{2}\right)} \\[0.5em]
        \implies \sin^2\left(\frac{\alpha_1+\alpha_2}{2}\right)+\cos^2\left(\frac{\alpha_1-\alpha_2}{2}\right)=\cos^2\left(\frac{\alpha_1+\alpha_2}{2}\right)+\sin^2\left(\frac{\alpha_1-\alpha_2}{2}\right) \\[0.5em]
        \implies 1-\cos^2\left(\frac{\alpha_1+\alpha_2}{2}\right)+\cos^2\left(\frac{\alpha_1-\alpha_2}{2}\right)=\cos^2\left(\frac{\alpha_1+\alpha_2}{2}\right)+1-\cos^2\left(\frac{\alpha_1-\alpha_2}{2}\right) \\[0.5em]
        \implies \cos^2\left(\frac{\alpha_1+\alpha_2}{2}\right)=\cos^2\left(\frac{\alpha_1-\alpha_2}{2}\right)
        \implies \cos\left(\frac{\alpha_1+\alpha_2}{2}\right)=\pm\cos\left(\frac{\alpha_1-\alpha_2}{2}\right) \\[0.5em]
        \implies \alpha_1\pm\alpha_2=\alpha_2\mp\alpha_1\bmod2\pi.
    \end{gather*}
    If $\alpha_1+\alpha_2=\alpha_2-\alpha_1\bmod2\pi$, then $\alpha_1=0\bmod\pi$ and 
    \begin{gather*}
        \beta_1=\arg(u)+\arg(v)=\pm\alpha_2\bmod\nicefrac{\pi}{2}=0\bmod\nicefrac{\pi}{2}
    \end{gather*}
    forces $\alpha_2=0\bmod\nicefrac{\pi}{2}$. Similarly, if $\alpha_1-\alpha_2=\alpha_2+\alpha_1\bmod2\pi$, then $\alpha_2=0\bmod\pi$ and
    \begin{gather*}
        \beta_3=\arg(u)-\arg(v)=\pm\alpha_1\bmod\nicefrac{\pi}{2}=0\bmod\nicefrac{\pi}{2}
    \end{gather*}
    forces $\alpha_1=0\bmod\nicefrac{\pi}{2}$.
\end{proof}

\begin{lemma}\label{lem:necessityzplus}
    \nomenclature{$\intalt{\cdot}{eq:Zplus}$}{isolating interpretation for \labelcref{eq:Zplus}}
    \labelcref{eq:Zplus} is necessary in $\axuniprime$.
\end{lemma}
\begin{proof}
    Let $\intalt{\cdot}{eq:Zplus}:\terms{\siguni}\to\{0,1\}$ be the interpretation inductively defined as
    \begin{gather*}
        \intalt{C_1\seqop C_2}{eq:Zplus}\defeq\intalt{C_1\parop C_2}{eq:Zplus}\defeq\max\left(\intalt{C_1}{eq:Zplus},\intalt{C_2}{eq:Zplus}\right), \\[0.5em]
        \intalt{\tf{qc/Zalpha}}{eq:Zplus}\defeq\begin{cases}
            1 & \text{if}\,\alpha\ne0\bmod\nicefrac{\pi}{2} \\
            0 & \text{otherwise}
        \end{cases}, \hspace{2em}
        \intalt{g}{eq:Zplus}\defeq0 \;\text{for any other generator}\;g.
    \end{gather*}
    Intuitively, we have $\intalt{C}{eq:Zplus}=1$ iff there is a Z-rotation gate whose parameter is not a multiple of $\nicefrac{\pi}{2}$ in $C$. There are some instances of \labelcref{eq:Zplus} that violate $\intalt{\cdot}{eq:Zplus}$ whereas all other axioms of $\axuniprime$ involving at most $1$ qubit as well as all the coherence laws respect it (see \cref{lem:eprimeclifford}). Hence, $\intalt{\cdot}{eq:Zplus}$ isolates some instances of \labelcref{eq:Zplus}, which implies that at least one such instance is necessary in $\axuniprime$. In other words, \labelcref{eq:Zplus} is the only axiom of $\axuniprime$ that does not remain in the Clifford fragment.
\end{proof}

\begin{lemma}\label{lem:necessityeprime}
    \labelcref{eq:eprime} is necessary in $\axuniprime$.
\end{lemma}
\begin{proof}
    The interpretation $\intalt{\cdot}{eq:e}$ defined in \cref{lem:necessitye} isolates \labelcref{eq:eprime} in $\axuniprime$.
\end{proof}

\begin{theorem}\label{th:qcprimeminimal}
    $\axuniprime$ is minimal.
\end{theorem}
\begin{proof}
    The necessity of \labelcref{eq:p,,eq:pplus,,eq:hh,,eq:bg,,eq:cx,,eq:cz,,eq:zn} in $\axuniprime$ is proved as in $\axuni$ (see \cref{lem:necessityp,,lem:necessitypplus,,lem:necessityhh,,lem:necessitybg,,lem:necessitycx,,lem:necessitycz,,lem:necessityzn}).
    The necessity of \labelcref{eq:z,,eq:Zplus,,eq:eprime} in $\axuniprime$ is proved by \cref{lem:necessityzprime,,lem:necessityzplus,,lem:necessityeprime}.
\end{proof}
\chapter{Extensions}\label{ch:ex}

\chaptertoc

\setboolean{english}{true}
\ifthenelse{\boolean{english}}{
    In this chapter, we present three extensions of $\catuni$, defining three new graphical languages---$\catiso$, $\catanc$, and $\catdis$---corresponding to different classes of quantum circuits. For each of them, we provide a complete axiomatization, which essentially corresponds to an enriched version of the axiomatization for unitary quantum circuits established in Chapter \ref{ch:qc}, with additional axioms governing the behavior of new primitives specific to each language.

    The first extension, $\catiso$, represents \emph{isometric quantum circuits}, which allow expressing the initialization of qubits in a specific state. This language can thus implement more quantum operations than $\catuni$. Precisely, it can implement all isometric operations, of which unitary operations are a special case. Isometric operations are quantum transformations that preserve all the information contained in a state while allowing it to be encoded into a larger system. Although this extension is interesting in its own right, it is mostly useful to us as an intermediate step in developing the second extension, $\catanc$. This latter language represents \emph{ancillable quantum circuits}, which also express exactly the isometric operations. However, $\catanc$ additionally allows qubits to be released once they become unnecessary, and thus makes it possible to add auxiliary qubits---called \emph{ancillas}---to temporarily increase the workspace. In order to guarantee that the overall evolution remains isometric, a qubit can only be released if it is in a specific state. This type of quantum circuit has many practical applications, in particular in the construction of quantum oracles \cite{nielsenchuang}, or in the parallelization of quantum circuits, which often involves a trade-off between space and time.

    In the context of $\catanc$ (but not $\catiso$), one can escape the impossibility result established in Chapter \ref{ch:qc} and remove the axiom involving an arbitrary number of qubits. This yields a complete axiomatization for ancillable quantum circuits consisting only of local axioms involving at most $3$ qubits. This significant simplification can also be applied to our third extension, $\catdis$, representing \emph{discardable quantum circuits}. Indeed, one can use an already established construction to extend our completeness results to CPTP maps (Completely Positive Trace-Preserving maps) \cite{discardconstruction}, which form a more general class of quantum operations with which quantum measurements and hybrid classical/quantum computation can be expressed. In this graphical language, any qubit can be discarded, regardless of its state.
}{
    Dans ce chapitre, nous présentons trois extensions de $\catuni$, en définissant trois nouveaux langages graphiques---$\catiso$, $\catanc$, et $\catdis$---correspondant à des classes différentes de circuits quantiques. Pour chacun d'entre eux, nous fournissons une axiomatisation complète, qui correspond essentiellement à une version enrichie de l'axiomatisation des circuits quantiques unitaires établie dans le chapitre \ref{ch:qc}, avec des axiomes supplémentaires régissant le comportement de nouvelles primitives propres à chaque langage.

    La première extension, $\catiso$, représente les \emph{circuits quantiques isométriques}, qui permettent d'exprimer l'initialisation de qubits dans un état spécifique. Ainsi, ce langage permet d'implémenter davantage d'opérations quantiques que $\catuni$. Précisément, il permet d'implémenter toutes les opérations isométriques, dont les opérations unitaires constituent un cas particulier. Les opérations isométriques sont des transformations quantiques qui préservent toute l'information contenue dans un état tout en permettant de l'encoder dans un système de plus grande taille. Bien que cette extension soit intéressante en tant que telle, elle nous est surtout utile en tant qu'étape intermédiaire dans l'élaboration de la seconde extension $\catanc$. Cette dernière représente les \emph{circuits quantiques ancillables} qui expriment, eux aussi, exactement les opérations isométriques. En revanche, $\catanc$ permet aussi de libérer des qubits lorsqu'ils deviennent inutiles, et ainsi donne la possibilité d'ajouter des qubits auxiliaires---appelés \emph{ancillas}---pour augmenter temporairement l'espace de travail. Afin de garantir que l'évolution globale soit isométrique, on ne peut libérer un qubit que s'il se trouve dans un état spécifique. Ce type de circuits quantiques admet de nombreuses applications pratiques, notamment dans la construction d'oracles quantiques \cite{nielsenchuang}, ou dans la parallélisation de circuits quantiques qui implique souvent un compromis entre l'espace et le temps.

    Dans le contexte de $\catanc$ (mais pas de $\catiso$), on peut échapper au résultat d'impossibilité établi dans le chapitre \ref{ch:qc} et supprimer l'axiome faisant intervenir un nombre arbitraire de qubits. On obtient ainsi une axiomatisation complète pour les circuits quantiques ancillables ne comportant que des axiomes locaux qui impliquent au plus $3$ qubits. Cette simplification significative peut être aussi appliquée à notre troisième extension, $\catdis$, représentant les \emph{circuits quantiques jetables}. En effet, on peut utiliser une construction déjà établie pour étendre nos résultats de complétude aux opérations CPTP (en anglais, Completely Positive Trace-Preserving maps) \cite{discardconstruction}, qui forment une classe d'opérations quantiques plus générale avec laquelle on peut exprimer les mesures quantiques et le calcul hybride classique/quantique. Dans ce langage graphique, on peut faire disparaître un sous-système en jetant certains qubits. Contrairement à $\catanc$, n'importe quel qubit peut être jeté dans $\catdis$, quel que soit son état.
}

\section{Isometric quantum circuits}\label{sec:ex:iso}

\subsection{The PROP $\catiso$}

We define \emph{isometric quantum circuits} as the freely generated PROP (see \cref{def:freeprop}) whose PROP-signature $\sigiso$ contains the five kinds of generators
\begin{gather*}
    \tf{qc/palpha}:0\to 0, \hspace{2em}
    \tf{qc/Zalpha}:1\to 1, \hspace{2em}
    \tf{qc/H}:1\to 1,\hspace{2em}
    \tf{qc/CNOT}:2\to 2, \\[0.5em]
    \tf{ex/winit}:0\to 1,
\end{gather*}
where the first two are parametrized by $\alpha\in\R$. In the following we may use the notation \tf{ex/winitn} to denote $n$ generators \tf{ex/winit} in parallel.

\begin{definition}[isometric quantum circuits]\label{def:qciso}
    \index{isometric quantum circuits}
    \nomenclature{$\catiso$}{PROP of isometric quantum circuits}
    \nomenclature{$\sigiso$}{signature of isometric quantum circuits}
    $\catiso\defeq\cat{PROP}_{\sigiso}$.
\end{definition}

\index{qubit initialization}
Notice that $\siguni\subset\sigiso$ and the only new generator is \tf{ex/winit}, which corresponds to the qubit initialization in the state $\ket{0}$. This implies $\catuni\hookrightarrow\catiso$, and the circuits of $\catuni$ are exactly the circuits of $\catiso$ containing no $\tf{ex/winit}$ gates. In fact, isometric quantum circuits allow expressing more quantum operations, namely isometries (see \cref{def:isometries,ex:proplinisouni}).

\begin{definition}[standard interpretation]\label{def:iqcinterpretation}
    \nomenclature{$\intiso{\cdot}$}{standard interpretation of isometric quantum circuits}
    Let $\intiso{\cdot}:\catiso\to\catisomap{2}$ be the \emph{standard interpretation} of isometric quantum circuits, inductively defined as
    \begin{gather*}
        \intiso{C_1\seqop C_2}\defeq\intiso{C_1}\seqop\intiso{C_2}, \hspace{2em}
        \intiso{C_1\parop C_2}\defeq\intiso{C_1}\parop\intiso{C_2}, \\[0.5em]
        \intiso{\tf{ex/winit}}\defeq\ket{0}, \hspace{2em}
        \intiso{g}\defeq\intuni{g}\,\text{for any}\,g\in\siguni.
    \end{gather*}
\end{definition}

As stated in the following proposition, the choice of the generators ensures that any isometry can be expressed as an isometric quantum circuit.

\begin{proposition}\label{prop:iqcuniversality}
    $\catiso$ is universal for $\catisomap{2}$.
\end{proposition}
\begin{proof}
    For any isometry $V\in\catisomap{2}(k,n+k)$ there exists a unitary $U\in\catunimap{2}(n+k,n+k)$ such that $V=U(\ket{0}^{\parop n}\parop\idmat{2^k})$ \cite{nielsenchuang}. By universality of $\catuni$ (see \cref{prop:qcuniversality}), there exists $C\in\catuni(n+k,n+k)$ such that $\intuni{C}=U$ and $\intiso{(\tf{ex/winit}^{\parop n}\parop\id{k})\seqop C}=V$.
\end{proof}

\begin{example}
    The qubit initialization in the state $\ket{1}$ and the copy $\ket{x}\mapsto\ket{xx}$ can respectively be expressed in $\catiso$ as
    \begin{gather*}
        \tf{ex/binitdef}
        \hspace{2em}\text{and}\hspace{2em}
        \tf{ex/copy}.
    \end{gather*}
\end{example}

\nomenclature{$\axiso$}{axiomatization of isometric quantum circuits}
The PROP $\catiso$ is equipped with the axiomatization $\axiso$ depicted in \cref{fig:axiso}, yielding the graphical language $\catiso/\axiso$. Every axiom of $\axuni$ is also in $\axiso$, and there are also two new axioms, namely \labelcref{eq:iz,,eq:icx}. These new axioms reveal that \tf{ex/winit} behaves as an annihilator on Z-rotations and on the control of a CNOT.

\begin{figure}[t!]
    \begin{figurebox}\begin{center}
        \vspace{-1.5em}
        \hspace{-1em}\begin{subfigure}{4.5cm}
            \begin{equation}\label{eq:iz}\tag{$\textup{iz}$}
                \tf{ex/iz_left}=\tf{ex/iz_right}
            \end{equation}
        \end{subfigure}\hspace{2em}
        \begin{subfigure}{4.1cm}
            \begin{equation}\label{eq:icx}\tag{$\textup{icx}$}
                \tf{ex/icx_left}=\tf{ex/icx_right}
            \end{equation}
        \end{subfigure}

        \hspace{-1em}\begin{subfigure}{2.9cm}
            \begin{equation*}\tag{$\textup{p}$}
                \tf{qc/p_left}=\tf{qc/p_right}
            \end{equation*}
        \end{subfigure}\hspace{2em}
        \begin{subfigure}{4.3cm}
            \begin{equation*}\tag{$\textup{p}+$}
                \tf{qc/pplus_left}=\tf{qc/pplus_right}
            \end{equation*}
        \end{subfigure}\hspace{2em}
        \begin{subfigure}{4.2cm}
            \begin{equation*}\tag{$\textup{z}$}
                \tf{ex/z_left}=\tf{ex/z_right}
            \end{equation*}
        \end{subfigure}

        \hspace{-1em}\begin{subfigure}{4.6cm}
            \begin{equation*}\tag{$\textup{hh}$}
                \tf{qc/hh_left}=\tf{qc/hh_right}
            \end{equation*}
        \end{subfigure}\hspace{2em}
        \begin{subfigure}{7.5cm}
            \begin{equation*}\tag{$\textup{h}$}
                \tf{qc/h_left}=\tf{qc/h_right}
            \end{equation*}
        \end{subfigure}

        \hspace{-1em}\begin{subfigure}{9.5cm}
            \begin{equation*}\tag{$\textup{e}$}
                \tf{qc/e_left}=\tf{qc/e_right}
            \end{equation*}
        \end{subfigure}

        \hspace{-1em}\begin{subfigure}{4.6cm}
            \begin{equation*}\tag{$\textup{bg}$}
                \tf{qc/bg_left}=\tf{qc/bg_right}
            \end{equation*}
        \end{subfigure}\hspace{2em}
        \begin{subfigure}{5.2cm}
            \begin{equation*}\tag{$\textup{cx}$}
                \tf{qc/cx_left}=\tf{qc/cx_right}
            \end{equation*}
        \end{subfigure}

        \hspace{-1em}\begin{subfigure}{7.6cm}
            \begin{equation*}\tag{$\textup{cz}$}
                \tf{qc/cz_left}=\tf{qc/cz_right}
            \end{equation*}
        \end{subfigure}\hspace{2em}
        \begin{subfigure}{5.1cm}
            \begin{equation*}\tag{$\textup{z}_n$}
                \tf{qc/zn_left}=\tf{qc/zn_right}
            \end{equation*}
        \end{subfigure}
    \end{center}\end{figurebox}
    \caption{Axiomatization $\axiso$ for $\catiso$. \label{fig:axiso}}
\end{figure}

\begin{proposition}\label{prop:iqcsoundness}
    $\catiso/\axiso$ is sound.
\end{proposition}
\begin{proof}
    Similarly to \cref{prop:qcsoundness}, it is enough to check that $\intiso{L}=\intiso{R}$ for any axiom $(L=R)\in\axiso$, which is done by direct computation.
\end{proof}

\subsection{Generalized cosine-sine decomposition}

As a step toward completeness of $\catiso/\axiso$, we introduce the \emph{generalized cosine-sine decomposition (GCSD)}, which is a generalization of the already-established \emph{cosine-sine decomposition (CSD)} \cite{csdhistory}. All considered matrices are complex, and we write $A:n\times m$ when the matrix $A$ has $n$ rows and $m$ columns. 

\index{RQ-decomposition}
\index{QL-decomposition}
\index{SVD-decomposition}
First recall some usual decompositions of an arbitrary square matrix $A:n\times n$. The \emph{RQ decomposition (RQD)} states that there exist a unitary matrix $Q:n\times n$ and an upper-triangular matrix $R:n\times n$ with real non-negative diagonal elements such that $A=RQ$. The \emph{QL decomposition (QLD)} states that there exist a unitary matrix $Q:n\times n$ and a lower-triangular matrix $L:n\times n$ with real non-negative diagonal elements such that $A=QL$. The \emph{singular value decomposition (SVD)} states that there exist two unitary matrices $U,V:n\times n$ and a real diagonal matrix $D=\diag(d_1,d_2,\dots,d_n)$ satisfying $d_1\ge d_2\ge\dots\ge d_n\ge 0$ and such that $A=UDV$ \cite{matrixalgebra}.

\begin{lemma}\label{lem:triangulardiagonal}
    If $L:n\times n$ is a lower-triangular matrix and $L^\dagger L$ is diagonal with non-zero diagonal elements, then $L$ is diagonal. If $R:n\times n$ is an upper-triangular matrix and $RR^\dagger$ is diagonal with non-zero diagonal elements, then $R$ is diagonal.
\end{lemma}
\begin{proof}
    We prove the statement for a lower-triangular matrix $L:n\times n$ by induction on $n$ (the statement for an upper-triangular matrix $R$ follows because $R^\dagger$ is a lower-triangular matrix such that $(R^\dagger)^\dagger R^\dagger=RR^\dagger$ is diagonal with non-zero elements). The base case $n=1$ is trivial. For the induction case where $L:(n+1)\times(n+1)$, let $D\defeq L^\dagger L$. Notice that $D_{n+1,n+1}=|L_{n+1,n+1}|^2\ne 0$ and $D_{i,n+1}=\overline{L_{n+1,i}}L_{n+1,n+1}=0$ for any $i\in\natset{n}$, which implies $L_{n+1,n+1}\ne 0$ and $L_{n+1,i}=0$. Hence, all non-diagonal elements of the last row and last column of $L$ are zeros, and we can use the IH on the submatrix obtained by deleting the last row and the last column of $L$.
\end{proof}

\begin{lemma}[\cite{csdhistory}]\label{lem:csd}
    \index{CS-decomposition}
    Given a unitary matrix $U:2n\times 2n$, the \emph{cosine-sine decomposition (CSD)} states that there exist unitary matrices $A_0,A_1,B_0,B_1:n\times n$, and real diagonal matrices $D_c,D_s:n\times n$ with non-negative elements such that $D_c^2+D_s^2=\idmat{n}$ and 
    \begin{gather*}
        U=\left[\begin{array}{c|c}
            A_0 & 0 \\
            \hline
            0 & A_1
        \end{array}\right]\cdot\left[\begin{array}{c|c}
            D_c & -D_s\\
            \hline
            D_s & D_c
        \end{array}\right]\cdot\left[\begin{array}{c|c}
            B_0 & 0 \\
            \hline
            0 & B_1
        \end{array}\right].
    \end{gather*}
\end{lemma}

\begin{lemma}\label{lem:gcsd}
    \index{GCS-decomposition}
    Given a unitary matrix $U:(2n-k)\times (2n-k)$ where $n\ge k\ge0$, the \emph{generalized cosine-sine decomposition (GCSD)} states that there exist unitary matrices $A_0,B_0:(n-k)\times (n-k)$, $A_1,B_1:n\times n$ and real diagonal matrices $D_c,D_s:(n-k)\times (n-k)$ with non-negative elements such that $D_c^2+D_s^2=\idmat{n-k}$ and
    \begin{gather*}
        \left[\begin{array}{c|c}
            \idmat{k} & 0 \\
            \hline
            0 & U
        \end{array}\right]=\left[\begin{array}{c|c|c}
            \idmat{k} & 0 & 0 \\
            \hline
            0 & A_0 & 0 \\
            \hline
            0 & 0 & A_1
        \end{array}\right]\cdot\left[\begin{array}{c|c|c|c}
            \idmat{k} & 0 & 0 & 0 \\
            \hline
            0 & D_c & 0 & -D_s\\
            \hline
            0 & 0 & \idmat{k} & 0\\
            \hline
            0 & D_s & 0 & D_c
        \end{array}\right]\cdot\left[\begin{array}{c|c|c}
            \idmat{k} & 0 & 0 \\
            \hline
            0 & B_0 & 0 \\
            \hline
            0 & 0 & B_1
        \end{array}\right].
    \end{gather*}
\end{lemma}
\begin{proof}
    Let $\hat{U}\defeq \idmat{k}\oplus U$. We can split $U$ into four blocks $U_{00}:(n-k)\times (n-k)$, $U_{01}:(n-k)\times n$, $U_{10}:n\times (n-k)$ and $U_{11}:n\times n$. Notice that the unitarity of $U$ implies the unitarity of $\hat{U}$.
    \begin{gather*}
        \hat{U}=\left[\begin{array}{c|c|c}
            \idmat{k} & 0 & 0 \\
            \hline
            0 & U_{00} & U_{01} \\
            \hline
            0 & U_{10} & U_{11}
        \end{array}\right]
    \end{gather*}

    Then, let $A_0DB_0$ be the SVD of $U_{00}$, which yields the following decomposition.
    \begin{gather*}
        \hat{U}=\left[\begin{array}{c|c|c}
            \idmat{k} & 0 & 0 \\
            \hline
            0 & A_0DB_0 & U_{01} \\
            \hline
            0 & U_{10} & U_{11}
        \end{array}\right]
        =\left[\begin{array}{c|c|c}
            \idmat{k} & 0 & 0 \\
            \hline
            0 & A_0 & 0 \\
            \hline
            0 & 0 & \idmat{n}
        \end{array}\right]\cdot\left[\begin{array}{c|c|c}
            \idmat{k} & 0 & 0 \\
            \hline
            0 & D & A_0^\dagger U_{01} \\
            \hline
            0 & U_{10}B_0^\dagger & U_{11}
        \end{array}\right]\cdot\left[\begin{array}{c|c|c}
            \idmat{k} & 0 & 0 \\
            \hline
            0 & B_0 & 0 \\
            \hline
            0 & 0 & \idmat{n}
        \end{array}\right]
    \end{gather*}

    Using respectively the RQD and QLD, we get
    \begin{gather*}
        \left[\begin{array}{c}0 \\ \hline A_0^\dagger U_{01}\end{array}\right]=RQ
        \hspace{3em}\textup{and}\hspace{3em}
        \left[\begin{array}{c|c}0 & U_{10}B_0^\dagger\end{array}\right]=A_1L
    \end{gather*}
    where $R:n\times n$ is upper-triangular, $L:n\times n$ is lower-triangular and $A_1,Q:n\times n$ are unitaries. Then, the middle matrix can be further decomposed as follows.
    \begin{gather*}
        \left[\begin{array}{c|c}
            \begin{array}{c|c}
                \idmat{k} & 0 \\
                \hline
                0 & D
            \end{array} & RQ \\
            \hline
            A_1L & U_{11}
        \end{array}\right]
        =\left[\begin{array}{c|c|c}
            \idmat{k} & 0 & 0 \\
            \hline
            0 & \idmat{n-k} & 0 \\
            \hline
            0 & 0 & A_1
        \end{array}\right]\cdot\left[\begin{array}{c|c}
            \begin{array}{c|c}
                \idmat{k} & 0 \\
                \hline
                0 & D
            \end{array} & R \\
            \hline
            L & A_1^\dagger U_{11}Q^\dagger
        \end{array}\right]\cdot\left[\begin{array}{c|c|c}
            \idmat{k} & 0 & 0 \\
            \hline
            0 & \idmat{n-k} & 0 \\
            \hline
            0 & 0 & Q
        \end{array}\right]
    \end{gather*}

    The unitarity of $\hat{U}$ forces the elements of the diagonal matrix $D$ to be between $0$ and $1$, and the SVD sorts them from largest to smallest. Let $\ell\ge k$ be such that the first $\ell-k$ diagonal elements of $D$ are $1$s and let $D_{00}:(n-\ell)\times(n-\ell)$ be the submatrix of $D$ which has only elements strictly smaller than $1$, which implies
    \begin{gather*}
        \left[\begin{array}{c|c}
            \idmat{k} & 0 \\
            \hline
            0 & D
        \end{array}\right]=\left[\begin{array}{c|c}
            \idmat{\ell} & 0 \\
            \hline
            0 & D_{00}
        \end{array}\right].
    \end{gather*}
    Then, we can split $V\defeq A_1^\dagger U_{11}Q^\dagger:n\times n$ into four blocks $V_{00}:\ell\times\ell$, $V_{01}:\ell\times(n-\ell)$, $V_{10}:(n-\ell)\times\ell$ and $V_{11}:(n-\ell)\times(n-\ell)$. Moreover, the orthonormality of the first $\ell$ rows and columns of $\hat{U}$ forces the middle matrix to have the form
    \begin{gather*}
        \left[\begin{array}{c|c|c|c}
            \idmat{\ell} & 0 & 0 & 0 \\
            \hline
            0 & D_{00} & 0 & D_{01}\\
            \hline
            0 & 0 & V_{00} & V_{01}\\
            \hline
            0 & D_{10} & V_{10} & V_{11}
        \end{array}\right]
    \end{gather*}
    where $D_{01}:(n-\ell)\times(n-\ell)$ is the resulting upper-triangular submatrix of $R$ and $D_{10}:(n-\ell)\times(n-\ell)$ is the resulting lower-triangular submatrix of $L$. The unitarity of $\hat{U}$ implies that 
    \begin{gather*}
        D_{00}D_{00}^\dagger+D_{01}D_{01}^\dagger=\idmat{n-\ell}
        \hspace{3em}\textup{and}\hspace{3em}
        D_{00}^\dagger D_{00}+D_{10}^\dagger D_{10}=\idmat{n-\ell}
    \end{gather*}
    where $D_{00}D_{00}^\dagger=D_{00}^\dagger D_{00}=D_{00}^2$ is diagonal with only non-negative strictly smaller than $1$ elements. Thus, $D_{01}D_{01}^\dagger$ and $D_{10}^\dagger D_{10}$ are diagonal with non-zero diagonal elements and \cref{lem:triangulardiagonal} forces $D_{01}$ and $D_{10}$ to be diagonal (with real non-negative diagonal elements as the diagonal elements of the RQD and QLD are so). Thus, $D_{00}^2+D_{01}^2=\idmat{n-\ell}=D_{00}^2+D_{10}^2$ which implies $D_s'\defeq D_{10}=D_{01}$. Notice that all diagonal elements of $D_s'$ are $>0$. Moreover, the unitarity of $\hat{U}$ implies $V_{01}D_s'=0$ and $D_s'V_{10}=0$, which forces $V_{01}=0$ and $V_{10}=0$.
    Let $D_c'\defeq D_{00}$. Again, the unitarity of $\hat{U}$ implies $D_s'D_c'+V_{11}D_s'=0$, which forces $V_{11}=-D_c'$. Then, the middle matrix can be further decomposed as follows.
    \begin{gather*}
        \left[\begin{array}{c|c|c|c}
            \idmat{\ell} & 0 & 0 & 0 \\
            \hline
            0 & D_c' & 0 & D_s'\\
            \hline
            0 & 0 & V_{00} & 0\\
            \hline
            0 & D_s' & 0 & -D_c'
        \end{array}\right]
        =\left[\begin{array}{c|c|c|c}
            \idmat{\ell} & 0 & 0 & 0 \\
            \hline
            0 & D_c' & 0 & -D_s'\\
            \hline
            0 & 0 & \idmat{\ell} & 0\\
            \hline
            0 & D_s' & 0 & D_c'
        \end{array}\right]\cdot\left[\begin{array}{c|c|c|c}
            \idmat{\ell} & 0 & 0 & 0 \\
            \hline
            0 & \idmat{n-\ell} & 0 & 0\\
            \hline
            0 & 0 & V_{00} & 0\\
            \hline
            0 & 0 & 0 & -\idmat{n-\ell}
        \end{array}\right]
    \end{gather*}

    Finally, we can pad $D_c'$ with $1$s and $D_s'$ with $0$s to get $D_c,D_s:(n-k)\times(n-k)$ such that
    \begin{gather*}
        \left[\begin{array}{c|c}
            \idmat{\ell} & 0 \\
            \hline
            0 & D_c'
        \end{array}\right]=\left[\begin{array}{c|c}
            \idmat{k} & 0 \\
            \hline
            0 & D_c
        \end{array}\right]
        \hspace{3em}\textup{and}\hspace{3em}
        \left[\begin{array}{c|c}
            0_\ell & 0 \\
            \hline
            0 & D_s'
        \end{array}\right]=\left[\begin{array}{c|c}
            0_k & 0 \\
            \hline
            0 & D_s
        \end{array}\right]
    \end{gather*}
    where $0_k$ represents the $k\times k$ zero matrix. All put together we get the following decomposition.
    \begin{gather*}
        \hat{U}=\left[\begin{array}{c|c|c}
            \idmat{k} & 0 & 0 \\
            \hline
            0 & A_0 & 0 \\
            \hline
            0 & 0 & A_1
        \end{array}\right]\cdot\left[\begin{array}{c|c|c|c}
            \idmat{k} & 0 & 0 & 0 \\
            \hline
            0 & D_c & 0 & -D_s\\
            \hline
            0 & 0 & \idmat{k} & 0\\
            \hline
            0 & D_s & 0 & D_c
        \end{array}\right]\cdot\left[\begin{array}{c|c|c}
            \idmat{n} & 0 & 0 \\
            \hline
            0 & V_{00} & 0\\
            \hline
            0 & 0 & -\idmat{n-\ell}
        \end{array}\right]\cdot\left[\begin{array}{c|c|c}
            \idmat{k} & 0 & 0 \\
            \hline
            0 & B_0 & 0 \\
            \hline
            0 & 0 & Q
        \end{array}\right]
    \end{gather*}
    
    And we are done with $B_1\defeq\left[\begin{array}{c|c}
            V_{00} & 0 \\
            \hline
            0 & -\idmat{n-\ell}
        \end{array}\right]Q$.
\end{proof}

\subsection{Completeness}

As explained previously, all unitary quantum circuits are also isometric quantum circuits and the axioms of $\axuni$ are also in $\axiso$. In particular, this means that every derivation performed in $\catuni/\axuni$ can also be performed in $\catiso/\axiso$. This is stated in general terms in the following lemma where $\axunik{k}$ and $\axisok{k}$ respectively denote the axiomatizations $\axuni$ and $\axiso$ restricted to axioms involving at most $k$ qubits.

\begin{lemma}\label{lem:axvan2axiso}
    \nomenclature{$\axisok{k}$}{restricted axiomatization of isometric quantum circuits}
    $\catuni/\axunik{k}\vdash C_1=C_2\implies\catiso/\axisok{k}\vdash C_1=C_2$ for any $k\in\N$.
\end{lemma}
\begin{proof}
    All the axioms of $\axunik{k}$ are also in $\axisok{k}$.
\end{proof}

Using \cref{lem:axvan2axiso}, we prove the equations depicted in \cref{fig:iqcidentities} in $\catiso/\axisok{3}$. Notice that these equations involve the Toffoli gate as the following shorthand notation (which can be seen as a generalization of \labelcref{eq:CNOTcXpi}).
\begin{gather*}
    \short\left(\tf{ex/tof}\right)=\tf{ex/tofdef}
\end{gather*}

\begin{figure}[t!]
    \begin{figurebox}\begin{center}
        \vspace{-1.5em}
        \hspace{-1em}\begin{subfigure}{4.3cm}
            \begin{equation}\label{eq:TOFTOF}
                \tf{ex/TOFTOF_01}=\tf{ex/TOFTOF_04}
            \end{equation}
        \end{subfigure}\hspace{1em}
        \begin{subfigure}{4.0cm}
            \begin{equation}\label{eq:winitbctrl}
                \tf{ex/winitbctrlS_left}=\tf{ex/winitbctrlS_right}
            \end{equation}
        \end{subfigure}\hspace{1em}
        \begin{subfigure}{4.4cm}
            \begin{equation}\label{eq:winitwctrl}
                \tf{ex/winitwctrlS_left}=\tf{ex/winitwctrlS_right}
            \end{equation}
        \end{subfigure}

        \hspace{-1em}\begin{subfigure}{5.8cm}
            \begin{equation}\label{eq:ctrlancZdef}
                \tf{ex/ctrlancZdef_01}=\tf{ex/ctrlancZdef_16}
            \end{equation}
        \end{subfigure}
    \end{center}\end{figurebox}
\caption{Some equations provable in $\catiso/\axisok{3}$. \label{fig:iqcidentities}}
\end{figure}

\begin{proof}[Proof of \cref{eq:TOFTOF} in $\catiso/\axisok{3}$]
    \begin{gather*}
        \tf{ex/TOFTOF_01}
        \eqeqref{}\tf{ex/TOFTOF_02}
        \eqeqref{eq:ctrlXplus}\tf{ex/TOFTOF_03}
        \eqeqref{eq:ctrlX2pi}\tf{ex/TOFTOF_04}
    \end{gather*}
\end{proof}

\begin{proof}[Proof of \cref{eq:winitbctrl} in $\catiso/\axisok{3}$]
    By induction on the number of controls where the base cases are proved as follows.
    \begin{gather*}
        \tf{ex/winitcRXalpha_01}
        \eqcref{def:ctrl}\tf{ex/winitcRXalpha_02} \\[0.5em]
        \eqeqref{eq:hh,eq:HHCNOT}\tf{ex/winitcRXalpha_03} \\[0.5em]
        \eqeqref{eq:icx}\tf{ex/winitcRXalpha_04}
        \eqeqrefcref{eq:hh,eq:pplus,eq:p0,eq:Zplus,eq:Z0}{def:ctrl}\tf{ex/winitcRXalpha_05}
    \end{gather*}
    \begin{gather*}
        \tf{ex/winitcZalpha_01}
        \eqeqref{eq:cZalphadef}\tf{ex/winitcZalpha_02}
        \eqeqref{eq:iz}\tf{ex/winitcZalpha_03} \\[0.5em]
        \eqeqref{eq:icx}\tf{ex/winitcZalpha_04}
        \eqeqref{eq:Zplus,eq:Z0}\tf{ex/winitcZalpha_05}
    \end{gather*}
    \begin{gather*}
        \tf{ex/winitcpalpha_01}
        \eqcref{def:ctrl}\tf{ex/winitcpalpha_02}
        \eqeqref{eq:iz}\tf{ex/winitcpalpha_03}
    \end{gather*}
    \begin{gather*}
        \tf{ex/winitcXalpha_01}
        \eqcref{def:ctrl}\tf{ex/winitcXalpha_02}
        \eqeqref{eq:iz}\tf{ex/winitcXalpha_03}
        \eqeqref{}\tf{ex/winitcXalpha_04}
    \end{gather*}
    The induction cases are proved as follows.
    \begin{gather*}
        \tf{ex/winitctrlRXalpha_01}
        \eqcref{def:ctrl}\tf{ex/winitctrlRXalpha_02}
        \eqihref\tf{ex/winitctrlRXalpha_03}
        \eqeqref{eq:CNOTCNOT,eq:hh}\tf{ex/winitctrlRXalpha_04}
    \end{gather*}
    \begin{gather*}
        \tf{ex/winitctrlZalpha_01}
        \eqcref{def:ctrl}\tf{ex/winitctrlZalpha_02}
        \eqihref\tf{ex/winitctrlZalpha_03}
        \eqeqref{}\tf{ex/winitctrlZalpha_04}
        \eqeqref{eq:hh}\tf{ex/winitctrlZalpha_05}
    \end{gather*}
    \begin{gather*}
        \tf{ex/winitctrlpalpha_01}
        \eqcref{def:ctrl}\tf{ex/winitctrlpalpha_02}
        \eqeqref{}\tf{ex/winitctrlpalpha_02}
    \end{gather*}
    \begin{gather*}
        \tf{ex/winitctrlXalpha_01}
        \eqcref{def:ctrl}\tf{ex/winitctrlXalpha_02}
        \eqeqref{}\tf{ex/winitctrlXalpha_03}
    \end{gather*}
\end{proof}

\begin{proof}[Proof of \cref{eq:winitwctrl} in $\catiso/\axisok{3}$]
    \begin{gather*}
        \tf{ex/winitwctrlS_01}
        \eqcref{lem:qcunitary,lem:ctrldagger}\tf{ex/winitwctrlS_02}
        \eqeqref{eq:winitbctrl}\tf{ex/winitwctrlS_03}
        \eqcref{lem:ctrlbwremove}\tf{ex/winitwctrlS_04}
    \end{gather*}
\end{proof}

\begin{proof}[Proof of \cref{eq:ctrlancZdef} in $\catiso/\axisok{3}$]
    \begin{gather*}
        \tf{ex/ctrlancZdef_01}
        \eqeqref{eq:winitbctrl}\tf{ex/ctrlancZdef_02}
        \eqcref{lem:ctrlzlift}\tf{ex/ctrlancZdef_03} \\[0.5em]
        \eqeqref{eq:TOFTOF,eq:ctrlZ0,eq:ctrlZplus}\tf{ex/ctrlancZdef_04} \\[0.5em]
        \eqcref{lem:ctrlbwremove}\tf{ex/ctrlancZdef_05} \\[0.5em]
        \eqcref{lem:ctrlbwcommute}\tf{ex/ctrlancZdef_06} \\[0.5em]
        \eqeqref{eq:XX,eq:ctrlZplus,eq:ctrlZ0}\tf{ex/ctrlancZdef_07} \\[0.5em]
        \eqeqref{eq:XX,eq:TOFTOF}\tf{ex/ctrlancZdef_08} \\[0.5em]
        \eqcref{lem:ctrlbwcommute}\tf{ex/ctrlancZdef_09} \\[0.5em]
        \eqeqrefcref{eq:CNOTcXpi}{lem:ctrlbwremove}\tf{ex/ctrlancZdef_10} \\[0.5em]
        \eqcref{lem:ctrlzlift}\tf{ex/ctrlancZdef_11} \\[0.5em]
        \eqeqref{}\tf{ex/ctrlancZdef_12}
        \eqeqref{eq:ctrlZaltdef}\tf{ex/ctrlancZdef_13} \\[0.5em]
        \eqcref{lem:ctrlswap}\tf{ex/ctrlancZdef_14}
        \eqcref{lem:ctrlzlift}\tf{ex/ctrlancZdef_15}
        \eqeqref{eq:winitbctrl}\tf{ex/ctrlancZdef_16}
    \end{gather*}
\end{proof}

Proving that $\catiso/\axiso$ is complete extensively uses the completeness of $\catuni/\axuni$. To relate isometric and unitary quantum circuits, we introduce the following technical lemma allowing to implement an arbitrary isometric quantum circuit as a unitary quantum circuit plugged into some \tf{ex/winit} gates.

\begin{lemma}\label{lem:pulloutinit}
    For any isometric quantum circuit $C\in\catiso(k,n+k)$ there exists a unitary quantum circuit $C'\in\catuni(n+k,n+k)$ such that
    \begin{gather*}
        \catiso/\axiso\vdash\tf{ex/pulloutinit_left}=\tf{ex/pulloutinit_right}.
    \end{gather*}
\end{lemma}
\begin{proof}
    The coherence laws (see \cref{fig:coherencelawsprop}) ensure that we can always move all the \tf{ex/winit} gates to the top left of the circuit.
\end{proof}

The new axioms \labelcref{eq:iz,,eq:icx} can be generalized as follows.

\begin{lemma}\label{lem:oneinitidentity}
    Given a unitary quantum circuit $C\in\catuni(1+k,1+k)$, if for any $x\in\{0,1\}^k$ we have $\intuni{C}\ket{0x}=\ket{0x}$, then 
    \begin{gather*}
        \catiso/\axiso\vdash\tf{ex/oneinitidentity_left}=\tf{ex/oneinitidentity_right}
    \end{gather*}
\end{lemma}
\begin{proof}
    The condition implies that there exists a unitary matrix $U\in\catunimap{2}(k,k)$ such that $\intuni{C}=\idmat{2^k}\oplus U$. By universality of $\catuni$ (see \cref{prop:qcuniversality}), there exists $C'\in\catuni(k,k)$ such that $\intuni{C'}=U$. Then, using the rewrite rules,
    \begin{gather*}
        \tf{qc/h_left}\longrightarrow\tf{qc/h_right}, \\[0.5em]
        \tf{ex/CNOTtoctrlXpi_left}\longrightarrow\tf{ex/CNOTtoctrlXpi_right}, \hspace{2em}
        \tf{ex/SWAPtoctrlXpi_left}\longrightarrow\tf{ex/SWAPtoctrlXpi_right},
    \end{gather*}
    we obtain a circuit $C''\in\catuni(k,k)$ containing only gates for which the control is defined (see \cref{def:ctrl}), while satisfying $\intuni{C''}=U$. Then, with a slight abuse of notation, we can consider the circuit $\lambda^1(C'')\in\catuni(1+k,1+k)$ obtained by controlling each gate of $C''$ by the first qubit and satisfying $\intuni{\lambda^1(C'')}=\intuni{C}$. By completeness of $\catuni/\axuni$ and \cref{lem:axvan2axiso}, we have $\catiso/\axiso\vdash C=\lambda^1(C'')$, and we conclude with the following derivation.
    \begin{gather*}
        \tf{ex/oneinitidentity_left}
        \eqeqref{}\tf{ex/oneinitidentity_mid}
        \eqeqref{eq:winitbctrl}\tf{ex/oneinitidentity_right}
    \end{gather*}
\end{proof}

A direct consequence of \cref{lem:oneinitidentity} is the completeness of $\catiso/\axiso$ for circuits containing at most one initialization. To prove the completeness of $\catiso/\axiso$ for arbitrary circuits we need to generalize \cref{lem:oneinitidentity} to any number of initializations. However, \cref{lem:oneinitidentity} does not generalize straightforwardly and this requires a finer matrix decomposition, namely the GCSD (see \cref{lem:gcsd}).

\begin{lemma}\label{lem:ninitidentity}
    Given a unitary quantum circuit $C\in\catuni(n+k,n+k)$, if for any $x\in\{0,1\}^k$ we have $\intuni{C}\ket{0^nx}=\ket{0^nx}$, then 
    \begin{gather*}
        \catiso/\axiso\vdash\tf{ex/ninitidentity_left}=\tf{ex/ninitidentity_right}
    \end{gather*}
\end{lemma}
\begin{proof}
    By induction on $n$. The case $n=0$ is trivial as there is no \tf{ex/winit}, and we can directly use \cref{lem:axvan2axiso}. Moreover, \cref{lem:oneinitidentity} proves the case $n=1$. Now, suppose $C\in\catuni(1+n+k,1+n+k)$. Let $K\defeq 2^k$ and $N\defeq 2^{n+k}$. The condition implies that there exists a unitary matrix $U:(2N-K)\times(2N-K)$ such that
    \begin{gather*}
        \intiso{C}=\left[\begin{array}{c|c}
            \idmat{K} & 0 \\
            \hline
            0 & U
        \end{array}\right].
    \end{gather*}

    \cref{lem:gcsd} gives the following decomposition
    \begin{gather*}
        \intiso{C}=\left[\begin{array}{c|c|c}
            \idmat{K} & 0 & 0 \\
            \hline
            0 & A_0 & 0 \\
            \hline
            0 & 0 & A_1
        \end{array}\right]\cdot\left[\begin{array}{c|c|c|c}
            \idmat{K} & 0 & 0 & 0 \\
            \hline
            0 & D_c & 0 & -D_s\\
            \hline
            0 & 0 & \idmat{K} & 0\\
            \hline
            0 & D_s & 0 & D_c
        \end{array}\right]\cdot\left[\begin{array}{c|c|c}
            \idmat{K} & 0 & 0 \\
            \hline
            0 & B_0 & 0 \\
            \hline
            0 & 0 & B_1
        \end{array}\right]
    \end{gather*}
    where $A_0,B_0:(N-K)\times (N-K)$ and $A_1,B_1:N\times N$ are unitary matrices, and $D_c,D_s:(N-K)\times (N-K)$ are real diagonal matrices with non-negative elements satisfying $D_c^2+D_s^2=I_{N-K}$. Notice that there exist $\alpha_i\in[0,\nicefrac{\pi}{2}]$ such that
    \begin{gather*}
        D_c=\diag(\cos(\alpha_1),\dots,\cos(\alpha_{N-K}))
        \hspace{1.5em}\text{and}\hspace{1.5em}
        D_s=\diag(\sin(\alpha_1),\dots,\sin(\alpha_{N-K})).
    \end{gather*}

    The sequence of gates $S(\alpha)\defeq\tf{ex/RYalphadef}\in\ctrlgateset^*$ satisfies
    \begin{gather*}
        \intiso{S(\alpha)}=\left[\begin{array}{c|c}
            \cos(\alpha) & -\sin(\alpha) \\
            \hline
            \sin(\alpha) & \cos(\alpha)
        \end{array}\right]
    \end{gather*}
    for any $\alpha\in\R$. Then, the following equality holds.
    \begin{gather*}
        \textstyle\intiso{\prod_{K\le i<N}\Lambda_{\bin(i)}(S(\alpha_{i-K+1}))}=\left[\begin{array}{c|c|c|c}
            \idmat{K} & 0 & 0 & 0 \\
            \hline
            0 & D_c & 0 & -D_s\\
            \hline
            0 & 0 & \idmat{K} & 0\\
            \hline
            0 & D_s & 0 & D_c
        \end{array}\right]
    \end{gather*}
    where $\bin(i)$ is the binary representation of $i$ of size $n+k$ (for instance, $\bin(K)=0^{n-1}10^{k}$ and $\bin(N-1)=1^{n+k}$). Notice that the $(1+j)$-th qubit of $\Lambda_{\bin(i)}(S(\alpha_{i-K+1}))$ is positively controlled if the $j$-th digit of $\bin(i)$ is $1$, and negatively controlled if the $j$-th digit of $\bin(i)$ is $0$. Additionally, let $C_{A_0},C_{B_0},C_{A_1},C_{B_1}\in\catuni(n+k,n+k)$ be such that
    \begin{gather*}
        \interp{C_{A_0}}_{\textup{i}}=\left[\begin{array}{c|c}
            \idmat{K} & 0 \\
            \hline
            0 & A_0
        \end{array}\right], \hspace{2em}
        \interp{C_{B_0}}_{\textup{i}}=\left[\begin{array}{c|c}
            \idmat{K} & 0 \\
            \hline
            0 & B_0
        \end{array}\right], \hspace{2em}
        \interp{C_{A_1}}_{\textup{i}}=A_1, \hspace{2em}
        \interp{C_{B_1}}_{\textup{i}}=B_1.
    \end{gather*}

    Then, following a similar procedure to the proof of \cref{lem:oneinitidentity}, we can use the universality of $\catuni$ to construct the following circuit $C'\in\catuni(1+n+k,1+n+k)$ satisfying $\intiso{C}=\intiso{C'}$,
    \begin{gather*}
        C'\defeq\tf{ex/ninitidentity_01}
    \end{gather*}
    where the notation \tf{qc/bwcontrol} may represent either a positive control or a negative control. Then, the following derivation concludes the proof.
    \begin{gather*}
        \tf{ex/ninitidentity_02}
        \eqeqref{}\tf{ex/ninitidentity_03} \\[0.5em]
        \eqeqref{eq:winitbctrl,eq:winitwctrl}\tf{ex/ninitidentity_04} \\[0.5em]
        \eqihref\tf{ex/ninitidentity_05} \\[0.5em]
        \eqeqref{eq:winitbctrl}\tf{ex/ninitidentity_06}
        \eqeqref{eq:winitbctrl,eq:winitwctrl}\tf{ex/ninitidentity_07}
        \eqihref\tf{ex/ninitidentity_08}
    \end{gather*}
    Notice that all the $\Lambda_{\bin(i)}(S(\alpha_{i-K+1}))$ can be removed using \labelcref{eq:winitbctrl} because every bitstring $\bin(i)$ satisfying $K\le i<N$ has at least one $1$ in its first $n$ digits. Indeed, each controlled gate has at least one positive control in front of an initialization, which ensures that \labelcref{eq:winitbctrl} is applicable.
\end{proof}

We are now ready to prove the completeness of $\catiso/\axiso$.

\begin{theorem}\label{th:iqccompleteness}
    $\catiso/\axiso$ is complete.
\end{theorem}
\begin{proof}
    This is a consequence of \cref{lem:ninitidentity}. More precisely, given two isometric quantum circuits $C_1,C_2\in\catiso(k,n+k)$ such that $\intiso{C_1}=\intiso{C_2}$, we have the following derivation.
    \begin{gather*}
        \tf{ex/iqccompleteness_01}
        \eqcref{lem:pulloutinit}\tf{ex/iqccompleteness_02}
        \eqcref{lem:qcunitary}\tf{ex/iqccompleteness_03} \\[0.5em]
        \eqcref{lem:ninitidentity}\tf{ex/iqccompleteness_04}
        \eqcref{lem:pulloutinit}\tf{ex/iqccompleteness_05}
    \end{gather*}
\end{proof}

\section{Ancillable quantum circuits}\label{sec:ex:anc}

\subsection{The PROPs $\catpos$ and $\catanc$}

In this section, we define \emph{ancillable quantum circuits} as the PROP $\catanc$. Just as in $\catiso$, we can initialize fresh qubits in the state $\ket{0}$, but we can also release qubits when they become useless. To guarantee that the overall evolution is an isometry, qubits can only be released when they are in the state $\ket{0}$ to ensure that the states of other qubits are not disturbed. This condition makes the definition of $\catanc$ a bit tedious. Unlike $\catuni$ and $\catiso$, the PROP $\catanc$ is not directly freely generated by some generators. Instead, we first define the freely generated PROP $\catpos$ of \emph{post-selectable quantum circuits} and define $\catanc$ to be a restriction of $\catpos$.

We define $\catpos$ as the freely generated PROP (see \cref{def:freeprop}) whose PROP-signature $\siganc$ contains the six kinds of generators
\begin{gather*}
    \tf{qc/palpha}:0\to 0, \hspace{2em}
    \tf{qc/Zalpha}:1\to 1, \hspace{2em}
    \tf{qc/H}:1\to 1, \hspace{2em}
    \tf{qc/CNOT}:2\to 2, \\[0.5em]
    \tf{ex/winit}:0\to 1,\hspace{2em}
    \tf{ex/wterm}:1\to 0,
\end{gather*}
where the first two are parametrized by $\alpha\in\R$.

\begin{definition}[post-selectable quantum circuits]\label{def:qcpos}
    \index{post-selectable quantum circuits}
    \nomenclature{$\catpos$}{PROP of post-selectable quantum circuits}
    \nomenclature{$\siganc$}{signature of ancillable quantum circuits}
    $\catpos\defeq\cat{PROP}_{\siganc}$.
\end{definition}

Post-selectable quantum circuits are interpreted as linear maps (see \cref{def:linearmap}) with their standard interpretation $\intpos{\cdot}:\catpos\to\catlinmap{2}$.

\begin{definition}[standard interpretation]\label{def:pqcinterpretation}
    \nomenclature{$\intpos{\cdot}$}{standard interpretation of post-selectable quantum circuits}
    Let $\intpos{\cdot}:\catpos\to\catlinmap{2}$ be the \emph{standard interpretation} of post-selectable quantum circuits, inductively defined as
    \begin{gather*}
        \intpos{C_1\seqop C_2}\defeq\intpos{C_1}\seqop\intpos{C_2}, \hspace{2em}
        \intpos{C_1\parop C_2}\defeq\intpos{C_1}\parop\intpos{C_2}, \\[0.5em]
        \intpos{\tf{ex/winit}}\defeq\ket{0}, \hspace{2em}
        \intpos{\tf{ex/wterm}}\defeq\bra{0}, \hspace{2em}
        \intpos{g}\defeq\intuni{g}\,\text{for any}\,g\in\siguni.
    \end{gather*}
\end{definition}

\begin{remark}
    \index{contraction}
    The functor $\intpos{\cdot}:\catpos\to\catlinmap{2}$ is not full, meaning that $\catpos$ is not universal for linear maps. Actually any linear map $A\in\catlinmap{2}(n,m)$ such that $||A\ket{\phi}||\le||\ket{\phi}||$ for any $\ket{\phi}$, namely all \emph{contractions}, can be implemented as a circuit in $\catpos$. This is not an issue because, in this thesis, we neither study $\catpos$ nor give a completeness result for it. Rather, $\catpos$ is just a step to define $\catanc$ properly.
\end{remark}

Since isometries are linear maps, there is an inclusion $\catisomap{2}\hookrightarrow\catlinmap{2}$, and we can define $\catanc$ and its standard interpretation $\intanc{\cdot}:\catanc\to\catisomap{2}$ as follows.

\begin{definition}[ancillable quantum circuits]\label{def:qcanc}
    \index{ancillable quantum circuits}
    \nomenclature{$\catanc$}{PROP of ancillable quantum circuits}
    \nomenclature{$\intanc{\cdot}$}{standard interpretation of ancillable quantum circuits}
    Let $\catanc$ be the PROP defined by
    \begin{gather*}
        \catanc(n,m)\defeq\left\{C:C\in\catpos(n,m)\;\text{s.t.}\;\intpos{C}\in\catisomap{2}(n,m)\right\}
    \end{gather*}
    for any $n,m\in\N$; and let $\intanc{\cdot}:\catanc\to\catisomap{2}$ be the restriction of $\intpos{\cdot}$ to $\catanc$.
\end{definition}

\index{qubit release}
Notice that $\catanc$ is indeed a PROP because identities and swaps are interpreted in $\catisomap{2}$ and because isometries are closed under sequential and parallel compositions. Moreover, $\siguni\subset\sigiso\subset\siganc$ and the only new generator is \tf{ex/wterm}, which corresponds to the qubit release. This implies $\catuni\hookrightarrow\catiso\hookrightarrow\catanc\hookrightarrow\catpos$, and the circuits of $\catiso$ are exactly the circuits of $\catanc$ containing no $\tf{ex/wterm}$ gates. Notice also that $\catanc(n,m)=\varnothing$ when $m<n$ because all isometries have at least as many outputs as inputs (otherwise, there would be a loss of information).

\begin{proposition}\label{prop:aqcuniversality}
    $\catanc$ is universal for $\catisomap{2}$.
\end{proposition}
\begin{proof}
    This is a direct consequence of $\catiso\hookrightarrow\catanc$ and \cref{prop:iqcuniversality}.
\end{proof}

\nomenclature{$\axanc$}{axiomatization of ancillable quantum circuits}
The PROP $\catanc$ is equipped with the axiomatization $\axanc$ depicted in \cref{fig:axanc}, yielding the graphical language $\catanc/\axanc$. Every axiom of $\axiso$ is also in $\axanc$ except \labelcref{eq:zn}, and there are only two new axioms, namely \labelcref{eq:i,,eq:w}. The axiom \labelcref{eq:i} allows creating a fresh qubit, and the axiom \labelcref{eq:w} expresses an important property of CNOT gates. Notice that \labelcref{eq:w} is neither in $\axuni$ nor in $\axiso$ because it is provable using \labelcref{eq:zn}.

\begin{figure}[t!]
    \begin{figurebox}\begin{center}
        \vspace{-1.5em}
        \hspace{-1em}\begin{subfigure}{3.1cm}
            \begin{equation}\label{eq:i}\tag{$\textup{i}$}
                \tf{ex/i_left}=\tf{ex/i_right}
            \end{equation}
        \end{subfigure}\hspace{2em}
        \begin{subfigure}{4.5cm}
            \begin{equation*}\tag{$\textup{iz}$}
                \tf{ex/iz_left}=\tf{ex/iz_right}
            \end{equation*}
        \end{subfigure}\hspace{2em}
        \begin{subfigure}{4.1cm}
            \begin{equation*}\tag{$\textup{icx}$}
                \tf{ex/icx_left}=\tf{ex/icx_right}
            \end{equation*}
        \end{subfigure}

        \hspace{-1em}\begin{subfigure}{2.9cm}
            \begin{equation*}\tag{$\textup{p}$}
                \tf{qc/p_left}=\tf{qc/p_right}
            \end{equation*}
        \end{subfigure}\hspace{2em}
        \begin{subfigure}{4.3cm}
            \begin{equation*}\tag{$\textup{p}+$}
                \tf{qc/pplus_left}=\tf{qc/pplus_right}
            \end{equation*}
        \end{subfigure}\hspace{2em}
        \begin{subfigure}{4.2cm}
            \begin{equation*}\tag{$\textup{z}$}
                \tf{ex/z_left}=\tf{ex/z_right}
            \end{equation*}
        \end{subfigure}

        \hspace{-1em}\begin{subfigure}{4.6cm}
            \begin{equation*}\tag{$\textup{hh}$}
                \tf{qc/hh_left}=\tf{qc/hh_right}
            \end{equation*}
        \end{subfigure}\hspace{2em}
        \begin{subfigure}{7.5cm}
            \begin{equation*}\tag{$\textup{h}$}
                \tf{qc/h_left}=\tf{qc/h_right}
            \end{equation*}
        \end{subfigure}

        \hspace{-1em}\begin{subfigure}{9.5cm}
            \begin{equation*}\tag{$\textup{e}$}
                \tf{qc/e_left}=\tf{qc/e_right}
            \end{equation*}
        \end{subfigure}

        \hspace{-1em}\begin{subfigure}{4.6cm}
            \begin{equation*}\tag{$\textup{bg}$}
                \tf{qc/bg_left}=\tf{qc/bg_right}
            \end{equation*}
        \end{subfigure}\hspace{2em}
        \begin{subfigure}{5.2cm}
            \begin{equation*}\tag{$\textup{cx}$}
                \tf{qc/cx_left}=\tf{qc/cx_right}
            \end{equation*}
        \end{subfigure}

        \hspace{-1em}\begin{subfigure}{7.6cm}
            \begin{equation*}\tag{$\textup{cz}$}
                \tf{qc/cz_left}=\tf{qc/cz_right}
            \end{equation*}
        \end{subfigure}\hspace{2em}
        \begin{subfigure}{4.8cm}
            \begin{equation*}\tag{$\textup{w}$}
                \tf{qc/w_left}=\tf{qc/w_right}
            \end{equation*}
        \end{subfigure}
    \end{center}\end{figurebox}
    \caption{Axiomatization $\axanc$ for $\catanc$. \label{fig:axanc}}
\end{figure}

\begin{proposition}\label{prop:aqcsoundness}
    $\catanc/\axanc$ is sound.
\end{proposition}
\begin{proof}
    Similarly to \cref{prop:qcsoundness}, it is enough to check that $\intanc{L}=\intanc{R}$ for any axiom $(L=R)\in\axanc$, which is done by direct computation.
\end{proof}

\begin{remark}
    Notice that $\catanc/\axanc$ is not defined as a freely generated PROP (see \cref{def:freeprop}). Still, with a slight abuse of notation, we treat it as a graphical language. This is without ambiguity because $\catanc/\axanc$ can be seen as the quotient of $\catanc$ by the restriction of $\catpos/\axanc\vdash\cdot=\cdot$ to the morphisms of $\catanc$.
\end{remark}

\subsection{Completeness}

As mentioned previously, all isometric quantum circuits are also ancillable quantum circuits and the axioms of $\axiso$ except \labelcref{eq:zn} are also in $\axanc$. This means that every derivation performed in $\catiso/\axiso$ without using \labelcref{eq:zn} can also be performed in $\catanc/\axanc$.

\begin{lemma}\label{lem:axisothree2axanc}
    $\catiso/\axisok{3}\vdash C_1=C_2\implies\catanc/\axanc\vdash C_1=C_2$.
\end{lemma}
\begin{proof}
    All the axioms of $\axisok{3}$ are also in $\axanc$ except \eqrefzn{2}, which is proved as follows (where \cref{lem:axvan2axiso} ensures that \labelcref{eq:ccZalphadef} can be used as it is provable in $\axunik{2}$).
    \begin{gather*}
        \tf{ex/ccZ2pi_01}
        \eqeqref{eq:ccZalphadef,eq:cZminuspi}\tf{ex/ccZ2pi_02}
        \eqeqref{eq:cZalphadef,eq:cz}\tf{ex/ccZ2pi_03} \\[0.5em]
        \eqeqref{eq:hh,eq:HHCNOT}\tf{ex/ccZ2pi_04}
        \eqeqref{}\tf{ex/ccZ2pi_05} \\[0.5em]
        \eqeqref{eq:w}\tf{ex/ccZ2pi_06}
        \eqeqref{eq:CNOTCNOT}\tf{ex/ccZ2pi_07}
        \eqeqref{eq:hh}\tf{ex/ccZ2pi_08}
    \end{gather*}
\end{proof}

Previously, controlled Z-rotation gates have been implemented as shorthand notations (see \cref{def:ctrl}) using an inductive definition. Importantly, given $n\in\N$, an $n$-controlled Z-rotation gate with parameter $\alpha\in\R$ uses some Z-rotation gates with parameter $\nicefrac{\alpha}{2^{n}}$. That is the reason why \labelcref{eq:zn} cannot be proved in $\catuni/\axunik{3}$ (see \cref{lem:necessityzn}) and why an infinite number of instances of \labelcref{eq:zn} is required in $\axuni$ (see \cref{th:unboundedness}). However, using ancillas, we can provably implement $n$-controlled Z-rotation gates without dividing the parameters. This is achieved with \labelcref{eq:ctrlancZdef}, and can be generalized for any $S\in\ctrlgateset^*$ as follows.
\begin{gather*}
    \tf{ex/ctrlancilla_example_left}=\tf{ex/ctrlancilla_example_right}
\end{gather*}

As stated in the following lemma, this allows using \eqrefzn{n-1} to prove \eqrefzn{n}.

\begin{lemma}\label{lem:znaqc}
    \labelcref{eq:zn} is provable in $\catanc/\axanc$ for any $n\ge2$.
\end{lemma}
\begin{proof}
    By induction on $n$, where the base case $n=2$ is proved in \cref{lem:axisothree2axanc} and where the induction case is proved as follows.
    \begin{gather*}
        \tf{ex/zn_01}
        \eqeqref{eq:i}\tf{ex/zn_02}
        \eqeqref{eq:ctrlancZdef}\tf{ex/zn_03}
        \eqihref\tf{ex/zn_04}
        \eqeqref{eq:TOFTOF}\tf{ex/zn_05}
        \eqeqref{eq:i}\tf{ex/zn_06}
    \end{gather*}
\end{proof}

We can then strengthen \cref{lem:axisothree2axanc} as follows.
\begin{lemma}\label{lem:axviso2axanc}
    $\catiso/\axiso\vdash C_1=C_2\implies\catanc/\axanc\vdash C_1=C_2$.
\end{lemma}
\begin{proof}
    All the axioms of $\axiso$ are also in $\axanc$ except \labelcref{eq:zn} which is proved by \cref{lem:znaqc}.
\end{proof}

We are now ready to prove completeness. As $\catiso$ and $\catanc$ express exactly the same linear maps, namely isometries, it is enough to show how to transform any ancillable quantum circuit into an isometric quantum circuit.

\begin{lemma}\label{lem:axvanc2axiso}
    For any ancillable quantum circuit $C\in\catanc(k,n+k)$, there exists an isometric quantum circuit $C'\in\catiso(k,n+k)$ such that $\catanc/\axanc\vdash C=C'$.
\end{lemma}
\begin{proof}
    Using the coherence laws (see \cref{fig:coherencelawsprop}), we can always pull out all the \tf{ex/wterm} gates to transform $C$ into a circuit $C''\seqop(\tf{ex/wterm}^{\parop m}\otimes\id{n+k})$ for some isometric quantum circuit $C''\in\catiso(k,m+n+k)$. Moreover, let $V\defeq\intanc{C}$. By universality of $\catiso$ (see \cref{prop:iqcuniversality}), there exists $C'\in\catiso(k,n+k)$ such that $\intiso{C'}=V$, and $\intanc{C''\seqop(\tf{ex/wterm}^{\parop m}\otimes\id{n+k})}=\intanc{C'}$ implies $\intiso{C''}=\intiso{\tf{ex/winit}^{\parop m}\otimes C'}$ (because the involved circuits are isometric). Then, using the completeness of $\catiso/\axiso$ (see \cref{th:iqccompleteness}) and \cref{lem:axviso2axanc}, we conclude with the following derivation.
    \begin{gather*}
        \tf{ex/axvanc2axiso_01}
        \eqeqref{}\tf{ex/axvanc2axiso_02}
        \eqcref{th:iqccompleteness,lem:axviso2axanc}\tf{ex/axvanc2axiso_03}
        \eqeqref{eq:i}\tf{ex/axvanc2axiso_04}
    \end{gather*}
\end{proof}

\begin{theorem}
    $\catanc/\axanc$ is complete.
\end{theorem}
\begin{proof}
    Direct consequence of \cref{th:iqccompleteness,lem:axviso2axanc,lem:axvanc2axiso}.
\end{proof}

It is remarkable that extending unitary quantum circuits with ancillas allows circumventing the previous impossibility result of \cref{ch:qc} (see \cref{th:unboundedness}). Indeed, $\axanc$ is only made of axioms involving at most three qubits. The main reason it is possible is that ancillable quantum circuits represent more linear maps than unitary quantum circuits, namely isometries versus unitaries.

\begin{remark}
    It turns out that, in these more expressive settings, most of the necessity arguments given in \cref{sec:qc:minimality} do not hold anymore, especially because we can now create fresh qubits using \labelcref{eq:i} and then apply axioms acting on more qubits. In fact, we already know that some axioms can be removed \cite{minimality}. We leave open the question of minimality for $\catanc$.
\end{remark}

\subsection{Application: quantum oracles}

\index{quantum oracle}
\index{standard oracle}
\index{phase oracle}
As an application of ancillable quantum circuits, we investigate their use in the context of quantum oracles, which play a central role in many quantum algorithms, including Grover's search algorithm and amplitude amplification. Unlike \emph{standard oracles}, which store the value of a Boolean function in an auxiliary qubit, \emph{phase oracles} encode the function directly into the phase of a quantum state. This representation is particularly useful because quantum algorithms often exploit interference between amplitudes, making phase information easier to manipulate.

As quantum computing is reversible, we cannot directly implement an arbitrary Boolean function $f:\{0,1\}^n\to\{0,1\}$ as a quantum circuit. Instead, what is commonly done is to consider a standard oracle $C_f\in\catuni(n+1,n+1)$ associated to $f$ satisfying 
\begin{gather*}
    \intuni{C_f}=\ket{x,y}\mapsto\ket{x,y\dirop f(x)},
\end{gather*}
which requires an additional qubit to store the value of $f(x)$ in a reversible way. Another option is to consider a phase oracle $O_f\in\catuni(n,n)$ associated to $f$ satisfying 
\begin{gather*}
    \intuni{O_f}=\ket{x}\mapsto(-1)^{f(x)}\ket{x},
\end{gather*}
with the advantage of using one fewer qubit.

As illustrated by \cref{ex:xor,ex:majority}, we can use the graphical language $\catanc/\axanc$ to compute a phase oracle given a standard oracle. This is achieved with the following equation \labelcref{eq:oracle} relating $C_f$ and $O_f$ using ancillas.
\begin{gather}\label{eq:oracle}
    \tf{ex/oracle_left}=\tf{ex/oracle_right}
\end{gather}

\begin{examplebreakable}\label{ex:xor}
    Let $f:(x,y)\mapsto x\dirop y$ be the ``xor'' Boolean function. Its corresponding standard oracle is defined as
    \begin{gather*}
        \tf{ex/oracle_xor_rev_left}\defeq\tf{ex/oracle_xor_rev_right}
    \end{gather*}
    and satisfies $\intuni{C_f}=\ket{x,y,z}\mapsto\ket{x,y,z\dirop f(x,y)}$. Then, we can find its corresponding phase oracle with the following derivation.
    \begin{gather*}
        \tf{ex/oracle_xor_01}
        \eqeqref{eq:oracle}\tf{ex/oracle_xor_02}
        \eqeqref{eq:hh,eq:HHCNOT}\tf{ex/oracle_xor_03} \\[0.5em]
        \eqeqref{eq:XX}\tf{ex/oracle_xor_04}
        \eqeqref{eq:wCNOT}\tf{ex/oracle_xor_05}
        \eqeqref{eq:icx}\tf{ex/oracle_xor_06} \\[0.5em]
        \eqeqref{eq:i}\tf{ex/oracle_xor_07}
        \eqeqrefcref{eq:hh}{def:shorthand}\tf{ex/oracle_xor_08}
    \end{gather*}
    As desired, $\intuni{O_f}=\ket{x,y}\mapsto(-1)^x(-1)^y\ket{x,y}=(-1)^{f(x,y)}\ket{x,y}$.
\end{examplebreakable}

\begin{examplebreakable}\label{ex:majority}
    Let $g:(x,y,z)\mapsto xy\dirop xz\dirop yz$ be the ``majority'' Boolean function. Its corresponding standard oracle is defined as
    \begin{gather*}
        \tf{ex/oracle_majority_rev_left}\defeq\tf{ex/oracle_majority_rev_right}
    \end{gather*}
    and satisfies $\intuni{C_g}=\ket{x,y,z,t}\mapsto\ket{x,y,z,t\dirop g(x,y,z)}$. Then, we can find its corresponding phase oracle with the following derivation.
    \begin{gather*}
        \tf{ex/oracle_majority_01}
        \eqeqref{eq:oracle}\tf{ex/oracle_majority_02}
        \eqeqref{}\tf{ex/oracle_majority_03} \\[0.5em]
        \eqeqref{eq:hh,eq:ctrlXaltdef}\tf{ex/oracle_majority_04}
        \eqcref{lem:ctrlzlift}\tf{ex/oracle_majority_05} \\[0.5em]
        \eqcref{def:generalizedctrl}\tf{ex/oracle_majority_06}
        \eqeqref{eq:winitwctrl}\tf{ex/oracle_majority_07}
        \eqeqref{eq:i}\tf{ex/oracle_majority_08}
    \end{gather*}
    As desired, $\intuni{O_g}=\ket{x,y,z}\mapsto(-1)^{xy}(-1)^{xz}(-1)^{yz}\ket{x,y,z}=(-1)^{g(x,y,z)}\ket{x,y,z}$.
\end{examplebreakable}

\section{Discardable quantum circuits}\label{sec:ex:dis}

\subsection{The PROP $\catdis$}

We define \emph{discardable quantum circuits} as the freely generated PROP (see \cref{def:freeprop}) whose PROP-signature $\sigdis$ contains the five kinds of generators
\begin{gather*}
    \tf{qc/Zalpha}:1\to 1, \hspace{2em}
    \tf{qc/H}:1\to 1, \hspace{2em}
    \tf{qc/CNOT}:2\to 2 \\[0.5em]
    \tf{ex/winit}:0\to 1, \hspace{2em}
    \tf{ex/discard}:1\to 0, 
\end{gather*}
where the first one is parametrized by $\alpha\in\R$.

\begin{definition}[discardable quantum circuits]\label{def:qcdis}
    \index{discardable quantum circuits}
    \nomenclature{$\catdis$}{PROP of discardable quantum circuits}
    \nomenclature{$\sigdis$}{signature of discardable quantum circuits}
    $\catdis\defeq\cat{PROP}_{\sigdis}$.
\end{definition}

Contrary to unitary, isometric, and ancillable quantum circuits, discardable quantum circuits are interpreted as CPTP maps (see \cref{sec:qm:cptp,ex:propcptp}).

\begin{definition}[standard interpretation]\label{def:dqcinterpretation}
    \nomenclature{$\intdis{\cdot}$}{standard interpretation of discardable quantum circuits}
    Let $\intdis{\cdot}:\catdis\to\catcptpmap{2}$ be the \emph{standard interpretation} of discardable quantum circuits, inductively defined as
    \begin{gather*}
        \intdis{C_1\seqop C_2}\defeq\intdis{C_1}\seqop\intdis{C_2}, \hspace{2em}
        \intdis{C_1\parop C_2}\defeq\intdis{C_1}\parop\intdis{C_2}, \\[0.5em]
        \intdis{\tf{ex/discard}}\defeq\rho\mapsto\trace(\rho), \hspace{2em}
        \intdis{g}\defeq\rho\mapsto\intiso{g}\rho\intiso{g}^\dagger \,\text{for any}\,g\in\sigdis\backslash\{\tf{ex/discard}\}.
    \end{gather*}
\end{definition}

\begin{remark}
    The reason why the global phase \tf{qc/palpha} is not a generator anymore is that its interpretation would be
    \begin{gather*}
        \rho\mapsto\intiso{\tf{qc/palpha}}\rho\intiso{\tf{qc/palpha}}^\dagger=e^{\ii\alpha}\rho e^{-\ii\alpha}=\rho,
    \end{gather*}
    which is the same as the identity.
\end{remark}

As stated in the following proposition, the choice of the generators ensures that any CPTP map can be expressed as a discardable quantum circuit.

\begin{proposition}\label{prop:dqcuniversality}
    $\catdis$ is universal for $\catcptpmap{2}$.
\end{proposition}
\begin{proof}
    According to Stinespring's dilation lemma \cite{stinespring}, any CPTP map $F\in\catcptpmap{2}(n,m)$ can be purified as an isometry $V\in\catisomap{2}(n,m+k)$ such that $F(\rho)=\trace_k(V\rho V^\dagger)$ where $\trace_k$ is the partial trace of the last $k$ qubits. By universality of $\catiso$ (see \cref{prop:iqcuniversality}), there exists $C\in\catiso(n,m+k)$ such that $\intiso{C}=V$. Let $C'\in\catdis(n,m+k)$ be the global-phase-free version of $C$. We have $\intdis{C'}=\rho\mapsto V\rho V^\dagger$, which implies $\intdis{C'\seqop(\id{m}\otimes\tf{ex/discard}^{\otimes k})}=F$.
\end{proof}

As illustrated by \cref{ex:measure,ex:and}, using discardable quantum circuits we can represent quantum measurement, classical computation, and classically controlled gates. This allows reasoning on fault-tolerant computations, error-correcting codes and measurement-based quantum computation for instance \cite{nielsenchuang}.

\begin{example}\label{ex:measure}
    The standard basis measurement can be expressed in $\catdis$ as the following discardable quantum circuit.
    \begin{gather*}
        \intdisbig{\tf{ex/zmeasure_right}}:\left[\begin{array}{cc}
            a & b \\
            c & d
        \end{array}\right]\mapsto\left[\begin{array}{cc}
            a & 0 \\
            0 & d
        \end{array}\right]
    \end{gather*}
    The resulting output wire can be interpreted as a classical bit encoded in a qubit where $a$ and $d$ are respectively the probabilities to be in states $0$ and $1$.
\end{example}

\begin{example}\label{ex:and}
    With the promise that the inputs are classical (meaning that the input mixed state is diagonal), the classical AND gate can be expressed in $\catdis$ as the following discardable quantum circuit
    \begin{gather*}
        \intdisbig{\tf{ex/and}}:\left[\begin{array}{cccc}
            p_{00} & 0 & 0 & 0 \\
            0 & p_{01} & 0 & 0 \\
            0 & 0 & p_{10} & 0 \\
            0 & 0 & 0 & p_{11}
        \end{array}\right]\mapsto\left[\begin{array}{cc}
            p_{00}+p_{01}+p_{10} & 0 \\
            0 & p_{11}
        \end{array}\right]
    \end{gather*}
    where $p_{xy}$ is the probability for the input to be in the state $xy\in\{0,1\}^2$.
\end{example}

\nomenclature{$\axdis$}{axiomatization of discardable quantum circuits}
The PROP $\catdis$ is equipped with the axiomatization $\axdis$ depicted in \cref{fig:axdis}, yielding the graphical language $\catdis/\axdis$. The axioms of $\axdis$ are the ones of $\axanc$ where the global phases have been removed and where \labelcref{eq:i} is replaced by \labelcref{eq:d}, together with three new axioms governing the behavior of \tf{ex/discard}, namely \labelcref{eq:dh,,eq:dz,,eq:dcx}.

\begin{figure}[t!]
    \begin{figurebox}\begin{center}
        \vspace{-1.5em}
        \hspace{-1em}\begin{subfigure}{3.1cm}
            \begin{equation}\label{eq:d}\tag{$\textup{d}$}
                \tf{ex/d_left}=\tf{ex/d_right}
            \end{equation}
        \end{subfigure}\hspace{2em}
        \begin{subfigure}{4.5cm}
            \begin{equation*}\tag{$\textup{iz}$}
                \tf{ex/iz_left}=\tf{ex/iz_right}
            \end{equation*}
        \end{subfigure}\hspace{2em}
        \begin{subfigure}{4.1cm}
            \begin{equation*}\tag{$\textup{icx}$}
                \tf{ex/icx_left}=\tf{ex/icx_right}
            \end{equation*}
        \end{subfigure}

        \hspace{-1em}\begin{subfigure}{4.3cm}
            \begin{equation}\label{eq:dh}\tag{$\textup{dh}$}
                \tf{ex/dh_left}=\tf{ex/dh_right}
            \end{equation}
        \end{subfigure}\hspace{0.7em}
        \begin{subfigure}{4.6cm}
            \begin{equation}\label{eq:dz}\tag{$\textup{dz}$}
                \tf{ex/dz_left}=\tf{ex/dz_right}
            \end{equation}
        \end{subfigure}\hspace{0.7em}
        \begin{subfigure}{4.3cm}
            \begin{equation}\label{eq:dcx}\tag{$\textup{dcx}$}
                \tf{ex/dcx_left}=\tf{ex/dcx_right}
            \end{equation}
        \end{subfigure}

        \hspace{-1em}\begin{subfigure}{4.6cm}
            \begin{equation*}\tag{$\textup{hh}$}
                \tf{qc/hh_left}=\tf{qc/hh_right}
            \end{equation*}
        \end{subfigure}\hspace{2em}
        \begin{subfigure}{6.9cm}
            \begin{equation}\label{eq:hdis}\tag{$\textup{h}_{\textup{dis}}$}
                \tf{qc/h_left}=\tf{ex/hdis_right}
            \end{equation}
        \end{subfigure}

        \hspace{-1em}\begin{subfigure}{4.2cm}
            \begin{equation*}\tag{$\textup{z}$}
                \tf{ex/z_left}=\tf{ex/z_right}
            \end{equation*}
        \end{subfigure}\hspace{1.5em}
        \begin{subfigure}{9.0cm}
            \begin{equation}\label{eq:edis}\tag{$\textup{e}_{\textup{dis}}$}
                \tf{qc/e_left}=\tf{ex/edis_right}
            \end{equation}
        \end{subfigure}

        \hspace{-1em}\begin{subfigure}{4.6cm}
            \begin{equation*}\tag{$\textup{bg}$}
                \tf{qc/bg_left}=\tf{qc/bg_right}
            \end{equation*}
        \end{subfigure}\hspace{2em}
        \begin{subfigure}{5.2cm}
            \begin{equation*}\tag{$\textup{cx}$}
                \tf{qc/cx_left}=\tf{qc/cx_right}
            \end{equation*}
        \end{subfigure}

        \hspace{-1em}\begin{subfigure}{7.6cm}
            \begin{equation*}\tag{$\textup{cz}$}
                \tf{qc/cz_left}=\tf{qc/cz_right}
            \end{equation*}
        \end{subfigure}\hspace{2em}
        \begin{subfigure}{4.8cm}
            \begin{equation*}\tag{$\textup{w}$}
                \tf{qc/w_left}=\tf{qc/w_right}
            \end{equation*}
        \end{subfigure}
    \end{center}\end{figurebox}
    \caption{Axiomatization $\axdis$ for $\catdis$. \label{fig:axdis}}
\end{figure}

\begin{proposition}\label{prop:dqcsoundness}
    $\catdis/\axdis$ is sound.
\end{proposition}
\begin{proof}
    Similarly to \cref{prop:qcsoundness}, it is enough to check that $\intdis{L}=\intdis{R}$ for any axiom $(L=R)\in\axdis$, which is done by direct computation.
\end{proof}

\subsection{Completeness}

To prove the completeness of $\catdis/\axdis$, we use the discard construction \cite{discardconstruction}, which gives a general procedure to transform a graphical language for isometries into a graphical language with discard interpreted as CPTP maps.

\begin{theorem}
    $\catdis/\axdis$ is complete.
\end{theorem}
\begin{proof}
    We apply the discard construction \cite{discardconstruction} to build $\axiso'$ from $\axiso$ by removing all global phases and by adding the equations
    \begin{gather}\label{eq:discardconstruction}
        C\seqop(\tf{ex/discard}^{\otimes m})=(\tf{ex/discard}^{\otimes n})
    \end{gather}
    for any circuit $C\in\catiso(n,m)$. The discard construction guarantees that $\catdis/\axiso'$ is complete. It remains to prove that all axioms of $\axiso'$  can be proved in $\catdis/\axdis$. All the axioms of $\axiso$ except \labelcref{eq:zn} are also in $\axdis$. Moreover, \labelcref{eq:zn} can be proved in $\catdis/\axdis$ following a similar proof as in $\catanc/\axanc$ by replacing each occurrence of \labelcref{eq:i} by \labelcref{eq:d} (and removing each occurrence of \labelcref{eq:p,,eq:pplus}). Finally, each instance of \labelcref{eq:discardconstruction} can be proved using \labelcref{eq:d,,eq:dh,,eq:dz,,eq:dcx}.
\end{proof}

It is remarkable that, just like ancillable quantum circuits, discardable quantum circuits allow circumventing the impossibility result of \cref{ch:qc} (see \cref{th:unboundedness}).

\subsection{Application: quantum teleportation}

\index{quantum teleportation}
As mentioned previously, the ability to initialize fresh qubits and discard unwanted ones makes the graphical language $\catdis/\axdis$ expressive enough to describe quantum protocols involving measurement and classical control (see \cref{ex:measure,ex:and}). As an application, we consider the quantum teleportation protocol, a fundamental primitive of quantum communication \cite{nielsenchuang}.

Quantum teleportation is a protocol that allows an unknown quantum state to be transmitted from one party, Alice, to another, Bob, using a shared entangled pair and the communication of two classical bits. Although no quantum information is physically sent through, the protocol faithfully transfers an arbitrary quantum state to Bob while destroying the original copy held by Alice. Teleportation is a fundamental application of entanglement and illustrates how quantum and classical resources can be combined to achieve tasks that are impossible in classical communication alone.

The protocol can be represented entirely as a discardable quantum circuit using the following shorthand notations. 
\begin{gather*}
    \short\left(\tf{ex/eprdef_left}\right)\defeq\tf{ex/eprdef_right}, \\[0.5em]
    \short\left(\tf{ex/zmeasure_left}\right)\defeq\tf{ex/zmeasure_right}, \hspace{2em}
    \short\left(\tf{ex/xmeasure_left}\right)\defeq\tf{ex/xmeasure_right}, \\[0.5em]
    \short\left(\tf{ex/xctrlclassic_left}\right)\defeq\tf{ex/xctrlclassic_right}, \hspace{2em}
    \short\left(\tf{ex/zctrlclassic_left}\right)\defeq\tf{ex/zctrlclassic_right}.
\end{gather*}

Using the axioms of $\axdis$, we prove \labelcref{eq:teleportation}, showing that the teleportation circuit can be transformed into a single wire, thereby proving that the protocol is equivalent to directly transmitting the quantum state from Alice to Bob.
\begin{gather}\label{eq:teleportation}
    \tf{ex/teleportation_01}=\tf{ex/teleportation_10}
\end{gather}

\begin{proof}[Proof of \cref{eq:teleportation} in $\catdis/\axdis$]
    \begin{gather*}
        \tf{ex/teleportation_01}
        \eqeqref{}\tf{ex/teleportation_02} \\[0.5em]
        \eqeqref{eq:CNOTctrlcom}\tf{ex/teleportation_03}
        \eqeqref{eq:dcx,eq:d}\tf{ex/teleportation_04} \\[0.5em]
        \eqeqref{eq:hh,eq:HHCNOT}\tf{ex/teleportation_05}
        \eqeqref{eq:w,eq:CNOTtrgtcom}\tf{ex/teleportation_06}  \\[0.5em]
        \eqeqref{eq:bg}\tf{ex/teleportation_07}
        \eqeqref{eq:icx,eq:dh,eq:d}\tf{ex/teleportation_08} \\[0.5em]
        \eqeqref{eq:hh,eq:HHCNOT}\tf{ex/teleportation_09}
        \eqeqref{eq:icx,eq:dh,eq:d}\tf{ex/teleportation_10}
    \end{gather*}
\end{proof}
\chapter{Control as a constructor}\label{ch:cp}

\chaptertoc

\setboolean{english}{true}
\ifthenelse{\boolean{english}}{
    In this chapter, we introduce a new formalism for defining graphical languages featuring control as a constructor. Controlled gates are a central concept in quantum and reversible models of computation. The idea is to condition the application of a gate on the state of an additional bit/qubit. For example, controlling a NOT gate gives the well-known CNOT gate, and adding another control gives the Toffoli gate. The previous chapters reveal that control lies at the heart of completeness proofs for quantum circuits. Although controlled gates are not directly elementary primitives of quantum circuits, we can implement them and treat them as shorthand notations. Considerable syntactic effort is thus invested, and the proofs concerning control are technical and sophisticated. In particular, the axiom involving an arbitrary number of qubits is described as a property of quantum control. Moreover, since control is a general concept that is not specific to quantum computing, it is natural to extract the part of the axiomatization that governs the behavior of control, in order to reveal the very essence of the structure of quantum circuits.

    Although the initial motivation comes from quantum circuits, and since control is a general and versatile concept, our new formalism is defined in full generality by extending the notion of PROP to the notion of \emph{controlled PROP (CPROP)}. Concretely, for any diagram $f$ with $n$ inputs and $n$ outputs, there is also a diagram $\ctrl(f)$ with $n+1$ inputs and $n+1$ outputs, corresponding to the control of $f$ by an additional wire. Thus, if we manage to prove an equation $f=g$, we obtain by construction a proof of $\ctrl(f)=\ctrl(g)$, whereas it might be difficult to establish such a proof in the context of standard PROPs. Formally, the constructor $\ctrl$ is defined as a \emph{control functor} satisfying a few simple axioms governing its elementary interactions with the other primitives of PROPs. We also highlight a fundamental property, namely the \emph{conjugation law}, which plays a central role when handling both control and reversible operations at the same time. Given an arbitrary operation $f$ and a reversible operation $g$, conjugating $f$ by $g$ gives the compute/uncompute pattern ``apply $g$, then $f$, then the inverse of $g$''. This pattern is widely used in algorithm design, for example for a change of basis, for the preparation and release of ancillas, for the implementation of oracles, and for circuit optimization \cite{protoquipper}. The control of such a pattern can be reduced to the control of $f$ alone. It is this property that we call the ``conjugation law'' and which yields the notion of \emph{conjugated controlled PROP (CCPROP)}. This law is graphically represented as follows, where $h$ represents the inverse of $g$.
    \begin{gather*}
        \tf{cp/conjugation_gfh_left}=\tf{cp/conjugation_gfh_right}
    \end{gather*}
    As an application, we show that CPROPs facilitate the diagrammatic reasoning about quantum circuits by defining $\catcuni$, the graphical language of \emph{controllable quantum circuits}. We provide an axiomatization for these circuits, and prove completeness by building on the results of Chapter \ref{ch:qc}. It is interesting to note that $\catcuni$, like $\catanc$, makes it possible to escape the impossibility result concerning the presence of axioms involving an arbitrary number of qubits. Indeed, the resulting axiomatization is composed of axioms involving at most $3$ qubits. Even more impressively, using CCPROPs yields a complete axiomatization containing only $5$ axioms and involving at most $2$ qubits.
}{
    Dans ce chapitre, nous introduisons un nouveau formalisme permettant de définir des langages graphiques avec le contrôle comme un constructeur. Les opérations contrôlées constituent un concept central dans les modèles de calcul quantiques et réversibles. L'idée est de conditionner l'application d'une opération selon l'état d'un bit/qubit additionnel. Par exemple, contrôler une porte NOT donne la porte bien connue CNOT, et l'ajout d'un autre contrôle donne la porte de Toffoli. Les chapitres précédents révèlent que le contrôle est au cœur des preuves de complétude pour les circuits quantiques. Bien que les opérations contrôlées ne soient pas directement des primitives élémentaires des circuits quantiques, nous pouvons les implémenter et les considérer comme des notations abrégées. Beaucoup d'efforts sont alors investis dans la syntaxe, tandis que les preuves à propos du contrôle sont techniques et sophistiquées. En particulier, l'axiome faisant intervenir un nombre arbitraire de qubits est décrit comme une propriété du contrôle quantique. De plus, comme le contrôle est un concept général qui n'est pas propre à l'informatique quantique, il est naturel d'extraire la partie de l'axiomatisation qui gouverne le comportement du contrôle, afin de révéler la substantifique moelle de la structure des circuits quantiques.

    Bien que la motivation initiale provienne des circuits quantiques, et comme le contrôle est un concept général et polyvalent, notre nouveau formalisme est défini en toute généralité en étendant la notion de PROP à la notion de \emph{PROP contrôlée (CPROP)}. Concrètement, pour tout diagramme $f$ admettant $n$ entrées et $n$ sorties, on a aussi un diagramme $\ctrl(f)$ admettant $n+1$ entrées et $n+1$ sorties, correspondant au contrôle de $f$ par un fil additionnel. Ainsi, si on parvient à prouver une équation $f=g$, on a par construction une preuve de $\ctrl(f)=\ctrl(g)$, alors qu'il pourrait être difficile d'établir une telle preuve dans le contexte des PROPs standards. Formellement, le constructeur $\ctrl$ est défini comme un \emph{foncteur de contrôle} satisfaisant quelques axiomes simples qui régissent ses interactions élémentaires avec les autres primitives des PROPs. Nous mettons aussi en évidence une propriété fondamentale, à savoir la \emph{loi de conjugaison}, qui joue un rôle central quand on manipule à la fois du contrôle et des opérations réversibles. Étant donné une opération quelconque $f$ et une opération réversible $g$, conjuguer $f$ par $g$ donne le pattern ``appliquer $g$, puis $f$, puis l'inverse de $g$''. Ce pattern est largement utilisé dans la conception d'algorithmes, par exemple pour un changement de base, pour la préparation et la libération d'ancillas, pour la mise en œuvre d'oracles, ainsi que pour l'optimisation de circuits \cite{protoquipper}. Le contrôle d'un tel pattern peut se réduire au contrôle de $f$ uniquement. C'est cette propriété que nous appelons ``loi de conjugaison'' et qui conduit à la notion de \emph{PROP contrôlée conjuguée (CCPROP)}. Cette loi est graphiquement représentée comme suit où $h$ représente l'inverse de $g$.
    \begin{gather*}
        \tf{cp/conjugation_gfh_left}=\tf{cp/conjugation_gfh_right}
    \end{gather*}
    À titre d'application, nous montrons que les CPROPs facilitent la manipulation de circuits quantiques en définissant $\catcuni$, le langage graphique des \emph{circuits quantiques contrôlables}. Nous fournissons une axiomatisation pour ces circuits, et prouvons la complétude en nous basant sur les résultats du chapitre \ref{ch:qc}. Il est intéressant de noter que $\catcuni$ permet, tout comme $\catanc$, d'échapper au résultat d'impossibilité concernant la présence d'axiomes faisant intervenir un nombre arbitraire de qubits. En effet, l'axiomatisation résultante est composée d'axiomes impliquant au plus $3$ qubits. De manière encore plus impressionnante, utiliser les CCPROPs permet d'obtenir une axiomatisation complète ne contenant que $5$ axiomes et au plus $2$ qubits.
}

\section{The controlled PROP formalism}\label{sec:cp:cfunctor}

\subsection{Control functor}

\nomenclature{$\cat{P}_\textup{endo}$}{sub-PROP of endomorphisms}
In this section, we formalize the notion of control as a constructor by equipping a PROP $\cat{P}$ with a \emph{control functor} $\ctrl$ that satisfies a few additional coherence laws. Control functors are only defined on the sub-PROP of endomorphisms $\cat{P}_\textup{endo}$, i.e. on the morphisms with equal domain and codomain.

\begin{definition}[control functor]\label{def:controlfunctor}
    \index{control functor}
    \nomenclature{$\ctrl$}{control functor}
    Given a PROP $\cat{P}$, a \emph{control functor} is a functor $\ctrl:\cat{P}_\textup{endo}\to\cat{P}_\textup{endo}$ mapping any object $n\in\N$ to the object $(n+1)$ and mapping any morphism $f:n\to n$ to the morphism $\ctrl(f):(n+1)\to(n+1)$ while satisfying the additional coherence laws \labelcref{eq:strenght,eq:controlswap,eq:swapconjugation} depicted in \cref{fig:coherencelawscprop}.
\end{definition}

\begin{figure}[t!]
    \begin{figurebox}\begin{center}
        \vspace{-1.5em}
        \hspace{-1em}\begin{subfigure}{4.9cm}
            \begin{equation}\label{eq:ctrlid}
                \begin{array}{ccc}
                    \ctrl(\id{n})&=&\id{n+1} \\
                    \tf{cp/ctrlid_left}&=&\tf{cp/ctrlid_right}
                \end{array}
            \end{equation}
        \end{subfigure}\hspace{2em}
        \begin{subfigure}{7.0cm}
            \begin{equation}\label{eq:ctrlseq}
                \begin{array}{ccc}
                    \ctrl(f\seqop g)&=&\ctrl(f)\seqop\ctrl(g) \\
                    \tf{cp/ctrlseq_left}&=&\tf{cp/ctrlseq_right}
                \end{array}
            \end{equation}
        \end{subfigure}

        \hspace{-1em}\begin{subfigure}{6.7cm}
            \begin{equation}\label{eq:strenght}
                \begin{array}{ccc}
                    \ctrl(f\parop \id{m})&=&\ctrl(f)\parop \id{m} \\
                    \tf{cp/strenght_left}&=&\tf{cp/strenght_right}
                \end{array}
            \end{equation}
        \end{subfigure}

        \hspace{-1em}\begin{subfigure}{10.8cm}
            \begin{equation}\label{eq:controlswap}
                \begin{array}{ccc}
                    (\swap{1,1}\parop \id{n})\seqop\ctrl(\ctrl(f))&=&\ctrl(\ctrl (f))\seqop(\swap{1,1}\parop \id{n}) \\
                    \tf{cp/ctrlswap_left}&=&\tf{cp/ctrlswap_right}
                \end{array}
            \end{equation}
        \end{subfigure}

        \hspace{-1em}\begin{subfigure}{10.8cm}
            \begin{equation}\label{eq:swapconjugation}
                \begin{array}{ccc}
                    \ctrl(\tau_{k,n,m,\ell}\seqop f\seqop\tau_{k,m,n,\ell}) &=& \tau_{k+1,n,m,\ell}\seqop \ctrl(f)\seqop\tau_{k+1,m,n,\ell} \\
                    \tf{cp/swapconjugation_right}&=&\tf{cp/swapconjugation_left}
                \end{array}
            \end{equation}
        \end{subfigure}
        
    \end{center}\end{figurebox}
    \caption{Coherence laws of control functors where $\tau_{k,n,m,\ell}\defeq(\id{k}\parop \swap{n,m}\parop \id{\ell})$. \label{fig:coherencelawscprop}}
\end{figure}

Graphically, functors can be depicted using boxes \cite{functorialboxes}. Thus, $\ctrl (f)$ is depicted as a bullet point on the additional wire connected to the diagram $f$, enclosed within a dotted box. This dotted box is omitted  when the diagram is made of a single morphism or when there are nested controls. For instance,
\begin{gather*}
    \begin{array}{cccc}
        \ctrl (f) \hspace{1em}&\hspace{1em} \ctrl(\ctrl (f)) \hspace{1em}&\hspace{1em} \ctrl (f\seqop g) \hspace{1em}&\hspace{1em} \ctrl (f\parop g) \\
        \tf{cp/ctrlf} ,\hspace{1em}&\hspace{1em} \tf{cp/ctrlctrlfvar}\!=\!\tf{cp/ctrlctrlf} ,\hspace{1em}&\hspace{1em} \tf{cp/ctrlfseqg} ,\hspace{1em}&\hspace{1em} \tf{cp/ctrlfparg}.
    \end{array}
\end{gather*}

We may write $\ctrl^n(f)$ for $n$ nested applications of $\ctrl$ from $f$, which can be inductively defined as $\ctrl^0(f)\defeq f$ and $\ctrl^{n+1}(f)\defeq\ctrl(\ctrl^{n}(f))$. Also, the coherence laws of PROPs (see \cref{fig:coherencelawsprop}) allow simplifying the drawings by stretching the line to depict morphisms that are controlled by non-consecutive wires. For instance, the following diagrams are the same modulo the coherence laws.

\begin{equation*}
    \tf{cp/swapctrlf_01}
    \defeq\tf{cp/swapctrlf_02}
    =\tf{cp/swapctrlf_03}
    =\tf{cp/swapctrlf_05}
\end{equation*}

On the one hand, \labelcref{eq:ctrlid,eq:ctrlseq} hold by definition of the control as a functor. On the other hand, \labelcref{eq:strenght,,eq:controlswap,,eq:swapconjugation} capture the expected behavior of a control: identities can be pulled out from the control; nested controls commute; and swaps, which are left-invertible by definition, satisfy the conjugation law. However, control functors are not PROP functors because $\ctrl(f\parop g)\ne\ctrl(f)\parop\ctrl(g)$. Yet, as illustrated by the following derivation, the expected behavior of the control functor applied to a parallel composition is still captured.

\begin{gather*}
    \tf{cp/ctrlpar_01}
    \eqeqref{eq:inter}\tf{cp/ctrlpar_02}
    \eqeqref{eq:inv,eq:nat}\tf{cp/ctrlpar_03}
    \eqeqref{eq:ctrlseq}\tf{cp/ctrlpar_04} \\[0.5em]
    \eqeqref{eq:swapconjugation}\tf{cp/ctrlpar_05} 
    \eqeqref{eq:strenght}\tf{cp/ctrlpar_06}
    \eqeqref{eq:inv,eq:nat}\tf{cp/ctrlpar_07}
\end{gather*}

\begin{example}\label{ex:hilbcontrolledprop}
    \nomenclature{$\ctrl_{\ket{1}}$}{a control functor in $\catlinmap{2}$}
    \nomenclature{$\ctrl_{\ket{0}}$}{a control functor in $\catlinmap{2}$}
    \nomenclature{$\ctrl_{\ket{-}}$}{a control functor in $\catlinmap{2}$}
    \nomenclature{$\ctrl_{\ket{d}}$}{a control functor in $\catlinmap{d}$}
    In $\catlinmap{2}$ (see \cref{ex:proplinisouni}), the standard notion of control is to apply a linear map $U\in\linmap{2^n}{2^n}$ on the targeted $n$-qubit system when the control qubit is in the state $\ket{1}$, and to apply the identity $\idmat{2^n}$ when the control qubit is in the state $\ket{0}$. This can be embedded as the following control functor.
    \begin{equation*}
        \ctrl_{\ket{1}}:U\mapsto\ketbra{0}{0}\parop \idmat{2^n}+\ketbra{1}{1}\parop U
    \end{equation*}
    However, this is not the only control functor. For instance, 
    \begin{equation*}
        \ctrl_{\ket{0}}:U\mapsto\ketbra{0}{0}\parop U+\ketbra{1}{1}\parop  \idmat{2^n}
        \hspace{1em}\text{and}\hspace{1em}
        \ctrl_{\ket{-}}:U\mapsto\ketbra{+}{+}\parop  \idmat{2^n}+\ketbra{-}{-}\parop U
    \end{equation*}
    are also control functors in $\catlinmap{2}$. In general, in dimension $d\in\N$, qudit linear maps $\catlinmap{d}$ admit a control functor 
    \begin{equation*}
        \textstyle\ctrl_{\ket{k}}: U\mapsto\ketbra{k}{k}\parop U+\sum_{\ell\ne k}\ketbra{\ell}{\ell}\parop  \idmat{d^n}
    \end{equation*}
    for any ${0\le k<d}$. Notice however that the  map ${U\mapsto\sum_{k}\ketbra{k}{k}\parop U^k}$ is not a control functor as it fails to be functorial in general when $d>2$.
\end{example}

Any PROP admits two trivial control functors $f\mapsto \id{1}\parop f$ and $f\mapsto \id{n+1}$ (where $f:n\to n$) which correspond to the two degenerate cases of a control, namely when $f$ is respectively always or never applied.  The following notion of \emph{points} can be used to rule out these two degenerate  cases. Intuitively, the points of a control functor are two specific morphisms \emph{false} ($\tf{cp/winit}:0\to 1$) and \emph{true} ($\tf{cp/binit}:0\to 1$) that respectively annihilate and fire the controlled gate when they are plugged into the control wire.

\begin{figure}[t!]
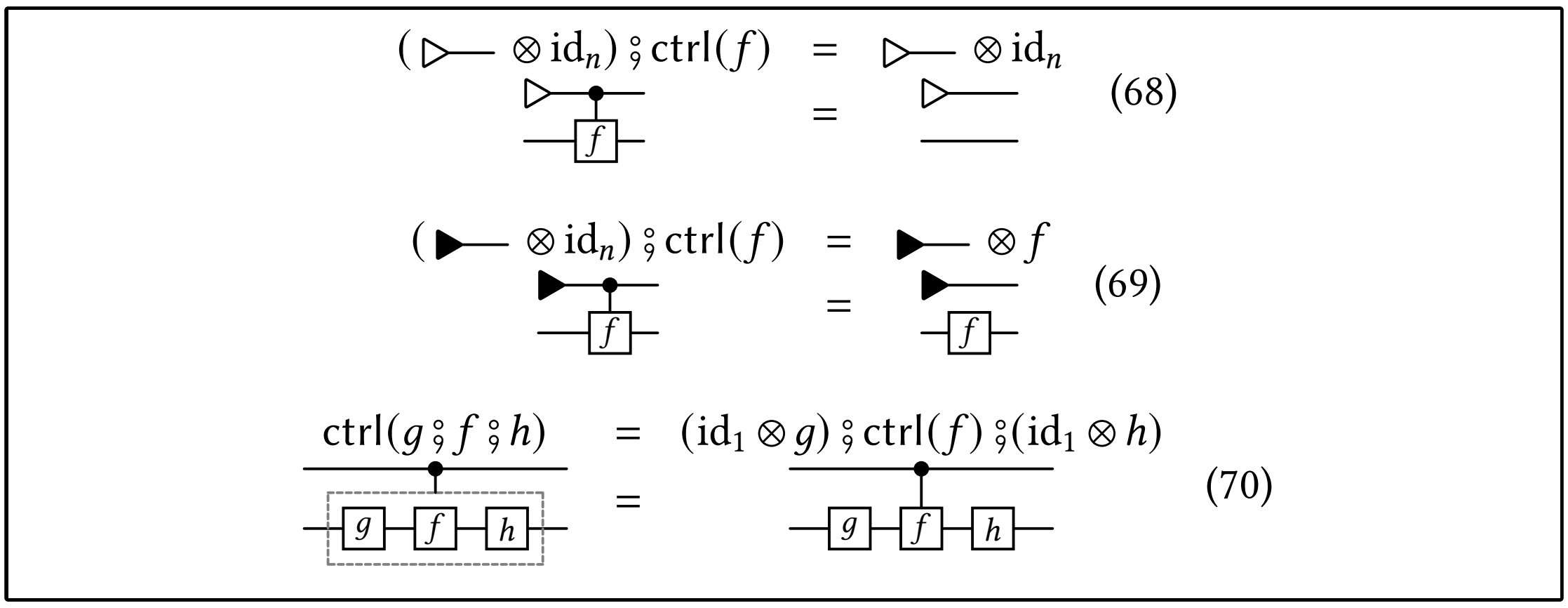

    \begin{figurebox}\begin{center}
        \vspace{-1.5em}
        \hspace{-1em}\begin{subfigure}{7.8cm}
            \begin{equation}\label{eq:falsepoint}
                \begin{array}{ccc}
                    (\tf{cp/winit}\parop \id{n})\seqop\ctrl(f) &=& \tf{cp/winit}\parop \id{n} \\
                    \tf{cp/winitcf} &=& \tf{cp/winitidf}
                \end{array}
            \end{equation}
        \end{subfigure}

        \hspace{-1em}\begin{subfigure}{7.5cm}
            \begin{equation}\label{eq:truepoint}
                \begin{array}{ccc}
                    (\tf{cp/binit}\parop \id{n})\seqop\ctrl(f) &=& \tf{cp/binit}\parop f \\
                    \tf{cp/binitcf} &=& \tf{cp/binitf}
                \end{array}
            \end{equation}
        \end{subfigure}

        \hspace{-1em}\begin{subfigure}{9.6cm}
            \begin{equation}\label{eq:conjugation}
                \begin{array}{ccc}
                    \ctrl(g\seqop f\seqop h)&=&(\id{1}\parop g)\seqop \ctrl(f)\seqop (\id{1}\parop h) \\
                    \tf{cp/conjugation_gfh_left}&=&\tf{cp/conjugation_gfh_right}
                \end{array}
            \end{equation}
        \end{subfigure}
    \end{center}\end{figurebox}
    \caption{Additional coherence laws that a controlled PROP may satisfy. \label{fig:morecoherencelawscprop}}
\end{figure}

\begin{definition}[points]
    \index{points}
    A control functor $\ctrl:\cat{P}_\textup{endo}\to\cat{P}_\textup{endo}$ has \emph{points} if there exist $\tf{cp/winit},\tf{cp/binit}\in\cat{P}(0,1)$ such that \labelcref{eq:falsepoint,eq:truepoint} are satisfied for any $f\in\cat{P}(n,n)$.
\end{definition}

\begin{example}
    In $\catlinmap{2}$, $\ket{0}$ and $\ket{1}$ are points of the control functor $\ctrl_{\ket{1}}$. In $\catlinmap{d}$, $\ket{\ell}$ and $\ket{k}$ are points of the control functor $\ctrl_{\ket{k}}$ whenever $\ell\ne k$.
\end{example}

Notice however that points do not necessarily exist, in particular when all morphisms of the PROP are endomorphisms, like in $\catunimap{2}$ for instance.

\subsection{Controlled PROPs}

We now focus on PROPs equipped with a distinguished control functor, that we call \emph{controlled PROPs}. The general case of PROPs with several control functors is described in \cref{sec:cp:polycprop}. Notice that a single control functor already offers a rich structure as other control functors may be obtained by conjugating the control wire with some invertible morphism. For instance, $\ctrl_{\ket{0}}$ and $\ctrl_{\ket{-}}$ (see \cref{ex:hilbcontrolledprop}) can be recovered by conjugating the control qubit of $\ctrl_{\ket{1}}$ with NOT or Hadamard gates respectively.

\begin{definition}[controlled PROP]\label{def:cprop}
    \index{controlled PROP}
    \index{CPROP}
    A \emph{controlled PROP (CPROP)} is a PROP equipped with a control functor.
\end{definition}

\begin{example}
    $\catlinmap{2}$, $\catisomap{2}$, and $\catunimap{2}$ with $\ctrl_{\ket{1}}$ as control functor are CPROPs.
\end{example}

Unless a different notation is specified, we systematically denote by $\ctrl$ the control functor of a controlled PROP. 

\begin{definition}[CPROP functor]\label{def:cpropfunctor}
    \index{CPROP functor}
    A \emph{CPROP functor} $F:\cat{P}\to\cat{Q}$ between two CPROPs $\cat{P}$ and $\cat{Q}$ is a PROP functor such that
    \begin{gather*}
        F(\ctrl(f))=\ctrl(F(f))
    \end{gather*}
    is satisfied for any $f\in\cat{P}_\textup{endo}$.
\end{definition}

Similarly to PROPs (see \cref{def:freeprop}), a CPROP $\cat{P}$ can be freely generated by a PROP-signature $\sig$ and an axiomatization $\ax$. We generalize the notion of terms and contexts (see \cref{def:terms,def:contexts}) to embed the control as follows.

\begin{definition}[controlled term]
    \index{controlled term}
    \nomenclature{$\cpropterms{\sig}$}{set of controlled terms induced by $\sig$}
    Given an arbitrary signature $\sig$, let $\cpropterms{\sig}$ be the set of \emph{controlled terms} freely generated as
    \begin{gather*}
        \small\infer{g:\dom(g)\to \cod(g)\in\cpropterms{\sig}}{g\in\sig}\;\raisebox{10pt}{,} \hspace{2em}
        \infer{\ctrl(f):n+1\to n+1\in\cpropterms{\sig}}{f:n\to n\in\cpropterms{\sig}}\;\raisebox{10pt}{,} \\[0.5em]
        \small\infer{f\seqop g:n\to m\in\cpropterms{\sig}}{f:n\to p\in\cpropterms{\sig} & g:p\to m\in\cpropterms{\sig}}\;\raisebox{10pt}{,} \hspace{2em}
        \infer{f\parop g:n+p\to m+q\in\cpropterms{\sig}}{f:n\to m\in\cpropterms{\sig} & g:p\to q\in\cpropterms{\sig}}\;\raisebox{10pt}{.}
    \end{gather*}
    Moreover, let $\cpropterms{\sig}(n,m)$ be the subset of controlled terms of type $n\to m$.
\end{definition}

\begin{definition}[controlled contexts]
    \index{controlled context}
    \nomenclature{$\contexts{\cpropterms{\sig}}{r,s}$}{set of contexts for $\cpropterms{\sig}$ with hole $r\to s$}
    Given a signature $\sig$ and $r,s\in\N$, let $\contexts{\cpropterms{\sig}}{r,s}$ be the set of \emph{controlled contexts} for $\cpropterms{\sig}$ with \emph{hole} $r\to s$ inductively defined as
    \begin{gather*}
        \footnotesize\infer{[\cdot]:r\to s\in\contexts{\cpropterms{\sig}}{r,s}}{}\;\raisebox{10pt}{,} \hspace{2em}
        \infer{\ctrl(K[\cdot]):n+1\to n+1\in\contexts{\cpropterms{\sig}}{r,s}}{K[\cdot]:n\to n\in\contexts{\cpropterms{\sig}}{r,s}}\;\raisebox{10pt}{,} \\[0.5em]
        \footnotesize\infer{f\seqop K[\cdot]:n\to m\in\contexts{\cpropterms{\sig}}{r,s}}{f:n\to p\in \cpropterms{\sig} & K[\cdot]:p\to m\in\contexts{\cpropterms{\sig}}{r,s}}\;\raisebox{10pt}{,} \hspace{0.8em}
        \footnotesize\infer{K[\cdot]\seqop g:n\to m\in\contexts{\cpropterms{\sig}}{r,s}}{K[\cdot]:n\to p\in\contexts{\cpropterms{\sig}}{r,s} & g:p\to m\in \cpropterms{\sig}}\;\raisebox{10pt}{,} \\[0.5em]
        \footnotesize\infer{f\parop K[\cdot]:n+p\to m+q\in\contexts{\cpropterms{\sig}}{r,s}}{f:n\to m\in \cpropterms{\sig} & K[\cdot]:p\to q\in\contexts{\cpropterms{\sig}}{r,s}}\;\raisebox{10pt}{,} \hspace{0.8em}
        \footnotesize\infer{K[\cdot]\parop g:n+p\to m+q\in\contexts{\cpropterms{\sig}}{r,s}}{K[\cdot]:n\to m\in\contexts{\cpropterms{\sig}}{r,s} & g:p\to q\in \cpropterms{\sig}}\;\raisebox{10pt}{.}
    \end{gather*}
\end{definition}

Naturally, substitutions (see \cref{def:substitution}) are straightforwardly extended to controlled contexts with $\ctrl(K[\cdot])[t]\defeq\ctrl(K[t])$.

\begin{definition}[freely generated CPROP]\label{def:freecprop}
    \index{freely generated CPROP}
    \nomenclature{$\cat{CPROP}_\sig/\ax$}{freely generated CPROP}
    Given a PROP-signature $\sig$ and an axiomatization $\ax$ for $\cpropterms{\sig}$, let $\cat{P}\defeq\cat{CPROP}_\sig/\ax$ be the \emph{freely generated CPROP} defined as the CPROP whose collection of morphisms $\cat{P}(n,m)$ is the set of terms $\cpropterms{\sig}(n,m)$ quotiented by the coherence laws \labelcref{eq:seqid,eq:parid,eq:sum,eq:seqasso,eq:parasso,eq:inter,eq:symid,eq:inv,eq:nat,eq:symtop,eq:symbot,eq:ctrlid,eq:ctrlseq,eq:strenght,eq:controlswap,eq:swapconjugation} together with the axioms of $A$. That is, the relation $\cat{P}\vdash \cdot=\cdot$ is the smallest congruence relation on $\cpropterms{\sig}$ containing the equations $\ax\cup\{\text{\labelcref{eq:seqid,eq:parid,eq:sum,eq:seqasso,eq:parasso,eq:inter,eq:symid,eq:inv,eq:nat,eq:symtop,eq:symbot}}\}\cup\{\text{\labelcref{eq:ctrlid,eq:ctrlseq,eq:strenght,eq:controlswap,eq:swapconjugation}}\}$, meaning
    \begin{gather*}
        \small\infer{\cat{P}\vdash t=t}{t\in\cpropterms{\sig}}\;\raisebox{10pt}{,} \hspace{2em}
        \infer{\cat{P}\vdash t_2=t_1}{\cat{P}\vdash t_1=t_2}\;\raisebox{10pt}{,} \hspace{2em}
        \infer{\cat{P}\vdash t_1=t_3}{\cat{P}\vdash t_1=t_2 & \cat{P}\vdash t_2=t_3}\;\raisebox{10pt}{,} \\[0.5em]
        \small\infer{\cat{P}\vdash L=R}{(L=R)\in\ax\cup\{\text{\labelcref{eq:seqid,eq:parid,eq:sum,eq:seqasso,eq:parasso,eq:inter,eq:symid,eq:inv,eq:nat,eq:symtop,eq:symbot}}\}\cup\{\text{\labelcref{eq:ctrlid,eq:ctrlseq,eq:strenght,eq:controlswap,eq:swapconjugation}}\}}\;\raisebox{10pt}{,} \hspace{1em}
        \infer{\cat{P}\vdash K[t_1]=K[t_2]}{\cat{P}\vdash t_1=t_2 & K[\cdot]\in\contexts{\cpropterms{\sig}}{\dom(t_i),\cod(t_i)}}\;\raisebox{10pt}{.}
    \end{gather*}
\end{definition}

Since the relation $\cat{P}\vdash \cdot=\cdot$ is a congruence, the control $\ctrl$ and the compositions $\seqop$ and $\parop$ are well-defined on equivalence classes. Moreover, \labelcref{eq:ctrlid,eq:ctrlseq,eq:strenght,eq:controlswap,eq:swapconjugation} hold in the quotient since they belong to the relation. This ensures that $\cat{P}$ is a CPROP.

Graphical languages (see \cref{def:graphicallanguage}) can also be defined as freely generated CPROPs. In these settings, the standard interpretation is defined as an identity-on-objects CPROP functor (see \cref{def:cpropfunctor}). Moreover, if an equation $t_1=t_2$ is provable in the language, then its controlled version ${\ctrl(t_1)=\ctrl(t_2)}$ follows directly by construction. 

\begin{example}
    \nomenclature{$\cat{CNOT}$}{CPROP of controlled NOT gates}
    \nomenclature{$\axcnot$}{axiomatization of controlled NOT gates}
    Building upon \cref{ex:booleancircuits}, we define $\cat{CNOT}$ as the freely generated CPROP whose PROP-signature contains the unique generator $\tf{qm/not}:1\to 1$. Let $\axcnot$ be the axiomatization made of the four axioms
    \begin{gather*}
        \tf{ca/NOTNOT_left}=\tf{ca/NOTNOT_right}\;(c_1), \hspace{2em}
        \tf{ca/wCNOT_left}=\tf{ca/wCNOT_right}\;(c_3), \\[0.5em]
        \tf{ca/CNOTSWAP_left}=\tf{ca/CNOTSWAP_right}\;(c_4), \hspace{2em}
        \tf{ca/CNOT_left}=\tf{ca/CNOT_right}\;(c_5).
    \end{gather*}
    Notice that $\tf{qc/smallCNOT}:2\to 2$ is not a generator of $\cat{CNOT}$ because it can be expressed as $\ctrl(\tf{qm/not})$. Moreover, the axiom $(c_2)$ of $\axnot$ is not in $\axcnot$ because it is provable within the formalism of CPROPs. 
    \begin{gather*}
        \cat{CNOT}/\axcnot\vdash\tf{cp/CNOTCNOT_01}
        \eqcref{def:functor}\tf{cp/CNOTCNOT_02}
        \overset{(c_1)}{=}\tf{cp/CNOTCNOT_03}
        \eqcref{def:functor}\tf{cp/CNOTCNOT_04}
    \end{gather*}
\end{example}

\subsection{Conjugated controlled PROPs}

\begin{definition}[conjugated CPROP]
    \index{conjugated CPROP}
    \index{conjugation law}
    \index{CCPROP}
    A \emph{conjugated CPROP} (CCPROP) $\cat{P}$ is a CPROP satisfying \labelcref{eq:conjugation} for any $f\in\cat{P}(n,n)$, $g\in\cat{P}(m,n)$, $h\in\cat{P}(n,m)$ such that $g\seqop h=\id{m}$.
\end{definition}

The equation \labelcref{eq:conjugation} is called \emph{conjugation law} and allows reducing (or extending when applied from right to left) the scope of the control.

\begin{example}
    $\catlinmap{2}$, $\catisomap{2}$, and $\catunimap{2}$ with $\ctrl_{\ket{1}}$ as control functor are CCPROPs.
\end{example}

The conjugation law is particularly important in algorithm design where the \emph{compute-uncompute} pattern $g\seqop f\seqop \invers{g}$ (taking $h=\invers{g}$) is often used to prepare and release ancillary bits (or qubits) and implement oracles. This law can also be used in compilation processes to minimize the number of controls.

Like PROPs and CPROPs (see \cref{def:freeprop,def:freecprop}), a CCPROP $\cat{P}$ can be freely generated by a PROP-signature $\sig$ and an axiomatization $\ax$. However, unlike freely generated PROPs and CPROPs, a freely generated CCPROP is not specified by purely equational axioms. This is because the conjugation law \labelcref{eq:conjugation} is conditional, since it applies only when the premise $g\seqop h=\id{m}$ is satisfied. As a consequence, for a graphical language defined as a freely generated CCPROP, defining $\cat{P}$ and then considering $\cat{P}/\ax$ may create new left-invertible morphisms, and therefore new instances of the conjugation law. Hence, the axioms of $\ax$ and the inference corresponding to the conjugation law must be taken into account simultaneously.

\begin{definition}[freely generated CCPROP]\label{def:freeccprop}
    \index{freely generated CCPROP}
    \nomenclature{$\cat{CCPROP}_\sig/\ax$}{freely generated CCPROP}
    Given a PROP-signature $\sig$ and an axiomatization $\ax$ for $\cpropterms{\sig}$, let $\cat{P}\defeq\cat{CCPROP}_\sig/\ax$ be the \emph{freely generated CCPROP} defined as the CCPROP whose collection of morphisms $\cat{P}(n,m)$ is the set of terms $\cpropterms{\sig}(n,m)$ quotiented by the coherence laws \labelcref{eq:seqid,eq:parid,eq:sum,eq:seqasso,eq:parasso,eq:inter,eq:symid,eq:inv,eq:nat,eq:symtop,eq:symbot,eq:ctrlid,eq:ctrlseq,eq:strenght,eq:controlswap,eq:swapconjugation} and the conjugation law \labelcref{eq:conjugation} together with the axioms of $A$. That is, the relation $\cat{P}\vdash \cdot=\cdot$ is the smallest congruence relation on $\cpropterms{\sig}$ containing the equations $\ax\cup\{\text{\labelcref{eq:seqid,eq:parid,eq:sum,eq:seqasso,eq:parasso,eq:inter,eq:symid,eq:inv,eq:nat,eq:symtop,eq:symbot}}\}\cup\{\text{\labelcref{eq:ctrlid,eq:ctrlseq,eq:strenght,eq:controlswap,eq:swapconjugation}}\}$ and closed under the conjugation law, meaning
    \begin{gather*}
        \small\infer{\cat{P}\vdash t=t}{t\in\cpropterms{\sig}}\;\raisebox{10pt}{,} \hspace{2em}
        \infer{\cat{P}\vdash t_2=t_1}{\cat{P}\vdash t_1=t_2}\;\raisebox{10pt}{,} \hspace{2em}
        \infer{\cat{P}\vdash t_1=t_3}{\cat{P}\vdash t_1=t_2 & \cat{P}\vdash t_2=t_3}\;\raisebox{10pt}{,} \\[0.5em]
        \small\infer{\cat{P}\vdash L=R}{(L=R)\in\ax\cup\{\text{\labelcref{eq:seqid,eq:parid,eq:sum,eq:seqasso,eq:parasso,eq:inter,eq:symid,eq:inv,eq:nat,eq:symtop,eq:symbot}}\}\cup\{\text{\labelcref{eq:ctrlid,eq:ctrlseq,eq:strenght,eq:controlswap,eq:swapconjugation}}\}}\;\raisebox{10pt}{,} \hspace{1em}
        \infer{\cat{P}\vdash K[t_1]=K[t_2]}{\cat{P}\vdash t_1=t_2 & K[\cdot]\in\contexts{\cpropterms{\sig}}{\dom(t_i),\cod(t_i)}}\;\raisebox{10pt}{,} \\[0.5em]
        \small\infer{\cat{P}\vdash \ctrl(t_1\seqop t_2\seqop t_3)=(\id{1}\parop t_1)\seqop\ctrl(t_2)\seqop(\id{1}\parop t_3)}{t_1:m\to n,t_2:n\to n,t_3:n\to m\in\cpropterms{\sig} & \cat{P}\vdash t_1\seqop t_3=\id{m}}\;\raisebox{10pt}{.}
    \end{gather*}
\end{definition}

\section{Conjugation in unitary CPROPs}\label{sec:cp:sufficientcondition}

A specific class of CPROP that will be of interest in this thesis arises when a dagger structure (see \cref{def:daggerprop}) coexists with the control structure, while ensuring that every morphism is invertible. This yields the notion of \emph{unitary CPROP}, extending the notion of \emph{unitary PROP} (see \cref{def:unitaryprop}).

\begin{definition}[unitary CPROP]\label{def:unitarycprop}
    \index{unitary CPROP}
    A \emph{unitary CPROP} $\cat{P}$ is a CPROP which is also a unitary PROP satisfying $(\ctrl(f))^\dagger=\ctrl(f^\dagger)$ for any $f\in\cat{P}(n,n)$.
\end{definition}

The conjugation law is particularly relevant for unitary CPROPs because, in this context, every inverse of $g$ can be provably transformed into $g^\dagger$. As stated in the following lemma, this allows us to remove the premise of the conjugation law.

\begin{lemma}\label{lem:conjugationconditionunitary}
    A unitary CPROP $\cat{P}$ is a conjugated CPROP if and only if 
    \begin{gather}\label{eq:conjugationunitary}
        \ctrl(g\seqop f\seqop g^\dagger)=(\id{1}\parop g)\seqop \ctrl(f)\seqop (\id{1}\parop g^\dagger)
    \end{gather}
    is satisfied for any $f,g\in\cat{P}(n,n)$.
\end{lemma}
\begin{proof}
    The instances of \labelcref{eq:conjugationunitary} correspond exactly to the instances of the conjugation law \labelcref{eq:conjugation} where $h=g^\dagger$. Then, all other instances can be straightforwardly proved using $\cat{P}\vdash h=g^\dagger\seqop g\seqop h=g^\dagger\seqop \id{n}=g^\dagger$, where the first step uses the unitarity of $\cat{P}$ and the second step uses the hypothesis $\cat{P}\vdash g\seqop h=\id{n}$.
\end{proof}

We provide a sufficient condition for the conjugation law to hold in the case of a unitary CPROP. Intuitively, proving the conjugation law for a small subset of morphisms implies the conjugation law for all of them.

\begin{definition}[reducibility]\label{def:reducibility}
    \index{reducibility}
    \nomenclature{$\cat{P}\vert_M$}{reduced sets of morphisms of $\cat{P}$}
    Given a unitary CPROP $\cat{P}$ and a subset of morphisms $M\subseteq\cat{P}$, let $\cat{P}\vert_M$ be the closure of $M$ under sequential and parallel composition, where the subsets of morphisms $\cat{P}\vert_M(n,n)$ are inductively defined as
    \begin{gather*}
        \infer{f\in\cat{P}\vert_M(\dom(f),\cod(f))}{f\in M}\;\raisebox{10pt}{,} \hspace{1.5em}
        \infer{f\seqop g\in\cat{P}\vert_M(n,n)}{f,g\in\cat{P}\vert_M(n,n)}\;\raisebox{10pt}{,} \hspace{1.5em}
        \infer{f\parop g\in\cat{P}\vert_M(n+m,n+m)}{f\in\cat{P}\vert_M(n,n) & g\in\cat{P}\vert_M(m,m)}\;\raisebox{10pt}{.}
    \end{gather*}
    Then, we say that $\cat{P}$ is \emph{$M$-reducible} if for any morphism $f\in\cat{P}(n,n)$ there exists a morphism $f'\in\cat{P}\vert_M(n,n)$ such that $\cat{P}\vdash f=f'$.
\end{definition}

Notice that $\cat{P}\vert_M$ is not necessarily a category (thus, not necessarily a PROP) because it may not contain $\id{n}$ or $\swap{n,m}$ for some $n,m\in\N$.

\begin{lemma}\label{lem:conjugationcondition}
    An $M$-reducible unitary CPROP $\cat{P}$ is a conjugated CPROP if 
    \begin{equation}\label{eq:conjugationcondition}\tag{$\star$}
        \cat{P}\vdash \tf{cp/conjugation_YZ_left} = \tf{cp/conjugation_YZ_right}
    \end{equation}
    is satisfied for any $x:n\to n,y:m\to m\in M$ and $i\in\natset{n+m-1}$ where $f_{x,i}$ and $g_{y,i}$ are defined as
    \begin{gather*}
        f_{x,i}\defeq\id{\max(0,i-n)}\parop x\parop\id{\max(0,m-i)}
        \hspace{2em}\text{and}\hspace{2em}
        g_{y,i}\defeq\id{\max(0,n-i)}\parop y\parop\id{\max(0,i-m)}.
    \end{gather*}
\end{lemma}
\begin{proof}
    For any $f,g,h\in\cat{P}(n,n)$ satisfying $\cat{P}\vdash g\seqop h=\id{n}$, we prove that the conjugation law holds, meaning
    \begin{gather*}
        \cat{P}\vdash \tf{cp/conjugation_biggfh_left} = \tf{cp/conjugation_biggfh_right}.
    \end{gather*}

    As $\cat{P}$ is $M$-reducible, any morphism in $\cat{P}(n,n)$ can be transformed into a morphism in $\cat{P}\vert_{M}(n,n)$.
    Moreover, notice that the coherence laws of PROPs (see \cref{fig:coherencelawsprop}) ensure that for any $f_0\in\cat{P}\vert_{M}(n,n)$ there exist $\ell\ge1$ and $p_k,q_k\in\N$, $x_k:n_k\to n_k\in M$ satisfying $p_k+n_k+q_k=n$ for all $1\le k\le \ell$, such that
    \begin{gather*}
        \cat{P}\vdash f_0=(\id{p_1}\parop x_1\parop\id{q_1})\seqop(\id{p_{2}}\parop x_{2}\parop\id{q_{2}})\seqop\dots\seqop(\id{p_{\ell}}\parop x_{\ell}\parop\id{q_{\ell}})
    \end{gather*}

    Intuitively, we can transform any morphism $f_0$ into a morphism $f_0'$ that is a sequential composition of $\ell$ layers each containing a single morphism of $M$ sandwiched between identities.
    Applied to $f$ and $g$, this yields $f'$ and $g'$ of the above form such that $\cat{P}\vdash f=f'$ and $\cat{P}\vdash g=g'$. Moreover,
    \begin{gather*}
        \cat{P}\vdash h=(g')^\dagger\seqop g'\seqop h=(g')^\dagger\seqop g\seqop h=(g')^\dagger\seqop \id{n}=(g')^\dagger
    \end{gather*}

    Then, assuming \eqref{eq:conjugationcondition}, we need to prove the following equation.
    \begin{gather}\label{eq:conjugationprime}
        \tf{cp/conjugation_big_prime_left}=\tf{cp/conjugation_big_prime_right}
    \end{gather}

    Let $\ell_f$ and $\ell_g$ be the number of layers of $f'$ and $g'$ respectively. In the rest of the proof, we prove \labelcref{eq:conjugationprime} by induction on $(\ell_g,\ell_f)$ with lexicographic order.
    If $f'=f_1'\seqop f_2'$ where $\ell_{f_i}$ is the number of layers of $f_i'$, then
    \begin{gather*}
        \tf{cp/conjugation_big_prime_left}
        =\tf{cp/conjproof_f_01} \\[0.5em]
        =\tf{cp/conjproof_f_02} 
        =\tf{cp/conjproof_f_03} \\[0.5em]
        \eqihref\tf{cp/conjproof_f_04} \\[0.5em]
        =\tf{cp/conjproof_f_05} 
        =\tf{cp/conjproof_f_06}
        =\tf{cp/conjugation_big_prime_right}
    \end{gather*}
    where the induction hypothesis is applied for $(\ell_g,\ell_{f_i})<(\ell_g,\ell_{f})$. If $g'=g_1'\seqop g_2'$ where $\ell_{g_i}$ is the number of layers of $g_i'$, then
    \begin{gather*}
        \tf{cp/conjugation_big_prime_left}
        =\tf{cp/conjproof_g_01} \\[0.5em]
        \eqihref\tf{cp/conjproof_g_02} \\[0.5em]
        \eqihref\tf{cp/conjproof_g_03}
        =\tf{cp/conjugation_big_prime_right}
    \end{gather*}
    where the first induction hypothesis is applied for $(\ell_{g_1},\ell_{f}+2\ell_{g_2})<(\ell_g,\ell_{f})$ and the second induction hypothesis is applied for $(\ell_{g_2},\ell_{f})<(\ell_g,\ell_{f})$. Notice that the layers of $(g_2')^\dagger$ are of the form $\id{p}\parop y^\dagger\parop\id{q}$ for some $y\in M$, and $y^\dagger$ is not necessarily in $M$. Hence, we actually prove \labelcref{eq:conjugationprime} for $g'$ whose layers are in $M$ and for $f'$ whose layers are in $M\cup M^\dagger$. This is direct for the base cases because \labelcref{eq:conjugationcondition} for $x$ implies \labelcref{eq:conjugationcondition} for $x^\dagger$ by \cref{def:unitarycprop}.

    The base cases $\ell_f=\ell_g=1$ are the cases where $f'$ and $g'$ have a single layer. Let 
    \begin{equation*}
        f'=(\id{p}\parop x\parop\id{q})
        \hspace{2em}\text{and}\hspace{2em}
        g'=(\id{r}\parop y\parop\id{s})
    \end{equation*}
    where $p,q,r,s\in\N$ and $x:n\to n,y:m\to m\in M$. If $p\ge r+m$ or $r\ge p+n$ then $f'$ and $g'$ trivially commute (as well as $(\id{1}\parop g')$ and $\ctrl(f')$), and so the statement is straightforwardly proved using the fact that $\cat{P}$ is unitary. Otherwise, there exists a unique $i\in\natset{n+m-1}$ such that
    \begin{equation*}
        \cat{P}\vdash f'=\id{\min(p,r)}\parop f_{x,i}\parop\id{\min(q,s)}
        \hspace{1em}\text{and}\hspace{1em}
        \cat{P}\vdash g'=\id{\min(p,r)}\parop g_{y,i}\parop\id{\min(q,s)}
    \end{equation*}

    Hence, we prove the base cases as follows.
    \begin{gather*}
        \tf{cp/conjproof_base_01}
        =\tf{cp/conjproof_base_02}
        =\tf{cp/conjproof_base_03} \\[0.5em]
        \eqeqref{eq:conjugationcondition}\tf{cp/conjproof_base_04} 
        =\tf{cp/conjproof_base_05}
        =\tf{cp/conjproof_base_06}
    \end{gather*}
\end{proof}

\section{Controllable quantum circuits}\label{sec:cp:cqc}

\subsection{The CPROP $\catcuni$}

In this section, we extend unitary quantum circuits by defining \emph{controllable quantum circuits} as a freely generated CPROP. We prove that the conjugation law holds in these settings, and give a completeness result for it. Using the CPROP formalism, we can use much simpler generators to define quantum circuits. This is because a Z-rotation gate can be seen as a controlled global phase gate, and a CNOT gate can be seen as a controlled NOT gate. In fact, we can simply take the global phases together with the Hadamard gate as generators and still capture all unitaries in $\catunimap{2}$.

We define controllable quantum circuits as the freely generated CPROP (see \cref{def:freecprop}) whose PROP-signature $\sigcuni$ contains the two kinds of generators
\begin{gather*}
    \tf{qc/palpha}:0\to 0
    \hspace{2em}\text{and}\hspace{2em}
    \tf{qc/H}:1\to 1
\end{gather*}
where the first is parametrized by $\alpha\in\R$.

\begin{definition}[controllable quantum circuits]\label{def:cqc}
    \index{controllable quantum circuits}
    \nomenclature{$\catcuni$}{CPROP of controllable quantum circuits}
    \nomenclature{$\sigcuni$}{signature of controllable quantum circuits}
    $\catcuni\defeq\cat{CPROP}_{\sigcuni}$.
\end{definition}

\begin{definition}[standard interpretation]\label{def:cqcinterpretation}
    \nomenclature{$\intcuni{\cdot}$}{interpretation of controllable quantum circuits}
    Let $\intcuni{\cdot}:\catcuni\to\catunimap{2}$ be the \emph{standard interpretation} of controllable quantum circuits, inductively defined as
    \begin{gather*}
        \intcuni{C_1\seqop C_2}\defeq\intcuni{C_1}\seqop\intcuni{C_2}, \hspace{2em}
        \intcuni{C_1\parop C_2}\defeq\intcuni{C_1}\parop\intcuni{C_2}, \\[0.5em]
        \intcuni{\ctrl(C)}\defeq\ketbra{0}{0}\parop\idmat{2^n}+\ketbra{1}{1}\parop \intcuni{C}, \hspace{2em}
        \intcuni{g}\defeq\intuni{g}\,\text{for any}\,g\in\sigcuni.
    \end{gather*}
\end{definition}

\begin{proposition}
    $\catcuni$ is universal for $\catunimap{2}$.
\end{proposition}
\begin{proof}
    Direct consequence of \cref{prop:qcuniversality} because
    \begin{gather*}
        \intuni{\tf{qc/Zalpha}}=\intcuni{\tf{cp/Zalphadef}}
        \hspace{2em}\text{and}\hspace{2em}
        \intuni{\tf{qc/CNOT}}=\intcuni{\tf{cp/CNOTdef_middle}}.
    \end{gather*}
\end{proof}

\nomenclature{$\axcuni$}{axiomatization of controllable quantum circuits}
The CPROP $\catcuni$ is equipped with the axiomatization $\axcuni$ depicted in \cref{fig:axcuni}, yielding the graphical language $\catcuni/\axcuni$. There are two kinds of axioms in $\axcuni$. On the one hand, \labelcref{eq:p,,eq:pplus,,eq:hh,,eq:cbg,,eq:ce} directly correspond to some axioms in $\axuniprime$. In particular the parameters of \labelcref{eq:ce} are computed with the same functions as in \labelcref{eq:eprime}. On the other hand, \labelcref{eq:conjhcalpha,,eq:conjcalphah,,eq:conjhccpi,,eq:conjccpih} are new and can be seen as instances of the conjugation law. Notice that some axioms of $\axuniprime$ do not appear in $\axcuni$ as they are trivialized within the CPROP formalism.

\begin{figure}[t!]
    \begin{figurebox}\begin{center}
        \vspace{-1.5em}
        \hspace{-1em}\begin{subfigure}{2.9cm}
            \begin{equation*}\tag{$\textup{p}$}
                \tf{qc/p_left}=\tf{qc/p_right}
            \end{equation*}
        \end{subfigure}\hspace{2em}
        \begin{subfigure}{4.3cm}
            \begin{equation*}\tag{$\textup{p}+$}
                \tf{qc/pplus_left}=\tf{qc/pplus_right}
            \end{equation*}
        \end{subfigure}\hspace{2em}
        \begin{subfigure}{4.6cm}
            \begin{equation*}\tag{$\textup{hh}$}
                \tf{qc/hh_left}=\tf{qc/hh_right}
            \end{equation*}
        \end{subfigure}

        \hspace{-1em}\begin{subfigure}{7.4cm}
            \begin{equation}\label{eq:cbg}\tag{$\textup{cbg}$}
                \tf{cp/cbg_left}=\tf{cp/cbg_right}
            \end{equation}
        \end{subfigure}

        \vspace{-1em}
        \hspace{-1em}\begin{subfigure}{9.1cm}
            \begin{equation}\label{eq:ce}\tag{$\textup{ce}$}
                \tf{cp/ce_left}=\tf{cp/ce_right}
            \end{equation}
        \end{subfigure}

        \vspace{0.6em}\noindent\rule{\textwidth}{0.4pt}
  
        \hspace{-1em}\begin{subfigure}{6.1cm}
            \begin{equation}\label{eq:conjhcalpha}
                \tf{cp/conjhcalpha_left}=\tf{cp/conjhcalpha_right}
            \end{equation}
        \end{subfigure}\hspace{2em}
        \begin{subfigure}{6.1cm}
            \begin{equation}\label{eq:conjcalphah}
                \tf{cp/conjcalphah_left}=\tf{cp/conjcalphah_right}
            \end{equation}
        \end{subfigure}
        
        \hspace{-1em}\begin{subfigure}{6.1cm}
            \begin{equation}\label{eq:conjhccpi}
                \tf{cp/conjhcccpi_left}=\tf{cp/conjhcccpi_right}
            \end{equation}
        \end{subfigure}\hspace{2em}
        \begin{subfigure}{6.1cm}
            \begin{equation}\label{eq:conjccpih}
                \tf{cp/conjccpich_left}=\tf{cp/conjccpich_right}
            \end{equation}
        \end{subfigure}
        
    \end{center}\end{figurebox}
    \caption{Axiomatization $\axcuni$ for $\catcuni$. \label{fig:axcuni}}
\end{figure}

\begin{proposition}\label{prop:cqcsoundness}
    $\catcuni/\axcuni$ is sound.
\end{proposition}
\begin{proof}
    Similarly to \cref{prop:qcsoundness}, it is enough to check that $\intcuni{L}=\intcuni{R}$ for any axiom $(L=R)\in\axcuni$, which is done by direct computation.
\end{proof}

As illustrated by the following example, compared to $\catuni$, where properties about controlled gates are tedious to establish (see \cref{sec:qc:ctrlproperties}), such properties may be easier to prove or even directly hold in $\catcuni/\axcuni$.

\begin{example}\label{ex:nohcommute}
    All Hadamard- and swap-free circuits in $\catcuni$ provably commute in $\catcuni/\axcuni$. Here is an example.
    \begin{gather*}
        \tf{cp/ctrlphasecommute_exemple_01}
        \eqeqref{eq:controlswap}\tf{cp/ctrlphasecommute_exemple_02}
        \eqeqref{eq:ctrlseq}\tf{cp/ctrlphasecommute_exemple_03}
        =\tf{cp/ctrlphasecommute_exemple_04} \\[0.5em]
        \eqeqref{eq:ctrlseq}\tf{cp/ctrlphasecommute_exemple_05}
        \eqeqref{eq:controlswap}\tf{cp/ctrlphasecommute_exemple_06}
    \end{gather*}
\end{example}

We proceed in two steps: first, we prove that $\catcuni/\axcuni$ is a conjugated CPROP (see \cref{sec:cp:cqcconjugation}) using the sufficient condition established in \cref{lem:conjugationcondition}; and then, we prove that $\catcuni/\axcuni$ is complete using an encoding/decoding procedure using the completeness of unitary quantum circuits (see \cref{sec:cp:cqccompleteness}). To this end, we prove the equations depicted in \cref{fig:cqcidentities}. The proofs are given in order of dependency.

\begin{figure}[t!]
    \begin{figurebox}\begin{center}
        \vspace{-1.5em}
        \hspace{-1em}\begin{subfigure}{7.5cm}
            \begin{equation}\label{eq:cph}
                \tf{cp/heuler_01}=\tf{cp/heuler_03}
            \end{equation}
        \end{subfigure}

        \hspace{-1em}\begin{subfigure}{8.0cm}
            \begin{equation}\label{eq:calphaminus}
                \tf{cp/xcalpha_01}=\tf{cp/xcalpha_06}
            \end{equation}
        \end{subfigure}

        \hspace{-1em}\begin{subfigure}{8.8cm}
            \begin{equation}\label{eq:cphvar}
                \tf{cp/heulervar_01}=\tf{cp/heulervar_05}
            \end{equation}
        \end{subfigure}

        \hspace{-1em}\begin{subfigure}{8.5cm}
            \begin{equation}\label{eq:chreduce}
                \tf{cp/chaltdef_01}=\tf{cp/chaltdef_11}
            \end{equation}
        \end{subfigure}

        \hspace{-1em}\begin{subfigure}{8.7cm}
            \begin{equation}\label{eq:ccalphareduce}
                \tf{cp/ccalphadef_01}=\tf{cp/ccalphadef_10}
            \end{equation}
        \end{subfigure}
        
        \hspace{-1em}\begin{subfigure}{8.7cm}
            \begin{equation}\label{eq:cccpireduce}
                \tf{cp/cccpidef_01}=\tf{cp/cccpidef_10}
            \end{equation}
        \end{subfigure}

        \hspace{-1em}\begin{subfigure}{6.1cm}
            \begin{equation}\label{eq:conjhh}
                \tf{cp/conjhh_01}=\tf{cp/conjhh_09}
            \end{equation}
        \end{subfigure}

        \hspace{-1em}\begin{subfigure}{6.1cm}
            \begin{equation}\label{eq:conjhccpivar}
                \tf{cp/conjhccpi_04}=\tf{cp/conjhccpi_01}
            \end{equation}
        \end{subfigure}\hspace{2em}
        \begin{subfigure}{6.1cm}
            \begin{equation}\label{eq:conjccpihvar}
                \tf{cp/conjccpih_04}=\tf{cp/conjccpih_01}
            \end{equation}
        \end{subfigure}
        
    \end{center}\end{figurebox}
    \caption{Some equations provable in $\catcuni/\axcuni$. \label{fig:cqcidentities}}
\end{figure}

\begin{proof}[Proof of \cref{eq:p0} in $\catcuni/\axcuni$]
    \begin{gather*}
        \tf{cp/0_01}
        \eqeqref{eq:p}\tf{cp/0_02}
        \eqeqref{eq:pplus}\tf{cp/0_03}
        \eqeqref{eq:p}\tf{cp/0_04}
    \end{gather*}
\end{proof}

\begin{proof}[Proof of \cref{eq:cph} in $\catcuni/\axcuni$]
    \begin{gather*}
        \tf{cp/heuler_01}
        \eqeqref{eq:hh,eq:p0}\tf{cp/heuler_02}
        \eqeqref{eq:ce}\tf{cp/heuler_03}
    \end{gather*}
\end{proof}

\begin{proof}[Proof of \cref{eq:calphaminus} in $\catcuni/\axcuni$]
    \begin{gather*}
        \tf{cp/xcalpha_01}
        \eqeqref{eq:hh}\tf{cp/xcalpha_02} \\[0.5em]
        \eqeqref{eq:ce}\tf{cp/xcalpha_03} \\[0.5em]
        \eqeqref{eq:p,eq:pplus}\tf{cp/xcalpha_04} \\[0.5em]
        \eqeqref{eq:pplus}\tf{cp/xcalpha_05}
        \eqeqref{eq:cph}\tf{cp/xcalpha_06}
    \end{gather*}
\end{proof}

\begin{proof}[Proof of \cref{eq:cphvar} in $\catcuni/\axcuni$]
    \begin{gather*}
        \tf{cp/heulervar_01}
        \eqeqref{eq:cph}\tf{cp/heulervar_02}
        \eqeqref{eq:pplus}\tf{cp/heulervar_03} \\[0.5em]
        \eqeqref{eq:hh}\tf{cp/heulervar_04}
        \eqeqref{eq:calphaminus}\tf{cp/heulervar_05}
    \end{gather*}
\end{proof}

\begin{proof}[Proof of \cref{eq:chreduce} in $\catcuni/\axcuni$]
    \begin{gather*}
        \tf{cp/chaltdef_01}
        \eqeqref{eq:cphvar}\tf{cp/chaltdef_02} \\[0.5em]
        \eqeqref{eq:pplus}\tf{cp/chaltdef_03} \\[0.5em]
        \eqeqref{eq:conjcalphah}\tf{cp/chaltdef_04} \\[0.5em]
        \eqeqref{eq:pplus,eq:p0}\tf{cp/chaltdef_05}
        \eqeqref{eq:conjhcalpha}\tf{cp/chaltdef_06} \\[0.5em]
        \eqeqref{eq:conjhcalpha}\tf{cp/chaltdef_07}
        \eqeqref{eq:pplus}\tf{cp/chaltdef_08} \\[0.5em]
        \eqeqref{eq:conjcalphah}\tf{cp/chaltdef_09} \\[0.5em]
        \eqeqref{eq:pplus,eq:p0}\tf{cp/chaltdef_10}
        \eqeqref{eq:conjhcalpha}\tf{cp/chaltdef_11}
    \end{gather*}
\end{proof}

\begin{proof}[Proof of \cref{eq:conjhh} in $\catcuni/\axcuni$]
    \begin{gather*}
        \tf{cp/conjhh_01}
        \eqeqref{eq:hh}\tf{cp/conjhh_02} 
        \eqeqref{eq:chreduce}\tf{cp/conjhh_03} \\[0.5em]
        \eqeqref{eq:p,eq:pplus}\tf{cp/conjhh_04} \\[0.5em]
        \eqeqref{eq:hh,eq:p0,eq:pplus}\tf{cp/conjhh_05} \\[0.5em]
        \eqeqref{eq:cphvar}\tf{cp/conjhh_06} \\[0.5em]
        \eqeqref{eq:hh,eq:p0,eq:pplus}\tf{cp/conjhh_07} \\[0.5em]
        \eqeqref{eq:cphvar}\tf{cp/conjhh_08} 
        \eqeqref{eq:chreduce}\tf{cp/conjhh_09}
    \end{gather*}
\end{proof}

\begin{proof}[Proof of \cref{eq:ccalphareduce} in $\catcuni/\axcuni$]
    \begin{gather*}
        \tf{cp/ccalphadef_01}
        \eqeqref{eq:pplus}\tf{cp/ccalphadef_02}
        \eqeqref{eq:hh,eq:p,eq:pplus}\tf{cp/ccalphadef_03} \\[0.5em]
        \eqeqref{eq:calphaminus}\tf{cp/ccalphadef_04}
        \eqeqref{eq:ctrlseq}\tf{cp/ccalphadef_05} \\[0.5em]
        \eqcref{ex:nohcommute}\tf{cp/ccalphadef_06} \\[0.5em]
        \eqeqref{eq:pplus}\tf{cp/ccalphadef_07} \\[0.5em]
        \eqeqref{eq:conjcalphah}\tf{cp/ccalphadef_08} \\[0.5em]
        \eqeqref{eq:pplus,eq:p0}\tf{cp/ccalphadef_09}
        \eqeqref{eq:conjhcalpha}\tf{cp/ccalphadef_10}
    \end{gather*}
\end{proof}

\begin{proof}[Proof of \cref{eq:conjhccpivar} in $\catcuni/\axcuni$]
    \begin{gather*}
        \tf{cp/conjhccpi_04}
        \eqeqref{eq:controlswap}\tf{cp/conjhccpi_03}
        \eqeqref{eq:conjhccpi}\tf{cp/conjhccpi_02}
        \eqeqref{eq:controlswap}\tf{cp/conjhccpi_01}
    \end{gather*}
\end{proof}

\begin{proof}[Proof of \cref{eq:conjccpihvar} in $\catcuni/\axcuni$]
    \begin{gather*}
        \tf{cp/conjccpih_04}
        \eqeqref{eq:controlswap}\tf{cp/conjccpih_03}
        \eqeqref{eq:conjccpih}\tf{cp/conjccpih_02}
        \eqeqref{eq:controlswap}\tf{cp/conjccpih_01}
    \end{gather*}
\end{proof}

\begin{proof}[Proof of \cref{eq:cccpireduce} in $\catcuni/\axcuni$]
    \begin{gather*}
        \tf{cp/cccpidef_01}
        \eqeqref{}\tf{cp/cccpidef_02}
        \eqeqref{eq:ccalphareduce}\tf{cp/cccpidef_03} \\[0.5em]
        \eqeqref{}\tf{cp/cccpidef_04}
        \eqeqref{eq:conjhccpivar}\tf{cp/cccpidef_05} \\[0.5em]
        \eqeqref{eq:conjhcalpha}\tf{cp/cccpidef_06} \\[0.5em]
        \eqeqref{eq:p,eq:pplus}\tf{cp/cccpidef_07} \\[0.5em]
        \eqeqref{eq:conjccpihvar}\tf{cp/cccpidef_08} \\[0.5em]
        \eqeqref{eq:pplus,eq:p}\tf{cp/cccpidef_09}
        \eqeqref{eq:conjhcalpha}\tf{cp/cccpidef_10}
    \end{gather*}
\end{proof}

\subsection{Proving the conjugation law}\label{sec:cp:cqcconjugation}

To prove that $\catcuni/\axcuni$ is a conjugated CPROP, we use the sufficient condition of \cref{lem:conjugationcondition}. To do so, we first prove that $\catcuni/\axcuni$ is a unitary CPROP.

\begin{lemma}\label{lem:cqcunitary}
    $\catcuni/\axcuni$ is a unitary CPROP where $(\cdot)^\dagger:\catcuni\to\catcuni$ is defined as
    \begin{gather*}
        (C_1\seqop C_2)^\dagger\defeq C_2^\dagger\seqop C_1^\dagger, \hspace{2em}
        (C_1\parop C_2)^\dagger\defeq C_1^\dagger\parop C_2^\dagger, \hspace{2em}
        (\ctrl(C))^\dagger\defeq \ctrl(C^\dagger), \\[0.5em]
        \id{n}^\dagger\defeq \id{n}, \hspace{2em}
        \swap{n,m}^\dagger\defeq \swap{m,n}, \hspace{2em}
        \left(\tf{qc/palpha}\right)^\dagger\defeq\tf{qc/minusalpha}, \hspace{2em}
        \left(\tf{qc/H}\right)^\dagger\defeq\tf{qc/H}.
    \end{gather*}
\end{lemma}
\begin{proof}
    The proof is similar to the one of \cref{lem:qcunitary}. That is, we have to prove 
    \begin{gather*}
        \catcuni/\axcuni\vdash C\seqop C^\dagger=C^\dagger\seqop C=\id{n}
    \end{gather*}
    for any $C\in\catcuni(n,n)$. We do so by induction on $C$. The base case $C=\tf{qc/H}$ is directly given by \labelcref{eq:hh}. The base case $C=\tf{cp/alpha}$ is proved using \labelcref{eq:p0,,eq:pplus}. The induction cases $C=C_1\seqop C_2$ and $C=C_1\parop C_2$ are proved as in \cref{lem:qcunitary}. Finally, the induction case $C=\ctrl(C_{\smash{0}})$ is proved as follows.
    \begin{gather*}
        \ctrl(C_{\smash{0}})\seqop \ctrl(C_{\smash{0}})^\dagger
        =\ctrl(C_{\smash{0}})\seqop \ctrl(C_{\smash{0}}^\dagger)
        =\ctrl(C_{\smash{0}}\seqop C_{\smash{0}}^\dagger)
        \eqihref\ctrl(\id{n})
        =\id{n+1}
    \end{gather*}
\end{proof}

In order to apply \cref{lem:conjugationcondition}, we additionally show that $\catcuni/\axcuni$ is $M_+$-reducible and $M$-reducible where $M$ and $M_+$ are the sets of morphisms defined as
\begin{gather*}
    \textstyle M\defeq
    \cup_{\alpha\in\R}\left\{\tf{qc/h}\;,\;\tf{cp/alpha}\;,\;\ctrl(\tf{cp/alpha})\;,\;\ctrl(\ctrl(\tf{cp/pi}))\right\},
    \hspace{2em}
    M_+\defeq M\cup\sigid\cup\sigswap.
\end{gather*}

\begin{lemma}\label{lem:cqcreducibleplus}
    $\catcuni/\axcuni$ is $M_+$-reducible.
\end{lemma}
\begin{proof}
    We explain a procedure to transform any morphism of $\catcuni$ into a morphism of $\catcuni\vert_{M_+}$. Throughout the procedure, whenever we have $\ctrl(f\seqop g)$ or $\ctrl(f\parop g)$, we can split the control as explained in \cref{sec:cp:cfunctor} (this is always possible because $\catcuni$ only contains endomorphisms). Then, whenever we have some $\swap{n,m}$ inside a control, we transform it into compositions of $\id{n}$, $\tf{qc/h}$, and $\ctrl(\ctrl(\tf{cp/pi}))$ using \labelcref{eq:symid,eq:symtop,eq:symbot,eq:cbg}. Then, using the functoriality of $\ctrl$ together with \labelcref{eq:strenght}, we can pull out all identities that are inside a control. We get a morphism in which all controls are of the form $\ctrl^n(\tf{qc/h})$ or $\ctrl^n(\tf{qc/palpha})$ for some $n\in\N$, and we can reduce the largest number of nested controls by applying \labelcref{eq:chreduce,,eq:ccalphareduce,,eq:cccpireduce} from left to right to get a morphism of $\catcuni\vert_{M_+}$ (where \labelcref{eq:ccalphareduce} is only applied when $\alpha\ne\pi$ to avoid infinite loops). We can guarantee that this process terminates. Indeed, given a morphism $f$, let $\mu(f)\defeq\dom(\ctrl^n(x))$ be maximum such that there is a $\ctrl^n(x)$ in $f$ where $x=\tf{qc/h}$ or $x=\tf{qc/palpha}$ for some $\alpha\in\R$; and let $\mu_{\ne\pi}(f)\defeq \dom(\ctrl^m(x))$ be maximum such that there is a $\ctrl^m(x)$ in $f$ where $x=\tf{qc/h}$ or $x=\tf{qc/palpha}$ for some $\alpha\in\R\backslash\{\pi\}$. Consider the lexicographic order $(\mu(f),\mu_{\ne\pi}(f))$. If $\mu(f)$ is reached by some $\ctrl^n(\tf{qc/h})$ or $\ctrl^n(\tf{qc/palpha})$ with $\alpha\ne\pi$, then applying \labelcref{eq:chreduce,,eq:ccalphareduce} as much as possible preserves $\mu(f)$ and decreases $\mu_{\ne\pi}(f)$; otherwise $\mu(f)$ is only reached by some $\ctrl^n(\tf{cp/pi})$ with $n\ge3$, and applying \eqref{eq:cccpireduce} as much as possible decreases $\mu(f)$. In both cases the pair $(\mu(f),\mu_{\ne\pi}(f))$ decreases for the lexicographic order.
\end{proof}

\begin{lemma}\label{lem:cqcreducible}
    $\catcuni/\axcuni$ is $M$-reducible.
\end{lemma}
\begin{proof}
    By \cref{lem:cqcreducibleplus}, $\catcuni/\axcuni$ is $M_+$-reducible, and it only remains to prove that all morphisms in $\sigid\cup\sigswap$ can be transformed into morphisms of $\catcuni\vert_M$. Each $\swap{n,m}$ can be transformed into compositions of $\id{n}$ and $\swap{1,1}$ using \labelcref{eq:symid,eq:symtop,eq:symbot}; each $\swap{1,1}$ can be transformed into compositions of $\id{n}$, $\tf{qc/h}$, and $\ctrl(\ctrl(\tf{cp/pi}))$ using \labelcref{eq:cbg}; and each $\id{n}$ can be transformed into $\ctrl(\tf{cp/0_01})\parop\cdots\parop\ctrl(\tf{cp/0_01})$ using \labelcref{eq:sum,eq:p0}.
\end{proof}

\begin{lemma}\label{lem:cqcconjuated}
    $\catcuni/\axcuni$ is a conjugated CPROP.
\end{lemma}
\begin{proof}
    $\catcuni/\axcuni$ is an $M$-reducible unitary CPROP (see \cref{lem:cqcunitary,lem:cqcreducible}) and \cref{lem:conjugationcondition} gives a sufficient condition \eqref{eq:conjugationcondition} for the conjugation law to hold in these settings. Proving that \eqref{eq:conjugationcondition} holds amounts to proving that for any $x:n\to n,y:m\to m\in M$ and $i\in\natset{n+m-1}$,
    \begin{equation*}
        \catcuni/\axcuni\vdash\tf{cp/conjugation_YZ_left}=\tf{cp/conjugation_YZ_right}
    \end{equation*}
    where
    \begin{gather*}
        f_{x,i}\defeq\id{\max(0,i-n)}\parop x\parop\id{\max(0,m-i)}
        \hspace{2em}\text{and}\hspace{2em}
        g_{y,i}\defeq\id{\max(0,n-i)}\parop y\parop\id{\max(0,i-m)}.
    \end{gather*}

    As $M$ contains four kinds of morphisms, there are many cases to prove. Fortunately, most cases are trivial. More precisely, when there are no Hadamard gates involved or when $\cup_{\alpha\in\R}\{\tf{cp/alpha}\}\cap\{x,y\}\ne\varnothing$, then the circuits always commute and all such cases can be proved as follows.
    \begin{gather*}
        \tf{cp/conjugation_trivial_cases_01}
        \eqeqref{}\tf{cp/conjugation_trivial_cases_02}
        \eqcref{lem:cqcunitary}\tf{cp/conjugation_trivial_cases_03} \\[0.5em]
        \eqcref{lem:cqcunitary}\tf{cp/conjugation_trivial_cases_04}
        \eqeqref{}\tf{cp/conjugation_trivial_cases_05}
    \end{gather*}
    As summarized in \cref{fig:cqcconjuatedsummary}, the other cases are either directly axioms of $\axcuni$ or provable in $\catcuni/\axcuni$.
\end{proof}

\begin{figure}[t!]
    \centering
    \setlength{\tabcolsep}{5pt}
    \begin{tabularx}{\linewidth}{|c|c|c|c|c|Y|}
        \hline
        $x:n\to n$ & $y:m\to m$ & $n$ & $m$ & $i\in\natset{n+m-1}$ & equation \\
        \hline
        $\tf{qc/H}$ & $\tf{qc/H}$ & $1$ & $1$ & $1$ & \labelcref{eq:conjhh} \\
        \hline
        $\tf{qc/H}$ & $\ctrl(\tf{cp/alpha})$ & $1$ & $1$ & $1$ & \labelcref{eq:conjcalphah} \\
        \hline
        $\tf{qc/H}$ & $\ctrl(\ctrl(\tf{cp/pi}))$ & $1$ & $2$ & $1$ & \labelcref{eq:conjccpihvar} \\
        \hline
        $\tf{qc/H}$ & $\ctrl(\ctrl(\tf{cp/pi}))$ & $1$ & $2$ & $2$ & \labelcref{eq:conjccpih} \\
        \hline
        $\ctrl(\tf{cp/alpha})$ & $\tf{qc/H}$ & $1$ & $1$ & $1$ & \labelcref{eq:conjhcalpha} \\
        \hline
        $\ctrl(\ctrl(\tf{cp/pi}))$ & $\tf{qc/H}$ & $2$ & $1$ & $1$ & \labelcref{eq:conjhccpivar} \\
        \hline
        $\ctrl(\ctrl(\tf{cp/pi}))$ & $\tf{qc/H}$ & $2$ & $1$ & $2$ & \labelcref{eq:conjhccpi} \\
        \hline
    \end{tabularx}
    \vspace{0.5em}
    \caption{Summary of which equation proves \eqref{eq:conjugationcondition} in \cref{lem:cqcconjuated}. \label{fig:cqcconjuatedsummary}}
\end{figure}

\subsection{Completeness}\label{sec:cp:cqccompleteness}

To prove completeness of controllable quantum circuits, we use an encoding/decoding procedure between $\catuni/\axuniprime$ and $\catcuni/\axcuni$. Thanks to \cref{lem:cqcreducibleplus}, we can actually simplify the proofs by conducting them using $\catcuni\vert_{M_+}$ instead of $\catcuni$. There are two key steps: the first one is to establish the relation between \labelcref{eq:zn} and the control of $\catcuni$ (see \cref{lem:ctrldecoding}); and the second is to ensure that there are enough axioms in $\axcuni$ to decode each axiom of $\axuni$ (see \cref{lem:decoding}).

\begin{definition}[encoding]\label{def:encoding}
    \index{encoding}
    \nomenclature{$\encoding$}{encoding from $\catcuni\vert_{M_+}$ to $\catuni$}
    Let $\encoding:\catcuni\vert_{M_+}\to\catuni$ be the \emph{encoding} inductively defined as
    \begin{gather*}
        \encoding(C_1\seqop C_2) \defeq \encoding(C_1)\seqop \encoding(C_2), \hspace{2em}
        \encoding(C_1\parop C_2) \defeq \encoding(C_1)\parop \encoding(C_2), \\[0.5em]
        \encoding(\id{n}) \defeq \id{n}, \hspace{2em}
        \encoding(\swap{n,m}) \defeq \swap{n,m}, \hspace{2em}
        \encoding(\tf{qc/palpha}) \defeq \tf{qc/palpha}, \\[0.5em]
        \encoding\left(\tf{qc/h}\right) \defeq \tf{qc/h}, \hspace{1.3em}
        \encoding\left(\tf{cp/calpha_middle}\right) \defeq \tf{qc/zalpha}, \hspace{1.3em}
        \encoding\left(\tf{cp/ccpi_middle}\right) \defeq \tf{cp/ccpidef}.
    \end{gather*}
\end{definition}

\begin{lemma}\label{lem:encodinginterp}
    $\intuni{\encoding(C)}=\intcuni{C}$ for any $C\in\catcuni\vert_{M_+}(n,n)$.
\end{lemma}
\begin{proof}
    By induction on $C$. The base cases are easily checked, and the induction cases are proved as follows where $\diamond$ is either $\seqop$ or $\parop$.
    \begin{gather*}
        \intuni{\encoding(C_1\diamond C_2)}
        \eqcref{def:encoding}\intuni{\encoding(C_1)\diamond\encoding(C_2)}
        \eqcref{def:qcinterpretation}\intuni{\encoding(C_1)}\diamond\intuni{\encoding(C_2)} \\[0.5em]
        \eqihref\intcuni{C_1}\diamond\intcuni{C_2}
        \eqcref{def:cqcinterpretation}\intcuni{C_1\diamond C_2}
    \end{gather*}
\end{proof}

\begin{definition}[decoding]\label{def:decoding}
    \index{decoding}
    \nomenclature{$\decoding$}{decoding from $\catuni$ to $\catcuni\vert_{M_+}$}
    Let $\decoding:\catuni\to\catcuni\vert_{M_+}$ be the \emph{decoding} inductively defined as
    \begin{gather*}
        \decoding(C_1\seqop C_2) \defeq \decoding(C_1)\seqop \decoding(C_2), \hspace{2em}
        \decoding(C_1\parop C_2) \defeq \decoding(C_1)\parop \decoding(C_2), \\[0.5em]
        \decoding(\id{n}) \defeq \id{n}, \hspace{2em}
        \decoding(\swap{n,m}) \defeq \swap{n,m}, \hspace{2em}
        \decoding(\tf{qc/palpha}) \defeq \tf{qc/palpha}, \\[0.5em]
        \decoding\left(\tf{qc/h}\right) \defeq \tf{qc/h}, \hspace{1.3em}
        \decoding\left(\tf{qc/zalpha}\right) \defeq \tf{cp/calpha}, \hspace{1.3em}
        \decoding\left(\tf{qc/CNOT}\right) \defeq \tf{cp/CNOTdef}.
    \end{gather*}
\end{definition}

\begin{lemma}\label{lem:decodingencoding}
    $\catcuni/\axcuni\vdash\decoding(\encoding(C))=C$ for any $C\in\catcuni\vert_{M_+}(n,n)$.
\end{lemma}
\begin{proof}
    By induction on $C$. The base cases are easily proved using \labelcref{eq:hh}, and the induction cases are proved as follows where $\diamond$ is either $\seqop$ or $\parop$.
    \begin{multline*}
        \decoding(\encoding(C_1\diamond C_2))
        \eqcref{def:encoding}\decoding(\encoding(C_1)\diamond\encoding(C_2)) \\
        \eqcref{def:decoding}\decoding(\encoding(C_1))\diamond\decoding(\encoding(C_2))
        \eqihref C_1\diamond C_2
    \end{multline*}
\end{proof}

\begin{lemma}\label{lem:ctrldecoding}
    $\catcuni/\axcuni\vdash \decoding(\lambda^n(\tf{qc/Zalpha}))=\ctrl^{n+1}(\tf{qc/palpha})$ for any $n\in\N$ and $\alpha\in\R$.
\end{lemma}
\begin{proof}
    Let $DZ^n(\alpha)\defeq\decoding(\lambda^n(\tf{qc/Zalpha}))$ and $DR^n(\alpha)\defeq\decoding(\lambda^n(\tf{qc/RXalpha}))$. We first prove
    \begin{gather*}
        \tf{cp/ctrldecoding_rx_left}=\tf{cp/ctrldecoding_rx_right}
    \end{gather*}
    by induction on $n\in\N$ where the base case $n=0$ is trivial, and where the induction case is proved as follows.
    \begin{gather*}
        \tf{cp/ctrldecoding_rx_01} \\[0.5em]
        \eqcref{def:ctrl,def:decoding}\tf{cp/ctrldecoding_rx_02} \\[0.5em]
        \eqeqref{eq:hh}\tf{cp/ctrldecoding_rx_03} \\[0.5em]
        \eqihref\tf{cp/ctrldecoding_rx_04} \\[0.5em]
        \eqeqref{}\tf{cp/ctrldecoding_rx_05}
        \eqeqref{eq:pplus,eq:p0}\tf{cp/ctrldecoding_rx_06} \\[0.5em]
        \eqeqref{eq:pplus,eq:p0,eq:hh}\tf{cp/ctrldecoding_rx_07} \\[0.5em]
        \eqeqrefcref{eq:conjugation}{lem:cqcconjuated}\tf{cp/ctrldecoding_rx_08} \\[0.5em]
        \eqeqref{eq:ctrlseq}\tf{cp/ctrldecoding_rx_09} \\[0.5em]
        \eqeqref{eq:ccalphareduce}\tf{cp/ctrldecoding_rx_10}
        \eqeqref{}\tf{cp/ctrldecoding_rx_11}
    \end{gather*}
    Then, we can prove the statement, namely
    \begin{gather*}
        \tf{cp/ctrldecoding_z_left}=\tf{cp/ctrldecoding_z_right}
    \end{gather*}
    by induction on $n\in\N$ where the base case $n=0$ is trivial, and where the induction case is proved as follows.
    \begin{gather*}
        \tf{cp/ctrldecoding_z_01}
        \eqcref{def:ctrl,def:decoding}\tf{cp/ctrldecoding_z_02} \\[0.5em]
        \eqihref\tf{cp/ctrldecoding_z_03}
        \eqeqref{eq:hh}\tf{cp/ctrldecoding_z_04}
        \eqeqref{eq:pplus,eq:p0}\tf{cp/ctrldecoding_z_05}
    \end{gather*}
\end{proof}

\begin{lemma}\label{lem:decoding}
    $\catuni/\axuniprime\vdash C_1=C_2\implies\catcuni/\axcuni\vdash\decoding(C_1)=\decoding(C_2)$.
\end{lemma}
\begin{proof}
    We prove that $\catcuni/\axcuni\vdash \decoding(L)=\decoding(R)$ for any axiom $(L=R)\in\axuniprime$. For some axioms this is trivial, namely \labelcref{eq:p,,eq:pplus,,eq:hh,,eq:eprime}, because their decodings are directly axioms of $\axcuni$. Moreover, \labelcref{eq:z,eq:Zplus} are decoded as the controlled versions of \labelcref{eq:p,eq:pplus} and are thus directly provable in $\catcuni/\axcuni$.
    The axiom \labelcref{eq:bg} is decoded as follows.
    \begin{gather*}
        \decoding\left(\tf{cp/decoding_bg_var_01}\right)
        \eqcref{def:decoding}\tf{cp/decoding_bg_var_02} \\[0.5em]
        \eqeqref{eq:cbg}\tf{cp/decoding_bg_var_03}\\[0.5em]
        \eqeqref{eq:hh,eq:pplus,eq:p}\tf{cp/decoding_bg_var_04}
        \eqeqref{eq:controlswap}\tf{cp/decoding_bg_var_05}
        \eqcref{def:decoding}\decoding\left(\tf{cp/decoding_bg_var_06}\right)
    \end{gather*}

    The axiom \labelcref{eq:cx} is decoded as follows.
    \begin{gather*}
        \decoding\left(\tf{cp/decoding_zcommut_01}\right)
        \eqcref{def:decoding}\tf{cp/decoding_zcommut_02}
        \eqeqref{eq:hh}\tf{cp/decoding_zcommut_03} \\[0.5em]
        \eqeqref{}\tf{cp/decoding_zcommut_04}
        \eqeqref{eq:pplus,eq:p}\tf{cp/decoding_zcommut_05}
        \eqeqref{eq:hh}\tf{cp/decoding_zcommut_06}
        \eqcref{def:decoding}\decoding\left(\tf{cp/decoding_zcommut_07}\right)
    \end{gather*}

    The axiom \labelcref{eq:cz} is decoded as follows.
    \begin{gather*}
        \decoding\left(\tf{cp/decoding_cz_01}\right)
        \eqcref{def:decoding}\tf{cp/decoding_cz_02}
        \eqeqref{eq:hh}\tf{cp/decoding_cz_03} \\[0.5em]
        \eqeqref{eq:ccalphareduce}\tf{cp/decoding_cz_04}
        \eqcref{def:decoding}\decoding\left(\tf{cp/decoding_cz_05}\right)
    \end{gather*}

    Finally, the axiom \labelcref{eq:zn} is decoded using \cref{lem:ctrldecoding} and \labelcref{eq:p}.
\end{proof}

\begin{theorem}\label{th:cqccompleteness}
    $\catcuni/\axcuni$ is complete.
\end{theorem}
\begin{proof}
    Let $C_1,C_2\in\catcuni(n,n)$ such that $\intcuni{C_1}=\intcuni{C_2}$. By \cref{lem:cqcreducible}, there are some $C_1',C_2'\in\catcuni\vert_{M}(n,n)$ such that $\catcuni/\axcuni\vdash C_i=C_i'$. \cref{lem:encodinginterp} and completeness of $\catuni/\axuniprime$ (see \cref{th:qcprimecompleteness}) imply $\catuni/\axuniprime\vdash\encoding(C_1')=\encoding(C_2')$. Then, by \cref{lem:decoding}, we get $\catcuni/\axcuni\vdash\decoding(\encoding(C_1'))=\decoding(\encoding(C_2'))$ and \cref{lem:decodingencoding} concludes the proof as follows.
    \begin{multline*}
        \catcuni/\axcuni\vdash C_1
        \eqcref{lem:cqcreducible}C_1'
        \eqcref{lem:decodingencoding}\decoding(\encoding(C_1')) \\
        \eqcref{lem:decoding,th:qcprimecompleteness}\decoding(\encoding(C_2'))
        \eqcref{lem:decodingencoding}C_2'
        \eqcref{lem:cqcreducible}C_2
    \end{multline*}
\end{proof}

It is remarkable that the axiomatization $\axcuni$ only contains axioms involving at most three qubits, each of which admits a natural and intuitive interpretation. In a sense, using the controlled PROP formalism makes it possible to isolate the essence of quantum circuits by abstracting away the parts of the axiomatization that are not specific to quantum computing. Moreover, as \labelcref{eq:conjhcalpha,,eq:conjcalphah,,eq:conjhccpi,,eq:conjccpih} are instances of the conjugation law \labelcref{eq:conjugation}, one can get rid of these axioms---yielding the complete axiomatization $\axccuni$ containing only five axioms involving at most two qubits---by directly considering controllable quantum circuits as a freely generated CCPROP.

\begin{corollary}\label{cor:ccqccompleteness}
    $\catccuni/\axccuni\defeq\cat{CCPROP}_{\sigcuni}/\axccuni$ is complete.
\end{corollary}

\section{Polycontrolled PROPs}\label{sec:cp:polycprop}

So far, we focused on PROPs that are equipped with a single control functor. It is natural to consider PROPs that admit multiple coexisting control functors.

\begin{definition}[polycontrolled PROP]
    \index{polycontrolled PROP}
    \index{poly-CPROP}
    A \emph{polycontrolled PROP (poly-CPROP)} is a PROP equipped with multiple control functors.
\end{definition}

As illustrated by the following example, considering poly-CPROPs instead of CPROPs can sometimes simplify diagrammatic reasoning. 

\begin{example}
    While controllable quantum circuits are defined using two generators and one control functor (see \cref{def:cqc}), we can also define a similar graphical language using one generator and two control functors \cite{qcarejustphase}. If we only have global phases \tf{qc/palpha} for any $\alpha\in\R$, and two control functors $\ctrl_Z$ and $\ctrl_X$, we can still express any unitary in $\catunimap{2}$ with the interpretation defined as
    \begin{gather*}
        \interp{\tf{qc/palpha}}\defeq e^{\ii\alpha}, \hspace{2em}
        \interp{\ctrl_Z(C)}\defeq \ctrl_{\ket{1}}(\interp{C}), \hspace{2em}
        \interp{\ctrl_X(C)}\defeq \ctrl_{\ket{-}}(\interp{C}).
    \end{gather*}
    Intuitively $\ctrl_Z$ allows implementing Z-rotations while $\ctrl_X$ allows implementing X-rotations. For instance, the Hadamard gate can be implemented by 
    \begin{gather*}
        \tf{cp/minuspiover4}\parop\ctrl_Z(\tf{cp/piover2})\seqop\ctrl_X(\tf{cp/piover2})\seqop\ctrl_Z(\tf{cp/piover2}).
    \end{gather*}
\end{example}

In the following, we review some notable properties that multiple coexisting control functors may satisfy.

\begin{figure}[t!]
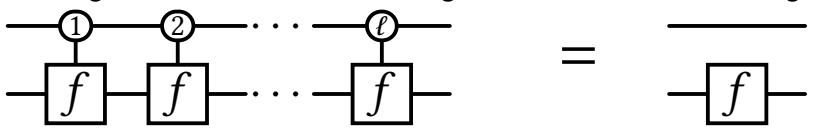

    \begin{figurebox}\begin{center}
        \vspace{-1.5em}
        \hspace{-1em}\begin{subfigure}{11.4cm}
            \begin{equation}\label{eq:compatibility}
                \begin{array}{ccc}
                    (\swap{1,1}\parop \id{n})\seqop\ctrl_1(\ctrl_2 (f))&=&\ctrl_2(\ctrl_1 (f))\seqop(\swap{1,1}\parop \id{n})  \\
                    \tf{cp/compatibility_left}&=&\tf{cp/compatibility_right}
                \end{array}
            \end{equation}
        \end{subfigure}

        \hspace{-1em}\begin{subfigure}{8.1cm}
            \begin{equation}\label{eq:commutativity}
                \begin{array}{ccc}
                    \ctrl_1(f)\seqop\ctrl_2(g) &=& \ctrl_2(g)\seqop \ctrl_1(f) \\
                    \tf{cp/commutativity_left}&=&\tf{cp/commutativity_right}
                \end{array}
            \end{equation}
        \end{subfigure}

        \hspace{-1em}\begin{subfigure}{8.5cm}
            \begin{equation}\label{eq:controlconjugacy}
                \begin{array}{ccc}
                    (g\parop\id{n})\seqop\ctrl_1(f) &=& \ctrl_2(f)\seqop(g\parop\id{n}) \\[0.3em]
                    \tf{cp/controlconjugatedness_left}&=&\tf{cp/controlconjugatedness_right}
                \end{array}
            \end{equation}
        \end{subfigure}

        \hspace{-1em}\begin{subfigure}{7.3cm}
            \begin{equation}\label{eq:exhaustivity}
                \begin{array}{ccc}
                    \ctrl_1(f)\seqop \ldots \seqop \ctrl_\ell(f) &=& \id{1}\parop f \\
                    \tf{cp/exhaustivity_left}&=&\tf{cp/exhaustivity_right}
                \end{array}
            \end{equation}
        \end{subfigure}
    \end{center}\end{figurebox}
    \caption{Some coherence laws that a polycontrolled PROP may satisfy. \label{fig:coherencelawspolycprop}}
\end{figure}

\begin{definition}[compatibility]\label{def:compatibility}
    Two control functors $\ctrl_1,\ctrl_2:\cat{P}_\textup{endo}\to\cat{P}_\textup{endo}$ are said to be \emph{compatible} if \labelcref{eq:compatibility} is satisfied for any $f\in\cat{P}(n,n)$.
\end{definition}

\begin{example}
    In $\catlinmap{2}$, $\ctrl_{\ket{1}}$ is compatible with $\ctrl_{\ket{0}}$ because each control can be obtained by conjugating the control wire of the other control with an $X$ gate that slides through the swaps. However, given a self-inverse $A:1\to1\notin\{\idmat{2},-\idmat{2},Z,-Z\}$ (meaning $A\seqop A=\id{1}$), $\ctrl_{\ket{1}}$ is not compatible with the control functor $\ctrl_A:U\mapsto \idmat{2}\parop A_nUA_n$ where $U$ acts on $n$ qubits and where $A_n$ applies $A$ gates to $n$ qubits in parallel. Intuitively, $\ctrl_A$ is independent of the state of the control qubit and always conjugates the target by a series of $A$ gates.
\end{example}

\begin{definition}[commutativity]\label{def:commutativity}
    Two control functors $\ctrl_1,\ctrl_2:\cat{P}_\textup{endo}\to\cat{P}_\textup{endo}$ are said to \emph{commute} if \labelcref{eq:commutativity} is satisfied for any $f,g\in\cat{P}(n,n)$.
\end{definition}

\begin{example}
    In $\catlinmap{2}$, $\ctrl_{\ket{1}}$ commutes with $\ctrl_{\ket{0}}$ but not with $\ctrl_{\ket{-}}$.
\end{example}

\begin{definition}[conversion]\label{def:controlconjugacy}
    Given two control functors $\ctrl_1,\ctrl_2:\cat{P}_\textup{endo}\to\cat{P}_\textup{endo}$, a morphism $g\in\cat{P}(1,1)$ \emph{converts} $\ctrl_1$ into $\ctrl_2$ if \labelcref{eq:controlconjugacy} is satisfied for any $f\in\cat{P}(n,n)$.
\end{definition}

\begin{example}
    In $\catlinmap{2}$, $X$ converts $\ctrl_{\ket{1}}$ into $\ctrl_{\ket{0}}$ (and vice versa). More generally, in $\catlinmap{d}$, $X_{+}\defeq\sum_k\ketbra{k+1\bmod d}{k}$ converts $\ctrl_{\ket{k}}$ into $\ctrl_{\ket{k+1\bmod d}}$.
\end{example}

\begin{definition}[exhaustivity]\label{def:exhaustivity}
    A family of $\ell$ control functors $\ctrl_k:\cat{P}_\textup{endo}\to\cat{P}_\textup{endo}$ (where $k\in\natset{\ell}$) is said to be \emph{exhaustive} if \labelcref{eq:exhaustivity} is satisfied for any $f\in\cat{P}(n,n)$.
\end{definition}

\begin{example}\label{ex:exhaustivity}
    In $\catlinmap{d}$, the family of control functors $(\ctrl_{\ket{k}})_{0\le k<d}$ is exhaustive. Intuitively, each controlled gate $\ctrl_{\ket{k}}(f)$ fires $f$ if the control qudit is in the state $\ket{k}$, which implies that if we apply all these controlled gates sequentially one after the other, then $f$ is fired exactly once.
\end{example}

\begin{remark}\label{ex:onerig}
    The control structure presented in \cite{onerig} is captured as a special case of our formalism. More precisely, the authors consider a PROP $\cat{P}$ containing only endomorphisms (meaning $\cat{P}=\cat{P}_\textup{endo}$) including a specific involution $x:1\to1$ (meaning $x\seqop x=\id{1}$), and two specific functors satisfying eight equations. In our settings, $\cat{P}$ exactly corresponds to a poly-CPROP with two commuting exhaustive control functors that are converted one into the other using the morphism $x$.
\end{remark}

\section{Controlled SMCs}\label{sec:cp:csmc}

In this chapter, we focused on SMCs that are PROPs. Nevertheless, the notion of control functor and its diagrammatic representation extend straightforwardly to arbitrary SMCs. The main difference is that a control functor is specific to a certain object.

\begin{definition}[control structure]\label{def:controlfunctorsmc}
    \index{control structure}
    \nomenclature{$\ctrl^{A}$}{control functor associated to object $A$}
    Given an SMC $\cat{C}$, a \emph{control structure} is a family of control functors $\ctrl^{A}:\cat{C}_\textup{endo}\to\cat{C}_\textup{endo}$ parametrized by objects $A\in\obj(\cat{C})$, mapping any object $B\in\obj(\cat{C})$ to the object $A\parop B$ and any morphism $f:B\to B$ to the morphism $\ctrl^A (f): A\parop B\to A\parop B$ while satisfying the additional coherence laws \labelcref{eq:controlidsmc,eq:controltensorsmc,eq:strenghtsmc,eq:controlswapsmc,eq:swapconjugationsmc} depicted in \cref{fig:coherencelawscsmc}.
\end{definition}

\begin{figure}[t!]
    \begin{figurebox}\begin{center}
        \vspace{-1.5em}
        \hspace{-1em}\begin{subfigure}{5.1cm}
            \begin{equation}\label{eq:ctrlidsmc}
                \begin{array}{ccc}
                    \ctrl^A(\id{B})&=&\id{A\parop B} \\
                    \tf{cp/ctrlid_smc_left}&=&\tf{cp/ctrlid_smc_right}
                \end{array}
            \end{equation}
        \end{subfigure}\hspace{2em}
        \begin{subfigure}{7.4cm}
            \begin{equation}\label{eq:ctrlseqsmc}
                \begin{array}{ccc}
                    \ctrl^A(f\seqop g)&=&\ctrl^A(f)\seqop\ctrl^A(g) \\
                    \tf{cp/ctrlseq_smc_left}&=&\tf{cp/ctrlseq_smc_right}
                \end{array}
            \end{equation}
        \end{subfigure}

        \hspace{-1em}\begin{subfigure}{4.9cm}
            \begin{equation}\label{eq:controlidsmc}
                \begin{array}{ccc}
                    \ctrl^I(f)&=&f \\
                    \tf{cp/controlid_smc_left}&=&\tf{cp/controlid_smc_right}
                \end{array}
            \end{equation}
        \end{subfigure}\hspace{1em}
        \begin{subfigure}{6.8cm}
            \begin{equation}\label{eq:controltensorsmc}
                \begin{array}{ccc}
                    \ctrl^{A\parop B}(f)&=&\ctrl^A(\ctrl^B (f)) \\
                    \tf{cp/controltensor_smc_left}&=&\tf{cp/controltensor_smc_right}
                \end{array}
            \end{equation}
        \end{subfigure}

        \hspace{-1em}\begin{subfigure}{7.2cm}
            \begin{equation}\label{eq:strenghtsmc}
                \begin{array}{ccc}
                    \ctrl^A(f\parop \id{B})&=&\ctrl^A(f)\parop \id{B} \\
                    \tf{cp/strenght_smc_left}&=&\tf{cp/strenght_smc_right}
                \end{array}
            \end{equation}
        \end{subfigure}

        \hspace{-1em}\begin{subfigure}{10.8cm}
            \begin{equation}\label{eq:controlswapsmc}
                \begin{array}{ccc}
                    (\swap{B,A}\parop \id{C})\seqop\ctrl^{A\parop B}(f)&=&\ctrl^{B\parop A}(f)\seqop(\swap{B,A}\parop \id{C}) \\
                    \tf{cp/ctrlswap_smc_left}&=&\tf{cp/ctrlswap_smc_right}
                \end{array}
            \end{equation}
        \end{subfigure}

        \hspace{-1em}\begin{subfigure}{12.3cm}
            \begin{equation}\label{eq:swapconjugationsmc}
                \begin{array}{ccc}
                    \ctrl^A(\tau_{B,C,D,E}\seqop f\seqop\tau_{B,D,C,E}) &=& \tau_{A\parop B,C,D,E}\seqop \ctrl^A(f)\seqop\tau_{A\parop B,D,C,E} \\
                    \tf{cp/swapconjugation_smc_right}&=&\tf{cp/swapconjugation_smc_left}
                \end{array}
            \end{equation}
        \end{subfigure}
        
    \end{center}\end{figurebox}
    \caption{Coherence laws of control functors where $\tau_{A,B,C,D}\defeq(\id{A}\parop \swap{B,C}\parop \id{D})$. \label{fig:coherencelawscsmc}}
\end{figure}

Notice that \labelcref{eq:ctrlidsmc,eq:ctrlseqsmc} hold by definition of the control as a functor; \labelcref{eq:controlidsmc,eq:controltensorsmc} guarantee that the control functor preserves the monoidal structure on objects; and \labelcref{eq:strenghtsmc,,eq:controlswapsmc,,eq:swapconjugationsmc} respectively correspond to \labelcref{eq:strenght,,eq:controlswap,,eq:swapconjugation}. Moreover, instantiating this generalized definition in the context of PROPs, we recover \cref{def:controlfunctor}.

The notion of points can also be extended to arbitrary SMCs. Moreover, if $\ctrl^A$ and $\ctrl^B$ have points (respectively denoted $\tf{cp/winit}_A,\tf{cp/binit}_A$ and $\tf{cp/winit}_B,\tf{cp/binit}_B$), then $\tf{cp/winit}_A\parop\tf{cp/ginit}_B$ and $\tf{cp/binit}_A\parop\tf{cp/binit}_B$ are points for $\ctrl^{A\parop B}$ for any $\tf{cp/ginit}_B:I\to B$, as well as $\tf{cp/ginit}_A\parop\tf{cp/winit}_B$ and $\tf{cp/binit}_A\parop\tf{cp/binit}_B$ for any $\tf{cp/ginit}_A:I\to A$.
\chapter{Term-based verification}\label{ch:tr}

\chaptertoc

\setboolean{english}{true}
\ifthenelse{\boolean{english}}{
    In this chapter, we focus on the verification and certification of quantum circuit equivalences which, as mentioned previously, constitutes both an important and difficult application for wielding quantum circuits. To achieve this, we need automatable methods that allow formally verifiable certificates to be generated. Recall that there are two possible types of rewrites: ``deformation'' rewrites, captured by the PROP formalism, which preserve the gates; and rewrites that use the axiomatization of the language and can change the gates. Our goal is to verify the equivalences induced by the first type of rewrite, which we call \emph{diagrammatic equivalences}.
    
    One possible approach is to represent circuits as specific graphs, such as directed acyclic graphs in which the order of the neighborhood matters. Then, the PROP formalism guarantees that two equivalent diagrams produce isomorphic graphs. This approach has already been studied \cite{stringdiagramtheoryii}. In this thesis, we tackle this problem with a different method: certifying equivalences as sequences of term rewrites. This allows providing certificates that are simpler, more conventional, and more easily verifiable with proof assistants such as Isabelle/HOL.

    We study two sub-problems of diagrammatic equivalence, laying the foundations for solving the general case in the future. In a sense, we split the structure of a PROP in two in order to bring out these two sub-problems. It turns out that a PROP can be seen as an enriched PRO, in which it is additionally possible to express wire permutations. In the first sub-problem, we restrict ourselves to an arbitrary PRO whose generators all have at least one input wire and one output wire. We define a \emph{normal form} as well as an associated normalizing rewrite system, and we prove termination and confluence. Thus, two diagrammatically equivalent terms can be rewritten into one another using the normalization procedure. In the second sub-problem, we restrict ourselves to a specific PRO that can express exactly all wire permutations. This structure exactly corresponds to the trivial PROP with no particular generators. Building on the previous normal form, we define a \emph{canonical form} and a canonizing rewrite system, for which we also prove termination and confluence. This guarantees the existence and uniqueness of the canonical form for any permutation, and provides a way to automate, certify, and verify diagrammatic equivalences for the sub-problems considered. These results have been implemented in Isabelle/HOL in \cite{trsisabelle}.
}{
    Dans ce chapitre, nous nous intéressons à la vérification et la certification d'équivalences de circuits quantiques qui, comme indiqué précédemment, constituent des applications à la fois importantes et difficiles pour manier les circuits quantiques. Pour y parvenir, nous avons besoin de méthodes automatisables qui permettent de générer des certificats vérifiables formellement. Rappelons qu'il existe deux types de réécritures possibles : des réécritures de ``déformation'' capturées par le formalisme des PROPs et qui préservent les portes ; et les réécritures qui utilisent l'axiomatisation du langage et qui peuvent changer les portes. Notre objectif est de vérifier les équivalences induites par le premier type de réécriture, que nous appelons \emph{équivalences diagrammatiques}.
    
    Une des approches possibles consiste à représenter les circuits comme des graphes spécifiques, tels que des graphes acycliques orientés dans lesquels l'ordre du voisinage a son importance. Alors, le formalisme des PROPs garantit que deux diagrammes équivalents produisent des graphes isomorphes. Cette approche a déjà été étudiée \cite{stringdiagramtheoryii}. Dans cette thèse, nous abordons ce problème avec une méthode différente : certifier les équivalences comme des séquences de réécritures de termes. Cela permet de fournir des certificats plus simples, plus conventionnels, et plus facilement vérifiables avec des assistants de preuve tels qu'Isabelle/HOL.

    Nous étudions deux sous-problèmes de l'équivalence diagrammatique, établissant ainsi une première étape qui pose les fondations pour résoudre le cas général dans le futur. En quelque sorte, nous divisons la structure de PROP en deux pour faire émerger ces deux sous-problèmes. Il se trouve qu'une PROP peut être vue comme une PRO enrichie, dans laquelle il est en outre possible d'exprimer les permutations de fils. Dans le premier sous-problème, nous nous restreignons à une PRO arbitraire dont les générateurs possèdent tous au moins un fil d'entrée et un fil de sortie. Nous définissons une \emph{forme normale} ainsi qu'un système de réécriture normalisant associé, et nous prouvons la terminaison et la confluence. Ainsi, deux termes diagrammatiquement équivalents peuvent être réécrits l'un en l'autre à l'aide de la procédure de normalisation. Dans le deuxième sous-problème, nous nous restreignons à une PRO particulière permettant d'exprimer exactement toutes les permutations de fils. Cette structure correspond exactement à la PROP triviale sans générateurs particuliers. En nous appuyant sur la forme normale précédente, nous définissons une \emph{forme canonique} et un système de réécriture canonisant dont nous prouvons également la terminaison et la confluence. Cela garantit l'existence et l'unicité de la forme canonique pour toute permutation. On obtient ainsi un moyen d'automatiser, de certifier, et de vérifier les équivalences diagrammatiques pour les sous-problèmes considérés. Ces résultats ont été implémentés en Isabelle/HOL dans \cite{trsisabelle}.
}

\section{Notations}\label{sec:tr:not}

\subsection{Lists}

\nomenclature{$\emptylist$}{empty list}
\nomenclature{$\firstop$}{plug a new element in a list}
\nomenclature{$\conop$}{list concatenation}
\nomenclature{$\listplusop$}{addition between numbers and lists}
\nomenclature{$\listminusop$}{subtraction between numbers and lists}
A list of $p$ elements of a set $A$ is denoted $xs=[xs_1,\dots,xs_p]\in A^p$. The list with $0$ elements is denoted $\emptylist\in A^0$. One can plug $x\in A$ to the left of $xs\in A^p$ with the operator $\firstop$ defined as $x\firstop xs\defeq [x,xs_1, \ldots ,xs_p]\in A^{p+1}$. More generally, one can define the concatenation of two lists $xs\in A^p$ and $ys\in A^q$ with the operator $\conop$ defined as $xs\conop ys\defeq [xs_1,\ldots, xs_p, ys_1, \ldots ,ys_q]\in A^{p+q}$. If $(A,+)$ is a group, given $xs\in A^p$ and $x\in A$, we define $xs\listplusop x\defeq[xs_1+x,\dots,xs_p+x]$ and $xs\listminusop x\defeq xs\listplusop (-x)$.

\subsection{Term rewriting systems}

\index{term rewriting systems}
\index{TRS}
\emph{Term rewriting systems (TRSs)} are defined as usual \cite{trs}. That is, a TRS $\trs$ is a set of rewrite rules of the form $L\longrightarrow R$ where $L,R$ are terms with the same type. We can perform local rewriting steps, meaning that a term $t_1$ can be rewritten into $t_2$, when there exists a rewrite rule $(L\longrightarrow R)\in\trs$ and a context $K[\cdot]$ such that $t_1=K[L]$ and $t_2=K[R]$. We write $t_1\rewrite{\trs}t_2$ when $t_1$ can be rewritten into $t_2$ using exactly one rewrite step, and $t_1\rewrite{\trs}^* t_2$ when $t_1$ can be rewritten into $t_2$ using any finite number (including zero) of rewrite steps.

The first notable property that a TRS may satisfy is called \emph{termination} and means that, starting from any term, we cannot perform rewriting infinitely.

\begin{definition}[termination]
    \index{termination}
    A TRS $\trs$ \emph{terminates} if it admits no infinite rewrite sequence $t_1\rewrite{\trs} t_2\rewrite{\trs} t_3\rewrite{\trs} \dots$. When no rewrite can be performed from a term $t$, we say that $t$ is \emph{terminating} and write $t\notrewrite{\trs}$.
\end{definition}

The second notable property that a TRS may satisfy is called \emph{confluence} and means that distinct rewriting paths from the same term will eventually converge to a common term.

\begin{definition}[confluence]
    \index{confluence}
    A TRS $\trs$ is \emph{confluent} if $t\rewrite{\trs}^* u$ and $t\rewrite{\trs}^* v$ imply that there exists a term $w$ such that $u\rewrite{\trs}^* w$ and $v\rewrite{\trs}^* w$.
\end{definition}

Termination and confluence imply the existence of a unique normal form yielding a clean proof structure to study TRSs. Moreover, confluence is very often proved using Newman's lemma \cite{trs}. However, in this chapter, we do not follow this usual procedure. Instead, we first define the normal form of a given term and prove directly that any term can be reduced to its normal form.

\section{Term rewriting in a state-and-effect-free PRO}\label{sec:tr:pro}

In this section, we fix an arbitrary state-and-effect-free PRO-signature $\sig=G\cup\sigid$, meaning that each generator $g\in G$ satisfies $\dom(g)>0$ and $\cod(g)>0$ (see \cref{def:stateeffect}). This assumption enables termination and confluence of our TRS while remaining sufficiently general for a wide range of practical applications. We consider $\cat{PRO}_\sig$ (see \cref{def:freepro}) and solve its underlying diagrammatic equivalence problem: given two terms $t_1,t_2\in\terms{\sig}$ such that $\cat{PRO}_\sig\vdash t_1=t_2$, how to effectively rewrite $t_1$ into $t_2$ using the coherence laws \labelcref{eq:seqid,eq:parid,eq:sum,eq:seqasso,eq:parasso,eq:inter}? To do so, we introduce a normal form and an associated TRS that we prove to be terminating and confluent.

\subsection{Normal form}

\index{layer}
\nomenclature{$\layer{n}{k}{g}$}{layer}
Our normal form is based on the so-called \emph{layers}, which are terms consisting of a single generator sandwiched between identities. That is,
\begin{gather*}
    \layer{n}{k}{g}\defeq \id{k}\parop(g\parop\id{n-k-\dom(g)})
\end{gather*}
where $n,k\in\N$ and $g\in G$. Graphically, a layer $\layer{n}{k}{g}$ can be depicted as follows.
\begin{gather*}
    \tf{tr/layer}
\end{gather*}
To guarantee that $\layer{n}{k}{g}$ is a well-defined term, we assume that $n\ge k+\dom(g)$. Moreover, we have 
\begin{gather*}
    \dom\left(\layer{n}{k}{g}\right)=n
    \hspace{2em}\text{and}\hspace{2em}
    \cod\left(\layer{n}{k}{g}\right)=n-\defect(g),
\end{gather*}
where $\defect(g)\defeq\dom(g)-\cod(g)$. Then, we can define \emph{sequences of layers} as sequential compositions of multiple layers. 

\begin{definition}[sequence of layers]
    \index{sequence of layers}
    \nomenclature{$\layers{n}{ks}{gs}$}{sequence of layers}
    Given $n,k\in\N$, $ks\in\N^p$, $g\in G$, and $gs\in G^p$ for some $p\in\N$, \emph{sequences of layers} are inductively defined as 
    \begin{gather*}
        \layers{n}{\emptylist}{\emptylist}\defeq \id{n}, \hspace{3em}
        \layers{n}{k\firstop ks}{g\firstop gs}\defeq \begin{cases}
            \layer{n}{k}{g} \;\;\text{if}\;\; p=0 \\
            \layer{n}{k}{g}\seqop\layers{n-\defect(g)}{ks}{gs} \;\;\text{otherwise}
        \end{cases}.
    \end{gather*}
\end{definition}

Again, there are some implicit assumptions  ensuring that the term $\layers{n}{ks}{gs}$ is well-defined. First, the two lists $ks$ and $gs$ must have the same size $p\in\N$. Second, the layers must be composable, meaning that the codomain of a given layer must match the domain of the next one. This can be captured as the conditions
\begin{gather*}
    \textstyle n-\sum_{j\in\natset{i-1}}\defect(gs_j)\ge ks_i+\dom(gs_i),
\end{gather*}
for any $i\in\natset{p}$. Moreover, we have
\begin{gather*}
    \dom\left(\layers{n}{ks}{gs}\right)=n
    \hspace{2em}\text{and}\hspace{2em}
    \textstyle\cod\left(\layers{n}{ks}{gs}\right)=n-\sum_{i\in\natset{p}}\defect(gs_i).
\end{gather*}

It turns out that any term can be expressed as a sequence of layers. Roughly speaking, this amounts to isolating each generator in a single layer. According to the coherence laws, two layers in sequence may commute when the outputs of the first generator are not connected to any inputs of the second generator. To obtain a \emph{normal form}, we must fix an order for the commuting layers. To do so, we require the top identities of a given layer to be smaller than the height of the generator of the following layer, meaning $ks_i<ks_{i+1}+\dom(gs_{i+1})$ for any $i\in\natset{p-1}$.

\begin{definition}[normal form]\label{def:pronf}
    \index{normal form}
    \nomenclature{$\nfterms{\sig}$}{set of terms in normal form}
    The set $\nfterms{\sig}\subseteq\terms{\sig}$ of terms in \emph{normal form} is inductively defined as follows: $\layers{n}{\emptylist}{\emptylist}$ is in normal form and $\layers{n}{k\firstop ks}{g\firstop gs}$ is in normal form if $\layers{n-\defect(g)}{ks}{gs}$ is in normal form while satisfying $k<ks_1+\textup{dom}(gs_1)$.
\end{definition}

\begin{example} 
    If $G=\{A:1\to1,B:2\to2\}$, then the following terms are equivalent and the right-hand-side one is in normal form.
    \begin{gather*}
        ((A\seqop\id{1})\parop ((A\parop A)\seqop B))\seqop(B\parop A)=\layers{3}{[0,1,2,1,0,2]}{[A,A,A,B,B,A]}
    \end{gather*}
    These terms can be diagrammatically represented as follows.
    \begin{gather*}
        \tf{tr/nf_example_left}=\tf{tr/nf_example_right}
    \end{gather*}
\end{example}

We introduce a procedure to turn any term into its normal form, relying on two new operators $\seqlayerop$ and $\parlayerop$ allowing to compute the resulting normal form of a sequential and a parallel composition of two normal forms respectively. While the definition of $\parlayerop$ is straightforward, the definition of $\seqlayerop$ requires mixing the layers of the two normal forms in order to satisfy the conditions of \cref{def:pronf}.

\begin{definition}[normalizer]\label{def:nfmap}
    \index{normalizer}
    \nomenclature{$\nfmap$}{normalizer}
    \nomenclature{$\seqlayerop$}{sequential composition of layers}
    \nomenclature{$\parlayerop$}{parallel composition of layers}
    Let $\nfmap:\terms{\sig}\to \nfterms{\sig}$ be the \emph{normalizer}, assigning to each term $t\in\terms{\sig}$ its normal form $\nfmap(t)\in\nfterms{\sig}$, inductively defined as
    \vspace{-0.5em}
    \begin{gather*}
        \nfmap(u\seqop v) \defeq \nfmap(u)\seqlayerop\nfmap(v), \hspace{2em}
        \nfmap(u\parop v) \defeq \nfmap(u)\parlayerop\nfmap(v), \\
        \nfmap(\id{n}) \defeq \layers{n}{\emptylist}{\emptylist}, \hspace{2em}
        \nfmap(g) \defeq \layers{\dom(g)}{0}{g},
    \end{gather*}
    where $\seqlayerop$ and $\parlayerop$ are inductively defined as
    \begin{gather*}
        \layers{n}{\emptylist}{\emptylist} \seqlayerop \layers{n}{ks}{gs} \defeq \layers{n}{ks}{gs}, \hspace{2em}
        \layers{n}{ks}{gs} \seqlayerop \layers{c}{\emptylist}{\emptylist}\defeq \layers{n}{ks}{gs}, \\[0.5em]
        \layers{n}{k\firstop ks}{g \firstop gs}\seqlayerop \layers{m}{\ell s}{hs}\defeq \layer{n}{k}{g}\seqlayerop   (\layers{n-\defect(g)}{ks}{gs}\seqlayerop \layers{m}{\ell s}{hs}), \\[0.5em]
        \layer{n}{\ell}{h}\seqlayerop \layers{n-\defect(h)}{k\firstop ks}{g\firstop gs}\defeq \begin{cases}
            \layers{n}{\ell\firstop k\firstop ks}{h\firstop g\firstop gs} \;\;\text{if}\;\;\ell<k+\dom(g)\\
            \layer{n}{k}{g}\seqop(\layer{n-\defect(g)}{\ell-\defect(g)}{h}\seqlayerop\layers{n-\defect(g)-\defect(h)}{ks}{gs}) \;\;\text{otherwise}
        \end{cases}\!\!\!, \\[0.5em]
        \layers{m}{\emptylist}{\emptylist} \parlayerop \layers{n}{ks}{gs} \defeq \layers{n+m}{ks\listplusop m}{gs}, \hspace{2em}
        \layers{n}{ks}{gs} \parlayerop \layers{m}{\emptylist}{\emptylist}\defeq \layers{n+m}{ks}{gs}, \\[0.5em]
        \layers{n}{ks}{gs}\parlayerop \layers{m}{\ell s}{hs}\defeq \layers{n+m}{ks\conop (\ell s\listplusop c)}{gs \conop hs},
    \end{gather*}
    where $c=\cod(\layers{n}{ks}{gs})$.
\end{definition}

Graphically, the notion of diagrammatic equivalence in PROs is known as \emph{planar isotopy}, and, roughly speaking, means that boxes can be moved horizontally without allowing wires to cross each other \cite[Theorem~3.1]{surveyselinger}. To avoid graph-theoretic technicalities and keep the focus on term rewriting, we work under the assumption that the normalizing map $\nfmap$ yields exactly the notion of diagrammatic equivalence in PROs without showing that it relates to planar isotopy.

As stated in the following lemma, the normalizing map's definition ensures that all normal forms are fixed points, meaning that normalizing a normal form does not change the normal form.
\begin{lemma}\label{lem:pronfnfterm}
    $\nfmap(t)=t$ for any $t\in \nfterms{\sig}$.
\end{lemma}
\begin{proof}
    The proof is by induction on the number of layers in $t$. The statement is trivial for $\layers{n}{\emptylist}{\emptylist}$, and when there is only one layer it can be proved as follows.
    \begin{gather*}
        \nfmap(\layer{n}{k}{g})
        =\nfmap(\id{k}\otimes(g\otimes\id{n-k-\dom(g)}))
        =\nfmap(\id{k})\parlayerop\left(\nfmap(g)\parlayerop\nfmap(\id{n-k-\dom(g)})\right) \\
        =\layers{k}{\emptylist}{\emptylist}\parlayerop\left(\layer{\dom(g)}{0}{g}\parlayerop\layers{n-k-\dom(g)}{\emptylist}{\emptylist}\right)
        =\layer{n}{k}{g}
    \end{gather*}
    Now, assuming that $\layers{n}{k\firstop ks}{g\firstop gs}$ is in normal form, the induction case can be proved as follows.
    \begin{gather*}
        \nfmap(\layers{n}{k\firstop ks}{g\firstop gs})
        =\nfmap(\layer{n}{k}{g}\seqop \layers{n-\defect(g)}{ks}{gs})
        =\nfmap(\layer{n}{k}{g})\seqlayerop \nfmap(\layers{n-\defect(g)}{ks}{gs}) \\
        \eqihref\layer{n}{k}{g}\seqlayerop \layers{n-\defect(g)}{ks}{gs}
        =\layers{n}{k\firstop ks} {g\firstop gs}
    \end{gather*}
    This proof has been verified with the proof assistant Isabelle/HOL in \cite{trsisabelle}.
\end{proof}

In order to simplify the proofs on the TRS and make the correspondence between generators and layers clearer, we apply a preprocessing step that replaces each generator $g$ by its corresponding layer $\layer{\dom(g)}{0}{g}$. The set of preprocessed terms is denoted $\ppterms{\sig}$ and satisfies $\nfterms{\sig}\subset\ppterms{\sig}\subset\terms{\sig}$.

\subsection{Rewriting system}

Let $\trs$ be the TRS containing the rewrite rules \labelcref{ru:seqasso,ru:parasso,ru:seqidleft,ru:seqidright,ru:idid,ru:ididctx,ru:par,ru:parseqidleft,ru:parseqidright,ru:layercom} defined in \cref{fig:protrs}. Some rewrite rules, namely \labelcref{ru:par,,ru:layercom}, are subject to additional applicability conditions. All such conditions are decidable and stable under rewriting, ensuring that the normalization procedure is effective and suitable for automation.

\begin{figure}[t!]
    \begin{figurebox}\begin{center}
        \vspace{-1em}
        \hspace{-0.8em}
        \begin{subfigure}{5.2cm}
            \begin{equation}\label{ru:seqasso}\tag{R1}
                (t\seqop u)\seqop v \longrightarrow t\seqop (u\seqop v)
            \end{equation}
        \end{subfigure}\hspace{2em}
        \begin{subfigure}{5.8cm}
            \begin{equation}\label{ru:parasso}\tag{R2}
                (t\parop u)\parop v \longrightarrow t\parop (u\parop v)
            \end{equation}
        \end{subfigure}

        \vspace{-0.3em}
        \hspace{-0.8em}
        \begin{subfigure}{3.5cm}
            \begin{equation}\label{ru:seqidleft}\tag{R3}
                \id{n}\seqop t \longrightarrow t
            \end{equation}
        \end{subfigure}\hspace{2em}
        \begin{subfigure}{3.5cm}
            \begin{equation}\label{ru:seqidright}\tag{R4}
                t\seqop\id{n} \longrightarrow t
            \end{equation}
        \end{subfigure}

        \vspace{-0.3em}
        \hspace{-0.8em}
        \begin{subfigure}{4.8cm}
            \begin{equation}\label{ru:idid}\tag{R5}
                \id{n}\parop\id{m} \longrightarrow \id{n+m}
            \end{equation}
        \end{subfigure}\hspace{2em}
        \begin{subfigure}{6.3cm}
            \begin{equation}\label{ru:ididctx}\tag{R6}
                \id{n}\parop(\id{m}\parop t) \longrightarrow \id{n+m}\parop t
            \end{equation}
        \end{subfigure}

        \vspace{-0.3em}
        \hspace{-0.8em}
        \begin{subfigure}{7.9cm}
            \begin{equation}\label{ru:par}\tag{R7}
                \begin{array}{c}
                    u\parop v \longrightarrow (u\parop\id{\dom(v)})\seqop(\id{\cod(u)}\parop v) \\
                    \text{if}\;\; u\ne\id{n}\wedge v\ne\id{m}
                \end{array}
            \end{equation}
        \end{subfigure}

        \vspace{-0.3em}
        \hspace{-0.8em}
        \begin{subfigure}{7.5cm}
            \begin{equation}\label{ru:parseqidleft}\tag{R8}
                \id{n}\parop(u\seqop v) \longrightarrow (\id{n}\parop u)\seqop(\id{n}\parop v)
            \end{equation}
        \end{subfigure}

        \vspace{-0.3em}
        \hspace{-0.8em}
        \begin{subfigure}{7.5cm}
            \begin{equation}\label{ru:parseqidright}\tag{R9}
                (u\seqop v)\parop\id{n} \longrightarrow (u\parop\id{n})\seqop(v\parop\id{n})
            \end{equation}
        \end{subfigure}

        \vspace{-0.3em}
        \hspace{-0.8em}
        \begin{subfigure}{11.1cm}
            \begin{equation}\label{ru:layercom}\tag{R10}
                \begin{array}{c}
                    \layers{n}{k_1\firstop k_2\firstop ks}{g_1\firstop g_2\firstop gs} \longrightarrow \layers{n}{k_2\firstop k_1-\defect(g_2)\firstop ks}{g_2\firstop g_1\firstop gs} \\
                    \text{if}\;\; k_1\ge k_2+\dom(g_2)
                \end{array}
            \end{equation}
        \end{subfigure}
        \vspace{0.2em}
    \end{center}\end{figurebox}
    \caption{The rewriting system $\trs$. \label{fig:protrs}}
\end{figure}

\begin{remark}\label{rk:procontextrules}
    In order to make the last rewrite rule \labelcref{ru:layercom} suitable for practical rewriting, we could replace it by the following two rules.
    \begin{equation}\label{ru:layercoma}\tag{R10.a}
        \begin{array}{c}
            \layer{n}{k_1}{g_1}\seqop\layer{n-\defect(g_1)}{k_2}{g_2} \longrightarrow \layer{n}{k_2}{g_2}\seqop \layer{n-\defect(g_2)}{k_1-\defect(g_2)}{g_1} \\
            \text{if}\;\; k_1\ge k_2+\textup{dom}(g_2)
        \end{array}
    \end{equation}
    \begin{equation}\label{ru:layercomb}\tag{R10.b}
        \begin{array}{c}
            \layer{n}{k_1}{g_1}\seqop (\layer{n-\defect(g_1)}{k_2}{g_2}\seqop t) \longrightarrow \layer{n}{k_2}{g_2}\seqop (\layer{n-\defect(g_2)}{k_1-\defect(g_2)}{g_1}\seqop t) \\
            \text{if}\;\; k_1\ge k_2+\textup{dom}(g_2)
        \end{array}
    \end{equation}
    The proofs presented in this chapter would still hold. The main difference is that \labelcref{ru:layercoma,,ru:layercomb} are more general and applicable more often than \labelcref{ru:layercom} because $t$ is arbitrary. In this thesis, we chose to fuse \labelcref{ru:layercoma,,ru:layercomb} into \labelcref{ru:layercom} to improve the readability of the TRS: \labelcref{ru:seqasso,ru:parasso,ru:seqidleft,ru:seqidright,ru:idid,ru:ididctx,ru:par,ru:parseqidleft,ru:parseqidright} transform any preprocessed term into a sequence of layers; and \labelcref{ru:layercom} commutes the layers to fulfill the normal form conditions.
\end{remark}

As stated in the following proposition, the rewriting system $\trs$ is sound with respect to the coherence laws.
\begin{proposition}\label{prop:prosoundness}
    $t_1\rewrite{\trs}^*t_2\implies\cat{PRO}_\sig\vdash t_1=t_2$ for any $t_1,t_2\in\ppterms{\sig}$.
\end{proposition}
\begin{proof}
    For any rewrite rule $(L\rewrite{}R)\in\trs$ and any context $K[\cdot]$, it is straightforward to prove $\cat{PRO}_\sig\vdash K[L]=K[R]$ by induction on $K[\cdot]$. The only interesting cases are the ones corresponding to \labelcref{ru:layercom} and are proved using, in particular, \labelcref{eq:inter}.
\end{proof}

In the following, we prove that preprocessed terms are reduced into their normal form by applying $\trs$. To do so, we show that $\trs$ terminates and is confluent. While the proofs are carried out manually in this thesis, the most important steps are formalized with the proof assistant Isabelle/HOL in \cite{trsisabelle}.

\subsection{Termination}

\begin{proposition}\label{prop:proterminaison}
    $\trs$ terminates.
\end{proposition}
\begin{proof}
    We show that any rewrite sequence $t_1\rewrite{\trs}t_2\rewrite{\trs}t_3\rewrite{\trs}\dots$ is finite. To do so, we define two non-negative quantities $\beta:\terms{\sig}\to\N$ and $\delta_D:\terms{\sig}\to\R^+$ (see \cref{fig:quantities}), where the latter is parametrized by $D\in\N$, and prove that $(\beta,\delta_D)$ strictly decreases in lexicographic order, for a carefully chosen $D\in\N$. 
    Notice that as $\delta_D$ takes real positive values, we must also show that its decrease is constant at each step, otherwise the value could decrease infinitely.   
    Given a term $t\in\terms{\sig}$, let $D(t)\defeq 2+\max_{g\in\gen(t)}|\defect(g)|$, where $\gen(t)$ is the set of generators of $G$ in $t$. Notice that $D(\cdot)$ is preserved under rewriting, meaning that $D(t_i)=D(t_j)$ for any $i,j$. Then, we prove that
    \begin{gather*}
        \beta(K[L])>\beta(K[R])
        \quad\text{or}\quad
        \beta(K[L])=\beta(K[R])\wedge\delta_D(K[L])\ge\delta_D(K[R])+\nicefrac{1}{D}
    \end{gather*}
    for any rewrite rule $(L\rewrite{}R)\in\trs$ and any context $K[\cdot]$, where we chose  the specific value $D\defeq D(K[L])=D(K[R])$. This is proved by induction on $K[\cdot]$ where the base cases $K[\cdot]=[\cdot]$ have been verified with the proof assistant Isabelle/HOL in \cite{trsisabelle}. More precisely, we prove  that \labelcref{ru:seqasso,ru:parasso,ru:seqidleft,ru:seqidright,ru:idid,ru:ididctx,ru:par,ru:parseqidleft,ru:parseqidright} strictly decrease $\beta$ while \labelcref{ru:layercom} preserves $\beta$ and strictly decreases $\delta_D$. A summary is presented in \cref{fig:terminationsumup}.
\end{proof}

\begin{remark}
    The fact that \labelcref{ru:layercom} strictly decreases $\delta_D$ is not trivial, and is only true with a careful choice of $D\in\N$. More precisely, $D\defeq D(K[L])=D(K[R])$ ensures that $D\ge 2-\defect(g_2)$, which implies $1-\nicefrac{1}{D}\ge\nicefrac{1}{D}(1-\defect(g_2))$. Moreover, the condition $k_1\ge k_2+\dom(g_2)$ with $\dom(g_2)\ge1$ yields the following.
    \begin{gather*}
        k_1\ge k_2+1
        \implies (1-\nicefrac{1}{D})k_1\ge (1-\nicefrac{1}{D})(k_2+1) \\
        \implies k_1 + \nicefrac{1}{D}k_2 \ge k_2 + \nicefrac{1}{D}k_1 + (1-\nicefrac{1}{D}) \ge k_2 + \nicefrac{1}{D}k_1 + \nicefrac{1}{D}(1-\defect(g_2)) \\
        \implies k_1 + \nicefrac{1}{D}k_2 \ge k_2 + \nicefrac{1}{D}(k_1-\defect(g_2)) + \nicefrac{1}{D}
        \implies \delta_D(L)\ge\delta_D(R)+\nicefrac{1}{D}
    \end{gather*}
\end{remark}

\begin{figure}[t!]
    \centering
        \setlength{\tabcolsep}{1pt}
        \resizebox{\linewidth}{!}{\begin{tabular}{|c|c|c|c|c|}
            \hline
            & $\alpha:\terms{\sig}\to\N$ & $\beta:\terms{\sig}\to\N$ & $\gamma:\terms{\sig}\to\N$ & $\delta_D:\terms{\sig}\to\R^+$ \\
            \hline
            $\id{n}$ & $0$ & $2$ & $n$ & $0$ \\
            \hline
            $g$ & $\begin{array}{c}
                nm^2{+}1 \;\text{if}\; g=\swap{n,m}\\
                0 \;\text{otherwise}
            \end{array}$ & $5$ & $0$ & $0$ \\
            \hline
            $u\seqop v$ & $\alpha(u)+\alpha(v)$ & $2\beta(u)+\beta(v)+1$ & $\gamma(u)+\gamma(v)$ & $\delta_D(u)+\frac{1}{D}\delta_D(v)$ \\ 
            \hline
            $u\parop v$ & $\alpha(u)+\alpha(v)$ & $\beta(u)^2\beta(v)$ & $\gamma(u)+2\gamma(v)$ & $\begin{array}{c}
                n+\delta_D(v) \;\text{if}\; u=\id{n}\\
                \delta_D(u)+\delta_D(v) \;\text{otherwise}
            \end{array}$\\
            \hline
            $\layer{n}{k}{g}$ & $\begin{array}{c}
                d+1 \;\text{if}\; g=\swap{d,1} \\
                \alpha(g) \;\text{otherwise}
            \end{array}$ & $200$ & $4(n-\dom(g))-3k$ & $k$ \\
            \hline
        \end{tabular}}
    \vspace{0.5em}
    \caption{Definition of the quantities $\alpha,\beta,\gamma:\terms{\sig}\to\N$ and $\delta_D:\terms{\sig}\to\R^+$. \label{fig:quantities}}
\end{figure}

\begin{figure}[t!]
    \centering
    \setlength{\tabcolsep}{5pt}
    \begin{tabularx}{\linewidth}{|c|Y|Y|Y|Y|}
        \hline
        Rewrite rules & $\;\;\alpha\;\;$ & $\;\;\beta\;\;$ & $\;\;\gamma\;\;$ & $\;\;\delta_D\;\;$ \\
        \hline
        \labelcref{ru:seqasso,,ru:parasso,,ru:seqidleft,,ru:seqidright,,ru:idid,,ru:ididctx,,ru:par,,ru:parseqidleft,,ru:parseqidright} & $=$ & $>$ & & \\
        \hline
        \labelcref{ru:layercom,,ru:layercoma,,ru:layercomb} & & $=$ & & $>$ \\
        \hline
        \labelcref{ru:swap0left,,ru:swap0right,,ru:swapreduce} & $>$ & & & \\
        \hline
        \labelcref{ru:layernat,,ru:layernata,,ru:layernatb} & $=$ & $=$ & $>$ & \\
        \hline
        \labelcref{ru:layercon,,ru:layercona,,ru:layerconb} & $>$ & & & \\
        \hline
        \labelcref{ru:layerfus,,ru:layerfusa,,ru:layerfusb} & $>$ & & & \\
        \hline
        \labelcref{ru:layercomswap,,ru:layercomswapa,,ru:layercomswapb} & $=$ & $=$ & $=$ & $>$ \\
        \hline
    \end{tabularx}
    \vspace{0.5em}
    \caption{Decrease ($>$) and preservation ($=$) under rewrite rules. \label{fig:terminationsumup}}
\end{figure}

\subsection{Confluence}

Confluence is established in two steps: first, \cref{lem:nfispreserved} shows that the normalizer $\nfmap$ is preserved under rewriting; and second, \cref{lem:nfterminaison} shows that terminating terms are in normal form.

\begin{lemma}\label{lem:nfispreserved}
    $t_1\rewrite{\trs}^* t_2 \implies \nfmap(t_1)=\nfmap(t_2)$ 
    for any $t_1,t_2\in\ppterms{\sig}$.
\end{lemma}
\begin{proof}
    For any rewrite rule $(L\rewrite{}R)\in\trs$ and any $K[\cdot]$, the equality $\nfmap(K[L])=\nfmap(K[R])$ is straightforwardly proved by induction on $K[\cdot]$ where the base cases $K[\cdot]=[\cdot]$ have been verified with Isabelle/HOL \cite{trsisabelle}.
\end{proof}

\begin{lemma}\label{lem:nfterminaison}
    $t\notrewrite{\trs}\implies t\in \nfterms{\sig}$ for any $t\in \ppterms{\sig}$.
\end{lemma}
\begin{proof}
    By induction on $t$. The base cases $t=\id{n}$ for $n\in\N$ are direct because $\id{n}\notrewrite{\trs}$ and $\id{n}\in \nfterms{\sig}$. The base cases $t\in G$ are trivial because $t\notin \ppterms{\sig}$.
    \begin{itemize}
        \item Suppose $t=u\seqop v$ and $t\notrewrite{\trs}$. Then $u,v\in \ppterms{\sig}$ and $u\notrewrite{\trs},v\notrewrite{\trs}$ which, by IH, implies $u,v\in \nfterms{\sig}$. Notice that $u\ne\id{n}\ne v$ otherwise \labelcref{ru:seqidleft,ru:seqidright} applies. So, it must be the case that $u=\layer{n}{k}{g}$ and $v=\layers{n-\defect(g)}{ks}{gs}$ for some $k,n,p\in\N$, $g\in G$, $ks\in\N^p$, $gs\in G^p$ such that $p>0$, otherwise \labelcref{ru:seqasso} applies. Moreover, $k<ks_1+\textup{dom}(gs_1)$, otherwise \labelcref{ru:layercom} applies. Hence, $t=\layers{n}{k\firstop ks}{g\firstop gs}\in \nfterms{\sig}$.
        \item Suppose $t=u\parop v$ and $t\notrewrite{\trs}$. Then $u\notrewrite{\trs},v\notrewrite{\trs}$. Notice that $u$ and $v$ are not necessarily in $\ppterms{\sig}$, so we cannot use the IH. Nevertheless, we know that $u,v\notin G$, otherwise $t\notin \ppterms{\sig}$. In fact, we know for sure that $u=\id{k}$ and $v=v_1\parop v_2$ for some $k\in\N$ and $v_1,v_2\in\terms{\sig}$, otherwise a rule among \labelcref{ru:parasso,,ru:idid,,ru:par,,ru:parseqidleft,,ru:parseqidright} applies. For the same reason and the fact that \labelcref{ru:ididctx} is not applicable, it must be the case that $v_1=g$ and $v_2=\id{\ell}$ for some $g\in G$ and $\ell\in\N$. Hence, $t=\id{k}\parop(g\parop\id{\ell})=\layer{k+\dom(g)+\ell}{k}{g}\in \nfterms{\sig}$.
    \end{itemize}
\end{proof}

\begin{proposition}\label{prop:proconfluence}
    $\trs$ is confluent in $\ppterms{\sig}$.
\end{proposition}
\begin{proof}
    Let $t\in \ppterms{\sig}$. If $t\rewrite{\trs}^*u$ and $t\rewrite{\trs}^*v$, then by \cref{prop:proterminaison} there exist $u',v'\in\ppterms{\sig}$ such that $u\rewrite{\trs}^*u'\notrewrite{\trs}$ and $v\rewrite{\trs}^*v'\notrewrite{\trs}$. \cref{lem:pronfnfterm,lem:nfispreserved,lem:nfterminaison} imply $\nfmap(t)=u'=v'$, which concludes the proof.
\end{proof}

As stated in the following theorem, the termination and confluence of $\trs$ solve our problem: given two diagrammatically equivalent terms $t_1,t_2\in\ppterms{\sig}$, we can effectively rewrite $t_1$ into $t_2$ using the rewrite rules.

\begin{theorem}\label{th:proeq}
    $\nfmap(t_1)=\nfmap(t_2)\implies t_1\rrewrite{\trs}^* t_2$ for any $t_1,t_2\in\ppterms{\sig}$.
\end{theorem}
\begin{proof}
    \cref{prop:proterminaison,lem:pronfnfterm,lem:nfispreserved,lem:nfterminaison} imply that $t_i\rewrite{\trs}^*\nfmap(t_i)$, and the assumption $\nfmap(t_1)=\nfmap(t_2)$ yields $t_1\rrewrite{\trs}^* t_2$.
\end{proof}

Notice however that the normal form map $\nfmap$ is useful on its own. Indeed, checking equivalence between two terms $t_1,t_2\in\ppterms{\sig}$ can be directly achieved by checking $\nfmap(t_1)=\nfmap(t_2)$. Nevertheless, as we plan to integrate our TRS approach in an overall rewriting-based certification pipeline, the TRS is more interesting to us.

\section{Term rewriting in the trivial PROP}\label{sec:tr:swap}

\index{trivial PROP}
In this section, we consider the \emph{trivial PROP} $\cat{PROP}_{\sigtp}$ where $\sigtp\defeq\sigid\cup\sigswap$ is the simplest PROP-signature. Notice that the trivial PROP can also be seen as the PRO whose generators are the swaps and whose axiomatization is the coherence laws \labelcref{eq:symid,eq:inv,eq:nat,eq:symtop,eq:symbot} (see \cref{lem:propsarepros}). As a consequence, we can use the results of the previous section. Intuitively, in this structure, the diagrams have no boxes and are just made of wires, which allows expressing any permutation. Notice that all terms in $\terms{\sigtp}$ have an equal number of inputs and outputs. We solve the underlying diagrammatic equivalence problem: given two terms $t_1,t_2\in\terms{\sigtp}$ such that $\cat{PROP}_{\sigtp}\vdash t_1=t_2$, how to effectively rewrite $t_1$ into $t_2$ using the coherence laws \labelcref{eq:seqid,eq:parid,eq:sum,eq:seqasso,eq:parasso,eq:inter,eq:symid,eq:inv,eq:nat,eq:symtop,eq:symbot} (see \cref{def:freeprop})? Notice that, when it is the case, both terms express the same permutation. To do so, we refine the normal form of \cref{def:pronf} to define a normal form for the trivial PROP---that we call \emph{canonical form} to prevent confusion---and provide an associated rewriting system that we prove to be terminating and confluent.

\subsection{Canonical form}

\index{permutation}
A permutation of size $n\in\N$ is a bijective map from $\natset{n}$ to itself. It turns out that permutations form a PROP $\cat{Perm}$. A permutation ${\pi\in\cat{Perm}(n,n)}$ is represented by $(\pi(1),\dots,\pi(n))$. For instance, the permutation ${(2,1,3)\in\cat{Perm}(3,3)}$ maps $1$ to $2$, $2$ to $1$ and $3$ to itself. There is only one permutation of size $0$, denoted $\emptyperm$, and only one permutation of size $1$, denoted $(1)$. In the following, $|\pi|$ denotes the size of the permutation $\pi$ and $\pi^{-1}$ its inverse, meaning $\pi^{-1}(\pi(i))=i$ for any $i\in\natset{|\pi|}$. Two permutations $\pi_1,\pi_2\in\cat{Perm}(n,n)$ can be composed sequentially with $\seqop$ where $(\pi_1\seqop\pi_2)(i)\defeq\pi_2(\pi_1(i))$ for any $i\in\natset{n}$. Two permutations $\pi_1\in\cat{Perm}(n,n)$ and $\pi_2\in\cat{Perm}(m,m)$ can be composed in parallel with the direct sum $\dirop$ defined as follows for any $i\in\natset{n+m}$.
\begin{gather*}
    (\pi_1\dirop\pi_2)(i)\defeq\begin{cases}
        \pi_1(i) &\text{if}\; 1\le i\le n\\
        n+\pi_2(i-n) &\text{if}\; n<i\le n+m
    \end{cases}
\end{gather*}
Each term $t:n\to n\in\terms{\sigtp}$ can be interpreted as a permutation of size $n$.

\begin{definition}[interpretation]
    \nomenclature{$\permmap$}{interpretation of the trivial PROP}
    Let $\permmap:\terms{\sigtp}\to\cat{Perm}$ be the interpretation inductively defined as
    \begin{gather*}
        \permmap(u\seqop v)\defeq\permmap(u)\seqop\permmap(v), \hspace{2em}
        \permmap(u\parop v)\defeq\permmap(u)\dirop\permmap(v) \\
        \permmap(\id{n})\defeq (1,\dots,n), \hspace{2em}
        \permmap(\swap{n,m})\defeq (m+1,\dots,m+n,1,\dots,m).
    \end{gather*}
\end{definition}

\index{toboggan}
\nomenclature{$\toboggan{n}{k}{d}$}{toboggan}
While normal forms are based on layers, our canonical forms are based on \emph{toboggans}, which are a particular kind of layers in which the generators are swaps. That is,
\begin{gather*}
    \toboggan{n}{k}{d}\defeq \layer{n}{k}{\swap{d,1}}
\end{gather*}
where $n,k,d\in\N$. Notice that, to guarantee that $\toboggan{n}{k}{d}$ is a well-defined term, we assume that $n\ge k+d+1$. Moreover, as $\defect(\swap{d,1})=0$,  we have 
\begin{gather*}
    \dom\left(\toboggan{n}{k}{d}\right)=\cod\left(\toboggan{n}{k}{d}\right)=n.
\end{gather*}
The interpretation of a toboggan is
\begin{gather*}
    \permmap\left(\toboggan{n}{k}{d}\right)=(1,\dots,k,k+2,\dots,k+d+1,k+1,k+d+2,\dots,n),
\end{gather*}
and, just like sequences of layers, we can define \emph{sequences of toboggans} as sequential compositions of multiple toboggans.

\begin{definition}[sequence of toboggans]
    \index{sequence of toboggans}
    \nomenclature{$\toboggans{n}{ks}{ds}$}{sequence of toboggans}
    Given $n\in\N$, $ks,ds\in\N^p$ for some $p\in\N$, \emph{sequences of toboggans} are defined as 
    \begin{gather*}
        \toboggans{n}{ks}{ds}\defeq\layers{n}{ks}{[\swap{ds_i,1}]_{i\in\natset{p}}}.
    \end{gather*}
\end{definition}

Again, the implicit assumptions ensuring that $\toboggans{n}{ks}{ds}$ is well-defined are captured as the condition
\begin{gather*}
    \textstyle n\ge ks_i+ds_i+1,
\end{gather*}
for any $i\in\natset{p}$. Moreover, we have
\begin{gather*}
    \dom\left(\toboggans{n}{ks}{ds}\right)=\cod\left(\toboggans{n}{ks}{ds}\right)=n.
\end{gather*}

It turns out that any term can be expressed as a sequence of toboggans. Similarly to layers, two toboggans in sequence may commute. But contrary to layers, two toboggans can even be transformed into other toboggans. In some sense, there are more layers to commute because, as illustrated by the following example, there exist multiple normal forms representing the same permutation. 

\begin{example}
    The following diagrams represent three different normal forms (see \cref{def:pronf}), because they are sequences of layers that cannot commute using \labelcref{ru:layercom}. Yet, they all are interpreted as the same permutation, namely $(1,3,2)$.
    \begin{gather*}
        \tf{tr/nf_perm_1}
        =\tf{tr/nf_perm_2}
        =\tf{tr/nf_perm_3}
    \end{gather*}
\end{example}

Hence, to obtain a unique \emph{canonical form}, we must fix stricter conditions.

\begin{definition}[canonical form]\label{def:cf}
    \index{canonical form}
    \nomenclature{$\cfterms{\sigtp}$}{set of terms in canonical form}
    The set $\cfterms{\sigtp}\subseteq\terms{\sigtp}$ of terms in \emph{canonical form} is inductively defined as follows: $\toboggans{n}{\emptylist}{\emptylist}$ is in canonical form and $\toboggans{n}{k\firstop ks}{d\firstop ds}$ is in canonical form if $d\ge1$ and $\toboggans{n}{ks}{ds}$ is in canonical form while satisfying $k<ks_1$.
\end{definition}

\begin{example}\label{ex:examplecf}
    The term 
    \begin{gather*}
        (\id{1}\parop\swap{1,1}\parop\swap{1,1})\seqop(\swap{2,2}\parop\id{1})\seqop(\swap{1,2}\parop\swap{1,1})\seqop(\id{1}\parop\swap{1,2}\parop\id{1})\seqop(\id{3}\parop\swap{1,1})\seqop(\swap{3,1}\parop\id{1})
    \end{gather*}
    is equivalent to $\toboggans{5}{[0,1,2,3]}{[2,3,1,1]}$, which is in canonical form. These terms can be diagrammatically represented as follows.
    \begin{gather*}
        \tf{tr/cf_example_left} = \tf{tr/cf_example_right}
    \end{gather*}
\end{example}

\begin{remark}
    Our canonical forms are similar to those presented in \cite{lafont}, yet they emerge as a specific instance of our normal form, offering new structural insights. While \cite{lafont} treats equivalence implicitly through diagrams, our approach explicitly handles syntax at the term level.
\end{remark}

\begin{definition}[canonizer]\label{def:canonizer}
    \index{canonizer}
    \nomenclature{$\cfmap$}{canonizer}
    Let $\cfmap:\cat{Perm}\to \cfterms{\sigtp}$ be the \emph{canonizer}, assigning to each permutation $\pi\in\cat{Perm}(n,n)$ its canonical form $\cfmap(\pi)\in\cfterms{\sigtp}(n,n)$, inductively defined as
    \vspace{-0.5em}
    \begin{gather*}
        \cfmap(\emptyperm)\defeq \id{0} \hspace{3em}
        \cfmap((1))\defeq \id{1} \\
        \cfmap(\pi)\defeq\begin{cases}
            \id{1}\parlayerop\cfmap(\pi|_1) \;\;\text{if}\;\;\pi(1)=1\\
            \toboggan{n}{0}{\pi^{-1}(1)-1}\seqlayerop(\id{1}\parlayerop\cfmap(\pi|_1)) \;\;\text{otherwise}
        \end{cases} 
    \end{gather*}
    where $\pi|_1\in\cat{Perm}(n-1,n-1)$ is the permutation satisfying $(\pi|_1)(i)\defeq\pi(i)-1$ when $1\le i<\pi^{-1}(1)$ and $(\pi|_1)(i)\defeq\pi(i+1)-1$ when $\pi^{-1}(1)\le i\le n-1$.
\end{definition}

\begin{remark}
    In \cref{def:canonizer}, the permutation $\pi|_1\in\cat{Perm}(n-1,n-1)$ corresponds to the permutation $\pi\in\cat{Perm}(n,n)$ where the wire starting at the $\pi^{-1}(1)$-th input and ending at the first output is removed. In fact, to construct the canonical form of a given permutation, we add a specific toboggan for each wire in the diagram. More precisely, the first toboggan decides which input is mapped to the first output, the second toboggan decides which input is mapped to the second output, and so on. Of course, when a toboggan is trivial (meaning $d=0$), then it is omitted. This implies, in particular, that there are at most $n$ toboggans in the canonical form of a permutation of size $n$.
\end{remark}

\begin{example}
    The canonical forms of the permutations $(1,3,2)$ and $(2,4,1,3)$ are computed as follows.
    \begin{gather*}
        \cfmap((1,3,2))
        =\id{1}\parlayerop\cfmap((2,1))
        =\id{1}\parlayerop(\toboggan{2}{0}{1}\seqlayerop(\id{1}\parlayerop\cfmap((1)))) \\
        =\id{1}\parlayerop(\toboggan{2}{0}{1}\seqlayerop\id{2})
        =\id{1}\parlayerop\toboggan{2}{0}{1}
        =\toboggan{3}{1}{1} \\[0.5em]
        \cfmap((2,4,1,3))
        =\toboggan{4}{0}{2}\seqlayerop(\id{1}\parlayerop\cfmap((1,3,2)))
        =\toboggan{4}{0}{2}\seqlayerop(\id{1}\parlayerop\toboggan{3}{1}{1}) \\
        =\toboggan{4}{0}{2}\seqlayerop\toboggan{4}{2}{1}
        =\toboggans{4}{[0,2]}{[2,1]}
    \end{gather*}
\end{example}

Notice that $\cfterms{\sigtp}\subset\nfterms{\sigtp}\subset\ppterms{\sigtp}\subset\terms{\sigtp}$. Moreover, as stated in the following lemma, the canonizing map's definition is compatible with $\permmap:\terms{\sigtp}\to\cat{Perm}$.

\begin{lemma}\label{lem:cfcfterm}
    $\cfmap(\permmap(t))=t$ for any $t\in \cfterms{\sigtp}$.
\end{lemma}
\begin{proof}
    By induction on the number of toboggans $p\in\N$. The base case $p=0$, where $t=\toboggans{n}{\emptylist}{\emptylist}$, is proved as follows.
    \begin{gather*}
        \cfmap(\permmap(\toboggans{n}{\emptylist}{\emptylist}))=\cfmap(\permmap(\id{n}))=\id{n}
    \end{gather*}
    The base case $p=1$, where $t=\toboggan{n}{k}{d}$, is proved as follows
    \begin{gather*}
        \cfmap(\permmap(\toboggan{n}{k}{d}))
        =\id{k}\parlayerop\cfmap(\permmap(\toboggan{n-k}{0}{d})) \\
        =\id{k}\parlayerop(\toboggan{n-k}{0}{d}\seqlayerop(\id{1}\parlayerop\cfmap((1,\dots,n-k-1)))) 
        =\id{k}\parlayerop(\toboggan{n-k}{0}{d}\seqlayerop\id{n-k}) \\
        =\id{k}\parlayerop\toboggan{n-k}{0}{d}
        =\toboggan{n}{k}{d}
    \end{gather*}
    The inductive case, where $t=\toboggans{n}{k\firstop ks}{d\firstop ds}$, is proved as follows (using the fact that $t$ is in canonical form).
    \begin{gather*}
        \cfmap(\permmap(\toboggans{n}{k\firstop ks}{d\firstop ds}))
        =\cfmap(\permmap(\toboggan{n}{k}{d}\seqop\toboggans{n}{ks}{ds})) \\
        =\cfmap((1,\dots,k)\dirop\permmap(\toboggan{n-k}{0}{d}\seqop\toboggans{n-k}{ks\listminusop k}{ds}))
        =\id{k}\parlayerop\cfmap(\permmap(\toboggan{n-k}{0}{d}\seqop\toboggans{n-k}{ks\listminusop k}{ds})) \\
        =\id{k}\parlayerop(\toboggan{n-k}{0}{d}\seqlayerop(\id{1}\parlayerop\cfmap(\permmap(\toboggans{n-(k+1)}{ks\listminusop (k+1)}{ds})))) \\
        \eqihref\id{k}\parlayerop(\toboggan{n-k}{0}{d}\seqlayerop(\id{1}\parlayerop\toboggans{n-(k+1)}{ks\listminusop (k+1)}{ds}))
        =\toboggans{n}{k\firstop ks}{d\firstop ds}
    \end{gather*}
\end{proof}

\subsection{Rewriting system}

\begin{figure}[t!]
    \begin{figurebox}\begin{center}
        \vspace{-1em}
        \hspace{-0.8em}
        \begin{subfigure}{5.2cm}
            \begin{equation}\tag{R1}
                (t\seqop u)\seqop v \longrightarrow t\seqop (u\seqop v)
            \end{equation}
        \end{subfigure}\hspace{2em}
        \begin{subfigure}{5.8cm}
            \begin{equation}\tag{R2}
                (t\parop u)\parop v \longrightarrow t\parop (u\parop v)
            \end{equation}
        \end{subfigure}

        \vspace{-0.3em}
        \hspace{-0.8em}
        \begin{subfigure}{3.5cm}
            \begin{equation}\tag{R3}
                \id{n}\seqop t \longrightarrow t
            \end{equation}
        \end{subfigure}\hspace{2em}
        \begin{subfigure}{3.5cm}
            \begin{equation}\tag{R4}
                t\seqop\id{n} \longrightarrow t
            \end{equation}
        \end{subfigure}

        \vspace{-0.3em}
        \hspace{-0.8em}
        \begin{subfigure}{4.8cm}
            \begin{equation}\tag{R5}
                \id{n}\parop\id{m} \longrightarrow \id{n+m}
            \end{equation}
        \end{subfigure}\hspace{2em}
        \begin{subfigure}{6.3cm}
            \begin{equation}\tag{R6}
                \id{n}\parop(\id{m}\parop t) \longrightarrow \id{n+m}\parop t
            \end{equation}
        \end{subfigure}

        \vspace{-0.3em}
        \hspace{-0.8em}
        \begin{subfigure}{7.9cm}
            \begin{equation}\tag{R7}
                \begin{array}{c}
                    u\parop v \longrightarrow (u\parop\id{\dom(v)})\seqop(\id{\cod(u)}\parop v) \\
                    \text{if}\;\; u\ne\id{n}\wedge v\ne\id{m}
                \end{array}
            \end{equation}
        \end{subfigure}

        \vspace{-0.3em}
        \hspace{-0.8em}
        \begin{subfigure}{7.5cm}
            \begin{equation}\tag{R8}
                \id{n}\parop(u\seqop v) \longrightarrow (\id{n}\parop u)\seqop(\id{n}\parop v)
            \end{equation}
        \end{subfigure}

        \vspace{-0.3em}
        \hspace{-0.8em}
        \begin{subfigure}{7.5cm}
            \begin{equation}\tag{R9}
                (u\seqop v)\parop\id{n} \longrightarrow (u\parop\id{n})\seqop(v\parop\id{n})
            \end{equation}
        \end{subfigure}

        \vspace{-0.3em}
        \hspace{-0.8em}
        \begin{subfigure}{3.6cm}
            \begin{equation}\label{ru:swap0left}\tag{R11}
                \swap{0,n} \longrightarrow \id{n}
            \end{equation}
        \end{subfigure}\hspace{2em}
        \begin{subfigure}{3.6cm}
            \begin{equation}\label{ru:swap0right}\tag{R12}
                \swap{n,0} \longrightarrow \id{n}
            \end{equation}
        \end{subfigure}

        \vspace{-0.5em}
        \hspace{-0.8em}
        \begin{subfigure}{7.8cm}
            \begin{equation}\label{ru:swapreduce}\tag{R13}
                \begin{array}{c}
                    \swap{n,m+1} \longrightarrow (\swap{n,m}\parop\id{1})\seqop(\id{m}\parop\swap{n,1}) \\
                    \text{if}\;\; n>0\wedge m>0
                \end{array}
            \end{equation}
        \end{subfigure}   

        \vspace{-0.3em}
        \hspace{-0.8em}
        \begin{subfigure}{10.4cm}
            \begin{equation}\label{ru:layernat}\tag{R14}
                \begin{array}{c}
                    \toboggans{n}{k_1\firstop k_2\firstop ks}{d_1\firstop d_2\firstop ds} \longrightarrow 
                    \toboggans{n}{k_2\firstop k_1+1\firstop ks}{d_2\firstop d_1\firstop ds} \\
                    \text{if}\;\; d_i\ge1 \;\;\text{and}\;\; k_2\le k_1<k_2+d_2-d_1
                \end{array}
            \end{equation}
        \end{subfigure}

        \vspace{-0.3em}
        \hspace{-0.8em}
        \begin{subfigure}{11.7cm}
            \begin{equation}\label{ru:layercon}\tag{R15}
                \begin{array}{c}
                    \toboggans{n}{k_1\firstop k_2\firstop ks}{d_1\firstop d_2\firstop ds} \longrightarrow 
                    \toboggans{n}{k_2\firstop k_1+1\firstop ks}{d_2-1\firstop d_1-1\firstop ds} \\
                    \text{if}\;\; d_i\ge1 \;\;\text{and}\;\; k_2\le k_1\wedge k_2+d_2-d_1\le k_1<k_2+d_2
                \end{array}
            \end{equation}
        \end{subfigure}

        \vspace{-0.3em}
        \hspace{-0.8em}
        \begin{subfigure}{9.7cm}
            \begin{equation}\label{ru:layerfus}\tag{R16}
                \begin{array}{c}
                    \toboggans{n}{k_1\firstop k_2\firstop ks}{d_1\firstop d_2\firstop ds} \longrightarrow 
                    \toboggans{n}{k_2\firstop ks}{d_2+d_1\firstop ds} \\
                    \text{if}\;\; d_i\ge1 \;\;\text{and}\;\; k_1=k_2+d_2
                \end{array}
            \end{equation}
        \end{subfigure}

        \vspace{-0.3em}
        \hspace{-0.8em}
        \begin{subfigure}{10.2cm}
            \begin{equation}\label{ru:layercomswap}\tag{R17}
                \begin{array}{c}
                    \toboggans{n}{k_1\firstop k_2\firstop ks}{d_1\firstop d_2\firstop ds} \longrightarrow 
                    \toboggans{n}{k_2\firstop k_1\firstop ks}{d_2\firstop d_1\firstop ds} \\
                    \text{if}\;\; d_i\ge1 \;\;\text{and}\;\; k_1> k_2+d_2
                \end{array}
            \end{equation}
        \end{subfigure}
        \vspace{0.2em}
    \end{center}\end{figurebox}
    \caption{The rewriting system $\trstp$. \label{fig:swaptrs}}
\end{figure}

Let $\trstp$ be the TRS containing the rewrite rules \labelcref{ru:seqasso,ru:parasso,ru:seqidleft,ru:seqidright,ru:idid,ru:ididctx,ru:par,ru:parseqidleft,ru:parseqidright,,ru:swap0left,ru:swap0right,ru:swapreduce,ru:layernat,ru:layercon,ru:layerfus,ru:layercomswap} defined in \cref{fig:swaptrs}. Notice that $\trstp$ contains all rules of $\trs$ except \labelcref{ru:layercom}, which has been replaced by the rules \labelcref{ru:layernat,ru:layercon,ru:layerfus,ru:layercomswap}, which, as illustrated by the following example, explain how to transform two consecutive toboggans $\toboggan{n}{k_1}{d_1}$ and $\toboggan{n}{k_2}{d_2}$ whenever $k_1\ge k_2$.

\begin{examplebreakable}
    \begin{gather*}
        \toboggans{4}{[1,0]}{[1,3]}=\tf{tr/layernat_example_left}\rewrite{\eqref{ru:layernat}}\tf{tr/layernat_example_right}=\toboggans{4}{[0,2]}{[3,1]} \\[0.5em]
        \toboggans{4}{[0,0]}{[3,2]}=\tf{tr/layercon_example_left}\rewrite{\eqref{ru:layercon}}\tf{tr/layercon_example_right}=\toboggans{4}{[0,1]}{[1,2]} \\[0.5em]
        \toboggans{4}{[1,0]}{[2,1]}=\tf{tr/layerfus_example_left}\rewrite{\eqref{ru:layerfus}}\tf{tr/layerfus_example_right}=\toboggans{4}{[0]}{[3]} \\[0.5em]
        \toboggans{4}{[2,0]}{[1,1]}=\tf{tr/layercom_example_left}\rewrite{\eqref{ru:layercomswap}}\tf{tr/layercom_example_right}=\toboggans{4}{[0,2]}{[1,1]}
    \end{gather*}
\end{examplebreakable}

As stated in the following proposition, the rewriting system $\trstp$ is sound with respect to the coherence laws.
\begin{proposition}\label{prop:permsoundness}
    $t_1\rewrite{\trstp}^*t_2\implies\cat{PROP}_{\sigtp}\vdash t_1=t_2$ for any $t_1,t_2\in\ppterms{\sigtp}$.
\end{proposition}
\begin{proof}
    For any rewrite rule $(L\rewrite{}R)\in\trstp$ and any context $K[\cdot]$, it is straightforward to prove $\cat{PROP}_{\sigtp}\vdash K[L]=K[R]$ by induction on $K[\cdot]$. The only interesting cases are the ones corresponding to \labelcref{ru:swapreduce,,ru:layernat,,ru:layercon,,ru:layerfus,,ru:layercomswap} and are proved using, in particular, \labelcref{eq:inv,,eq:nat,,eq:symtop,,eq:symbot}.
\end{proof}

\begin{remarkbreakable}\label{rk:permcontextrules}
    As explained in \cref{rk:procontextrules}, the rewrite rules \labelcref{ru:layernat,,ru:layercon,,ru:layerfus,,ru:layercomswap} can be replaced by the following ones.
    \begin{equation}\label{ru:layernata}\tag{R14.a}
        \begin{array}{c}
            \toboggan{n}{k_1}{d_1}\seqop\toboggan{n}{k_2}{d_2} \longrightarrow \toboggan{n}{k_2}{d_2}\seqop \toboggan{n}{k_1+1}{d_1} \\
            \text{if}\;\; d_i\ge1 \;\;\text{and}\;\; k_2\le k_1<k_2+d_2-d_1
        \end{array}
    \end{equation}
    \begin{equation}\label{ru:layernatb}\tag{R14.b}
        \begin{array}{c}
            \toboggan{n}{k_1}{d_1}\seqop(\toboggan{n}{k_2}{d_2}\seqop t) \longrightarrow \toboggan{n}{k_2}{d_2}\seqop(\toboggan{n}{k_1+1}{d_1}\seqop t) \\
            \text{if}\;\; d_i\ge1 \;\;\text{and}\;\; k_2\le k_1<k_2+d_2-d_1
        \end{array}
    \end{equation}
    \begin{equation}\label{ru:layercona}\tag{R15.a}
        \begin{array}{c}
            \toboggan{n}{k_1}{d_1}\seqop\toboggan{n}{k_2}{d_2} \longrightarrow \toboggan{n}{k_2}{d_2-1}\seqop \toboggan{n}{k_1+1}{d_1-1} \\
            \text{if}\;\; d_i\ge1 \;\;\text{and}\;\; k_2\le k_1\wedge k_2+d_2-d_1\le k_1<k_2+d_2
        \end{array}
    \end{equation}
    \begin{equation}\label{ru:layerconb}\tag{R15.b}
        \begin{array}{c}
            \toboggan{n}{k_1}{d_1}\seqop(\toboggan{n}{k_2}{d_2}\seqop t) \longrightarrow \toboggan{n}{k_2}{d_2-1}\seqop(\toboggan{n}{k_1+1}{d_1-1}\seqop t) \\
            \text{if}\;\; d_i\ge1 \;\;\text{and}\;\; k_2\le k_1\wedge k_2+d_2-d_1\le k_1<k_2+d_2
        \end{array}
    \end{equation}
    \begin{equation}\label{ru:layerfusa}\tag{R16.a}
        \begin{array}{c}
            \toboggan{n}{k_1}{d_1}\seqop\toboggan{n}{k_2}{d_2} \longrightarrow \toboggan{n}{k_2}{d_1+d_2} \\
            \text{if}\;\; d_i\ge1 \;\;\text{and}\;\; k_1=k_2+d_2
        \end{array}
    \end{equation}
    \begin{equation}\label{ru:layerfusb}\tag{R16.b}
        \begin{array}{c}
            \toboggan{n}{k_1}{d_1}\seqop(\toboggan{n}{k_2}{d_2}\seqop t) \longrightarrow \toboggan{n}{k_2}{d_1+d_2}\seqop t \\
            \text{if}\;\; d_i\ge1 \;\;\text{and}\;\; k_1=k_2+d_2
        \end{array}
    \end{equation}
    \begin{equation}\label{ru:layercomswapa}\tag{R17.a}
        \begin{array}{c}
            \toboggan{n}{k_1}{d_1}\seqop\toboggan{n}{k_2}{d_2} \longrightarrow \toboggan{n}{k_2}{d_2}\seqop \toboggan{n}{k_1}{d_1} \\
            \text{if}\;\; d_i\ge1 \;\;\text{and}\;\; k_1> k_2+d_2
        \end{array}
    \end{equation}
    \begin{equation}\label{ru:layercomswapb}\tag{R17.b}
        \begin{array}{c}
            \toboggan{n}{k_1}{d_1}\seqop(\toboggan{n}{k_2}{d_2}\seqop t) \longrightarrow \toboggan{n}{k_2}{d_2}\seqop(\toboggan{n}{k_1}{d_1}\seqop t) \\
            \text{if}\;\; d_i\ge1 \;\;\text{and}\;\; k_1> k_2+d_2
        \end{array}
    \end{equation}
\end{remarkbreakable}

\subsection{Termination}

In order to prove termination and confluence, we build upon the result of \cref{sec:tr:pro} and follow a similar proof flow.

\begin{proposition}\label{prop:permterminaison}
    $\trstp$ terminates.
\end{proposition}
\begin{proof}
    We improve the proof of \cref{prop:proterminaison} by defining two additional non-negative quantities $\alpha,\gamma:\terms{\sigtp}\to\N$ and show that $\trstp$ strictly decreases $(\alpha,\beta,\gamma,\delta_2)$ in lexicographic order (notice that, as $\defect(g)=0$ for any $g\in\sigtp$, we can take $D=2$ for $\delta_D$). The definitions of $\alpha$, $\beta$, $\gamma$ and $\delta_2$ are given in \cref{fig:quantities}, and a summary of which rewrite rules strictly decrease or preserve each quantity is given in \cref{fig:terminationsumup}. Again, all the base cases have been verified with Isabelle/HOL in \cite{trsisabelle}.
\end{proof}

\subsection{Confluence}

\begin{lemma}\label{lem:cfispreserved}
    $t_1\rewrite{\trstp}^* t_2\implies\permmap(t_1)=\permmap(t_2)$ for any $t_1,t_2\in \ppterms{\sigtp}$.
\end{lemma}
\begin{proof}
    For any rewrite rule $(L\rewrite{}R)\in\trstp$ and any $K[\cdot]$, the equality $\permmap(K[L])=\permmap(K[R])$ is straightforwardly proved by induction on $K[\cdot]$ where the base cases $K[\cdot]=[\cdot]$ have been verified with Isabelle/HOL in \cite{trsisabelle}.
\end{proof}

\begin{lemma}\label{lem:cfterminaison}
    $t\notrewrite{\trstp}\implies t\in \cfterms{\sigtp}$ for any $t\in \ppterms{\sigtp}$.
\end{lemma}
\begin{proof}
    All rewrite rules of $\trs$ are in $\trstp$ except \labelcref{ru:layercom}, which exactly corresponds to \labelcref{ru:layercomswap} in $\trstp$ when $g_i=\swap{d_i,1}$ for some $d_i\ge1$. Moreover, every generator $\swap{n,m}$ in $t$ satisfies $n\ge1$ and $m=1$, otherwise a rule among \labelcref{ru:swap0left,ru:swap0right,ru:swapreduce} applies. Thus, \cref{lem:nfterminaison} applies and we can assume that $t\in \nfterms{\sigtp}$. This implies that there exist $n\in\N$, $ks,ds\in\N^p$ for some $p>0$ satisfying $ds_i\ge1$ for any $i\in\natset{p}$, such that $t=\toboggans{n}{ks}{ds}$. But then $\forall i\in\natset{p-1}:ks_i<ks_{i+1}$, otherwise a rule among \labelcref{ru:layernat,ru:layercon,ru:layerfus} applies. Hence, $t\in \cfterms{\sigtp}$.
\end{proof}

\begin{proposition}\label{prop:permconfluence}
    $\trstp$ is confluent in $\ppterms{\sigtp}$.
\end{proposition}
\begin{proof}
    Let $t\in\ppterms{\sigtp}$. If $t\rewrite{\trstp}^*u$ and $t\rewrite{\trstp}^*v$, then by \cref{prop:permterminaison} there exist $u',v'\in\ppterms{\sigtp}$ such that $u\rewrite{\trstp}^*u'\notrewrite{\trstp}$ and $v\rewrite{\trstp}^*v'\notrewrite{\trstp}$. \cref{lem:cfcfterm,lem:cfispreserved,lem:cfterminaison} imply $\cfmap(\permmap(t))=u'=v'$, which concludes the proof.
\end{proof}

As stated in the following theorem, the termination and confluence of $\trstp$ solve our problem: given two terms $t_1,t_2\in\ppterms{\sigtp}$ expressing the same permutation, we can effectively rewrite $t_1$ into $t_2$ using the coherence laws.

\begin{theorem}\label{th:swap}
    $\permmap(t_1)=\permmap(t_2)\implies t_1\rrewrite{\trstp}^* t_2$ for any $t_1,t_2\in\ppterms{\sigtp}$.
\end{theorem}
\begin{proof}
    \cref{prop:permterminaison,lem:cfcfterm,lem:cfispreserved,lem:cfterminaison} imply that $t_i\rewrite{\trstp}^*\cfmap(\permmap(t_i))$, and the assumption $\permmap(t_1)=\permmap(t_2)$ yields $t_1\rrewrite{\trstp}^* t_2$.
\end{proof}

\bookmarksetup{startatroot}

\chapter*{Conclusion}\label{ch:cc}
\markboth{Conclusion}{Conclusion}
\addcontentsline{toc}{chapter}{Conclusion}

In this thesis, we have improved the completeness of quantum circuits by providing two minimal complete axiomatizations of unitary quantum circuits in \cref{ch:qc}, thereby pointing out an impossibility result inherent to the underlying structure: at least one axiom involving $n$ qubits is necessary for any $n\in\N$ to ensure completeness. Then, in \cref{ch:ex}, we have extended completeness to more expressive quantum circuit fragments, two of which allow circumventing the impossibility result. In \cref{ch:cp}, we isolated the part of the axiomatization that governs the control structure of quantum operations by defining a new general formalism featuring control as a constructor. Again, this allows circumventing the impossibility result. Finally, in \cref{ch:tr}, we began applying the axiomatizations of quantum circuits in practice by developing techniques to verify and certify the equivalence of circuits. In the following, we give future directions to continue the work achieved in this thesis.

\section*{Future directions}

\textit{Minimality of all axiomatizations.}
While we proved that both axiomatizations of unitary quantum circuits are minimal (see \cref{th:qcminimal,th:qcprimeminimal}), we leave open whether the other axiomatizations introduced throughout this thesis are minimal or not. As a matter of fact, we already know that some axioms of $\axanc$ and $\axdis$ can be removed \cite{minimality} without losing completeness, and we have already found a few necessity proofs for some other axioms.

\textit{New completeness results.}
It would be interesting to extend the completeness results even further than we did in \cref{ch:ex}. For instance, we could consider post-selectable quantum circuits or measurable quantum circuits. Another direction is to generalize completeness to higher dimensions, such as qutrits, qupits (prime-dimensional), or even qudits. This has been achieved very recently using our formalism of controlled PROPs \cite{blakequdit}. Additionally, the completeness of Clifford+T quantum circuits remains open and constitutes, in my opinion, one of the most important open questions in the field.

\textit{Other controlled PROP applications.}
The formalism of controlled PROPs has proven to be very useful in the context of quantum circuits (see \cref{ch:cp} and \cite{blakequdit,schober}). This suggests that the same is true for other types of graphical languages, such as Boolean circuits. It would be interesting to provide other applications of our formalism using already established results, to better reveal its full potential.

\textit{Quantum circuit optimization.}
One of the initial motivations of this thesis was to use the original complete axiomatization to develop circuit optimization methods. Due to the other contributions, this task was postponed but is still relevant today; and even more relevant than before, now that we have provided better axiomatizations and more expressive models.

\textit{General case of diagrammatic equivalence.}
The two rewriting systems provided in \cref{ch:tr} solve two sub-problems of diagrammatic equivalence. This work initiated a new research group whose current goal is to solve a more general case, using the results of this thesis as a foundation. Hence, further investigations, including practical implementations using the proof assistant Isabelle/HOL, are being conducted.

\section*{Last words}

I had the good fortune of beginning this work shortly after the completeness of quantum circuits had been established. It was truly rewarding to contribute to this wonderful research topic over the past few years. Human knowledge is built on countless tiny contributions. I like to think that this thesis is one of them.

\printbibliography[heading=bibintoc]
\listoffigures
\printindex
\printnomenclature

    \setboolean{english}{false}
    \setboolean{english}{true}
    \ifthenelse{\boolean{english}}{
    \chapter*{Abstract}
    \markboth{Abstract}{Abstract}
    \addcontentsline{toc}{chapter}{Abstract}

    From algorithm design to compilation, quantum circuits play a central role throughout quantum computing, offering a natural and universal language for describing how information is processed through elementary gates. This thesis builds on a recently introduced complete axiomatization of quantum circuits, that is, a set of axioms from which every valid equivalence between quantum circuits can be derived. We improve and extend this result in several ways.
    In particular, we provide a minimal axiomatization consisting of only ten axioms, each with a meaningful interpretation. We show that each of these axioms is necessary for completeness, and establish an impossibility result: any complete axiomatization must contain axioms involving arbitrarily many qubits.
    Furthermore, we extend completeness to more expressive fragments of quantum circuits that include new primitives such as qubit initialization, release, and discard. We show that two of these extensions circumvent the impossibility result by allowing auxiliary qubits to be used as temporary workspace.
    Additionally, we introduce controlled PROPs, a new formalism that treats control as a constructor. This versatile formalism strengthens our previous completeness results, yielding an even more compact axiomatization consisting of only five axioms.
    Finally, we tackle the problem of formally verifying quantum circuit equivalences by developing term rewriting systems for a restricted class of equivalences, paving the way for automated certification techniques.
    Together, these contributions provide a stronger foundation for wielding quantum circuits.
}{
    \chapter*{Résumé}
    \markboth{Résumé}{Résumé}
    \addcontentsline{toc}{chapter}{Résumé}

    De la conception d'algorithmes à la compilation, les circuits quantiques jouent un rôle central à tous les niveaux de l'informatique quantique, offrant un langage naturel et universel pour décrire la manière dont l'information est traitée à travers des portes élémentaires. Cette thèse s'appuie sur une axiomatisation complète des circuits quantiques récemment introduite, c'est-à-dire un ensemble d'axiomes permettant de dériver toute équivalence valide entre circuits quantiques. Nous améliorons et étendons ce résultat de plusieurs manières.
    En particulier, nous proposons une axiomatisation minimale constituée de seulement dix axiomes, chacun doté d'une interprétation significative. Nous montrons que chacun de ces axiomes est nécessaire à la complétude, et établissons un résultat d'impossibilité : toute axiomatisation complète doit contenir des axiomes faisant intervenir un nombre arbitrairement grand de qubits.
    Nous étendons également la complétude à des fragments plus expressifs de circuits quantiques, qui incluent de nouvelles primitives telles que l'initialisation, la libération et la suppression de qubits. Nous montrons que deux de ces extensions permettent de contourner le résultat d'impossibilité en autorisant l'utilisation de qubits auxiliaires comme espace de travail temporaire.
    Nous introduisons par ailleurs les PROPs contrôlées, un nouveau formalisme qui traite le contrôle comme un constructeur. Ce formalisme polyvalent renforce nos précédents résultats de complétude et conduit à une axiomatisation encore plus compacte, constituée de seulement cinq axiomes.
    Enfin, nous abordons le problème de la vérification formelle des équivalences entre circuits quantiques en développant des systèmes de réécriture de termes pour une classe restreinte d'équivalences, ouvrant ainsi la voie à des techniques de certification automatisées.
    Ensemble, ces contributions fournissent des fondements plus solides pour manier les circuits quantiques.
}

    \setboolean{english}{false}
    \setboolean{french}{true}

\end{document}